\documentclass[12pt]{article}

\usepackage{enumitem}
\usepackage{indentfirst}
\usepackage{graphicx}
\usepackage[colorlinks, citecolor=blue	,filecolor=blue,linkcolor=blue, urlcolor=blue]{hyperref}
\usepackage{xurl}
\usepackage{amsmath}
\usepackage{amsthm}
\usepackage{color}
\usepackage{amssymb}
\usepackage{pdflscape}
\usepackage{natbib}
\usepackage{mathrsfs}
\usepackage{subcaption}
\usepackage{cancel}
\usepackage{ragged2e}
\usepackage{tikz}  
\usetikzlibrary{calc}
\usepackage{pgfplots} 
\usepgfplotslibrary{fillbetween}
\usepackage{bbm}
\usepackage[dvipsnames]{xcolor}

\allowdisplaybreaks

\usepackage[paperwidth=8.5in, paperheight=12in, left=1.25in,top=1.25in,right=1.25in,bottom=1.25in,bindingoffset=0cm]{geometry}
\usepackage{setspace}

\DeclareMathSizes{12}{12}{6.5}{5.5}

\usepackage{sectsty}
\sectionfont{\large\bfseries}            % Section: bold, large

\usepackage{titlesec}
\titlespacing*{\subsection}{0pt}{0ex}{1em}
\titleformat{\subsection}[runin]
  {\normalfont\normalsize\bfseries}
  {\thesubsection.}{0.5em}{}[.]

\titlespacing*{\subsubsection}{0pt}{0ex}{1em}
\titleformat{\subsubsection}[runin]
  {\normalfont\normalsize\bfseries}
  {\thesubsubsection.}{0.5em}{}[.]

\newtheoremstyle{boldtheorem}
  {}{}                 % Space above/below
  {\normalfont}        % Body font
  {}                   % Indent
  {\bfseries}          % Theorem head font
  {.}                  % Punctuation after theorem head
  {.5em}               % Space after theorem head
  {\thmname{#1}\thmnumber{ #2}\thmnote{ (\textbf{#3})}}

\theoremstyle{boldtheorem}

\newtheorem{proposition}{Proposition}
\newtheorem{corollary}{Corollary}
\newtheorem{definition}{Definition}
\newtheorem{lemma}{Lemma}

\newtheorem{example}{Example}
\newtheorem{assumption}{Assumption}
\newtheorem{observation}{Observation}
\newtheorem{claim}{Claim}
\newtheorem{inductionhypothesis}{Induction hypothesis}
\newtheorem{theorem}{Theorem}
\newtheorem*{case}{Case}

\DeclareMathOperator*{\E}{\mathbb{E}}
\DeclareMathOperator*{\R}{\mathbb{R}}

\DeclareMathOperator*{\PP}{\mathbb{P}}
\DeclareMathOperator*{\argmax}{\textnormal{argmax}}
\DeclareMathOperator*{\entcost}{\textnormal{EntCost}}
\DeclareMathOperator*{\kl}{\textnormal{KL}}
\DeclareMathOperator*{\supp}{\textnormal{supp}}
\DeclareMathOperator*{\cav}{\textnormal{cav}}

\newcommand\beq{\begin{equation}}
\newcommand\eeq{\end{equation}}
\newcommand\bit{\begin{itemize}}
\newcommand\eit{\end{itemize}}
\newcommand\ben{\begin{enumerate}}
\newcommand\een{\end{enumerate}}
\newcommand\bea{\begin{eqnarray}}
\newcommand\eea{\end{eqnarray}}
\newcommand\beas{\begin{eqnarray*}}
\newcommand\eeas{\end{eqnarray*}}
\newcommand\beqa{\begin{eqnarray}}
\newcommand\eeqa{\end{eqnarray}}

\newcommand\marg{\textnormal{marg}}
\newcommand{\barray}{\left\{\begin{array}{ccc}}
\newcommand{\earray}{\end{array}\right.}

\newenvironment{enumerate*}%
  {\begin{enumerate}[partopsep=0pt, topsep=0pt]%
    \setlength{\itemsep}{0pt}%
    \setlength{\parskip}{0pt}%
    \setlength{\parsep}{0pt}%
    \setlist{nolistsep}} 
  {\end{enumerate}}

\newenvironment{enumerateroman*}%
  {\begin{enumerate}[partopsep=0pt, topsep=0pt, label=(\roman*)]%
    \setlength{\itemsep}{0pt}%
    \setlength{\parskip}{0pt}%
    \setlength{\parsep}{0pt}%
    \setlist{nolistsep}} 
  {\end{enumerate}}

\newenvironment{itemize*}%
  {\begin{itemize}[partopsep=0pt, topsep=0pt]%
    \setlength{\itemsep}{0pt}%
    \setlength{\parskip}{0pt}%
    \setlength{\parsep}{0pt}}
  {\end{itemize}}

\newenvironment{enumerate*bracket}%
  {\begin{enumerate}[(1)]%
    \setlength{\itemsep}{0pt}%
    \setlength{\parskip}{0pt}}%
  {\end{enumerate}}

\begin{document}

{
\setstretch{1.0}

\title{Bilateral Trade with Costly Information Acquisition\footnote{This paper is based on Chapter 3 of Daniil Larionov's PhD dissertation at the University of Mannheim. We are especially grateful to Tommaso Denti for many insightful conversations. We thank Alex Bloedel, Nina Bobkova, Tilman B\"orgers, Laura Doval, H\"ulya Eraslan, Andr\'es Espitia, Michael Greinecker, Vitali Gretschko, Samuel H\"afner, Pavel Ilinov, Nenad Kos, Takashi Kunimoto, Jiangtao Li, J\"org Lingens, Andrei Matveenko, Mich\`ele M\"uller-Itten, Marco Ottaviani, Martin Peitz, Paolo Piacquadio, Luciano Pomatto, Justus Preusser, Doron Ravid, Nicolas Schutz, Egor Starkov, Roland Strausz, Bruno Strulovici, Bal\'azs Szentes, Stefan Terstiege, Thomas Tröger, Elias Tsakas, C\'edric Wasser, Yaron Yehezkel, Gabriel Ziegler, the seminar participants at ZEW Mannheim, the University of Copenhagen, the HKU Business School, Kobe University, Humboldt University of Berlin,  Maastricht University, the University of St. Gallen, Singapore Management University, Bocconi University and the audiences of the 2024 MaCCI Annual Conference, the 2024 MaCCI IO day, the 2024 North American Summer Meeting of the Econometric Society, the 2024 EEA-ESEM meeting, ASSA 2025 Annual Meeting, the Nordic Economic Theory Group, the 14th Conference on Economic Design, the 24th Annual SAET Conference, and the 2025 World Congress of the Econometric Society for their useful comments and suggestions. Daniil Larionov gratefully acknowledges support by the German Research Foundation (DFG) through CRC TR 224 (Project B01). Takuro Yamashita gratefully acknowledges funding from the European Research Council (ERC) under the European Union's Horizon 2020 research and innovation program (grant agreement No 714693),  ANR under grant ANR-17-EURE-0010 (Investissements d'Avenir program), and Japan Society for the Promotion of Science (JSPS, grant No 23K01311).}   }
\author{Daniil Larionov\footnote{University of M\"unster.  \href{mailto:daniil.larionov@wiwi.uni-muenster.de }{daniil.larionov@wiwi.uni-muenster.de}.  $^{\ddagger}$Institute of Social and Economic Research, University of Osaka. \href{mailto:yamashita@iser.osaka-u.ac.jp}{yamashita@iser.osaka-u.ac.jp}.}   \and Takuro Yamashita$^{\ddagger}$ } 
\date{December 24, 2026 \\[0.2cm]
Click \href{https://www.daniillarionov.com/research/bilateral_trade_with_costly_information_acquisition.pdf}{here} for the latest version.
}
\maketitle

}

{
\setstretch{1.25}

\begin{small}
 \noindent \textbf{Abstract.} We extend the classical market-for-lemons environment to allow the buyer and the seller to acquire costly, flexibly chosen information before trading an indivisible good. Each party can learn about both the good's value and what the other party knows. We show that a bilateral trade mechanism attains ex post efficiency only if it induces information choices that make the parties' interim beliefs \textit{common knowledge}. Under entropy-based information costs, any implementable ex post efficient mechanism is payoff-equivalent to a price coordination mechanism with termination fees. Without intermediation, no trading mechanism can sustain non-trivial learning in any ex post efficient equilibrium. An intermediary can help overcome this impossibility by subsidizing trade on the equilibrium path and threatening off-path money burning to align the parties' information choices.  \\

 \noindent\textbf{Keywords:} Bilateral Trade, Flexible Information
Acquisition, Mechanism Design, Common Knowledge, Rational
Inattention, Intermediation.

\noindent\textbf{JEL Classification:} D61, D82, D83, D86.
\end{small}
}

\newpage

\section{Introduction}

On February 1, 2008, Microsoft offered to acquire Yahoo for \$31 per share, a 62 percent premium over Yahoo's closing price the preceding day \citep{Microsoft2008Yahoo}. The proposed merger would combine Microsoft's dominance in computer software with Yahoo's substantial presence in internet search and online advertising.  Yahoo rejected the proposal as ``substantially undervaluing'' its business and reportedly sought as much as \$40  per share, more than twice its pre-announcement share price \citep{Clark2008Yahoo}. Microsoft indicated its willingness to raise the offer to \$33 per share, but the parties ultimately failed to reach an agreement, and Microsoft withdrew from the negotiations on May 3, 2008 \citep{Microsoft2008Yahoowithdrawal}.

The negotiations failed even though both companies publicly recognized substantial potential gains from the merger. Microsoft expected at least \$1 billion in annual synergies from economies of scale in advertising, the combination of engineering resources, the elimination of redundancies, and innovation \citep{Microsoft2008Yahoo}. Yahoo, in turn, cited analysts' estimates of \$2-3 billion in a March 2008 investor presentation \citep{Yahoo2008SEC}, a substantial amount relative to its 2007 revenue of approximately \$7 billion \citep{Yahoo2007Results}. Yet, despite the prospect of such gains from trade, the parties could not agree on a transaction price.

The failure to realize gains from trade is a well-known phenomenon in economics. In his seminal analysis of markets for ``lemons,'' \cite{Akerlof1970} showed how sellers' \textit{exogenously given} private information about the quality of their goods can prevent efficient trade. Much of the subsequent literature on bilateral trade has similarly focused on exogenous informational asymmetries between buyers and sellers. However, in many economically important bilateral negotiations, information is \textit{endogenous}, as buyers and sellers make costly, strategic investments in learning. In the Microsoft-Yahoo negotiations, for example, both parties sought to learn about the potential value of the merger and improve their negotiating positions. Microsoft reported having devoted ``considerable time and resources" to analyzing the merger proposal \citep{Microsoft2008Yahoo}, while Yahoo's board held over twenty meetings to review it \citep{Yahoo2008SEC2}. The companies' senior management teams and financial advisors met in person seven times. During those meetings, Yahoo shared its assessment of potential synergies from the merger and ``sought to understand Microsoft's thinking with regard to the regulatory issues" \citep{Yahoo2008SEC2}. Thus, the meetings involved a significant effort to share information and \textit{learn what the other party knows}.

Similar informational considerations arise in many other settings involving complex bilateral negotiations, such as procurement contracts, patent licensing, real estate, and financial transactions. Motivated by these examples, we introduce \emph{two-sided flexible information acquisition} into the classical bilateral trade environment \`{a} la \cite{Akerlof1970} and study its implications for the possibility of efficient trade. 

In our model, a buyer and a seller can trade an indivisible good. The buyer's and the seller's valuations for the good depend on an unknown state of the world. As in \cite{Akerlof1970}, we assume that the buyer's valuation always exceeds the seller's valuation, so that there are gains from trade in every state\footnote{We discuss how our results extend to more general settings, including the private-values environment of \cite{MyersonSatterthwaite1983}, in \hyperref[extensions_section]{Appendix~\ref*{extensions_section}}.}.  Both parties are initially uninformed about the state and share a common prior. The trade between the parties is facilitated by a trading mechanism. We \textit{do not} restrict attention to take-it-or-leave-it offers or any other fixed mechanism. Instead, we consider \textit{a general class of mechanisms}, allowing arbitrary message spaces, allocation and payment rules.

Before trading, each party can acquire information by choosing a costly signal. Rather than restricting information acquisition to a fixed family of signals, we allow each party to choose flexibly what to learn. Signals may reveal information not only about the payoff-relevant state but also about what the other party knows about that state, what the other party knows about the first party's information, and so on. \textit{Higher-order uncertainty} thus plays a central role in our model. To accommodate such rich information structures, we develop a novel ranking of signals.  When two signals induce the same distribution of posterior beliefs about the other party's signal realizations, we compare their payoff-informativeness using a novel refinement of the classical \cite{Blackwell1951} order. Otherwise, the signals are left incomparable. We require information costs to be strictly increasing in informativeness according to this ranking, but impose no further restrictions on their form. This flexibility is motivated by the informational complexity of real-world negotiations, where parties acquire information about both the value of a transaction and each other's knowledge.

Our primary focus is on \textit{ex post} efficient mechanisms. Since gains from trade are positive in every state, \textit{ex post} efficiency requires trade to occur with probability one, regardless of what the parties learn in equilibrium. Thus, the parties do not need to acquire information to determine whether trade should take place. Nevertheless, depending on the trading mechanism, they may have private incentives to acquire information in order to gain an informational advantage over the other party and thereby secure more favorable terms of trade. A mechanism therefore affects not only the parties' incentives to report information but also their incentives to acquire it. Their information acquisition choices give rise to a \cite{Harsanyi1967} type space, with signal realizations serving as endogenously determined types. We refer to the joint distribution of these signal realizations and the payoff-relevant state as an \textit{information structure}. We call an information structure \textit{efficient} if it is induced by the parties' signal choices in an \textit{ex post} efficient equilibrium of \textit{some} bilateral trade mechanism.

We establish a striking epistemic restriction on efficient information structures. Under any efficient information structure, the parties' interim beliefs about the payoff-relevant state must be \textit{common knowledge}. More precisely, whenever a signal realization profile occurs with positive probability, the corresponding signal realizations of the two parties induce exactly the same posterior beliefs about the state. Remarkably, this result holds even for asymmetric information costs, for information costs that are bounded above by an arbitrarily small positive constant, and for a very general class of trading mechanisms, including those that \textit{subsidize trade}.

Because the information structure is itself an equilibrium outcome in our model, the common knowledge restriction places a fundamental limit on what trading mechanisms can achieve. Our result thus extends the classical insight of \cite{Akerlof1970} to a setting in which both parties strategically acquire flexible information and provides a new theoretical perspective on why complex bilateral negotiations, such as those between Microsoft and Yahoo, may fail to realize anticipated gains from trade. With flexible two-sided information acquisition, an \textit{ex post} efficient mechanism must not only provide incentives for trade but also induce signal choices that generate common knowledge of beliefs. Unless a mechanism is \textit{informationally fine-tuned} to induce common knowledge of beliefs, it cannot attain \textit{ex post} efficiency.

The need for informationally fine-tuned mechanisms arises from a tension between the private benefits and costs of information. Information can be privately valuable because it may allow a party to secure more favorable terms of trade given the other party's information. In particular, a buyer may seek information to avoid paying too much for a \textit{lemon}, while a seller may seek it to avoid selling a \textit{peach} too cheaply. Yet acquiring information is costly. If a party can deviate to a signal that is strictly less payoff-informative while preserving the joint distribution of the two parties' signal realizations, her expected gross payoff from trade remains unchanged while her information cost strictly decreases, making her deviation profitable. Our proof shows that at least one party has an opportunity for precisely such a profitable deviation whenever the parties' posterior beliefs are not common knowledge.

The incentives underlying our common knowledge result have broader implications for the design of trading mechanisms. To explore these implications, we consider environments in which information costs are proportional to the expected reduction in entropy of the payoff-relevant state. In these environments, each party's information cost depends only on the distribution of her posterior beliefs about the state, while the correlation between the parties' signals can vary without affecting their costs. We therefore refer to these as \textit{Entropy} environments with a \textit{free correlation device (FCD)}.

In Entropy-FCD environments, we obtain a complete characterization of implementable trading mechanisms and the information structures that can arise in equilibrium under voluntary participation, without restricting attention to \textit{ex post} efficient outcomes. Combining this characterization with our common knowledge result, we show that any \textit{ex post} efficient bilateral trade mechanism satisfying voluntary participation is payoff-equivalent to a \textit{price coordination mechanism with termination fees}. In a price coordination mechanism with termination fees, the parties may choose to abstain or pick an offer from a menu of offers specifying transaction prices. If either party abstains, trade does not occur and no payments are made. If both parties select the same offer, trade takes place at the corresponding prices; otherwise, negotiations terminate and the parties incur the associated termination fees.

Termination fees are a familiar feature of complex negotiations. They are particularly prevalent in mergers and acquisitions\footnote{The use of termination fees is by no means confined to mergers and acquisitions. In commercial real estate, a 2015 agreement for the sale of three properties involving Global Income Trust and Griffin Capital stipulated termination fees of up to \$3 million, payable under specified circumstances \citep{SEC2015}. In pharmaceutical licensing, Replidyne's agreement with Asubio Pharma stipulated a termination fee of up to 375 million yen \citep{ReplidyneSEC2008}. Upon terminating its license to develop and commercialize an antibiotic in June 2008, Replidyne paid the full amount \citep{ReplidyneSEC2009}.}. \cite{BatesLemmon2003}'s seminal paper documents that, by 1998, more than 60\% of merger transactions in their sample included termination fees payable by the target, while approximately 13\% included termination fees payable by the acquirer. More recently, a report by \cite{Weil2026} finds that all U.S. sponsor-backed going-private transactions in their 2025 sample included termination fees payable by the target, while 80\% also included termination fees payable by the acquirer. The amounts at stake can be substantial. For example, the original 2022 merger agreement between Microsoft and Activision Blizzard stipulated a termination fee of approximately \$2.27 billion payable by Activision Blizzard and a reverse termination fee of up to \$3 billion payable by Microsoft under different termination contingencies \citep{SEC2022}.

In our model, termination fees play a distinct \textit{commitment role}. By penalizing disagreements over terms of trade, they align the parties' information acquisition incentives. Since such disagreements never occur in an \textit{ex post} efficient equilibrium, these fees fulfill their purpose without being paid along the equilibrium path. This commitment mechanism is consistent with the \textit{efficiency theory} of termination fees, which receives empirical support in the corporate finance literature on mergers and acquisitions. In particular, \cite{Officer2003} argues that termination fees encourage prospective acquirers to undertake transaction-specific investments and reveal valuable private information. Similarly, \cite{BatesLemmon2003} emphasize the role of termination fees in protecting negotiating parties against negotiation costs and information externalities. Our theoretical analysis provides an additional commitment rationale for termination fees: by discouraging disagreements, they help sustain the common knowledge of beliefs necessary for \textit{ex post} efficient trade.

The commitment role of termination fees also reveals a limitation of \textit{unintermediated} trading mechanisms. A trading mechanism is unintermediated if it never allows a third party to retain the good and is \textit{ex post} budget balanced. Under \textit{ex post} budget balance, a payment that penalizes one party necessarily benefits the other, so termination fees cannot penalize both parties for disagreement at the same time. An unintermediated mechanism can therefore control the parties' incentives to acquire information only imperfectly. Formalizing this tension, we show that, when the parties' valuation ranges overlap, no unintermediated mechanism can sustain nontrivial information acquisition in an \textit{ex post} efficient equilibrium. Efficient unintermediated trade is thus possible only without learning, that is, only when gains from trade are large enough so that a single price can deter costly learning. When they are not, efficient unintermediated trade is impossible altogether.

This impossibility theorem is similar in spirit to the classical result of \cite{MyersonSatterthwaite1983}, but rests on a fundamentally different incentive problem. Whereas their impossibility arises from incentives to misrepresent exogenously given private information, ours stems from incentives to acquire information in the first place. In our setting, \textit{ex post} efficiency requires common knowledge of posterior beliefs, yet sustaining distinct posteriors requires off-path penalties for disagreement that cannot be imposed on both parties through budget-balanced transfers. Consequently, efficient unintermediated trade is possible only without learning, and becomes impossible altogether when no efficient no-learning equilibrium can be sustained.

\input{figures/efficiency_in_entropy_fcd/role_of_intermediation.tex}

These limitations of unintermediated trade naturally raise the question of whether intermediation can restore efficiency and at what cost. To investigate this, we consider an intermediary that maximizes her expected revenue subject to \textit{ex post} efficiency and voluntary participation by both trading parties. We use our \textit{common knowledge theorem}  to show that the intermediary's problem can be reformulated as a family of Bayesian persuasion problems à la \cite{KamenicaGentzkow2011}, in which the intermediary optimizes over Bayes-plausible distributions of \textit{common} posterior beliefs.

We solve the intermediary's problem explicitly in a \textit{symmetric binary environment} with two equally likely states, identical Entropy-FCD information costs, and constant gains from trade across states. In this simplified setting, we characterize the solution in terms of just two parameters: the gains from trade, $\textnormal{gft}$, and the difference in the parties' valuations across states, $\delta$, both normalized by the scale of information costs.

\hyperref[fig:role_of_intermediation_in_symmetric_binary_environments]{Figure \ref{fig:role_of_intermediation_in_symmetric_binary_environments}} illustrates the solution and highlights two distinct roles of intermediation in restoring \textit{ex post} efficiency. In its \textit{financing role}, an intermediary subsidizes trade when gains from trade are insufficient to cover the costs of efficient implementation. In its \textit{commitment role}, she uses termination fees to align the parties' information acquisition incentives and sustain common knowledge of beliefs.

In order to better understand these two roles, recall that our impossibility theorem rules out nontrivial learning in efficient unintermediated trade, but not efficient trade without learning. With sufficiently large gains from trade, a single price leaves both parties enough surplus to deter deviations involving costly learning and selective withdrawal from trade. As $\delta$ increases, however, these deviations become more attractive, raising the gains from trade needed to sustain efficiency without intermediation. The {\color{blue}solid blue curve} marks the resulting threshold for efficient unintermediated trade. Below this curve, no single price can deter such deviations by both parties.

An intermediary may try to overcome this incentive problem by inducing nontrivial learning, backed by termination fees that penalize both parties for off-path disagreement. Her optimal learning policy depends only on $\delta$. When $\delta$ is small, the parties' valuations differ little across states relative to information costs, and the intermediary optimally induces no learning. Beyond a critical threshold $\delta^*$, however, she induces increasingly informative signals in the \cite{Blackwell1951} sense, approaching full revelation of the state as $\delta\to\infty$. Her optimal revenue, by contrast, depends on both $\delta$ and the gains from trade. The {\color{magenta}dashed magenta curve} marks the intermediary's break-even threshold, below which efficient implementation requires subsidies.

For $\delta>\delta^*$, a distinct region emerges between the {\color{blue}solid blue curve} and the {\color{magenta}dashed magenta curve} in which efficient unintermediated trade is impossible, yet the intermediary can restore efficiency with nonnegative expected revenue. Here, intermediation provides \textit{commitment without financing}. This contrasts with the classical literature on bilateral trade, which emphasizes the subsidies required for efficient implementation \citep{MyersonSatterthwaite1983}. In our setting, the obstacle is instead the inability of budget-balanced transfers to sustain nontrivial information acquisition and maintain common knowledge of posterior beliefs at the same time. By committing to termination fees that penalize both parties for off-path disagreement, an intermediary can overcome this obstacle without having to subsidize trade.

\section{Related literature}

Our paper connects several strands of the literature on information acquisition, strategic incentives, and the design of contracts and economic institutions.

\subsection{Bilateral trade, efficiency, and information} Our primary contribution is to the classical literature on efficient bilateral trade under asymmetric information, which builds on the seminal papers of \cite{Akerlof1970} and \cite{MyersonSatterthwaite1983}. Subsequent papers in that literature examine efficient trade under interdependent valuations, correlated information, risk aversion, and various budget-balance requirements (see, e.g., \cite{Samuelson1984}, \cite{gresik1991}, \cite{FieselerKittsteinerMoldovanu2003}, and, more recently, \cite{GarrattPycia2026} and \cite{KunimotoZhang2026b,KunimotoZhang2026a}).

Building on the classical literature, \cite{carroll2016} studies the breakdown of trade through contagious adverse selection. Like ours, his framework accommodates rich hierarchies of beliefs about the parties' valuations. For a fixed payoff environment and trading mechanism, he bounds the expected welfare loss in the best equilibrium across all information structures. \cite{Schottmueller2023} jointly optimizes the information structure and trading mechanism to maximize expected gains from trade. Like us, he emphasizes the structural properties of information, characterizing optimal information structures under signal independence. \cite{KartikZhong2026} study robust predictions in bilateral trade with interdependent values, characterizing the set of payoffs attainable under posted prices across all information structures.

In contrast to these papers, in which the trading parties take their information as given, we study the possibility of efficient bilateral trade under \emph{endogenous} information acquisition by the parties themselves. \cite{MadaraszPycia2026} consider a closely related problem. In their baseline model, a privately informed buyer chooses a costly experiment that determines what both parties learn\footnote{In Appendix B.3, \cite{MadaraszPycia2026} note that their results extend to environments in which the seller can also choose a costly experiment, either simultaneously with or after the buyer.}. The seller observes the experiment choice and her own signal realization before making a take-it-or-leave-it offer. \cite{MadaraszPycia2026}'s  remarkable \textit{cost-over-content} theorem establishes that, in a broad class of payoff environments, each buyer type chooses a least-cost experiment regardless of its informational content.

There are, however, important differences between our paper and \cite{MadaraszPycia2026}. We focus on \emph{ex post} efficiency, assume fully flexible information acquisition with hidden signal choices and private signal realizations, and allow for arbitrary trading mechanisms. Our common knowledge theorem thus complements their cost-over-content theorem. Whereas their theorem restricts the cost of equilibrium experiments under take-it-or-leave-it offers\footnote{In an earlier version \citep{MadaraszPycia2025}, the authors study more general mechanisms. More precisely, they introduce endogenous information into the setting of \cite{MyersonSatterthwaite1983}. Under publicly observed signal choices and realizations, they show that efficient trade requires both parties to choose their least-cost signals. Their analysis is restricted to budget-balanced and individually rational mechanisms. Their result thus again restricts the cost, rather than the joint informational content, of equilibrium signals. Moreover, our common knowledge theorem imposes none of their restrictions on the trading mechanisms and relies on a very different proof strategy.}, ours restricts their joint informational content in any \emph{ex post} efficient equilibrium, irrespective of the trading mechanism. In particular, the parties' equilibrium signals need not be least-cost in our framework.

Unlike in the baseline model of \cite{MadaraszPycia2026}, signal choices are hidden in \cite{JanssenRoy2025}. Like us, they study bilateral trade with two-sided learning and gains from trade in every state\footnote{Earlier contributions to bilateral trade with two-sided information acquisition include \cite{Dang2008}, who studies ultimatum bargaining with binary common values, and \cite{FarhiTirole2015}, who study bundled versus piecemeal bargaining over assets with safe and risky components.}. In their setting, however, each party simply decides whether to learn the good's quality at a fixed cost, and trade proceeds through a take-it-or-leave-it offer by the seller. They establish the existence of an efficient equilibrium with asymmetric information in the game with costless learning that can be approximated by equilibria with strictly positive acquisition costs. At strictly positive costs, however, efficiency under their bargaining protocol requires both parties to remain uninformed. By contrast, the more general trading mechanisms we consider can incentivize costly learning without distorting the allocation. Under fully flexible learning and hidden signals, we nevertheless establish that the parties' interim beliefs must be common knowledge in any \emph{ex post} efficient equilibrium.

Hidden signals also feature in the analysis of \cite{PavanTirole2026}. They study Stackelberg games in which a leader acquires information before interacting with a follower, a framework that nests \cite{Akerlof1970}. Of particular relevance to our paper is their extension of the Akerlof model to fully flexible learning by the seller under entropy costs. They characterize when an efficient equilibrium exists in which the seller remains uninformed. Our results speak directly to the robustness of their findings to two-sided learning and the availability of more general trading mechanisms. In particular, our results for Entropy-FCD environments establish that, even allowing for arbitrary mechanisms, efficient unintermediated trade is possible if and only if a single price deters \textit{both parties} from learning and selectively opting out.

While \cite{PavanTirole2026} study flexible learning by the seller, a closely related literature focuses on flexible learning by the buyer. \cite{RoeslerSzentes2017} characterize buyer-optimal information structures when the seller observes the buyer's experiment choice before setting a price. Making experiment choices private and costly, \cite{RavidRoeslerSzentes2022} show that equilibria converge to the Pareto-worst free-learning equilibrium as acquisition costs vanish, resulting in inefficient trade. \cite{Ravid2020} allows the buyer to learn about both the good's quality and the terms of the seller's offer. Moving beyond posted prices, \cite{Mensch2020} characterizes revenue-maximizing mechanisms for buyers who can privately acquire costly information about their valuations. \cite{MenschRavidThereze2026} extend the analysis of flexible learning to monopolistic screening with endogenous product quality. Our paper complements this literature by allowing for flexible learning on both sides of the market.

Two-sided learning is also considered in the robust mechanism design framework of \cite{Carroll2019}. In a bilateral trade model with binary private values, he characterizes mechanisms that maximize worst-case expected welfare, net of information costs, across a broad class of \emph{information games} in which both parties can take costly actions to influence their own or each other's information. Whereas his analysis seeks robustness across information games, ours characterizes the restrictions that fully flexible information acquisition imposes on efficient trade across all trading mechanisms.

\subsection{Flexible learning in games and mechanism design}

Beyond its implications for bilateral trade, our paper contributes to the growing literature on flexible learning in games and mechanism design. Particularly close to our approach is that of \cite{Denti2023}, who studies Bayesian games and, like us, allows players to acquire information about both the payoff-relevant state and their opponents' signals. Unlike us, however, he fixes the game and studies the implications of  information acquisition for equilibrium behavior, whereas we derive predictions for information structures in \emph{ex post} efficient equilibria that are robust to the choice of a trading game.

\cite{DentiRavid2025} share our interest in deriving robust predictions under flexible learning, but pursue a different notion of robustness. Holding the game fixed, they characterize the equilibrium behavior attainable across a rich class of learning technologies. In particular, they identify a refinement of Bayes correlated equilibrium that characterizes exactly the attainable distributions of states and actions.

\cite{GleyzeandPernoud2023} ask how the choice of mechanism shapes agents' incentives to learn. Allowing agents to acquire costly information about both their own and others' preferences in a mechanism design setting with transferable utility, they introduce a notion of \emph{informationally simple} mechanisms, i.e., those in which agents have no incentive to acquire information about anyone's preferences but their own. Informational simplicity is necessary for the existence of a dominant-strategy equilibrium in the extended game that includes information acquisition. They show, however, that this condition generically rules out most economically meaningful mechanisms\footnote{In subsequent work, \cite{PernoudGleyze2026} derive structural properties of equilibrium information choices in standard auctions. Like our common knowledge theorem, their analysis reveals restrictions on what agents learn in equilibrium. Relatedly, \cite{TerstiegeWasser2022} study endogenous information choices in an auction setting in which the seller designs a revenue-maximizing mechanism after observing the bidders' information disclosure choices.}. Interestingly, our common knowledge theorem offers a strikingly different perspective on the informational requirements for efficient trade, requiring the parties to perfectly coordinate what they learn about the payoff-relevant state.

\subsection{Rich signal spaces}

Our approach to flexible information acquisition builds on modeling a rich signal space of finite measurable partitions of a common probability space. This approach dates back to \cite{GreenandStokey1978} and has since been adopted in the literature on information design, notably in Bayesian persuasion with multiple senders \citep{GentzkowKamenica2017}. More recently, \cite{BrooksFrankelKamenica2024} study informational comparisons in rich signal spaces, while \cite{BrooksFrankelKamenica2025} examine their relationship to \cite{Harsanyi1967} type spaces.

\cite{FrankelKamenica2026} study two-player games with flexible information acquisition on a rich signal space. Unlike us, they fix both the game and the marginal experiments induced by the players' signals, focusing on the players' incentives to correlate signals. In our framework, both the marginal experiments and their correlation structure are endogenous. This additional flexibility is central to our common knowledge theorem, whose proof relies on deviations that change what a player learns about the payoff-relevant state while preserving what she learns about the other player's signal. Exploiting this flexibility, we derive structural restrictions on efficient equilibrium information choices that hold across \textit{all bilateral trade games}.

\subsection{Common knowledge, agreement, and no-trade theorems}

Our paper relates naturally to the literature on common knowledge and agreement. \cite{Aumann1976} shows that agents with a common prior must agree on their posterior beliefs whenever those beliefs are common knowledge. Our theorem provides an endogenous counterpart to this insight in bilateral trade: common knowledge of the parties' posterior beliefs is not an assumption but a consequence of their information choices.

The connection between agreement and willingness to trade is central to the literature on no-trade theorems \citep{MilgromStokey1982,Morris1994}. More recently, \cite{Morris2020} and \cite{ArieliBabichenkoSandomirskiyTamuz2021} use no-trade conditions to characterize the joint distributions of posterior beliefs consistent with a common prior. Our results impose a further restriction on such distributions that stems not from common-prior consistency alone but from the parties' incentives to acquire information.

\subsection{Costly information and informational comparisons}

Our approach to flexible learning extends the theory of information costs to strategic settings. Building on \cite{Blackwell1951}, we develop a novel approach to comparing the informational content of signals. In our framework, a signal induces a distribution of posterior beliefs about the payoff-relevant state and a distribution of posterior beliefs about the other player's signal. Whenever two signals of a given player induce the same distribution of posterior beliefs about the other player's signal, we compare their payoff-informativeness using the \cite{Blackwell1951} order on the induced distributions of posterior beliefs about the state. Otherwise, the two signals are left incomparable.

If the payoff-relevant state is binary, our common knowledge theorem holds for any cost function that is strictly increasing in our informational ranking. To extend the result beyond binary states, we refine our notion of payoff-informativeness by introducing the idea of  \textit{conditional informativeness}. In a nutshell, whenever pooling a subset of payoff-relevant states yields the same distribution of posterior beliefs under both signals, we apply the \cite{Blackwell1951} order conditional on that subset. This refined informational ranking is consistent with the expected reduction in Shannon entropy of the payoff-relevant state, which is widely used in the rational inattention literature \citep{Sims2003,MatejkaMckay2015, CaplinDeanLeahy2019}.

Much of the literature on information costs has pursued generalizations of the entropy specification within a decision-theoretic framework, without explicitly accounting for higher-order information in strategic interactions. \cite{CaplinDeanLeahy2022} introduce several classes of posterior-separable costs and provide a behavioral characterization of the entropy cost. \cite{DentiMarinacciRustichini2022} examine when posterior-based costs can be derived from costs defined over Blackwell experiments. \cite{PomattoStrackTamuz2023} provide an axiomatic characterization of experiment-based costs that feature constant marginal costs of information production. \cite{BloedelZhong2025} derive information costs from optimal sequential learning, providing an optimization-based foundation for uniformly posterior-separable costs. More recently, \cite{ChengKim2026} characterize information costs that are monotone with respect to the  \cite{Blackwell1951} order. In contrast to this literature, our approach explicitly allows a player's information cost to depend on both players' signal choices and formulates cost monotonicity in terms of informational comparisons that distinguish between learning about the payoff-relevant state and learning about the other's information.

\section{Model}

\label{model section}

\subsection{Environment}

An indivisible good can be traded between two players, a seller and a buyer. Their valuations for the good depend on a payoff-relevant state $\theta \in \Theta$, where $\Theta$ is finite and $|\Theta| \geq 2$. In state $\theta$, the buyer's and seller's valuations are $u^b(\theta)$ and $u^s(\theta)$, respectively. 
In the baseline model, we assume that $u^b(\theta) > u^s(\theta)>0$ for all $\theta \in \Theta$, so that there are gains from trade in every payoff-relevant state. This specification accommodates, in particular, the finite counterpart of the classical market-for-lemons setting of \cite{Akerlof1970}\footnote{In \hyperref[extensions_section]{Appendix~\ref*{extensions_section}}, we discuss how to extend our results to a general interdependent-values setting. This broader formulation also nests the private-values model of \cite{MyersonSatterthwaite1983}.}.

We assume that neither player knows the true payoff-relevant state at the outset. However, the players may choose to acquire information about it.   To model information acquisition, we introduce a probability space $\left( \Omega, \mathcal{F}, \mathbb{P} \right)$, where $\Omega$ is an \textit{uncountable} Polish space of fundamental states of the world, $\mathcal{F}$ is the Borel $\sigma$-algebra on $\Omega$, and $\mathbb{P}$ is a \textit{non-atomic} probability measure on $(\Omega, \mathcal{F})$. The uncountability of $\Omega$ and non-atomicity of $\mathbb P$ provide sufficient underlying uncertainty to support a rich class of information structures. The payoff-relevant state is determined by a random variable $\mathbf{\Theta}: \Omega \rightarrow \Theta$. The mapping $\mathbf{\Theta}$ is commonly known among the players, but the realized fundamental state $\omega \in \Omega$ is unobserved by both players. The probability space $\left(\Omega,\mathcal F,\mathbb P\right)$ thus represents the uncertainty about all primitive aspects of the environment, while the random variable $\mathbf{\Theta}$ extracts the payoff-relevant component of that uncertainty.  The law of $\mathbf{\Theta}$, denoted by $\mu_0 \in \Delta(\Theta)$, constitutes the players' common prior over payoff-relevant states. Without loss of generality, we take $\Theta = \textnormal{supp}(\mu_0)$ so that $\mu_0$ has full support; that is $\mu_0(\theta) > 0$ for all $\theta \in \Theta$.

Players acquire information by choosing signals. A signal for player $p$ is a \textit{finitely valued} random variable \(\sigma^p:\Omega\to S^p\). Without loss of generality, we take $S^p$ to be a finite subset of \(\mathbb N\) and $S^p = \textnormal{supp}(\sigma^p)$, and denote the set of all signals of player \(p\) by:
\begin{equation*}
  \Sigma^p \equiv \left\{ \sigma^p:\Omega \to  \mathbb{N} \mid \text{$\sigma^p$ is measurable and finitely valued} \right\}.
\end{equation*}

Information acquisition is costly. Because a player's signal may resolve uncertainty not only about the payoff-relevant state but also about the other player's information, the cost of information acquisition may depend on the entire signal profile. Formally, player \(p\)'s information cost is given by $c^p:\Sigma^p\times\Sigma^{-p}\to\mathbb{R}_{+}\cup\{+\infty\}$. We encode player-specific technological infeasibility by allowing her cost $c^p$ to take the value $+\infty$. To avoid trivial solutions, we assume that for any $\sigma^{-p} \in \Sigma^{-p}$, there exists  $\sigma^p_0 \in \Sigma^p$ such that $c^p(\sigma^p_0, \sigma^{-p}) < +\infty$. For instance, $\sigma_0$ could be a signal that reveals no information, with  $c^p(\sigma_0, \sigma^{-p}) = 0$ for every $\sigma^{-p} \in \Sigma^{-p}$. We introduce an informativeness ranking on signals and discuss information cost functions in more detail in \hyperref[conditionally monotone cost of information acquisition section]{Section~\ref*{conditionally monotone cost of information acquisition section}}.

\subsection{Mechanisms, timing, and payoffs}
Trade between the seller and the buyer is governed by a mechanism specified at the \textit{ex ante} stage. A mechanism is a tuple $(M,q,t)$, where $M=M^b\times M^s$ and $M^p$ is a finite message space for player $p$. The allocation rule is $q=(q^b,q^s)$, where $q^b:M\to[0,1]$ specifies the probability that the buyer receives the good, and $q^s:M\to[0,1]$ specifies the probability that the seller gives up the good following each message profile. Naturally, we assume that the mechanism satisfies \textit{physical feasibility}, i.e., $0 \leq q^b(m) \leq q^s(m) \leq 1$ for all $m \in M$. The payment rule is $t=(t^b,t^s)$, where $t^b:M\to\mathbb R$ denotes the payment made by the buyer to the mechanism and $t^s:M\to\mathbb R$ denotes the payment made by the mechanism to the seller. The timing of the entire interaction is as follows:
\begin{enumerate*}

\item A mechanism $\big{(} M, q, t  \big{)} $ is publicly announced.

\item $\omega \in \Omega$ is drawn according to $\mathbb{P}$, but nobody observes it. 

\item Each player $p$ simultaneously and privately chooses   $\sigma^p \in \Sigma^p$.

\item Each player $p$ simultaneously and privately observes $s^p=\sigma^p(\omega)$.

\item Each player $p$ simultaneously and privately sends $m^p \in M^p$ to the mechanism.

\item Allocations and transfers are determined according to ${(} q, t   {)}$.
\end{enumerate*}

Payoffs are quasilinear, with the buyer's utility from not receiving the good and the seller's utility from retaining it normalized to zero.  Under this normalization, the buyer gets $q^b(m)u^b(\theta) - t^b(m) - c^b(\sigma^b, \sigma^s)$, the seller gets $t^s(m) - q^s(m)u^s(\theta)  - c^s(\sigma^s, \sigma^b)$, where $\theta = \mathbf{\Theta}(\omega)$ and $c^p$ is the cost of information acquisition for player $p$.

\subsection{Voluntary participation in trade}

We \textit{do not} generally impose voluntary participation in trade. Our main result, the common knowledge of beliefs, established in \hyperref[perfect correlation of signal realizations lemma]{Theorem~\ref*{perfect correlation of signal realizations lemma}}, holds \textit{both with and without it}. Some of our applications, however, require voluntary participation, so we introduce its definition.
\begin{definition}[\textbf{Voluntary participation in trade}] 
  \label{voluntary_participation_definition} 
  A mechanism $\left( M, q, t \right)$ admits voluntary participation in trade if for each player $p$, there is a message $m_{\emptyset}^p \in M^p$ such that $q^b(m_{\emptyset}^p, m^{-p}) = t^b(m_{\emptyset}^p, m^{-p}) = q^s(m_{\emptyset}^p, m^{-p}) = t^s(m_{\emptyset}^p, m^{-p}) = 0$ for any message $m^{-p} \in M^{-p}$ of the other player.
  We refer to $m_{\emptyset}^p$ as the \textit{opt-out message} of player $p$.
\end{definition}

\subsection{Budget balance and intermediation}
 We \textit{do not} generally impose budget balance on the mechanisms, neither \textit{ex ante}, nor \textit{ex post}. In particular, the common knowledge result of \hyperref[perfect correlation of signal realizations lemma]{Theorem~\ref*{perfect correlation of signal realizations lemma}} holds \textit{even for mechanisms that may run a deficit and subsidize trade}. Moreover, since \hyperref[perfect correlation of signal realizations lemma]{Theorem \ref*{perfect correlation of signal realizations lemma}} relies only on incentive compatibility and \textit{ex post} efficiency, it continues to apply under additional restrictions on the mechanism, such as budget balance or limited liability. In many applications, however, we are interested in \textit{unintermediated} mechanisms.  A mechanism is unintermediated if implementing it does not require the presence of a third party to facilitate trade, i.e. if there is  \textit{ex post} budget balance and the good is never retained by a third party. 
 \begin{definition}[\textbf{Unintermediated mechanism}]
  \label{unintermediated_mechanism_definition}
  A mechanism $\left( M, q, t \right)$ is unintermediated if $q^b(m) = q^s(m)$ and $t^b(m) = t^s(m)$ for all $m \in M$.
\end{definition}

\subsection{Solution concept}

Our solution concept is Nash equilibrium with pure signal choices. The focus on pure signal choices is natural since the fundamental probability space $\left(\Omega,\mathcal{F},\mathbb{P}\right)$ represents the entirety of uncertainty in our environment, and players thus have no access to additional randomization devices at the information acquisition stage. Importantly, as we show below, pure signal choices already allow for arbitrarily rich patterns of correlation between the players' signal realizations and the payoff-relevant state\footnote{One could endow the players with additional randomization devices and thus allow for mixed and even correlated signal choices. Accommodating such choices, however, raises substantial technical challenges in our setting. Similar challenges arise in multi-sender Bayesian persuasion (see, e.g., \citealp{GentzkowKamenica2017,LiNorman2018}). We discuss the challenges associated with mixed and correlated signal choices in more detail in \hyperref[mixed strategies wlog appendix]{Appendix~\ref*{mixed strategies wlog appendix}}.}. Note also that the distinction between Nash and sequential equilibrium notions has little bearing on our analysis, as every Nash equilibrium in our model is outcome-equivalent to a perfect Bayesian equilibrium\footnote{Intuitively, since signal choices are private and every realization of an equilibrium signal has positive probability, Nash equilibrium already ensures optimal reporting following any equilibrium
signal realization. Off-path reporting information sets can therefore arise only following a player's
own deviation in information acquisition. Reporting behavior at these information sets can be made
sequentially optimal without changing equilibrium outcomes, since Nash equilibrium already rules
out profitable joint deviations in information acquisition and reporting.}.

\subsection{Information structures}

\label{information structures subsection}
The random state $\mathbf{\Theta}$ and the signals $\big{(} \sigma^b, \sigma^{s}  \big{)}$ give rise to an induced \cite{Harsanyi1967} type space, where $S^b$ and $S^s$, the sets of signal realizations, are endogenously determined finite sets of types for the buyer and the seller, and $\alpha \in \Delta \left( \Theta \times S^b \times S^s  \right)$ is the joint law of $\left(\mathbf{\Theta}, \sigma^b, \sigma^{s}\right)$.  We call $\alpha$ an \textit{information structure}.  Since all sets are finite, the information structure can be represented as a collection of matrices, one for each $\theta \in \Theta$, of the following form:
 \begin{small}
    \begin{center}
         \begin{tabular}{c|cccccc}
          State $\theta \in \Theta$       &  $s_1^s$    & $\dots$   &  $s_{j}^s$     &  $\dots$       & $s_J^s$       \\ \hline
         $s_1^b$    &  ${\alpha}_{11}(\theta)$ & $\dots$ &  $\alpha_{1j}(\theta)$ &   $\dots$  & $\alpha_{1J}(\theta)$  \\
         $\vdots$    &   $\vdots$  & $\ddots$ & $\vdots$ & $\ddots$  &  $\vdots$   \\
         $s_{i}^b$    &  ${\alpha}_{i1}(\theta)$  & $\dots$ & $\alpha_{ij}(\theta)$ &  $\dots$  &  $\alpha_{iJ}(\theta)$  \\
          $\vdots$   &     $\vdots$  & $\ddots$ & $\vdots$   & $\ddots$  & $\vdots$ \\
          $s_{I}^b$                                        & $\alpha_{I1}(\theta)$    & $\dots$      & $\alpha_{Ij}(\theta)$  & $\dots$   &   ${\alpha}_{I J}(\theta)$    \\ 
        \end{tabular} 
    \end{center}
  \end{small}
  where $ \alpha_{ij}(\theta) \equiv\alpha\left(\theta, s_i^b, s_j^s \right)$ denotes the joint probability of the buyer observing the signal realization $s_i^b$, the seller observing the signal realization $s_j^s$, and the payoff-relevant state being $\theta$. When we want to emphasize the dependence of the information structure on the pair of signals $\big{(} \sigma^b, \sigma^{s}  \big{)}$, we write $\alpha[\sigma^b, \sigma^{s}]$ instead of $\alpha$.

  To make this more concrete, consider the following simple example:
  \begin{example} \label{simplest_example}
    Let $\Omega = [0,1]$, $\mathbb{P}$ be uniform on $\Omega$, and $\Theta = \{\underline{\theta}, \overline{\theta}\}$. Let  $\mathbf{\Theta}: \Omega \to \Theta$ partition $\Omega$ into two intervals, inducing the uniform prior $\mu_0 = \left( \frac{1}{2}, \frac{1}{2} \right)$ on $\Theta$, as follows:
     \begin{center}
        \begin{tikzpicture}[x=10cm, y=1cm]
            \draw[thick, magenta] (0,0) -- (1/2,0);
            \draw[thick, blue] (1/2,0) -- (1,0);
            \filldraw (0,0) circle (2pt) node[above] {$0$};
            \filldraw (1,0) circle (2pt) node[above] {$1$};
            \filldraw (1/2,0) circle (1pt) node[above] {$\frac{1}{2}$};
            \node[above] at ({1/4}, 0) {$\color{magenta}\underline{\theta}$};
            \node[above] at ({3/4}, 0) {$\color{blue}\overline{\theta}$};
        \end{tikzpicture}
    \end{center}

    The buyer's signal $\sigma^b: \Omega \to \{s_1^b, s_2^b\}$ partitions $\Omega$ as follows:
     \begin{center}
        \begin{tikzpicture}[x=10cm, y=1cm]
            \draw[thick, dashed] (0,0) -- (1,0);
            \draw[thick] (1/3,0) -- (1/2,0);
            \draw[thick] (2/3,0 ) -- (1,0);
            \filldraw (0,0) circle (2pt) node[below] {$0$};
            \filldraw (1,0) circle (2pt) node[below] {$1$};
            \filldraw (1/3,0) circle (1pt) node[below] {$\frac{1}{3}$};
            \filldraw (1/2,0) circle (1pt) node[below] {$\frac{1}{2}$};
            \filldraw (2/3,0) circle (1pt) node[below] {$\frac{2}{3}$};
            \node[below] at ({1/6}, 0) {\color{gray}$s_1^b$};
            \node[below] at ({5/12}, 0) {\color{gray}$s_2^b$};
            \node[below] at ({7/12}, 0) {\color{gray}$s_1^b$};
            \node[below] at ({5/6}, 0) {\color{gray}$s_2^b$};
        \end{tikzpicture}
    \end{center}

    The seller's signal $\sigma^s: \Omega \to \{s_1^s, s_2^s\}$ partitions $\Omega$ as follows:
    \begin{center}
        \begin{tikzpicture}[x=10cm, y=1cm]
            \draw[thick, dashed] (0,0) -- (1,0);
            \draw[thick] (1/3,0) -- (1,0);
            \filldraw (0,0) circle (2pt) node[below] {$0$};
            \filldraw (1,0) circle (2pt) node[below] {$1$};
            \filldraw (1/3,0) circle (1pt) node[below] {$\frac{1}{3}$};
            \filldraw (1/2,0) circle (1pt) node[below] {$\frac{1}{2}$};
            \filldraw (2/3,0) circle (1pt) node[below] {$\frac{2}{3}$};
            \node[below] at ({1/6}, 0) {\color{gray}$s_1^s$};
            \node[below] at ({5/12}, 0) {\color{gray}$s_2^s$};
            \node[below] at ({7/12}, 0) {\color{gray}$s_2^s$};
            \node[below] at ({5/6}, 0) {\color{gray}$s_2^s$};
        \end{tikzpicture}
    \end{center}
  Using the partitions of $\Omega$ defined by the signals and the random state $\mathbf{\Theta}$, we can compute the information structure $\alpha$ as follows:
  \begin{center}
            \begin{tabular}{c|ccc}
                $\underline{\theta} \in \Theta$ & $s_1^s$ & $s_2^s$ \\ \hline
                $s_1^b$ & $\alpha_{11}(\underline{\theta}) = \frac{1}{3}$ & $\alpha_{12}(\underline{\theta}) = 0$ \\[0.2cm]
                $s_2^b$ & $\alpha_{21}(\underline{\theta}) = 0$ & $\alpha_{22}(\underline{\theta}) = \frac{1}{6}$
            \end{tabular}
            \qquad
            \begin{tabular}{c|ccc}
                $\overline{\theta} \in \Theta$ & $s_1^s$ & $s_2^s$ \\ \hline
                $s_1^b$ & $\alpha_{11}(\overline{\theta}) = 0$ & $\alpha_{12}(\overline{\theta}) = \frac{1}{6}$ \\[0.2cm]
                $s_2^b$ & $\alpha_{21}(\overline{\theta}) = 0$ & $\alpha_{22}(\overline{\theta}) = \frac{1}{3}$
            \end{tabular}
        \end{center} 
        Observe that the marginal of $\alpha$ on $\Theta$ coincides with the prior $\mu_0$, i.e., $\marg_{\Theta} \alpha = \mu_0$.
  \end{example}

   Following \cite{KamenicaGentzkow2011}, we say that  an information structure is \textit{Bayes-plausible} if its marginal on $\Theta$ coincides with the common prior $\mu_0$.  It is straightforward to see that any pair of signals $\big{(} \sigma^b, \sigma^{s}  \big{)}$ induces a Bayes-plausible information structure jointly with the random state $\mathbf{\Theta}$.  Theorem 1 in \cite{KaiHaoYang2020} implies that the converse is also true under our assumption of non-atomicity of the probability space $\left(\Omega, \mathcal{F}, \mathbb{P}\right)$: \textit{for any Bayes-plausible information structure $\alpha$, there exists a pair of signals $\big{(} \sigma^b, \sigma^{s}  \big{)}$ that induces it jointly with $\mathbf{\Theta}$}.  

   This richness of the set of information structures that can be induced by signals is a key feature of our model.  In particular, it allows the players to endogenously induce arbitrary correlation structures in their signals, even conditional on the payoff-relevant state, and thus flexibly learn about each other's information in addition to learning about the state. The flexibility of our learning environment stands in contrast to much of the literature on information acquisition in games and mechanism design, which often assumes that the players can only acquire information about their own payoffs or are exogenously restricted to a small set of signals\footnote{Notable exceptions include \cite{Denti2023}, \cite{DentiRavid2025}, and \cite{FrankelKamenica2026} who allow players to acquire information about others' information in a fixed Bayesian game.}.

   Observe that the signal technology satisfies two richness properties. First, as we argued above, every Bayes-plausible information structure is inducible. Second, holding one player's signal fixed, the other player can induce any information structure that preserves the joint law of the state and the fixed signal. Indeed, let $\alpha \equiv \alpha[\sigma^p, \sigma^{-p}]$, and consider a unilateral deviation by player $p$ to $\tilde{\sigma}^p: \Omega \to \tilde{S}^p$. It is easy to see that $\tilde{\alpha} \equiv \alpha[\tilde{\sigma}^p, \sigma^{-p}]$ must satisfy $\marg_{\Theta \times S^{-p}} \ \tilde{\alpha} = \marg_{ \Theta \times S^{-p}} \ \alpha$. The next lemma, which also follows from Theorem 1 in \cite{KaiHaoYang2020}, shows that this is the only restriction.
\begin{lemma}
\label{Respect of marginals lemma}
Suppose $\alpha \in \Delta\big{(} \Theta \times S^p \times S^{-p} \big{)}$ is induced by $(\mathbf{\Theta}, \sigma^p, \sigma^{-p})$. Then for any $\tilde{\alpha} \in \Delta\big{(} \Theta \times \tilde{S}^p \times S^{-p} \big{)}$ such that $\textnormal{marg}_{ \Theta \times S^{-p}} \ \tilde{\alpha} = \textnormal{marg}_{ \Theta \times S^{-p}} \ \alpha$, there exists a signal $\tilde{\sigma}^p: \Omega \to \tilde{S}^p$ such that $\tilde{\alpha}$ is induced by $(\mathbf{\Theta}, \tilde{\sigma}^p, \sigma^{-p})$.
\end{lemma}

\subsection{Hierarchies of beliefs and common knowledge}
\label{hierarchies_of_beliefs_and_common_knowledge_subsection}

A signal realization $s^p_k \in S^p$ induces a posterior belief $\mu^p_k \in \Delta(\Theta)$ of player $p$ about the payoff-relevant state $\theta$, where $\mu^p_k(\theta) \equiv \sum_{s^{-p} \in S^{-p}} \alpha(\theta, s^{-p} | s^p_k)$. Beyond this first-order belief, $s^p_k$ also induces a joint belief about the other player's first-order belief and the payoff-relevant state, a joint belief about the other player's second-order belief and the payoff-relevant state, and so on. Iterating this reasoning generates a hierarchy of beliefs for each player. 

We are especially interested in hierarchies of beliefs in which the players agree on the likelihood of every payoff-relevant state, know with certainty that they agree, know with certainty that they know with certainty that they agree, and so on. Following \cite{Aumann1976} and \cite{Myerson1997}, we introduce the following definition\footnote{Formally, our definition builds on \cite{Myerson1997} rather than on \cite{Aumann1976}, but the two definitions are closely related. See \cite{EraslanKhanOzyurtUyanik2024} on the relationship between the two.}:
\begin{definition}[Common knowledge of beliefs] \label{common_knowledge_of_beliefs_definition}
An information structure $\alpha \in \Delta\big{(} \Theta \times S^b \times S^s \big{)}$ induces common knowledge of beliefs if for any $s_i^b \in S^b$ and $s_j^s \in S^s$ and the corresponding posterior beliefs $\mu_i^b \in \Delta(\Theta)$ and $\mu_j^s \in \Delta(\Theta)$ we have:
\begin{center}
$\mu_i^b \neq \mu_j^s \quad \implies \quad \alpha(\theta, s_i^b, s_j^s) = 0  \quad \textnormal{ for all } \theta \in \Theta$.
\end{center}
\end{definition}

An information structure satisfying \hyperref[common_knowledge_of_beliefs_definition]{Definition~\ref*{common_knowledge_of_beliefs_definition}} leaves the players \textit{symmetrically informed} about the payoff-relevant state at the interim stage. Having observed her signal realization, each player has the same posterior belief about the payoff-relevant state as the other player, hence knows the other player's posterior belief, but also knows that the other player knows her posterior belief, and so on. Thus, their common posterior belief is itself common knowledge. Equivalently, signal realizations that induce different posterior beliefs are never observed together.

An information structure that \textit{does not} induce common knowledge of beliefs is provided by \hyperref[simplest_example]{Example~\ref*{simplest_example}}. Indeed, the signal realization profile $(s_1^b, s_1^s)$ occurs with positive probability, but the induced posteriors, $\mu_1^b = \left( \frac{2}{3}, \frac{1}{3} \right)$ and $\mu_1^s = \left( 1, 0 \right)$, differ.

Note that \hyperref[common_knowledge_of_beliefs_definition]{Definition~\ref*{common_knowledge_of_beliefs_definition}} does not imply that each player knows the other's signal realization with certainty. Indeed, different signal realizations may induce the same posterior belief about the payoff-relevant state. Thus, even though the players are symmetrically informed about the payoff-relevant state at the interim stage, the information structure may still generate residual \textit{strategic uncertainty} about the other player's signal realization. Moreover, observing both signal realizations may reveal additional information about the payoff-relevant state to both players, i.e. the posterior conditional on both signal realizations may differ from the common interim posterior. The following example illustrates this possibility:
\begin{example}
Let $\Theta = \{ \underline{\theta}, \overline{\theta} \}$, $S^b = \{ s_1^b, s_2^b, s_3^b \}$, and $S^s = \{ s_1^s, s_2^s, s_3^s \}$, and consider the information structure $\alpha \in \Delta\big{(} \Theta \times S^b \times S^s \big{)}$ given by the following matrices:
\begin{center}
\begin{tabular}{c|ccc}
   $\underline{\theta} \in \Theta$       &  $s_1^s$    & $s_2^s$  & $s_3^s$ \\ \hline
$s_1^b$    &  $0$ & $\frac{1}{9}$  & $0$ \\
$s_2^b$    &  $\frac{1}{9}$  & $0$ & $0$ \\
$s_3^b$    &  $0$ & $0$ & $\frac{1}{3}$
\end{tabular}
\qquad
\begin{tabular}{c|ccc}
   $\overline{\theta} \in \Theta$       &  $s_1^s$    & $s_2^s$  & $s_3^s$ \\ \hline
$s_1^b$    &  $\frac{1}{9}$ & $0$  & $0$ \\
$s_2^b$    &  $0$  & $\frac{1}{9}$ & $0$ \\
$s_3^b$    &  $0$ & $0$ & $\frac{2}{9}$
\end{tabular}
\end{center}
Observe that $\mu_1^b = \mu_1^s = \mu_2^b = \mu_2^s = \left( \frac{1}{2}, \frac{1}{2} \right)$ and $\mu_3^b = \mu_3^s = \left( \frac{3}{5}, \frac{2}{5} \right)$. Moreover, every pair of signal realizations that occurs with positive probability induces the same posterior belief for the two players. Hence, the information structure induces common knowledge of beliefs. However, conditional on either $(s_1^b,s_2^s)$ or $(s_2^b,s_1^s)$, the state is $\underline{\theta}$ with probability one. Thus, although the players are symmetrically informed at the interim stage, joining their signals may still reveal strictly more information to both.
\end{example}

\section{Strategies, equilibria, and direct mechanisms}
\label{direct mechanism subsection}

Consider a mechanism $\big{(} M, q, t  \big{)}$. A strategy is a tuple $\big{(} \sigma^p,  \big{\{} \mathbf{m}^p[\hat{\sigma}^p] \big{\}}_{\hat{\sigma}^p \in \Sigma^p} \big{)}$, where $\sigma^p$ is a signal chosen by player $p$ on path, and $\big{\{} \mathbf{m}^p[\hat{\sigma}^p] \big{\}}_{\hat{\sigma}^p \in \Sigma^p}$ is a family of reporting functions, one for each $\hat{\sigma}^p \in \Sigma^p$, mapping signal realizations from $\hat{\sigma}^p$ to mixed messages, i.e. $ \mathbf{m}^p[\hat{\sigma}^p] : \textnormal{supp}(\hat{\sigma}^p) \rightarrow \Delta (M^p)$. As player $p$ chooses $\sigma^p$ at the information acquisition stage, her on-path reporting behavior is given by  $\mathbf{m}^p[{\sigma}^p]$, i.e. when player $p$ observes a signal realization $s^p \in S^p$, then she draws her message from $\mathbf{m}^p[\sigma^p](s^p)$.

Given a signal profile $\left(\sigma^b, \sigma^s\right)$, a \textit{direct mechanism} associated with the signal profile has message spaces $M^p = S^p$ (or $M^p=S^p \cup \{ m_{\emptyset}^p \}$ when \hyperref[voluntary_participation_definition]{voluntary participation} is imposed), where $S^p = \textnormal{supp}(\sigma^p)$. Truthful revelation means that, following the on-path signal choice $\sigma^p$, player $p$ truthfully reports her signal realization $s^p \in S^p$ to the mechanism. In a truthful-revelation equilibrium, player $p$ may use any reporting function $\mathbf{m}^p[\hat{\sigma}^p]: \textnormal{supp}(\hat{\sigma}^p) \to \Delta (M^p)$ after a deviation to a different signal $\hat{\sigma}^p \in \Sigma^p$.

We say that two equilibria are \textit{equivalent} if they induce the same on-path signal choices $\sigma^b$ and $\sigma^s$, and, conditional on every on-path signal realization profile, the same expected allocations and transfers. Our focus on direct mechanisms is justified by the following revelation principle, established in \hyperref[Revelation principle appendix proof]{Appendix \ref*{Revelation principle appendix proof}}.

\begin{proposition}[\textbf{Revelation principle}]
\label{Revelation principle}
For any Nash equilibrium of any bilateral trade mechanism there exists a direct bilateral trade mechanism with an equivalent truthful-revelation Nash equilibrium.
\end{proposition}

When considering direct mechanisms, we write $q_{ij}^p \equiv q^p(s_i^b, s_j^s)$ and $t_{ij}^p \equiv t^p(s_i^b, s_j^s)$ for the allocation and transfer functions evaluated at the signal realizations $s_i^b \in S^b$ and $s_j^s \in S^s$ of the buyer and seller, respectively.

\section{Learning and cost of information}

\label{conditionally monotone cost of information acquisition section}

\subsection{Motivation} 
\label{motivation_learning_and_cost_of_information_subsection}

In the spirit of rational inattention modeling, we interpret our information acquisition environment as a \textit{reduced-form} representation of a richer multistage learning process. In such a process, a player may acquire payoff-relevant information both directly, from external information sources, and indirectly, from information held by the other player. The latter may arise through costly verification, voluntary disclosure, communication, or inference from the other player's observable behavior. Our model does not formally represent these separate learning channels. Instead, a player's chosen signal summarizes her overall informational outcome. The informativeness ranking introduced below is designed to distinguish, in reduced form, changes in payoff-relevant information from changes in information about the other player's signal, thereby capturing the distinction between direct and indirect learning.

\subsection{Signal informativeness comparisons}
\label{informativeness_comparisons_subsection}

Given two signals $\sigma^p: \Omega \to S^p$ and $\tilde{\sigma}^p: \Omega \to \tilde{S}^p$ for player $p$, we would like to determine when one is more informative than the other. To compare the information that the two signals provide about the payoff-relevant state, we consider the distributions of posterior beliefs $\tau^p, \tilde{\tau}^p \in \Delta\Delta(\Theta)$ induced by $\sigma^p$ and $\tilde{\sigma}^p$, respectively. In our two-player environment, however, a signal may also provide information about the other player's information. Consequently, two signals cannot in general be compared without first fixing the other player's signal.

Holding $\sigma^{-p}: \Omega \to S^{-p}$ fixed, each realization $s_k^p$ of $\sigma^p$ induces a posterior belief $\nu_k^p \in \Delta(S^{-p})$ about the other player's signal realization, where $\nu_k^p(s^{-p}) \equiv \sum_{\theta \in \Theta} \alpha[\sigma^p,\sigma^{-p}](\theta,s^{-p} | s_k^p)$. The signal $\sigma^p$ therefore induces a distribution $\zeta^p \in \Delta\Delta(S^{-p})$ of such posterior beliefs, just as $\tilde{\sigma}^p$ induces a corresponding distribution $\tilde{\zeta}^p  \in \Delta \Delta(S^{-p})$. These distributions capture the extent to which the two signals resolve player $p$'s higher-order uncertainty about the information held by the other player. To illustrate these two dimensions of informativeness, let us revisit \hyperref[simplest_example]{Example~\ref*{simplest_example}}.

\setcounter{example}{0}
\begin{example}[continued]

  The distribution $\tau^b \in \Delta\Delta(\Theta)$ of the buyer's posterior beliefs about the payoff-relevant state and the distribution $\zeta^b \in \Delta\Delta(S^s)$ of the buyer's posterior beliefs about the seller's signal realization are given by:

  \begin{center}
    \begin{tabular}{c| cc}
      $\tau^b \in \Delta \Delta(\Theta)$ & $\mu^b(\underline{\theta})$ & $\mu^b(\overline{\theta})$ \\ \hline
      $\tau^b(\mu_1^b) = \frac{1}{2}$ & $\frac{2}{3}$ & $\frac{1}{3}$ \\
      $\tau^b(\mu_2^b) = \frac{1}{2}$ & $\frac{1}{3}$ & $\frac{2}{3}$
    \end{tabular}
    \qquad
    \begin{tabular}{c| cc}
      $\zeta^b \in \Delta \Delta(S^s)$ & $\nu^b(s_1^s)$ & $\nu^b(s_2^s)$ \\ \hline
      $\zeta^b(\nu_1^b) = \frac{1}{2}$ & $\frac{2}{3}$ & $\frac{1}{3}$ \\
      $\zeta^b(\nu_2^b) = \frac{1}{2}$ & $0$ & $1$
    \end{tabular}
  \end{center}
\end{example}

We impose the following informativeness ranking on signals\footnote{The ranking in \hyperref[more_informative_signals_definition_blackwell]{Definition~\ref*{more_informative_signals_definition_blackwell}} is sufficiently strong for us to establish our informational fine-tuning theorem when the payoff-relevant state is binary (see \hyperref[perfect correlation of signal realizations lemma binary]{Theorem \ref*{perfect correlation of signal realizations lemma binary}}). To establish the theorem in full generality (see \hyperref[perfect correlation of signal realizations lemma]{Theorem \ref*{perfect correlation of signal realizations lemma}}), we refine the ranking by comparing more pairs $\tau^p, \tilde{\tau}^p \in \Delta\Delta(\Theta)$. The other components of the definition remain unchanged. See \hyperref[conditional_informativeness_cost_of_information_section]{Section~\ref*{conditional_informativeness_cost_of_information_section}} for the proposed refinement.}:

\begin{definition}[More informative signals]

\label{more_informative_signals_definition_blackwell}

For a fixed signal $\sigma^{-p}$ of the other player, a signal $\sigma^p$ is more informative than another signal $\tilde{\sigma}^p$ for player $p$, denoted $\sigma^p \succ \tilde{\sigma}^p \mid \sigma^{-p}$, if the following two conditions hold:

\begin{enumerate*}

\item $\zeta^p = \tilde{\zeta}^p$,

\item $\tau^p$ is a strict mean-preserving spread\footnote{$\tau^p$ is a strict mean-preserving spread of $\tilde{\tau}^p$ if $\tau^p$ is a mean-preserving spread of $\tilde{\tau}^p$, and $\tau^p \neq \tilde{\tau}^p$.} of $\tilde{\tau}^p$, denoted $\tau^p \in \textnormal{SMPS}\left(\tilde{\tau}^p\right)$, i.e. $\tau^p$ is strictly more informative than $\tilde{\tau}^p$ in the sense of \cite{Blackwell1951}.

\end{enumerate*}

\end{definition}

The restrictions built into \hyperref[more_informative_signals_definition_blackwell]{Definition~\ref*{more_informative_signals_definition_blackwell}} ensure that two signals are ranked only if they resolve player $p$'s uncertainty about the other player's information in exactly the same way, that is, only if $\zeta^p=\tilde{\zeta}^p$. Thus, many pairs of signals remain unranked, making our informativeness ranking deliberately weak. Moreover, the ranking has a natural interpretation in terms of the two learning channels described in \hyperref[motivation_learning_and_cost_of_information_subsection]{Subsection~\ref*{motivation_learning_and_cost_of_information_subsection}}. If two signals generate exactly the same distribution of posterior beliefs about the other player's signal realization, then any difference in their payoff-informativeness cannot be attributed to differences in what the player learns through the indirect channel, that is, through strategic interaction with the other player. Instead, in our reduced-form interpretation, the additional payoff-relevant information is attributed to the direct learning channel, that is, to information acquired from external sources. Consequently, when we require information costs to respect our informativeness ranking, we impose only that acquiring strictly more payoff-relevant information through the direct channel is strictly more costly, holding fixed the distribution of information attributed to the indirect channel. We impose no restriction on the relative costs of signals that differ in the information they provide about the other player's information, whether through voluntary disclosure, observable behavior, or other forms of indirect learning. Our restriction is therefore relatively weak: it directly disciplines costs only for a limited class of signal comparisons.

\subsection{Cost of information} Naturally, we assume that the cost of information is consistent with our informativeness ranking. In fact, this is the only restriction we impose on the cost of information. Formally, we have the following assumption:

\begin{assumption}[\textbf{Cost of information}]
  \label{cost_of_information_assumption_blackwell}
   $c^p: \Sigma^p \times \Sigma^{-p} \to \R_+ \cup \{ +\infty \}$, the cost of information of player $p$, is strictly monotone with respect to the signal informativeness ranking in \hyperref[more_informative_signals_definition_blackwell]{Definition~\ref*{more_informative_signals_definition_blackwell}}. That is, for any signals $\sigma^p, \tilde{\sigma}^p \in \Sigma^p$ of player $p$ and any other player's signal $\sigma^{-p} \in \Sigma^{-p}$ such that $\sigma^p \succ \tilde{\sigma}^p \mid \sigma^{-p}$ in the sense of \hyperref[more_informative_signals_definition_blackwell]{Definition~\ref*{more_informative_signals_definition_blackwell}}, we have
   \begin{center}
    $c^p(\sigma^p, \sigma^{-p}) > c^p(\tilde{\sigma}^p, \sigma^{-p}) \quad \textnormal{ or } \quad c^p(\sigma^p, \sigma^{-p}) = c^p(\tilde{\sigma}^p, \sigma^{-p}) = +\infty$.
   \end{center}
\end{assumption}

\paragraph{}

It is worthwhile to reflect on what \hyperref[cost_of_information_assumption_blackwell]{Assumption~\ref*{cost_of_information_assumption_blackwell}}  says and what it does not say. It does not say that the cost of information is the same for both players. In fact, the two players' costs may be very different and have arbitrarily different magnitudes. In particular, the cost of information may be high for the buyer and low for the seller. The cost of a player may even be bounded above by an arbitrarily small number, while the other player's cost may be unbounded. 

\hyperref[cost_of_information_assumption_blackwell]{Assumption~\ref*{cost_of_information_assumption_blackwell}} also does not say that all signal profiles are technologically feasible for both players. In fact, it explicitly allows for some signal profiles to have infinite cost. Thus, the set of technologically feasible signal profiles is not required to be arbitrarily rich. However, for every fixed signal of the other player, the set of finite-cost signals is downward closed under our informativeness ranking: if a signal has finite cost, then every signal ranked as less informative also has finite cost.

Much of the generality of \hyperref[cost_of_information_assumption_blackwell]{Assumption~\ref*{cost_of_information_assumption_blackwell}} comes from the fact that the dependence of the cost of information of player $p$ on the other player's signal $\sigma^{-p}$ is left completely unrestricted. The cost of information of player $p$ may be very different for different signals $\sigma^{-p}$ of the other player. There are several economically natural reasons why this may be so. One possibility is that information acquisition generates positive spillovers. In transactions involving firms, real estate, or other complex assets, one party's due diligence may create a data room, organize records, or generate reusable test results that lower the cost of information acquisition for the other party. More generally, the players may rely on a common information-production technology with substantial fixed costs, so that investment in information by one player reduces the cost of producing information for the other.

Information acquisition by one player may also make information acquisition by the other more costly. For instance, a seller may engage in strategic obfuscation, selectively organize information, restrict access to relevant records, or otherwise make independent verification more difficult. Alternatively, the players may compete for scarce inputs into information production, such as specialized experts, laboratory facilities, or proprietary data. Intensive information acquisition by one player can then raise the other's cost of acquiring information.

There is therefore no compelling economic reason to impose any particular restriction on how one player's cost of information depends on the other player's signal. The dependence may even be non-monotone. A moderate amount of information acquisition by one player may lower the other's costs by generating useful inputs or identifying which dimensions of uncertainty are worth investigating, while sufficiently intensive information acquisition may instead increase those costs through competition for scarce expertise. By leaving the dependence of \(c^p(\sigma^p,\sigma^{-p})\) on \(\sigma^{-p}\) unrestricted, \hyperref[cost_of_information_assumption_blackwell]{Assumption~\ref*{cost_of_information_assumption_blackwell}} accommodates all of these possibilities.

\section{Informational fine-tuning of efficient mechanisms}

\label{informational_fine_tuning_section_binary_state_result}

We now turn to the study of \textit{ex post} efficient mechanisms. Our main goal is to provide a characterization of \textit{efficient} information structures. We say that an information structure $\alpha \in \Delta(\Theta\times S^b\times S^s)$ is efficient if it is induced by the players' on-path signal choices in \textit{at least one} ex post efficient Nash equilibrium of \textit{at least one} bilateral trade mechanism. By the \hyperref[Revelation principle]{revelation principle}, every such equilibrium has an equivalent truthful-revelation equilibrium of a direct mechanism. Moreover, the equivalent direct equilibrium is also \textit{ex post} efficient, since the revelation construction preserves the conditional expected allocation following every on-path signal-realization profile. Thus, an information structure \(\alpha\in\Delta(\Theta\times S^b\times S^s)\) is efficient if there is a direct mechanism \((M,q,t)\) and a truthful-revelation Nash equilibrium of that mechanism such that \(\alpha\) is induced by the players' on-path signal choices $\sigma^b : \Omega \to S^b$ and $\sigma^s : \Omega \to S^s$, jointly with the payoff-relevant state \(\mathbf{\Theta}\), and $q_{ij}^b=q_{ij}^s=1$ for every pair \((s_i^b,s_j^s)\in S^b\times S^s\) that occurs with positive probability under \(\alpha\).

In order to facilitate exposition, we first establish a version of our main result for the case of a binary state. The general case is established in \hyperref[informational_fine_tuning_section]{Section \ref*{informational_fine_tuning_section}}.

\begin{theorem}[\textbf{Informational fine-tuning with a binary state}]
\label{perfect correlation of signal realizations lemma binary} 
Suppose that the payoff-relevant state is binary, i.e. \(\Theta = \{ \underline{\theta}, \overline{\theta} \}\), and \hyperref[cost_of_information_assumption_blackwell]{Assumption~\ref*{cost_of_information_assumption_blackwell}} holds. If \(\alpha\) is an efficient information structure, then \(\alpha\) induces \hyperref[common_knowledge_of_beliefs_definition]{common knowledge of beliefs}.
\end{theorem}

Formally, \hyperref[perfect correlation of signal realizations lemma binary]{Theorem~\ref*{perfect correlation of signal realizations lemma binary}} is a special case of the general informational fine-tuning result of \hyperref[perfect correlation of signal realizations lemma]{Theorem~\ref*{perfect correlation of signal realizations lemma}}, hence we do not provide a separate proof here. However, the binary case makes the economic intuition and the key steps of the proof particularly transparent, so we briefly outline the argument.

The central intuition is that information acquisition can be privately valuable even when it is unnecessary to determine whether trade should take place. A buyer may wish to acquire information to avoid paying too high a price for a \textit{lemon}, while a seller may wish to acquire information to avoid selling a \textit{peach} at too low a price. Yet acquiring information is costly. If a player can reduce the informativeness of her signal about the payoff-relevant state without changing her information about the other party's signal or her expected gross payoff from trade, she has a profitable incentive to do so. The proof exploits this observation to derive restrictions on the information structures that can arise in \textit{ex post} efficient equilibria.

To formalize this observation,  consider an efficient information structure $\alpha$, and let $\mu_i^b \in \Delta(\Theta)$ be the buyer's posterior belief about the payoff-relevant state following signal realization $s_i^b \in S^b$. Without loss, we can reorder signal realizations so that $\mu_1^b(\underline{\theta}) \leq \dots \leq \mu_I^b(\underline{\theta})$, where $I = |S^b|$. Suppose that there are two buyer signal realizations $s_i^b$ and $s_{i^*}^b$ that induce different posterior beliefs, with $\mu_i^b(\underline{\theta})<\mu_{i^*}^b(\underline{\theta})$. We show that, for any seller signal realization $s_j^s$, it is \textit{impossible} to have both $\alpha_{i^*j}(\underline{\theta})>0$ and  $\alpha_{ij}(\overline{\theta})>0$. Indeed, if both were possible, we could perturb $\alpha$ by shifting a small amount of probability from $(s_{i^*}^b, s_j^s, \underline{\theta})$ to $(s_i^b, s_j^s, \underline{\theta})$ and from $(s_i^b, s_j^s, \overline{\theta})$ to $(s_{i^*}^b, s_j^s, \overline{\theta})$, leaving the rest of the information structure unchanged. Let us use $\alpha_\epsilon$ to denote the information structure obtained by this perturbation and illustrate it in  \hyperref[perturbed_information_structure_table_main_text]{Table \ref*{perturbed_information_structure_table_main_text}}.
\begin{table}[t]
\centering
\caption{\textit{Perturbation of the information structure $\alpha$ to $\alpha_\epsilon$.}}
\label{perturbed_information_structure_table_main_text}
   \begin{small}
          \begin{tabular}{c|c c c  }
           State $\underline{\theta} \in \Theta$    & $\dots$   &  $s_j^s$    &  $\dots$        \\ \hline 
          $\vdots$ &  & \vdots & \\
          $s_i^b$  &  &  ${\alpha}_{ij}(\underline{\theta}) + \epsilon$ &   \\
          $\vdots$ &  & \vdots & \\
          $s_{i^*}^b$ &   & {\color{magenta} ${\alpha}_{i^*j}(\underline{\theta}) - \epsilon$ }     &  \\
          $\vdots$ &  & \vdots & 
          \end{tabular}
          \qquad
          \begin{tabular}{c|c c c }
           State $\overline{\theta} \in \Theta$    & $\dots$   &  $s_j^s$    &  $\dots$          \\ \hline 
          $\vdots$ &  & \vdots & \\
          $s_i^b$  &  & {\color{blue} ${\alpha}_{ij}(\overline{\theta}) - \epsilon$ } &   \\
          $\vdots$ &  & \vdots & \\
          $s_{i^*}^b$ &   & ${\alpha}_{i^*j}(\overline{\theta}) + \epsilon$     &  \\
          $\vdots$ &  & \vdots &  
          \end{tabular}
    \end{small}
\end{table}

The key observation is that this perturbation constitutes a profitable unilateral deviation by the buyer. First, $\alpha_\epsilon$ preserves the joint distribution of the payoff-relevant state and the seller's signal. By \hyperref[Respect of marginals lemma]{Lemma~\ref*{Respect of marginals lemma}}, the buyer can therefore induce $\alpha_\epsilon$ by changing her own signal while holding the seller's signal fixed. Second, the perturbation preserves the joint distribution of the two players' signal realizations, and hence the distribution of the buyer's posterior beliefs about the seller's signal. However, it strictly reduces the informativeness of the buyer's signal about the payoff-relevant state. Indeed, letting $p_i$ and $p_{i^*}$ denote the respective probabilities of the buyer's signal realizations under $\alpha$, the perturbation changes the buyer's posterior beliefs to
\begin{equation*}
\mu_{i,\epsilon}^b(\underline{\theta})=\mu_i^b(\underline{\theta})+\frac{\epsilon}{p_i},
\qquad
\mu_{i^*,\epsilon}^b(\underline{\theta})=\mu_{i^*}^b(\underline{\theta})-\frac{\epsilon}{p_{i^*}}.
\end{equation*}
Thus, the two posterior beliefs move closer together, while their probabilities and weighted average remain unchanged. The distribution of the buyer's payoff-relevant posteriors therefore undergoes a \textit{strict mean-preserving contraction}, implying a strict reduction in information acquisition costs by \hyperref[cost_of_information_assumption_blackwell]{Assumption~\ref*{cost_of_information_assumption_blackwell}}. At the same time, \emph{ex post} efficiency requires trade at every signal realization profile occurring with positive probability under $\alpha$. Since the perturbation preserves both the distribution of the payoff-relevant state and the joint distribution of signal realizations, the buyer's expected gross payoff remains unchanged under $\alpha_\epsilon$. The deviation is therefore strictly profitable, contradicting the fact that $\alpha$ is induced in an equilibrium.

The preceding argument imposes an \emph{agreement} restriction on the equilibrium signal choices. For any seller signal realization, if it can occur in state $\underline{\theta}$ together with a buyer signal realization that assigns a relatively high posterior probability to $\underline{\theta}$, then it \emph{cannot} occur in state $\overline{\theta}$ together with another buyer signal realization that assigns a strictly lower posterior probability to $\underline{\theta}$. Moreover, an analogous agreement restriction holds when the roles of the buyer and seller are reversed.

Taken together, these agreement restrictions have strong implications for the equilibrium information structure. In the general proof presented in \hyperref[proof_of_the_main_result_appendix]{Appendix~\ref{proof_of_the_main_result_appendix}}, we use an induction argument to show that these restrictions force the information structure to \textit{unravel} into a block-diagonal form, with the buyer and seller sharing the same posterior beliefs within each block. This establishes \hyperref[common_knowledge_of_beliefs_definition]{common knowledge of beliefs}.

\section{Conditional informativeness and cost of information}

\label{conditional_informativeness_cost_of_information_section}

\subsection{Refinement} In order to establish the informational fine-tuning theorem in full generality, we introduce a refinement of our informativeness ranking in \hyperref[more_informative_signals_definition_blackwell]{Definition~\ref*{more_informative_signals_definition_blackwell}}. The proposed refinement captures the idea of \textit{conditional resolution of payoff-relevant uncertainty}. Intuitively, one distribution of posterior beliefs is more informative than another if, for some subset of payoff-relevant states, it allows a player to discriminate more finely among the states within that subset while leaving unchanged the distribution of information about the states outside the subset and about whether the true state lies in the subset. Thus, the comparison isolates an increase in the resolution of uncertainty within a particular group of states while holding fixed the distribution of the corresponding pooled information.

\begin{definition}[More informative signals]

\label{more_informative_signals_definition}

For a fixed signal $\sigma^{-p}$ of the other player, a signal $\sigma^p$ is more informative than another signal $\tilde{\sigma}^p$ for player $p$, denoted $\sigma^p \succ \tilde{\sigma}^p \mid \sigma^{-p}$, if the following two conditions hold:

\begin{enumerate*}

\item $\zeta^p = \tilde{\zeta}^p$,

\item $\tau^p$ is \textit{conditionally more informative} than $\tilde{\tau}^p$.

\end{enumerate*}

\end{definition}

Observe that \hyperref[more_informative_signals_definition]{Definition~\ref*{more_informative_signals_definition}} keeps the first condition of \hyperref[more_informative_signals_definition_blackwell]{Definition~\ref*{more_informative_signals_definition_blackwell}} unchanged, but replaces the second condition with a stronger requirement we introduce below. Thus, the dependence of the information cost on the other player's signal remains completely unrestricted, but the payoff-relevant component of the ranking is strengthened.

\subsection{Definition of conditional informativeness}
\label{payoff_informativeness_subsection}

Formally, conditional informativeness extends the standard strict \cite{Blackwell1951} order\footnote{In particular, if $\tau \in \Delta \Delta (\Theta)$ is a strict mean-preserving spread\footnote{$\tau$ is a strict mean-preserving spread of $\tilde{\tau}$ if $\tau$ is a mean-preserving spread of $\tilde{\tau}$ and $\tau \neq \tilde{\tau}$.} of $\tilde{\tau} \in \Delta \Delta (\Theta)$, then $\tau$ is conditionally more informative than $\tilde{\tau}$. The converse, however, need not hold: conditional informativeness may rank distributions of posterior beliefs that are not ranked by the strict Blackwell order.}. To make this extension precise, take a Bayes-plausible distribution of posterior beliefs $\tau^p \in \Delta\Delta(\Theta)$ and fix a subset $\Xi \subseteq \Theta$ of payoff-relevant states with $|\Xi| \geq 2$ and consider the posteriors obtained by pooling all the states in $\Xi$ into a single state $\xi$. Let $\textnormal{pool}_{\Xi}: \Delta(\Theta) \to \Delta\left((\Theta \setminus \Xi) \cup \{\xi\}\right)$ be the corresponding pooling map:
\begin{equation*}
\textnormal{pool}_{\Xi}: \mu \mapsto \rho \quad \textnormal{ where } \quad \rho(\theta) = \begin{cases}
\mu(\theta) & \textnormal{if } \theta \in \Theta \setminus \Xi, \\
\sum_{\theta' \in \Xi} \mu(\theta') & \textnormal{if } \theta = \xi,
\end{cases}
\end{equation*}
and $\psi_{\Xi}^p \equiv \textnormal{pool}_{\Xi} \# \tau^p$ be the distribution of pooled posteriors\footnote{The notation $\textnormal{pool}_{\Xi} \# \tau^p$ denotes the push-forward of $\tau^p$ under the pooling map $\textnormal{pool}_{\Xi}$, i.e. \begin{equation*}
\psi_{\Xi}^p(\rho) = \tau^p(\textnormal{pool}_{\Xi}^{-1}(\{\rho\})) = \sum_{\mu \in \textnormal{supp}(\tau^p)} \mathbbm{1}\{\textnormal{pool}_{\Xi}(\mu) = \rho\} \tau^p(\mu) \quad \textnormal{ for all } \rho \in \Delta\left((\Theta \setminus \Xi) \cup \{\xi\}\right).
\end{equation*}} induced by $\tau^p \in \Delta\Delta(\Theta)$.

Pooling eliminates all information about how posterior probability mass is distributed among the payoff-relevant  states in $\Xi$, while preserving the posterior probability assigned to every state outside $\Xi$ and the total posterior probability assigned to $\Xi$.  Thus, when two distributions of posterior beliefs induce the same distribution of pooled posteriors, differences captured by our conditional informativeness comparison concern how finely they resolve uncertainty among the states within $\Xi$.

To capture how finely a distribution of posterior beliefs resolves uncertainty among the states in $\Xi$, we consider the \textit{conditional posterior distribution} on $\Xi$. Let $\Delta_{\Xi}^{+}(\Theta) \equiv \{ \mu \in \Delta(\Theta) : \mu(\Xi) > 0 \}$ be the set of posteriors that assign positive probability to $\Xi$ and $\textnormal{cond}_{\Xi}: \Delta_{\Xi}^{+}(\Theta) \to \Delta(\Xi)$ be the corresponding conditioning map:
\begin{equation*}
\textnormal{cond}_{\Xi}: \mu \mapsto \pi \quad \textnormal{ where } \quad \pi(\theta) = \frac{\mu(\theta)}{\mu(\Xi)} \quad \textnormal{ for all } \theta \in \Xi.
\end{equation*}
The conditional posterior distribution on $\Xi$ induced by $\tau^p$ is:
\begin{equation*}
\phi_{\Xi}^p(\pi) = \frac{1}{\mu_0(\Xi)} \sum_{\mu \in \textnormal{supp}(\tau^p) \cap \Delta_{\Xi}^{+}(\Theta)} \mathbbm{1}\{\textnormal{cond}_{\Xi}(\mu) = \pi\} \mu(\Xi) \tau^p(\mu) \quad \textnormal{ for all } \pi \in \Delta(\Xi).
\end{equation*}
Thus, $\phi_{\Xi}^p$ describes the distribution of player $p$'s posterior beliefs over the states in $\Xi$, conditional on the payoff-relevant state belonging to $\Xi$. 

To make these concepts more concrete, consider the following example:
\begin{example}
Let $\Omega = [0,1]$, $\mathbb{P}$ be uniform on $\Omega$, and $\Theta = \{\underline{\theta}, \overline{\theta}, \hat{\theta}\}$. Let  $\mathbf{\Theta}: \Omega \to \Theta$ partition $\Omega$ into three intervals, inducing the  prior $\mu_0 = \left( \frac{1}{3}, \frac{1}{3}, \frac{1}{3} \right)$ on $\Theta$, as follows:
\begin{center}
        \begin{tikzpicture}[x=10cm, y=1cm]
    
            % Draw the state segment from 0 to 1
            \draw[thick, magenta] (0,0) -- (1/3,0);
            \draw[thick, blue] (1/3,0) -- (2/3,0);
            \draw[thick, Green] (2/3,0) -- (1,0);
          
            % Mark the endpoints
            \filldraw (0,0) circle (2pt) node[above] {$0$};
            \filldraw (1,0) circle (2pt) node[above] {$1$};
            
            % Mark the boundaries of the states
            \filldraw (1/3,0) circle (1pt) node[above] {$\frac{1}{3}$};
            \filldraw (2/3,0) circle (1pt) node[above] {$\frac{2}{3}$};

            % Place state labels at midpoints of each state segment
            \node[above] at ({1/6}, 0) {$\color{magenta}\underline{\theta}$};
            \node[above] at ({1/2}, 0) {$\color{blue}\overline{\theta}$};
            \node[above] at ({5/6}, 0) {$\color{Green}\hat{\theta}$};
          \end{tikzpicture}
        \end{center}
        Suppose the buyer's signal $\sigma^b: \Omega \to \{s_1^b, s_2^b\}$ partitions $\Omega$ as follows:
          \begin{center}
        \begin{tikzpicture}[x=10cm, y=1cm]
    
            % Draw the dashed signal segment from 0 to 1
            \draw[thick, dashed] (0,0) -- (1,0);

            % Label s_2^p using non-dashed line
            \draw[thick] (1/4,0) -- (1/3,0);
            \draw[thick] (1/2,0) -- (2/3,0);
            \draw[thick] (3/4,0) -- (1,0);

            % Mark the endpoints
            \filldraw (0,0) circle (2pt) node[below] {$0$};
            \filldraw (1,0) circle (2pt) node[below] {$1$};
            
            % Mark the boundaries of the states
            \filldraw (1/4,0) circle (1pt) node[below] {$\frac{1}{4}$};
            \filldraw (1/3,0) circle (1pt) node[below] {$\frac{1}{3}$};
            \filldraw (1/2,0) circle (1pt) node[below] {$\frac{1}{2}$};
            \filldraw (2/3,0) circle (1pt) node[below] {$\frac{2}{3}$};
            \filldraw (3/4,0) circle (1pt) node[below] {$\frac{3}{4}$};

            % Place state labels at midpoints of each state segment
            \node[below] at ({1/8}, 0) {\color{gray}$s_1^b$};
            \node[below] at ({7/24}, 0) {\color{gray}$s_2^b$};
            \node[below] at ({5/12}, 0) {\color{gray}$s_1^b$};
            \node[below] at ({7/12}, 0) {\color{gray}$s_2^b$};
            \node[below] at ({17/24}, 0) {\color{gray}$s_1^b$};
            \node[below] at ({7/8}, 0) {\color{gray}$s_2^b$};
          \end{tikzpicture}
        \end{center}
        The distribution $\tau^b \in \Delta\Delta(\Theta)$ of the buyer's posterior beliefs induced by $\sigma^b$ is:
        \begin{center}
            \begin{tabular}{c|ccc}
                                        $\tau^b \in \Delta \Delta(\Theta)$            &       $\mu^b(\underline{\theta})$       & $\mu^b(\overline{\theta})$  & $\mu^b(\hat{\theta})$      \\ \hline
             $\tau^b(\mu_1^b)=\frac{1}{2}$                        & $\frac{1}{2}$  & $\frac{1}{3}$  & $\frac{1}{6}$      \\[0.2cm]
            $\tau^b(\mu_2^b)=\frac{1}{2}$                         & $\frac{1}{6}$  & $\frac{1}{3}$  & $\frac{1}{2}$                   
            \end{tabular}
        \end{center}
        Take $\Xi = \{\underline{\theta}, \overline{\theta}\}$ to be the conditioning set. The corresponding distributions of the buyer's pooled and conditional posterior beliefs induced by $\sigma^b$ are:
        \begin{center}
          \begin{tabular}{c|cc}
            $\psi^b_\Xi \in \Delta\Delta\left((\Theta \setminus \Xi) \cup \{ \xi \}\right)$                    &   $\rho^b(\xi)$     & $\rho^b(\hat{\theta})$         \\ \hline
        $\psi^b_\Xi(\rho^b_1)=\frac{1}{2}$    & $\frac{5}{6}$   & $\frac{1}{6}$      \\[0.2cm]
       $\psi^b_\Xi(\rho^b_2)=\frac{1}{2}$   &  $\frac{1}{2}$ & $\frac{1}{2}$           \\[0.3cm]     
       \end{tabular}
       \qquad
         \begin{tabular}{c|cc}
                $\phi^b_{\Xi} \in \Delta\Delta(\Xi)$                    &       $\pi^b(\underline{\theta})$      & $\pi^b(\overline{\theta})$       \\ \hline
            $\phi^b_{\Xi}(\pi^b_1)=\frac{5}{8}$                        & $\frac{3}{5}$  & $\frac{2}{5}$     \\[0.2cm]
           $\phi^b_{\Xi}(\pi^b_2)=\frac{3}{8}$                         & $\frac{1}{3}$  & $\frac{2}{3}$     \\[0.3cm]
           \end{tabular}
      \end{center}
\end{example}

We are now ready to state our formal definition:
\begin{definition}[Conditional informativeness]
\label{more_payoff_informative_distributions_of_posteriors_definition}
A Bayes-plausible distribution of posterior beliefs $\tau^p \in \Delta\Delta(\Theta)$ of player $p$ is conditionally more informative than another Bayes-plausible distribution of posterior beliefs $\tilde{\tau}^p \in \Delta\Delta(\Theta)$ of player $p$, denoted $\tau^p \succ_{\textnormal{payoff}} \tilde{\tau}^p$, if there exists a subset of payoff-relevant states $\Xi \subseteq \Theta$ with $|\Xi| \geq 2$ such that the following two conditions hold:
\begin{enumerate*}
\item $\psi_{\Xi}^p = \tilde{\psi}_{\Xi}^p$,
\item $\phi_{\Xi}^p$ is a strict mean-preserving spread of $\tilde{\phi}_{\Xi}^p$, denoted $\phi_{\Xi}^p \in \textnormal{SMPS}(\tilde{\phi}_{\Xi}^p)$.
\end{enumerate*}
\end{definition}

Two observations immediately follow from \hyperref[more_payoff_informative_distributions_of_posteriors_definition]{Definition~\ref*{more_payoff_informative_distributions_of_posteriors_definition}}. 
\begin{observation}
Our conditional informativeness ranking extends the standard strict Blackwell order. Indeed, if $\tau^p$ is a strict mean-preserving spread of $\tilde{\tau}^p$, we may take $\Xi=\Theta$. In this case, $\psi_{\Xi}^p=\tilde{\psi}_{\Xi}^p$ is trivially satisfied, while the conditional posterior distributions trivially coincide with the unconditional posterior distributions, $\phi_{\Xi}^p=\tau^p$ and $\tilde{\phi}_{\Xi}^p=\tilde{\tau}^p$. Hence, $\tau^p \in \textnormal{SMPS}(\tilde{\tau}^p)$ implies that  $\tau^p \succ_{\textnormal{payoff}} \tilde{\tau}^p$.
\end{observation}

\begin{observation}
  If $|\Theta|=2$, then $\tau^p \succ_{\textnormal{payoff}} \tilde{\tau}^p$ if and only if $\tau^p$ is a strict mean-preserving spread of $\tilde{\tau}^p$. Thus, in binary-state environments, our conditional informativeness ranking coincides with the standard strict Blackwell order.
\end{observation}

One might worry that the payoff-informativeness ranking in \hyperref[more_payoff_informative_distributions_of_posteriors_definition]{Definition~\ref*{more_payoff_informative_distributions_of_posteriors_definition}} may be ill-defined, in the sense that there may exist two different subsets $\Xi', \Xi'' \subseteq \Theta$ such that $\tau^p$ is conditionally Blackwell more informative than $\tilde{\tau}^p$ given $\Xi'$ and $\tilde{\tau}^p$ is conditionally Blackwell more informative than $\tau^p$ given $\Xi''$. In this case, the two distributions of posterior beliefs would be ranked in opposite directions at the same time, making the ranking internally inconsistent. Fortunately, this cannot happen.

To see that, consider the function $\textnormal{EEnt}: \Delta\Delta(\Theta) \to \R$ defined as:
\begin{equation}\label{expected_entropy_of_a_distribution_of_posteriors}
\textnormal{EEnt}(\tau^p) \equiv \sum_{\mu \in \textnormal{supp}(\tau^p)} \tau^p(\mu) H(\mu),  \tag{EENT}
\end{equation}
where $H(\mu) \equiv - \sum_{\theta \in \Theta} \mu(\theta) \log \mu(\theta)$ is the Shannon entropy of a posterior $\mu \in \Delta(\Theta)$, with the usual convention that $0 \log 0 = 0$.  $\textnormal{EEnt}$ is thus the expected entropy of the distribution of posterior beliefs $\tau^p \in \Delta\Delta(\Theta)$. We show the following:
\begin{lemma}
\label{expected_entropy_lemma}
If $\tau^p \succ_{\textnormal{payoff}} \tilde{\tau}^p$, then $\textnormal{EEnt}(\tau^p) < \textnormal{EEnt}(\tilde{\tau}^p)$.
\end{lemma}

\hyperref[expected_entropy_lemma]{Lemma~\ref*{expected_entropy_lemma}}, proven in \hyperref[expected_entropy_lemma_proof]{Appendix \ref*{expected_entropy_lemma_proof}}, implies that our conditional informativeness ranking is well-defined. Indeed, if both $\tau^p \succ_{\textnormal{payoff}} \tilde{\tau}^p$ and $\tilde{\tau}^p \succ_{\textnormal{payoff}} \tau^p$ held, then \hyperref[expected_entropy_lemma]{Lemma~\ref*{expected_entropy_lemma}} would imply both $
\textnormal{EEnt}(\tau^p)<\textnormal{EEnt}(\tilde{\tau}^p)$ and $\textnormal{EEnt}(\tilde{\tau}^p)<\textnormal{EEnt}(\tau^p)$, a contradiction. The same argument also shows that our ranking is acyclic; in particular, if $\tau^p \succ_{\textnormal{payoff}} \tilde{\tilde{\tau}}^p$ and $\tilde{\tilde{\tau}}^p \succ_{\textnormal{payoff}} \tilde{\tau}^p$, then either $\tau^p \succ_{\textnormal{payoff}} \tilde{\tau}^p$ or $\tau^p$ and $\tilde{\tau}^p$ are unranked.

One might wonder whether conditional informativeness actually leaves any pairs of distributions of posterior beliefs unranked. By \hyperref[expected_entropy_lemma]{Lemma~\ref*{expected_entropy_lemma}}, every conditional informativeness comparison is consistent with the ranking induced by the expected entropy function \eqref{expected_entropy_of_a_distribution_of_posteriors}. The converse, however, is not true: our conditional informativeness ranking is incomplete. This is immediate when $|\Theta|=2$, since in that case our ranking coincides with the strict Blackwell order, which is well-known to be incomplete. The next example shows that incompleteness persists even when $|\Theta|>2$ by providing a pair of unranked distributions of posterior beliefs for $|\Theta|=3$.
\begin{example}[Unranked distributions of posterior beliefs]
  \label{unranked_distributions_of_posteriors_example}
Let $\Theta = \{\theta_1, \theta_2, \theta_3\}$ and $\mu_0 = \left( \frac{1}{3}, \frac{1}{3}, \frac{1}{3} \right)$. Consider the following two distributions of posterior beliefs:
\begin{center}
\begin{tabular}{c|ccc}
$\tau^p \in \Delta\Delta(\Theta)$ & $\mu^p(\theta_1)$ & $\mu^p(\theta_2)$ & $\mu^p(\theta_3)$ \\ \hline
$\tau^p(\mu_1^p) = \frac{1}{3}$ & $\frac{2}{3}$ & $\frac{1}{6}$ & $\frac{1}{6}$ \\
$\tau^p(\mu_2^p) = \frac{2}{3}$ & $\frac{1}{6}$ & $\frac{5}{12}$ & $\frac{5}{12}$
\end{tabular}
\qquad
\begin{tabular}{c|ccc}
$\tilde{\tau}^p \in \Delta\Delta(\Theta)$ & $\mu^p(\theta_1)$ & $\mu^p(\theta_2)$ & $\mu^p(\theta_3)$ \\ \hline
$\tilde{\tau}^p(\mu_1^p) = \frac{1}{4}$ & $\frac{2}{3}$ & $\frac{1}{4}$ & $\frac{1}{12}$ \\
$\tilde{\tau}^p(\mu_2^p) = \frac{3}{4}$ & $\frac{2}{9}$ & $\frac{13}{36}$ & $\frac{5}{12}$
\end{tabular}
\end{center}
It is easy to verify that $\tau^p$ and $\tilde{\tau}^p$ are Bayes-plausible. It is also easy to verify that for any proper conditioning set $\Xi \subset \Theta$, the distributions of pooled posteriors $\psi_{\Xi}^p$ and $\tilde{\psi}_{\Xi}^{p}$ induced by $\tau^p$ and $\tilde{\tau}^p$ are different. These two posterior distributons are also unranked for $\Xi = \Theta$, i.e. neither strictly dominates the other in the Blackwell order\footnote{To see that, define $f: \Delta(\Theta) \to \R$ as $f(\mu) \equiv \left( \mu(\theta_2) - \mu(\theta_3)\right)^2$ and $g: \Delta(\Theta) \to \R$ as $g(\mu) = \left( \mu(\theta_1) + 4\mu(\theta_2) - \frac{5}{3}\right)^2$. Both $f$ and $g$ are convex. Moreover, we have the following inequalities:
\begin{align*}
&\sum_{\mu \in \textnormal{supp}(\tau^p)} \tau^p(\mu) f(\mu) = 0  < \frac{1}{108} = \sum_{\mu \in \textnormal{supp}(\tilde{\tau}^p)}\tilde{\tau}^p(\mu) f(\mu)  \\
 &\sum_{\mu \in \textnormal{supp}(\tau^p)} \tau^p(\mu) g(\mu) =\frac{1}{18}  >  0 = \sum_{\mu \in \textnormal{supp}(\tilde{\tau}^p)} \tilde{\tau}^p(\mu) g(\mu),
\end{align*}
showing that $\tau^p$ and $\tilde{\tau}^p$ are not Blackwell-ordered.}.
\end{example}

\hyperref[unranked_distributions_of_posteriors_example]{Example~\ref*{unranked_distributions_of_posteriors_example}} shows that our conditional informativeness ranking, although it extends the strict Blackwell order, remains incomplete. Two distributions of posterior beliefs are ranked only when one yields a finer resolution of uncertainty within some subset of payoff-relevant states, while the distribution of the corresponding pooled information is held fixed. This reflects the idea that a player may devote additional resources to distinguishing among a particular set of payoff-relevant contingencies without changing what she knows about the broader location of the true payoff-relevant state.

\subsection{Cost of information} Taken together with \hyperref[more_informative_signals_definition]{Definition~\ref*{more_informative_signals_definition}}, our conditional informativeness ranking yields a relatively weak restriction on the cost of information. A strict cost ordering is required only when the player's higher-order information is unchanged and, within the payoff-relevant component, one signal represents a strict refinement of a particular conditional dimension of uncertainty. No direct restriction is imposed on other signal profiles. The following assumption states this formally.
\begin{assumption}[\textbf{Cost of information}]
  \label{cost_of_information_assumption}
   $c^p: \Sigma^p \times \Sigma^{-p} \to \R_+ \cup \{ +\infty \}$, the cost of information of player $p$, is strictly monotone with respect to the signal informativeness ranking in \hyperref[more_informative_signals_definition]{Definition~\ref*{more_informative_signals_definition}}. That is, for any signals $\sigma^p, \tilde{\sigma}^p \in \Sigma^p$ of player $p$ and any other player's signal $\sigma^{-p} \in \Sigma^{-p}$ such that $\sigma^p \succ \tilde{\sigma}^p \mid \sigma^{-p}$ in the sense of \hyperref[more_informative_signals_definition]{Definition~\ref*{more_informative_signals_definition}}, we have:
   \begin{center}
    $c^p(\sigma^p, \sigma^{-p}) > c^p(\tilde{\sigma}^p, \sigma^{-p}) \quad \textnormal{ or } \quad c^p(\sigma^p, \sigma^{-p}) = c^p(\tilde{\sigma}^p, \sigma^{-p}) = +\infty$.
   \end{center}
\end{assumption}

\subsection{Free correlation devices}
\label{free_correlation_devices_subsection}

A particularly simple class of information acquisition environments is one in which each player's cost depends only on her own signal, so that $c^p(\sigma^p,\sigma^{-p})=c^p(\sigma^p)$. When, moreover, a player's cost depends on her signal only through the induced distribution of posterior beliefs over $\Theta$, the correlation between the players' signal realizations can be varied while holding their posterior distributions, and thus their information costs, fixed. We therefore refer to such environments as \textit{free correlation device (FCD)} environments. The following are important examples of FCD environments satisfying \hyperref[cost_of_information_assumption]{Assumption~\ref*{cost_of_information_assumption}}.

\begin{example}[\textbf{Binary Blackwell-FCD}]
\label{binary_blackwell_fcd_example}
Let $\Theta = \{\underline{\theta}, \overline{\theta}\}$.  The cost of information of player $p$ is given by $c^p(\sigma^p) \equiv C^p(\tau^p)$ where $\tau^p \in \Delta\Delta(\Theta)$ is the distribution of posterior beliefs induced by $\sigma^p$ and $C^p: \Delta\Delta(\Theta) \to \R_+ \cup \{+\infty\}$ is a strictly increasing function with respect to the Blackwell order on $\Delta\Delta(\Theta)$.
\end{example}

\begin{example}[\textbf{Entropy-FCD}]

\label{entropy_fcd_example}
Let $\Theta$ be arbitrary and the cost of information of  player $p$ is given by $c^p(\sigma^p) \equiv C^p(\tau^p)$ where $\tau^p \in \Delta\Delta(\Theta)$ is the distribution of posterior beliefs induced by $\sigma^p$ and $C^p: \Delta\Delta(\Theta) \to \R_+$ is given by
\begin{equation}
C^p(\tau^p) \equiv \chi^p \left(H(\mu_0) - \textnormal{EEnt}(\tau^p)\right), \tag{EC}
\end{equation}
where $\chi^p > 0$ is a constant, $H(\mu_0)$ is the entropy of the prior $\mu_0$, and $\textnormal{EEnt}$ is defined in \eqref{expected_entropy_of_a_distribution_of_posteriors}.  \hyperref[expected_entropy_lemma]{Lemma~\ref*{expected_entropy_lemma}} implies that this information cost satisfies \hyperref[cost_of_information_assumption]{Assumption~\ref*{cost_of_information_assumption}}.
\end{example}

\hyperref[entropy_fcd_example]{Entropy-FCD} environments are particularly tractable. In \hyperref[entropy_fcd_environments_section]{Section~\ref*{entropy_fcd_environments_section}}, we provide a characterization of  all implementable pairs of information structures and bilateral trade mechanisms satisfying voluntary participation in \hyperref[entropy_fcd_example]{Entropy-FCD} environments. Combining this characterization with the common-knowledge result of \hyperref[perfect correlation of signal realizations lemma]{Theorem~\ref*{perfect correlation of signal realizations lemma}}, we study the classic problem of optimal subsidies for efficient trade.

Observe that \hyperref[cost_of_information_assumption]{Assumption~\ref*{cost_of_information_assumption}} also accommodates posterior non-separable information costs, provided that they are strictly monotone with respect to the conditional informativeness ranking in \hyperref[more_payoff_informative_distributions_of_posteriors_definition]{Definition~\ref*{more_payoff_informative_distributions_of_posteriors_definition}}. In particular, any strictly increasing non-affine transformation of the expected entropy reduction yields such a cost.

\begin{example}[\textbf{Posterior non-separable-FCD}]

\label{posterior_non_separable_fcd_example}

Let \(\Theta\) be arbitrary. The cost of information of player \(p\) is given by $c^p(\sigma^p)\equiv C^p(\tau^p)$, where \(\tau^p\in\Delta\Delta(\Theta)\) is the distribution of posterior beliefs induced by \(\sigma^p\), $C^p(\tau^p)\equiv f\left(H(\mu_0)-\textnormal{EEnt}(\tau^p)\right)$ for some strictly increasing non-affine function \(f:\left[0, H(\mu_0)\right]\to\R_+\cup\{+\infty\}\).

\end{example}

The entropy-based examples above should not be taken to suggest that \hyperref[cost_of_information_assumption]{Assumption~\ref*{cost_of_information_assumption}} requires information costs to be determined by the expected entropy of the distributions of posteriors induced by the signals. Our conditional informativeness ranking in \hyperref[more_payoff_informative_distributions_of_posteriors_definition]{Definition~\ref*{more_payoff_informative_distributions_of_posteriors_definition}} is strictly weaker than requiring costs to be ordered by expected entropy, as illustrated by \hyperref[unranked_distributions_of_posteriors_example]{Example~\ref*{unranked_distributions_of_posteriors_example}}. Thus, \hyperref[cost_of_information_assumption]{Assumption~\ref*{cost_of_information_assumption}} leaves room for admissible cost functions that depend on features of posterior beliefs beyond expected entropy. Constructing simple closed-form examples of such costs appears less straightforward, and we therefore leave this question for future research.

\subsection{Invariance of the cost restriction}

\hyperref[posterior_non_separable_fcd_example]{Example~\ref*{posterior_non_separable_fcd_example}} illustrates the following more general invariance property of our information costs:

\begin{lemma}[\textbf{Invariance under monotone transformations}]

\label{invariance_under_monotone_transformations_lemma}

Suppose \(c^p:\Sigma^p\times\Sigma^{-p}\to\R_+\cup\{+\infty\}\) satisfies \hyperref[cost_of_information_assumption]{Assumption~\ref*{cost_of_information_assumption}}. For any strictly increasing function \(f:\R_+\cup\{+\infty\}\to\R_+\cup\{+\infty\}\) such that \(f(+\infty)=+\infty\), the transformed cost function $\tilde c^p(\sigma^p,\sigma^{-p})\equiv f\!\left(c^p(\sigma^p,\sigma^{-p})\right)$ also satisfies \hyperref[cost_of_information_assumption]{Assumption~\ref*{cost_of_information_assumption}}.

\end{lemma}

\hyperref[invariance_under_monotone_transformations_lemma]{Lemma~\ref*{invariance_under_monotone_transformations_lemma}} highlights the ordinal nature of the restriction imposed by \hyperref[cost_of_information_assumption]{Assumption~\ref*{cost_of_information_assumption}}. The assumption requires that a strict increase in informativeness be accompanied by a strict increase in cost whenever the more informative signal is feasible, but places no restriction on the magnitude of that increase. Hence, any strictly increasing transformation of an admissible cost function preserves the required cost ordering. The condition $f(+\infty)=+\infty$ ensures that the set of feasible signals is unchanged.

This invariance substantially enlarges the class of information costs covered by our analysis. Starting from any cost function satisfying \hyperref[cost_of_information_assumption]{Assumption~\ref*{cost_of_information_assumption}}, one can generate other cost functions via strictly increasing transformations, while preserving the required relation between informativeness and information cost.

\section{Informational fine-tuning in general state spaces}

\label{informational_fine_tuning_section}

We are now ready to state our first main result in full generality.
\begin{theorem}[\textbf{Informational fine-tuning}]
\label{perfect correlation of signal realizations lemma}
Suppose \hyperref[cost_of_information_assumption]{Assumption~\ref*{cost_of_information_assumption}} holds. 
If \(\alpha\) is an efficient information structure, then \(\alpha\) induces \hyperref[common_knowledge_of_beliefs_definition]{common knowledge of beliefs}.
\end{theorem}

The proof of \hyperref[perfect correlation of signal realizations lemma]{Theorem~\ref*{perfect correlation of signal realizations lemma}} extends the binary-state argument from \hyperref[informational_fine_tuning_section_binary_state_result]{Section~\ref*{informational_fine_tuning_section_binary_state_result}} to arbitrary finite state spaces. For any pair of payoff-relevant states $\Xi=\{\underline{\theta},\overline{\theta}\}$, the conditional informativeness ranking in \hyperref[more_payoff_informative_distributions_of_posteriors_definition]{Definition \ref*{more_payoff_informative_distributions_of_posteriors_definition}}  and
\hyperref[cost_of_information_assumption]{Assumption~\ref*{cost_of_information_assumption}} allow us to apply the same perturbation argument as in the binary-state case. This yields analogous \textit{agreement} restrictions on the parties' \textit{conditional} posteriors over the payoff-relevant state. An induction argument then shows that these agreement restrictions imply that the parties' conditional posteriors are common knowledge given $\Xi$.

Since $\Xi$ was chosen arbitrarily, this conditional common knowledge result holds for every pair of payoff-relevant states. Consequently, whenever the parties' signal realizations occur together, their posterior likelihood ratios coincide for every pair of states. This implies equality of their full posterior beliefs and hence \hyperref[common_knowledge_of_beliefs_definition]{common knowledge of beliefs}. For the details, see the formal proof of \hyperref[perfect correlation of signal realizations lemma]{Theorem~\ref*{perfect correlation of signal realizations lemma}} in \hyperref[proof_of_the_main_result_appendix]{Appendix~\ref*{proof_of_the_main_result_appendix}}.

\section{Implementability in Entropy-FCD environments}
\label{entropy_fcd_environments_section}

\subsection{Preliminaries}

We now turn to \hyperref[entropy_fcd_example]{Entropy-FCD} environments, in which the cost of information is proportional to the expected reduction in entropy. We provide a complete characterization of all implementable pairs of information structures and bilateral trade mechanisms, without imposing \textit{ex post} efficiency. To rule out trivial solutions, we henceforth require mechanisms to satisfy \hyperref[voluntary_participation_definition]{voluntary participation}.

In order to state our characterization, we will find it useful to represent the information cost function of each player $p$ in terms of the entire information structure. For a fixed set of payoff-relevant states $\Theta$ and any finite sets of signal realizations $ S^b $ and  $S^s$, define the extended entropy cost function $\entcost^p: \Delta(\Theta \times S^b \times S^s) \to \R$ as:
\begin{equation}\label{extended_entropy_cost_function_as_function_of_information_structure}
{\entcost}^p(\alpha) \equiv \chi^p \bigg{(}H(\mu_0) + \sum_{s^p_k \in S^p} \sum_{\theta \in \Theta} A_k^p(\theta) \log A_k^p(\theta)  - \sum_{s^p_k \in S^p} A_k^p \log A_k^p  \bigg{)}, \tag{EC-A}
\end{equation}
where $A_k^p \equiv \sum_{s^{-p} \in S^{-p}} \sum_{\theta \in \Theta} \alpha(\theta, s^p_k, s^{-p})$ is the probability of player $p$ observing signal realization $s^p_k \in S^p$ under $\alpha$, and $A_k^p(\theta) \equiv \sum_{s^{-p} \in S^{-p}} \alpha(\theta, s^p_k, s^{-p})$ is the joint probability of player $p$ observing signal realization $s^p_k \in S^p$ and the payoff-relevant state being $\theta \in \Theta$ under $\alpha$, and $H(\mu_0)$ is the entropy of the prior $\mu_0$, with $0\log0 = 0$ by convention.

In an \hyperref[entropy_fcd_example]{Entropy-FCD} environment, whenever $\textnormal{marg}_{\Theta} \alpha = \mu_0$, $\entcost^p(\alpha)$ coincides with player $p$'s entropy cost associated with the information structure $\alpha$. In particular, we have $c^p(\sigma^b,\sigma^s)=\entcost^p\left(\alpha[\sigma^b,\sigma^s]\right)$ for each player $p$\footnote{We define $\entcost^p$ on the entire simplex, rather than only on inducible information structures, for later use in optimization problems in which inducibility of $\alpha$ is imposed as a constraint.}.

 The following lemma, formally proven in \hyperref[cost function convexity lemma proof]{Appendix \ref*{cost function convexity lemma proof}}, will be useful in our analysis:

\begin{lemma}
\label{cost function convexity lemma}
${\entcost}^p$ is continuous and convex in $\alpha$ for any player $p$.
\end{lemma}

Fix a signal profile $(\sigma^b,\sigma^s)$ and let $S^p=\textnormal{supp}(\sigma^p)$ and $M^p=S^p\cup\{m_\emptyset^p\}$ for each player $p$. A direct mechanism consists of allocation functions $q^p: M^b\times M^s\to[0,1]$ and transfer functions $t^p:M^b\times M^s\to\mathbb R$ for each player $p$.  Let $\mathbf m_T^p:S^p\to S^p$ denote the truthful reporting function, so that $\mathbf m_T^p(s^p)=s^p$ for every $s^p\in S^p$. Define the utility functions $U^b: \Theta \times M^b \times S^s \to \R$ and $U^s: \Theta \times S^b \times  M^s \to \R$ as follows:
\begin{align*}
U^b(\theta, m^b, s^s) &\equiv  q^b(m^b, s^s) u^b(\theta) - t^b(m^b, s^s), \\
U^s(\theta, s^b, m^s) &\equiv t^s(s^b, m^s) - q^s(s^b, m^s) u^s(\theta).
\end{align*}

Suppose that player $-p$ chooses $\sigma^{-p}$ and reports truthfully. Player $p$ optimally chooses $\sigma^p$ and reports truthfully if $(\sigma^p,\mathbf m_T^p)$ solves the following problem:
\begin{equation} \label{incentive_compatibility_in_terms_of_signals}
\max_{\substack{
\tilde{\sigma}^p \in \Sigma^p \\
\tilde{\mathbf{m}}^p : \tilde{S}^p \to M^p 
}}
 \sum_{\theta \in \Theta} \sum_{\tilde{s}^p \in \tilde{S}^p}  \sum_{s^{-p} \in S^{-p}} \tilde{\alpha}(\theta, \tilde{s}^p, s^{-p}) U^p(\theta, \tilde{\mathbf{m}}^p(\tilde{s}^p), s^{-p}) - {\entcost}^p(\tilde{\alpha}), \tag{$\textnormal{IC}^p$}
\end{equation}
where $\tilde{S}^p = \textnormal{supp}(\tilde{\sigma}^p)$ and $\tilde{\alpha} = \alpha[\tilde{\sigma}^p, \sigma^{-p}]$ is the information structure induced by player $p$'s deviation to $\tilde{\sigma}^p$ and the other player's on-path signal choice $\sigma^{-p}$. The maximization is over all pairs of signal choices $\tilde{\sigma}^p \in \Sigma^p$ and reporting functions $\tilde{\mathbf{m}}^p : \textnormal{supp}(\tilde{\sigma}^p) \to M^p$. Without loss of generality, we restrict attention to pure reporting deviations.

\subsection{Implementability}

Observe that the objective in the incentive-compatibility condition \eqref{incentive_compatibility_in_terms_of_signals} depends on the players' signal choices only through the information structure they induce. We can therefore recast incentive compatibility directly in terms of information structures. Accordingly, for a given Bayes-plausible information structure $\alpha\in\Delta(\Theta\times S^b\times S^s)$, we say that the information structure-mechanism pair $(\alpha,q,t)$ is \textit{implementable} if $\left(\alpha, \mathbf{m}_T\right)$  solve the following problem for each player $p$:
\begin{align} 
&\max_{\substack{
\tilde{S}^p \subset \mathbb{N}, \ |\tilde{S}^p| < \infty \\
\tilde{\alpha} \in \Delta(\Theta \times \tilde{S}^p \times S^{-p}) \\
\tilde{\mathbf{m}}^p : \tilde{S}^p \to M^p 
}}
 \sum_{\theta \in \Theta} \sum_{\tilde{s}^p \in \tilde{S}^p}  \sum_{s^{-p} \in S^{-p}} \tilde{\alpha}(\theta, \tilde{s}^p, s^{-p}) U^p(\theta, \tilde{\mathbf{m}}^p(\tilde{s}^p), s^{-p}) - {\entcost}^p(\tilde{\alpha}), \tag{$\textnormal{IC}^p_{\alpha}$}  \label{incentive_compatibility_in_terms_of_information_structure} \\
 & \textnormal{subject to} \quad \marg_{\Theta \times S^{-p}} \tilde{\alpha} = \marg_{\Theta \times S^{-p}} \alpha. \tag{$\textnormal{MARG}^p$} \label{marginal_constraint_in_terms_of_information_structure}
\end{align}

The equivalence between \eqref{incentive_compatibility_in_terms_of_signals} and \eqref{incentive_compatibility_in_terms_of_information_structure} follows from our earlier characterization of inducible information structures. Every Bayes-plausible information structure $\alpha$ is induced by some signal profile $(\sigma^b,\sigma^s)$. Holding $\sigma^{-p}$ fixed, any deviation $\tilde\sigma^p$ induces an information structure $\tilde\alpha=\alpha[\tilde\sigma^p,\sigma^{-p}]$ satisfying \eqref{marginal_constraint_in_terms_of_information_structure}. Conversely, by \hyperref[Respect of marginals lemma]{Lemma~\ref*{Respect of marginals lemma}}, every information structure $\tilde\alpha$ satisfying \eqref{marginal_constraint_in_terms_of_information_structure} can be induced by some deviation $\tilde\sigma^p$ together with the other player's on-path signal choice $\sigma^{-p}$.

\subsection{Restricted deviations}

The incentive-compatibility constraints in \eqref{incentive_compatibility_in_terms_of_information_structure} allow a player to deviate jointly in information acquisition and reporting and are therefore difficult to verify directly. We show that it is without loss of generality to consider a much smaller class of \textit{restricted deviations}.  A restricted deviation allows a player to choose an information structure on the augmented signal set $\tilde S^p=S^p\cup\{s_\emptyset^p\}$, report truthfully after every realization in $S^p$, and abstain from participation after observing $s_\emptyset^p$. The corresponding \textit{restricted incentive-compatibility constraint} for player $p$ is\footnote{With a slight abuse of notation, we identify $\alpha$ with its extension to the augmented set $\Theta\times\tilde S^p\times S^{-p}$ that assigns zero probability to $s_\emptyset^p$.}
\begin{align} 
&\alpha \in \argmax_{\tilde{\alpha} \in \Delta(\Theta \times \tilde{S}^p \times S^{-p})}
 \sum_{\theta \in \Theta} \sum_{s^p \in S^p}  \sum_{s^{-p} \in S^{-p}} \tilde{\alpha}(\theta, s^p, s^{-p}) U^p(\theta, s^p, s^{-p}) - {\entcost}^p(\tilde{\alpha}), \tag{$\textnormal{R-IC}^p$}  \label{incentive_compatibility_in_terms_of_information_structure_restricted} \\
 & \textnormal{subject to} \quad \marg_{\Theta \times S^{-p}} \tilde{\alpha} = \marg_{\Theta \times S^{-p}} \alpha, \nonumber
\end{align}
   
The following lemma, whose proof is relegated to \hyperref[restricted ex ante incentive compatibility is without loss of generality proof]{Appendix \ref*{restricted ex ante incentive compatibility is without loss of generality proof}}, establishes that it is without loss of generality to restrict attention to these deviations.

\begin{lemma}
\label{restricted ex ante incentive compatibility is without loss of generality lemma}
$\left(\alpha, q, t \right)$ is implementable if and only if  \eqref{incentive_compatibility_in_terms_of_information_structure_restricted} holds for each player $p$.
\end{lemma}

The argument underlying \hyperref[restricted ex ante incentive compatibility is without loss of generality lemma]{Lemma \ref{restricted ex ante incentive compatibility is without loss of generality lemma}} is straightforward. If player $p$ has $K$ on-path signal realizations, the direct mechanism offers her only $K+1$ relevant actions: reporting one of the $K$ signal realizations or abstaining from participation. Consider any profitable unrestricted deviation. Pooling all signal realizations that induce the same action leaves the induced allocation and transfers unchanged and yields an information structure with at most one signal realization per action. Because signal labels are payoff irrelevant, these realizations can then be relabeled so that every non-abstention realization is reported truthfully, while the remaining realization is labeled $s_\emptyset^p$ and leads to abstention. The resulting information structure is a Blackwell garbling of the original deviation and is therefore weakly cheaper under the \hyperref[entropy_fcd_example]{Entropy-FCD} cost, while inducing the same allocation and transfers. Hence any profitable unrestricted deviation can be replaced by a profitable restricted deviation.

Observe that the restricted incentive compatibility condition \eqref{incentive_compatibility_in_terms_of_information_structure_restricted} in particular requires $\alpha$ to be optimal among all information structures on $\Theta\times S^b\times S^s$ satisfying the relevant marginal constraint. Let $q_{ij}^p\equiv q^p(s_i^b,s_j^s)$ and $t_{ij}^p\equiv t^p(s_i^b,s_j^s)$ denote the allocation and transfer functions evaluated at $(s_i^b,s_j^s)$. It follows that for any implementable information structure-mechanism pair $(\alpha,q,t)$, we must have
 \begin{align}
   \alpha \in &\argmax_{\tilde{\alpha} \in \Delta(\Theta \times S^b \times S^s)} \sum_{\theta \in \Theta} \sum_{s_i^b \in S^b} \sum_{s_j^s \in S^s}  \tilde{\alpha}_{ij}(\theta) \left(q^b_{ij}u^b(\theta) - t^b_{ij} \right)  - {\entcost}^b(\tilde{\alpha}) \tag{$\textnormal{R-IC-S}^b$} \label{incentive_compatibility_in_terms_of_information_structure_restricted_same_signal_set_buyer} \\
 & \textnormal{subject to} \quad \sum_{s_i^b \in S^b} \tilde{\alpha}_{ij}(\theta) = \sum_{s_i^b \in S^b} \alpha_{ij}(\theta) \quad \forall (\theta, s_j^s) \in \Theta \times S^s. \nonumber \\
\alpha \in &\argmax_{\tilde{\alpha} \in \Delta(\Theta \times S^b \times S^s)} \sum_{\theta \in \Theta} \sum_{s_i^b \in S^b} \sum_{s_j^s \in S^s}  \tilde{\alpha}_{ij}(\theta) \left( t^s_{ij}- q^s_{ij}u^s(\theta)  \right)  - {\entcost}^s(\tilde{\alpha}),  \tag{$\textnormal{R-IC-S}^s$} \label{incentive_compatibility_in_terms_of_information_structure_restricted_same_signal_set_seller} \\
&\textnormal{subject to}  \quad \sum_{s_j^s \in S^s} \tilde{\alpha}_{ij}(\theta) = \sum_{s_j^s \in S^s} \alpha_{ij}(\theta) \quad \forall (\theta, s_i^b) \in \Theta \times S^b.  \nonumber 
\end{align}

The maximization problems in \eqref{incentive_compatibility_in_terms_of_information_structure_restricted_same_signal_set_buyer} and \eqref{incentive_compatibility_in_terms_of_information_structure_restricted_same_signal_set_seller} are finite-dimensional concave problems with linear constraints. Their gross payoffs are linear in the deviating information structure, while the cost functions are convex by \hyperref[cost function convexity lemma]{Lemma \ref*{cost function convexity lemma}}.

 The entropy cost also rules out the optimality of information structures whose induced posteriors assign zero probability to some state. Intuitively, the entropy term has an infinite slope as a posterior probability approaches zero,  which makes sure that the marginal cost of information goes to infinity if any of the posteriors approaches zero. Thus, such a boundary solution can always be profitably perturbed. The following lemma, whose proof is relegated to \hyperref[all posteriors must be strictly positive proof]{Appendix \ref*{all posteriors must be strictly positive proof}}, formalizes this observation.
\begin{lemma}[\textbf{Strictly positive posteriors}]
\label{all posteriors must be strictly positive lemma}
Suppose $\alpha$  is Bayes-plausible, and satisfies \eqref{incentive_compatibility_in_terms_of_information_structure_restricted_same_signal_set_buyer} and \eqref{incentive_compatibility_in_terms_of_information_structure_restricted_same_signal_set_seller}. Then we have $\mu_i^b(\theta)>0$ for any $\theta \in \Theta$ and for any $s_i^b \in S^b$. Likewise, we have $\mu_j^s(\theta)>0$ for any $\theta \in \Theta$ and for any $s_j^s \in S^s$ .
\end{lemma}
 
By \hyperref[all posteriors must be strictly positive lemma]{Lemma \ref{all posteriors must be strictly positive lemma}}, the objective functions in \eqref{incentive_compatibility_in_terms_of_information_structure_restricted_same_signal_set_buyer} and \eqref{incentive_compatibility_in_terms_of_information_structure_restricted_same_signal_set_seller} are differentiable at any optimum. Together with the concavity of the objectives and linearity of the constraints, this allows optimality on the original signal spaces to be characterized by the corresponding Karush-Kuhn-Tucker (KKT) conditions.

\subsection{Implementability conditions}

\label{implementability_conditions_section}

The KKT conditions ensure the optimality of $\alpha$ against deviations that remain on the original signal spaces $S^b$ and $S^s$, but restricted incentive compatibility conditions in \eqref{incentive_compatibility_in_terms_of_information_structure_restricted} also require ruling out deviations that place positive probability on the additional realization $s_\emptyset^p$. The following theorem adds precisely this requirement and provides necessary and sufficient conditions for implementability of an information structure-mechanism pair $(\alpha,q,t)$.

\begin{theorem}[\textbf{Implementability conditions}]
\label{global implementability conditions proposition}
Let $\alpha\in\Delta(\Theta\times S^b\times S^s)$ be a Bayes-plausible information structure and $(q,t)$ be a direct mechanism. Then $(\alpha,q,t)$ is implementable if and only if $\mu_i^b(\theta)>0$ for every $(\theta,s_i^b)\in\Theta\times S^b$ and $\mu_j^s(\theta)>0$ for every $(\theta,s_j^s)\in\Theta\times S^s$, and 
 there exist multipliers $\lambda_j^b(\theta)\in\mathbb R$ for every $(\theta,s_j^s)\in\Theta\times S^s$, $\lambda_i^s(\theta)\in\mathbb R$ for every $(\theta,s_i^b)\in\Theta\times S^b$, and $\phi_{ij}^b(\theta) \in \mathbb R$, $\phi_{ij}^s(\theta)\in\mathbb R$ for every $(\theta,s_i^b,s_j^s)\in\Theta\times S^b\times S^s$ such that the following conditions hold:
\begin{align}
  & {q}_{ij}^b u^b({\theta}) - t_{ij}^b - \chi^b \log  \mu_i^b(\theta)  - {\lambda}_{j}^b(\theta) + \phi_{ij}^b(\theta) = 0 \quad  \forall (\theta, s_i^b, s_j^s) \in \Theta \times S^b \times S^s;  \tag{$\textnormal{ST}^b$} \label{stationary_condition_buyer} \\
 & t_{ij}^s - q_{ij}^s u^s(\theta) - \chi^s \log \mu_j^s(\theta) - \lambda^s_{i}(\theta) + \phi^s_{ij}(\theta) = 0 \quad   \forall (\theta, s_i^b, s_j^s) \in \Theta \times S^b \times S^s;   \tag{$\textnormal{ST}^s$} \label{stationary_condition_seller} \\
 &{\phi}_{ij}^b(\theta) \geq 0, \quad {\phi}_{ij}^s(\theta) \geq 0  \qquad \forall (\theta, s_i^b, s_j^s) \in \Theta \times S^b \times S^s;   \tag{DF} \label{dual_feasibility} \\
 &\alpha_{ij}(\theta){\phi}_{ij}^b(\theta) = 0, \quad \alpha_{ij}(\theta){\phi}_{ij}^s(\theta) = 0 \qquad \forall (\theta, s_i^b, s_j^s) \in \Theta \times S^b \times S^s;   \tag{CS} \label{complementary_slackness} \\
 &\sum_{\theta \in \Theta} \exp \left(-\frac{1}{\chi^b}\min_{s_j^s \in S^s} \{ {\lambda}_j^b (\theta) \}\right)  \leq 1, \qquad  \sum_{\theta \in \Theta} \exp \left(-\frac{1}{\chi^s}\min_{s_i^b \in S^b} \{ {\lambda}_i^s (\theta) \}\right)  \leq 1.   \tag{NA} \label{no_abstention}
\end{align}
\end{theorem}

The stationarity conditions in \eqref{stationary_condition_buyer} and \eqref{stationary_condition_seller}, the dual feasibility conditions in \eqref{dual_feasibility}, and the complementary slackness conditions in \eqref{complementary_slackness} are the KKT conditions for the concave maximization problems in \eqref{incentive_compatibility_in_terms_of_information_structure_restricted_same_signal_set_buyer} and \eqref{incentive_compatibility_in_terms_of_information_structure_restricted_same_signal_set_seller}. The multipliers $\lambda_j^b(\theta)$ and $\lambda_i^s(\theta)$ are associated with the respective marginal constraints, while $\phi_{ij}^b(\theta)$ and $\phi_{ij}^s(\theta)$ are associated with the nonnegativity constraints on $\tilde{\alpha}_{ij}(\theta)$\footnote{Although the optimization problems in \eqref{incentive_compatibility_in_terms_of_information_structure_restricted_same_signal_set_buyer} and \eqref{incentive_compatibility_in_terms_of_information_structure_restricted_same_signal_set_seller} are written over the probability simplex \(\Delta(\Theta\times S^b\times S^s)\), no separate multiplier for the unit-mass constraint of either problem is required. The marginal constraints already imply normalization: summing them over all \((\theta,s^{-p})\) fixes the total mass of \(\tilde\alpha\) at one. Hence the simplex normalization constraint is redundant, and the KKT system can be written using only the marginal-equality and nonnegativity constraints.}. These KKT conditions ensure that $\alpha$ is optimal against deviations that remain on the original signal spaces $S^b$ and $S^s$. It remains to rule out deviations that place positive probability on the additional signal realization $s_\emptyset^p$. The no-abstention conditions in \eqref{no_abstention} provide precisely the additional restrictions needed to rule out such deviations. The following lemma, whose proof is presented in \hyperref[proof of global implementability lemma]{Appendix \ref*{proof of global implementability lemma}}, establishes this formally.
\begin{lemma}[Implementability conditions]
\label{global implementability lemma}
Suppose that $\alpha$ induces strictly positive posteriors for both players and satisfies \eqref{stationary_condition_buyer}, \eqref{stationary_condition_seller}, \eqref{dual_feasibility}, and \eqref{complementary_slackness} for multipliers $\lambda^b=\left(\lambda_j^b(\theta)\right)_{(\theta,s_j^s)\in\Theta\times S^s}$, $\lambda^s=\left(\lambda_i^s(\theta)\right)_{(\theta,s_i^b)\in\Theta\times S^b}$, $\phi^b=\left(\phi_{ij}^b(\theta)\right)_{(\theta,s_i^b,s_j^s)\in\Theta\times S^b\times S^s}$, and $\phi^s=\left(\phi_{ij}^s(\theta)\right)_{(\theta,s_i^b,s_j^s)\in\Theta\times S^b\times S^s}$. Then $\alpha$ satisfies the restricted incentive compatibility conditions in  \eqref{incentive_compatibility_in_terms_of_information_structure_restricted} for both players if and only if $\lambda^b$ and $\lambda^s$ satisfy \eqref{no_abstention}.
\end{lemma}

The key idea behind the proof of \hyperref[global implementability lemma]{Lemma \ref*{global implementability lemma}} is to characterize a player's incentives to introduce an abstention signal realization $s_\emptyset^p$ for a given information structure $\alpha$ and direct mechanism $(q,t)$. By convexity of the information cost (\hyperref[cost function convexity lemma]{Lemma \ref*{cost function convexity lemma}}), existence of a profitable deviation to a different information structure implies existence of profitable marginal deviations in the same direction. We decompose such a marginal deviation into two components: a reallocation of probability mass among the original signal realizations and a transfer of probability mass from the support of $\alpha$ to $s_\emptyset^p$. Since the KKT conditions rule out a positive marginal gain from the former component, the marginal gain from the latter must be strictly positive.

By stationarity in \eqref{stationary_condition_buyer} and \eqref{stationary_condition_seller} and complementary slackness in \eqref{complementary_slackness}, the marginal opportunity cost of withdrawing probability mass from a cell in the support of $\alpha$ is given by the corresponding $\lambda$-multiplier. Since information costs depend only on the player's own payoff-posteriors and the other player's  payoff-posteriors have full support, the deviating player can, in each state, withdraw probability mass from a cell associated with the lowest $\lambda$-multiplier. Thus, e.g. for the buyer, the maximal marginal gain per unit of probability mass assigned to $s_\emptyset^b$ is given by
\begin{equation}
    \max_{\rho\in\Delta(\Theta)}
    \left\{
    -\sum_{\theta\in\Theta}\rho(\theta)
    \min_{s_j^s\in S^s}\{\lambda_j^b(\theta)\}
    +\chi^b H(\rho)
    \right\}, \tag{BESTDEV} \label{best_deviation_problem_for_the_buyer_abstention}
\end{equation}
where $\rho$ is the buyer's posterior belief after observing $s_\emptyset^b$. Requiring that the value of \eqref{best_deviation_problem_for_the_buyer_abstention} be nonpositive yields the buyer's no-abstention condition in \eqref{no_abstention}.

Our approach to \hyperref[global implementability lemma]{Lemma \ref*{global implementability lemma}} is closely related to the study of endogenous consideration sets in the rational inattention literature by \cite{CaplinDeanLeahy2019} and \cite{BloedelDentiPomatto2026}\footnote{See also \cite{MullerIttenArmenterStangebye2026}, who introduce the notion of an ignorance equivalent to study, among other things, how expanding the menu of available actions affects learning incentives.}. As in these papers, optimality conditional on a given set of actions being taken with positive probability does not guarantee optimality when other actions are available. Our no-abstention conditions are counterparts of the conditions that rule out the inclusion of additional actions in the consideration set.

\subsection{Discussion} The characterization of implementability in \hyperref[global implementability conditions proposition]{Theorem \ref*{global implementability conditions proposition}} makes our framework suitable for studying a broad range of familiar mechanism design problems in bilateral trade with endogenous information acquisition. For example, one can maximize revenue subject to implementability and \hyperref[voluntary_participation_definition]{voluntary participation}, maximize expected gains from trade subject to budget balance, or impose additional institutional restrictions on admissible mechanisms. The characterization also permits comparative analysis of how optimal information acquisition varies with valuations and information acquisition costs. For any fixed number of signal realizations, these mechanism design problems reduce to finite-dimensional mathematical programs.

These mathematical programs are generally nontrivial because the implementability conditions include the complementarity constraints in \eqref{complementary_slackness}. Complementary slackness links the support of the endogenous information structure to the associated multipliers, generating nonconvexities and potentially violating the standard constraint qualifications used in nonlinear programming. At the same time, this places our mechanism design problems within the well-developed class of \textit{mathematical programs with complementarity constraints}. Weaker constraint qualifications and specialized analytical and numerical methods are available for such problems (see, e.g., \cite{mpecbook1998}). Our characterization therefore provides a natural starting point for future work on optimal bilateral trade mechanisms with flexible information acquisition under alternative objectives and institutional constraints.

\section{Efficiency in Entropy-FCD environments}
\label{efficient_mechanisms_in_entropy_fcd_environments_section}

\subsection{Preliminaries}

Our focus in the remainder of the paper is on mechanisms that attain \textit{ex post} efficiency in \hyperref[entropy_fcd_example]{Entropy-FCD} environments. This allows us to bring together the two main theorems we have developed so far. \hyperref[perfect correlation of signal realizations lemma]{Theorem~\ref*{perfect correlation of signal realizations lemma}} shows that efficiency requires common knowledge of beliefs, sharply restricting the information structures that can support efficiency. \hyperref[global implementability conditions proposition]{Theorem~\ref*{global implementability conditions proposition}}, in turn, characterizes the allocations and transfers that can implement a given information structure in an \hyperref[entropy_fcd_example]{Entropy-FCD} environment. Combining these two theorems yields substantially sharper conclusions about efficient mechanisms than either result delivers in isolation.

In any \textit{ex post} efficient equilibrium, trade occurs with probability one at every on-path signal profile, and the players share the same posterior belief. Applying the implementability conditions to such profiles pins down each player's transfer as a function of the common posterior and the relevant information acquisition multipliers. The following lemma, formally established in \hyperref[proof_of_lemma:transfers_for_common_posteriors]{Appendix \ref*{proof_of_lemma:transfers_for_common_posteriors}}, records this implication.

\begin{lemma}[On-path transfer identities]
\label{lemma:transfers_for_common_posteriors}
Let $\left(M,q,t\right)$ be a direct mechanism with an efficient truthful equilibrium, and let $\alpha\in\Delta(\Theta\times S^b\times S^s)$ be the corresponding equilibrium information structure. Take any $(s_i^b,s_j^s)\in S^b\times S^s$ with $\sum_{\theta\in\Theta}\alpha_{ij}(\theta)>0$, and denote their common posterior by $\mu\equiv\mu_i^b=\mu_j^s$. Then, we have
\begin{equation*}
      t_{ij}^b = u^b(\theta) - \chi^b\log \mu(\theta) - \lambda_j^b(\theta) \quad \textnormal{and} \quad t_{ij}^s = u^s(\theta) + \chi^s\log \mu(\theta) + \lambda_i^s(\theta) \quad \forall \theta \in \Theta,
\end{equation*}
where $\lambda_j^b(\theta)$ and $\lambda_i^s(\theta)$ are the multipliers satisfying the conditions in \hyperref[global implementability conditions proposition]{Theorem~\ref*{global implementability conditions proposition}}.
\end{lemma}

\hyperref[lemma:transfers_for_common_posteriors]{Lemma \ref*{lemma:transfers_for_common_posteriors}} suggests that posterior beliefs, rather than the particular signal realizations that generate them, are the relevant objects for the study of efficient mechanisms in \hyperref[entropy_fcd_example]{Entropy-FCD} environments. Efficiency requires the players to share the same posterior at every on-path signal realization profile, and \hyperref[lemma:transfers_for_common_posteriors]{Lemma \ref*{lemma:transfers_for_common_posteriors}} ties the associated transfers to that posterior through the information acquisition optimality conditions. Signal realizations that induce the same posterior are therefore largely redundant from the perspective of on-path equilibrium payoffs.

\subsection{Indirect implementation and payoff equivalence}
We now exploit this observation to obtain a simpler representation of efficient mechanisms. For each player, we merge signal realizations that induce the same posterior belief and interpret each resulting posterior class as a proposed set of transaction terms. Agreement on the same posterior class leads to trade at the associated prices, whereas disagreement leads to termination and off-path payments. This yields a natural class of \textit{indirect mechanisms} that preserves the equilibrium distribution of posterior beliefs, information acquisition costs, and expected payoffs conditional on each posterior class.

\begin{definition}[Price coordination with termination fees]
\label{price_coordination_with_termination_fees_definition}

A \textit{price coordination mechanism with termination fees} is characterized by a pair of termination fees $(F^b,F^s)$ and a finite menu of offers $\mathcal O=\{o_k\}_{k=1}^K$. Associated with each offer is a pair of prices $(P_k^b,P_k^s)$\footnote{Different offers may specify the same pair of prices, i.e. there may exist $o_k,o_\ell\in\mathcal O$ with $o_k\neq o_\ell$ but $(P_k^b,P_k^s)=(P_\ell^b,P_\ell^s)$. In the extreme case, all offers may specify the same prices, in which case the mechanism reduces to a pure coordination game.}. Player $p$'s message set is $M^p\equiv \mathcal O\cup\{m_\emptyset^p\}$, where $m_\emptyset^p$ denotes opting out. If either player opts out, there is no trade and no payments are made. If both players choose the same offer, $o^b=o^s=o_k$ for some $k$, trade occurs: the buyer receives the good and pays the price  $P_k^b$, while the seller receives the payment of $P_k^s$. If the players choose  different offers, $o^b\neq o^s$, negotiations terminate without trade: the buyer pays her termination fee $F^b$, while the seller receives her termination fee $F^s$.
\end{definition}

Thus, offers govern payments conditional on agreement, whereas termination fees are paid only upon a breakdown in negotiations. Note that a price coordination mechanism need not satisfy \textit{ex post} budget balance, so the buyer's payment and the seller's receipt may differ. We return to \textit{ex post} budget balance in \hyperref[unintermediated_trade_and_ex_post_budget_balance_section]{Subsection \ref*{unintermediated_trade_and_ex_post_budget_balance_section}}, where we study  \hyperref[unintermediated_mechanism_definition]{unintermediated} efficient mechanisms.

In general, however, this mechanism structure is essentially without loss for the study of efficient mechanisms. The following theorem establishes that formally.

\begin{theorem}[Payoff equivalence]
\label{payoff_equivalence_theorem}

In an \hyperref[entropy_fcd_example]{Entropy-FCD} environment, any implementable mechanism that attains \textit{ex post} efficiency under \hyperref[voluntary_participation_definition]{voluntary participation} is payoff-equivalent to a \hyperref[price_coordination_with_termination_fees_definition]{price coordination mechanism with termination fees}.
\end{theorem}

The proof of \hyperref[payoff_equivalence_theorem]{Theorem \ref*{payoff_equivalence_theorem}} is relegated to \hyperref[payoff_equivalence_theorem_proof]{Appendix \ref*{payoff_equivalence_theorem_proof}}. It proceeds by successively merging the signal realizations that induce the same posterior belief for each player. Setting the new transfers equal to the expected old transfers conditional on the corresponding posterior preserves the players' expected gross payoffs, while preserving the distribution of posteriors ensures that their information costs remain unchanged. The key observation is that, by \hyperref[lemma:transfers_for_common_posteriors]{Lemma \ref*{lemma:transfers_for_common_posteriors}}, the $\lambda$-multipliers associated with the merged signal realizations are weighted averages of the original multipliers. Hence, the no-abstention conditions remain satisfied after the merger. By common knowledge of beliefs, disagreement on posterior classes is an off-path event. The remaining implementability conditions can therefore be satisfied by choosing sufficiently unfavorable termination fees for both players without affecting their equilibrium payoffs.

An efficient equilibrium of a \hyperref[price_coordination_with_termination_fees_definition]{price coordination mechanism with termination fees} can thus be represented by a finitely supported Bayes-plausible distribution over posteriors $\tau\in\Delta \Delta^+(\Theta) $, where $\Delta^+(\Theta)$ is the set of all fully supported beliefs over $\Theta$, i.e.  $\Delta^+(\Theta) \equiv \{\mu\in\Delta(\Theta):\mu(\theta)>0\ \textnormal{for all }\theta\in\Theta \}$. Letting $\textnormal{supp}(\tau) = \{ \mu_1, \dots, \mu_K \}$, we can write  the efficient equilibrium conditions in terms of the associated prices $(P_k^b,P_k^s)_{1 \leq k \leq K}$, termination fees $\left(F^b, F^s\right)$ and multipliers $(\lambda_k^b(\theta),\lambda_k^s(\theta))_{1\leq k \leq K, \ \theta \in \Theta}$ as:
\begin{small}
\begin{equation}
\begin{aligned}[c]
 &P^b_k = u^b(\theta) - \chi^b \log \mu_k(\theta) - \lambda_k^b(\theta), \\
 &\sum_{\theta \in \Theta} \exp\left( -    \frac{1}{\chi^b}\min_{1 \leq k \leq K} \{ \lambda_k^b(\theta) \}  \right) \leq 1, \\
 &F^b \geq \max_{\substack{k\neq\ell\\\theta\in\Theta}}
\left\{
P_\ell^b-u^b(\theta)
+\chi^b\log\frac{\mu_\ell(\theta)}{\mu_k(\theta)}
\right\},
\end{aligned}
\quad
\begin{aligned}[c]
 &P_k^s = u^s(\theta) + \chi^s \log \mu_k(\theta) + \lambda_k^s(\theta) \quad  \forall k, \theta; \\ 
 &\sum_{\theta \in \Theta} \exp\left( -    \frac{1}{\chi^s}\min_{1 \leq k \leq K} \{ \lambda_k^s(\theta) \}  \right) \leq 1; \\
 &F^s \leq \min_{\substack{k\neq\ell\\\theta\in\Theta}}
\left\{
P_k^s-u^s(\theta)
+\chi^s\log\frac{\mu_\ell(\theta)}{\mu_k(\theta)}
\right\}.
\end{aligned}
\tag{EQ} \label{efficient_equilibrium_conditions_for_price_coordination_mechanism_with_termination_fees}
\end{equation}
\end{small}
If $K=1$, no disagreement between price offers can occur, so the conditions on the termination fees are vacuous, and the termination fees can be set arbitrarily.

Observe that the conditions in \eqref{efficient_equilibrium_conditions_for_price_coordination_mechanism_with_termination_fees} can be satisfied for any finitely-supported Bayes-plausible $\tau\in\Delta(\Delta^+(\Theta))$ as long as the mechanism need not be \emph{unintermediated}. Indeed, the on-path identities determine the multipliers, and sufficiently large downward shifts in buyer prices and upward shifts in seller prices ensure the respective no-abstention conditions hold. The termination fees can then be chosen sufficiently large for the buyer and sufficiently small for the seller to satisfy the respective constraints. Hence, absent restrictions linking the buyer's and seller's outcomes, any finitely-supported Bayes-plausible $\tau\in\Delta(\Delta^+(\Theta))$ can be induced in an efficient equilibrium of a price coordination mechanism with termination fees.

\subsection{(Im)possibility of unintermediated efficient trade}
\label{unintermediated_trade_and_ex_post_budget_balance_section}

We now show that the picture is quite different if the mechanism is required to be \hyperref[unintermediated_mechanism_definition]{unintermediated}.  Recall that a mechanism is unintermediated if it is \textit{ex post} budget balanced and the good is never retained by a third party. More formally, in any unintermediated mechanism, we have $t^b(m) = t^s(m)$ and $q^b(m) = q^s(m)$ for all $m\in M$. 

We say that there is \textit{non-trivial learning} in equilibrium if the equilibrium information structure $\alpha$ induces at least two distinct posterior beliefs for at least one player with positive probability. We establish the following theorem in \hyperref[proof_of_impossibility_of_unintermediated_trade_theorem]{Appendix~\ref*{proof_of_impossibility_of_unintermediated_trade_theorem}}.

\begin{theorem}[Impossibility of efficient trade]
\label{impossibility_of_unintermediated_trade_theorem}

In an \hyperref[entropy_fcd_example]{Entropy-FCD} environment, assume $\min_{\theta\in\Theta}u^b(\theta) < \max_{\theta\in\Theta}u^s(\theta)$.
Then no \hyperref[unintermediated_mechanism_definition]{unintermediated} mechanism can achieve non-trivial learning in an efficient equilibrium under \hyperref[voluntary_participation_definition]{voluntary participation}.
\end{theorem}

The proof of \hyperref[impossibility_of_unintermediated_trade_theorem]{Theorem \ref*{impossibility_of_unintermediated_trade_theorem}} proceeds by contradiction. If learning is non-trivial, there exist at least two on-path signal profiles inducing distinct common posteriors. Take two such profiles and consider the implementability conditions at the two profiles obtained by exchanging the indices of the players' signal realizations. Those exchanged profiles are off-path by common knowledge of beliefs. For any pair of states, a reduction in the probability of trade is least costly to the buyer when her valuation is lowest and most beneficial to the seller when her valuation is highest. Combining the implementability conditions across the two off-path profiles eliminates the terms involving on-path transfers and information acquisition costs. Thus, whenever $\min_{\theta\in\Theta}u^b(\theta)<\max_{\theta\in\Theta}u^s(\theta)$, any reduction in the probability of trade at the off-path profiles requires a greater reduction in the seller's receipts than in the buyer's payments, which is incompatible with \textit{ex post} budget balance. If trade occurs with probability one at both off-path profiles, however, the implementability conditions imply that the two common posteriors coincide, contradicting non-trivial learning.

If $\min_{\theta\in\Theta}u^b(\theta) < \max_{\theta\in\Theta}u^s(\theta)$, \hyperref[impossibility_of_unintermediated_trade_theorem]{Theorem~\ref*{impossibility_of_unintermediated_trade_theorem}} thus implies that an unintermediated mechanism can attain \textit{ex post} efficiency only in the absence of non-trivial learning. By Bayes plausibility, the equilibrium distributions of posteriors must then be degenerate: both players' posterior beliefs equal the prior $\mu_0$ with probability one. \hyperref[payoff_equivalence_theorem]{Theorem~\ref{payoff_equivalence_theorem}}, in turn, states that any \textit{ex post} efficient mechanism that admits \hyperref[voluntary_participation_definition]{voluntary participation} is payoff equivalent to a \hyperref[price_coordination_with_termination_fees_definition]{price coordination mechanism with termination fees}. In the absence of non-trivial learning, the equilibrium posterior distribution is degenerate, so the mechanism can be represented by a single on-path offer. For an unintermediated mechanism, the buyer's payment and the seller's receipt coincide, so this offer is characterized by a single transaction price $P$, with either player being able to opt out. It follows from  \eqref{efficient_equilibrium_conditions_for_price_coordination_mechanism_with_termination_fees} that $P$ implements efficient trade if and only if
\begin{equation}
 \chi^s \log \left(\sum_{\theta \in \Theta} \mu_0(\theta) \exp\left(\frac{u^s(\theta)}{\chi^s}\right)  \right)  \leq P \leq - \chi^b \log \left(\sum_{\theta \in \Theta} \mu_0(\theta) \exp\left(-\frac{u^b(\theta)}{\chi^b}\right)  \right), \label{single_price_condition_for_no_learning} \tag{$\textnormal{EQ}_0$}
\end{equation}
and thus can only exist if the right-hand side is weakly larger than the left-hand side.

\subsection{(Im)possibility in symmetric binary environments}
\label{symmetric_binary_environment_impossibility_of_efficiency_section}

Let us study the possibility of efficient trade in a particularly simple environment that is nonetheless rich enough to illustrate the main forces at play. Consider the following definition:

\begin{definition}[Symmetric binary environment]
\label{symmetric_binary_environment_definition}
 An \hyperref[entropy_fcd_example]{Entropy-FCD} environment is a \textit{symmetric binary environment} if $\Theta=\{\underline{\theta},\overline{\theta}\}$, the prior is uniform, $\mu_0(\underline{\theta})=\mu_0(\overline{\theta})=\frac{1}{2}$, the players have the same information acquisition cost parameter, $\chi^b=\chi^s\equiv\chi$, and gains from trade are constant across states, $\textnormal{GFT} \equiv u^b(\underline{\theta})-u^s(\underline{\theta}) = u^b(\overline{\theta})-u^s(\overline{\theta})>0$.
 \end{definition}

   \hyperref[symmetric_binary_environment_definition]{Definition~\ref*{symmetric_binary_environment_definition}} implies that $\frac{1}{\chi} \left(u^b(\overline{\theta})-u^b(\underline{\theta})\right) = \frac{1}{\chi} \left(u^s(\overline{\theta})-u^s(\underline{\theta})\right) \equiv\delta$. The parameter $\delta$ captures the extent to which the players' valuations differ across states relative to their information costs. Relabeling the two states if necessary, we may assume without loss of generality that $\delta\geq0$. The case of $\delta = 0$ is trivial as there is no difference in valuations across states, so we henceforth assume $\delta > 0$.

  Let $\textnormal{gft} \equiv \frac{\textnormal{GFT}}{\chi}$ be  the  normalized gains from trade and observe that $\min_{\theta\in\Theta}u^b(\theta) < \max_{\theta\in\Theta}u^s(\theta)$ if and only if $\textnormal{gft} < \delta$\footnote{Indeed, under our assumptions $\max_{\theta \in \Theta} u^s(\theta) = u^s(\overline{\theta}) = u^s(\underline{\theta}) + \chi \delta$ and $\min_{\theta \in \Theta} u^b(\theta) = u^b(\underline{\theta})$.}. Thus, if $\textnormal{gft} \geq \delta$, efficient trade can be trivially achieved by a single-price mechanism without learning. If, instead, $\textnormal{gft} < \delta$, then \hyperref[impossibility_of_unintermediated_trade_theorem]{Theorem~\ref*{impossibility_of_unintermediated_trade_theorem}} implies that no \hyperref[unintermediated_mechanism_definition]{unintermediated} mechanism can achieve non-trivial learning in an \textit{ex post} efficient equilibrium under \hyperref[voluntary_participation_definition]{voluntary participation}. In particular, in any efficient equilibrium of an unintermediated mechanism, both players' posterior beliefs must be equal to the prior $\mu_0$ with probability one. Any such mechanism is payoff-equivalent to a single-price offer, with the price $P$ satisfying \eqref{single_price_condition_for_no_learning}. In a \hyperref[symmetric_binary_environment_definition]{symmetric binary environment}, such a price exists if and only if\footnote{See the detailed derivation in \hyperref[derivation_of_condition_single_price_condition_for_no_learning_symmetric_binary_environment]{Appendix~\ref*{derivation_of_condition_single_price_condition_for_no_learning_symmetric_binary_environment}}.}
  \begin{equation}
    \textnormal{GFT} + \chi \left( 2\log2 + \delta - 2\log\left(1+e^{\delta}\right) \right) = \textnormal{GFT} + \chi R^*_{\textnormal{NL}}(\delta) \geq 0, \tag{POS} \label{single_price_condition_for_no_learning_symmetric_binary_environment} 
  \end{equation}
  where $R^*_{\textnormal{NL}}: \R_{++} \to \R$ is defined by $R^*_{\textnormal{NL}}(\delta) \equiv 2\log2 + \delta - 2\log\left(1+e^{\delta}\right)$. The condition in \eqref{single_price_condition_for_no_learning_symmetric_binary_environment} can be rewritten as $\textnormal{gft} \geq - R_{\textnormal{NL}}^*(\delta)$. It is easy to check that $R^*_\textnormal{NL}$ is strictly decreasing in $\delta$, and that $\lim_{\delta \to 0^+} R^*_{\textnormal{NL}}(\delta) = 0$ and $\lim_{\delta \to +\infty} R^*_{\textnormal{NL}}(\delta) = -\infty$. Moreover $- R^*_\textnormal{NL}(\delta)<\delta$ for all $\delta > 0$. The resulting three regions are summarized in \hyperref[table:unintermediated_trade_regions]{Table~\ref*{table:unintermediated_trade_regions}}. For a fixed $\delta$, the players can achieve efficient unintermediated trade as long as (normalized) gains from trade are sufficiently high. When they are not, a natural question is whether intermediation can restore efficient trade. To address this question, we first study the intermediary's revenue maximization problem in a general \hyperref[entropy_fcd_example]{Entropy-FCD} environment. We then return to symmetric binary environments in \hyperref[revenue_maximization_in_symmetric_binary_environments_section]{Subsection~\ref*{revenue_maximization_in_symmetric_binary_environments_section}}, where the solution can be characterized explicitly and compared directly with the conditions for unintermediated trade presented in \hyperref[table:unintermediated_trade_regions]{Table~\ref*{table:unintermediated_trade_regions}}.
  
\begin{table}[t]
\centering
\caption{Efficient unintermediated trade in symmetric binary environments}
\label{table:unintermediated_trade_regions}
\begin{tabular}{l | l | l | l}

&
\textbf{High gft}
&
\textbf{Medium gft}
&
\textbf{Low gft}
\\[1.5ex]
\hline

\rule{0pt}{3ex}\textbf{Parameters} & $\textnormal{gft}\geq \delta$ & $-R_{\textnormal{NL}}^*(\delta)\leq \textnormal{gft}<\delta$ & $\textnormal{gft}< -R_{\textnormal{NL}}^*(\delta)$ \\[1.5ex]

\textbf{Valuation ranges} & Separated & Overlapping & Overlapping \\[1.5ex]

\hyperref[impossibility_of_unintermediated_trade_theorem]{\textbf{Theorem~\ref*{impossibility_of_unintermediated_trade_theorem}}} &  Does not apply & Applies & Applies \\[1.5ex]

\textbf{Non-trivial learning} & Not needed & {\color{red}Impossible} & {\color{red}Impossible} \\[1.5ex]

\textbf{Efficient trade} & {\color{Green}Possible}  & {\color{Green}Possible} & {\color{red}Impossible} \\

\end{tabular}
\end{table}

\subsection{Intermediated trade and revenue maximization}
\label{intermediated_trade_and_revenue_maximization_section}

Let us study an intermediary who seeks to implement the \textit{ex post} efficient allocation while maximizing expected revenue, or equivalently, minimizing any subsidy required to support efficient trade.  By \hyperref[payoff_equivalence_theorem]{Theorem~\ref*{payoff_equivalence_theorem}}, it is without loss of generality to restrict attention to \hyperref[price_coordination_with_termination_fees_definition]{price coordination mechanisms with termination fees}. The intermediary thus  chooses a finitely supported Bayes-plausible distribution over fully supported posterior beliefs, the associated buyer and seller prices and termination fees, subject to the efficient equilibrium conditions in \eqref{efficient_equilibrium_conditions_for_price_coordination_mechanism_with_termination_fees}. Define the set
\begin{equation*}
  \mathcal{BP}^{+}(\mu_0) \equiv \left\{ \tau\in\Delta \left( \Delta^+(\Theta) \right) \quad \textnormal{s.t.} \quad  |\textnormal{supp}(\tau)|< \infty \quad \textnormal{and} \quad \sum_{\mu \in \textnormal{supp}(\tau)} \mu \tau(\mu) = \mu_0 \right\}.
\end{equation*}
For any $\tau\in\mathcal{BP}^{+}(\mu_0)$, write $\textnormal{supp}(\tau)=\{\mu_1,\ldots,\mu_K\}$ with $K=|\operatorname{supp}(\tau)|$. We consider
\begin{equation}
\sup_{\substack{\tau\in\mathcal{BP}^{+}(\mu_0)\\ (P_k^b,P_k^s)_{1 \leq k \leq K}, \ (F^b,F^s) \\ (\lambda_k^b(\theta),\lambda_k^s(\theta))_{1\leq k \leq K, \ \theta \in \Theta}}} \quad  \sum_{k=1}^K \tau(\mu_k) \left( P_k^b - P_k^s \right) 
\qquad \textnormal{s.t.} \quad \eqref{efficient_equilibrium_conditions_for_price_coordination_mechanism_with_termination_fees}. 
\tag{REVMAX} \label{max_revenue_program}
\end{equation}

Observe that the termination fees do not enter the objective function in \eqref{max_revenue_program}, as they are only paid upon disagreement, which occurs with probability zero on path of any efficient equilibrium. Hence, the intermediary can always choose the termination fees to satisfy the respective constraints in \eqref{efficient_equilibrium_conditions_for_price_coordination_mechanism_with_termination_fees} without affecting her expected revenue. We can further relax the intermediary's problem as follows:
\begin{equation}
\sup_{\substack{\tau\in\mathcal{BP}^{+}(\mu_0)\\ (P_k^b,P_k^s)_{1 \leq k \leq K} \\ (\Lambda^b(\theta),\Lambda^s(\theta))_{\theta \in \Theta}}} \quad  \sum_{k=1}^K \tau(\mu_k) \left( P_k^b - P_k^s \right) 
\qquad \textnormal{subject to} 
\tag{REL} \label{relaxed_max_revenue_program}
\end{equation}
\begin{equation*}
\begin{aligned}[c]
 &P^b_k \leq u^b(\theta) - \chi^b \log \mu_k(\theta) - \Lambda^b(\theta), \\
 &\sum_{\theta \in \Theta} \exp\left( -    \frac{\Lambda^b(\theta)}{\chi^b}  \right) \leq 1,
\end{aligned}
\qquad
\begin{aligned}[c]
 &P_k^s \geq u^s(\theta) + \chi^s \log \mu_k(\theta) + \Lambda^s(\theta) \quad  \forall k, \theta; \\ 
 &\sum_{\theta \in \Theta} \exp\left( -    \frac{\Lambda^s(\theta)}{\chi^s}  \right) \leq 1.
\end{aligned}
\end{equation*}

\begin{lemma}[Relaxation is without loss]
\label{relaxation_is_without_loss_lemma}
The programs \eqref{max_revenue_program} and \eqref{relaxed_max_revenue_program} have the same supremum. Moreover, every feasible solution of \eqref{relaxed_max_revenue_program} can be extended to a feasible solution of \eqref{max_revenue_program} with the same objective value.
\end{lemma}

\begin{proof}
Take any feasible solution of \eqref{relaxed_max_revenue_program}. Define $\lambda_k^b(\theta)
\equiv u^b(\theta)-\chi^b\log\mu_k(\theta)-P_k^b$ and $\lambda_k^s(\theta) \equiv P_k^s-u^s(\theta)-\chi^s\log\mu_k(\theta)$ for every $k$ and $\theta$. The on-path price identities in \eqref{efficient_equilibrium_conditions_for_price_coordination_mechanism_with_termination_fees} then hold by construction. The price constraints in \eqref{relaxed_max_revenue_program} imply $\lambda_k^b(\theta) \geq \Lambda^b(\theta)$ and  $\lambda_k^s(\theta)\geq\Lambda^s(\theta)$ for every $k,\theta$. Hence
$\min_k\lambda_k^b(\theta) \geq \Lambda^b(\theta)$ and $\min_k\lambda_k^s(\theta)\geq\Lambda^s(\theta)$. Since \(x\mapsto\exp(-x/\chi^p)\) is decreasing, the no-abstention constraints in \eqref{relaxed_max_revenue_program} imply the corresponding no-abstention constraints in
\eqref{efficient_equilibrium_conditions_for_price_coordination_mechanism_with_termination_fees}. Conversely, for any feasible solution of \eqref{max_revenue_program}, define $\Lambda^b(\theta)\equiv\min_k\lambda_k^b(\theta)$ and $\Lambda^s(\theta)\equiv\min_k\lambda_k^s(\theta)$. The on-path price identities and no-abstention conditions then imply all the constraints in \eqref{relaxed_max_revenue_program}. Hence the two programs have the same supremum.
\end{proof}

Observe that the constraints on the buyer price $P_k^b$ in \eqref{relaxed_max_revenue_program} can be equivalently written as $P_k^b \leq \min_{\theta\in\Theta} \left\{u^b(\theta)-\chi^b\log\mu_k(\theta)-\Lambda^b(\theta) \right\}$ for all $k$. Since $\tau(\mu_k)>0$ for every $\mu_k\in\operatorname{supp}(\tau)$, replacing $P_k^b$ by the right-hand side of the preceding inequality preserves feasibility and weakly increases the objective. Hence, without loss, we may set $P_k^b = \min_{\theta\in\Theta} \left\{u^b(\theta)-\chi^b\log\mu_k(\theta)-\Lambda^b(\theta) \right\}$ for all $k$. By the same reasoning, we may set $P_k^s = \max_{\theta\in\Theta} \left\{u^s(\theta)+\chi^s\log\mu_k(\theta)+\Lambda^s(\theta) \right\}$ for all $k$ without loss. Plugging these expressions into the objective function in \eqref{relaxed_max_revenue_program}, we can futher observe that the resulting objective is weakly decreasing in $\Lambda^b(\theta)$ and $\Lambda^s(\theta)$ for every $\theta$. Hence, without loss, we may set the no-abstention constraints in \eqref{relaxed_max_revenue_program} to hold with equality.

Now, define $\gamma^p(\theta) \equiv \exp\left( -    \frac{\Lambda^p(\theta)}{\chi^p}  \right)$ for each player $p$ and all $\theta \in \Theta$. By the preceding argument, we may impose the no-abstention constraints in \eqref{relaxed_max_revenue_program} with equality, so that $\sum_{\theta\in\Theta}\gamma^p(\theta)=1$ for each player $p$ and $0<\gamma^p(\theta)\leq 1$ for all $\theta\in\Theta$ for each player $p$. Thus, $\gamma^b$ and $\gamma^s$ are fully supported distributions over $\Theta$, i.e. $\gamma^b,\gamma^s \in\Delta^+(\Theta)$. Define the revenue function $R: \Delta^+(\Theta)^3 \to \mathbb{R}$ as follows:
\begin{equation}
R(\mu,\gamma^b,\gamma^s) \equiv \min_{\theta\in\Theta} \left\{u^b(\theta)-\chi^b\log\frac{\mu(\theta)}{\gamma^b(\theta)} \right\} + \min_{\theta\in\Theta} \left\{-u^s(\theta)-\chi^s\log\frac{\mu(\theta)}{\gamma^s(\theta)} \right\}. \tag{REV} \label{revenue_function_intermediated_trade}
\end{equation}
The intermediary's problem in \eqref{relaxed_max_revenue_program} can therefore be equivalently written as
\begin{equation}
\mathscr{R} \equiv \sup_{\substack{\tau\in\mathcal{BP}^{+}(\mu_0)\\ \gamma^b, \gamma^s \in \Delta^+(\Theta) }} \quad \sum_{\mu \in \textnormal{supp}(\tau)} \tau(\mu) R(\mu,\gamma^b,\gamma^s). \tag{P} \label{max_revenue_program_transformed}
\end{equation}

 The intermediary's problem in \eqref{max_revenue_program_transformed} may not attain its supremum, as its feasible set is not compact. In order to deal with this challenge, we pursue a compactification approach. Observe first that for any fixed $\gamma^b,\gamma^s\in\Delta^+(\Theta)$, the revenue function $R(\cdot,\gamma^b,\gamma^s)$ can be continuously extended to a function $\overline{R}(\cdot,\gamma^b,\gamma^s):\Delta(\Theta)\to\mathbb{R}$ on the entire simplex $\Delta(\Theta)$. Furthermore, each $\gamma^b(\theta)$ and $\gamma^s(\theta)$ can be uniformly bounded away from zero for every $\theta\in\Theta$ without loss. By the standard Carathéodory support-reduction argument from Bayesian persuasion, any finitely supported Bayes-plausible distribution of posteriors $\tau\in \Delta \Delta(\Theta)$ can then be replaced by a Bayes-plausible distribution of posteriors with support of at most $|\Theta|$ without loss. More formally, we consider the following compactified version of the intermediary's problem in \eqref{max_revenue_program_transformed}:
 \begin{equation}
\overline{\mathscr{R}} \equiv \sup_{\substack{\tau\in\Delta \Delta (\Theta), \ |\textnormal{supp}(\tau)| \leq |\Theta| \\ \gamma^b, \gamma^s \in \Delta^+(\Theta) }} \quad \sum_{\mu \in \textnormal{supp}(\tau)} \tau(\mu) \overline{R}(\mu,\gamma^b,\gamma^s) \quad \textnormal{s.t.} \quad \sum_{\mu \in \textnormal{supp}(\tau)} \mu \tau(\mu) = \mu_0, \tag{$\overline{\textnormal{P}}$} \label{max_revenue_program_compactified}
\end{equation}

We establish the following lemma in \hyperref[proof_of_lemma:compactification_of_max_revenue_program]{Appendix \ref*{proof_of_lemma:compactification_of_max_revenue_program}}.
\begin{lemma}[Attainment]
\label{compactification_of_max_revenue_program_lemma}
Problem \eqref{max_revenue_program_compactified} attains its supremum, and $\overline{\mathscr{R}} = \mathscr{R}$.
Moreover, there exists a solution $\left(\tau, \gamma^b, \gamma^s\right) \in \Delta \Delta (\Theta) \times \Delta^+(\Theta) \times \Delta^+(\Theta)$ to \eqref{max_revenue_program_compactified} such that each $\gamma^p \in \mathcal{G}^p$, where each $\mathcal{G}^p$ is a compact subset of $\Delta^{+}(\Theta)$ defined as
\begin{equation}
  \mathcal{G}^p \equiv \left\{ \gamma^p \in \Delta^{+}(\Theta) :  \quad \gamma^p(\theta) \geq \underline{\gamma}^p(\theta) > 0 \textnormal{ for any } \theta\in\Theta  \right\}, \tag{$\mathcal{G}$} \label{definition_of_the_set_gamma_p}
\end{equation}
where each $\underline{\gamma}^p(\theta)$ is the value of the following convex program\footnote{We show in \hyperref[proof_of_lemma:compactification_of_max_revenue_program]{Appendix \ref*{proof_of_lemma:compactification_of_max_revenue_program}} that the infimum in \eqref{definition_of_the_lower_bound_on_gamma_p} is attained, and is strictly positive for all $\theta\in\Theta$.}:
\begin{equation}
\underline{\gamma}^p(\theta) \equiv \inf_{\gamma^p \in \Delta^{+}(\Theta)} \gamma^p(\theta)  \quad \textnormal{s.t.} \qquad \chi^p \kl \left( \mu_0 \middle\| \gamma^p \right) \leq  C, \tag{$\underline{\gamma}$} \label{definition_of_the_lower_bound_on_gamma_p}
\end{equation}
where $\kl(\mu_0||\gamma^p)$ is the Kullback-Leibler divergence of the prior $\mu_0$ from $\gamma^p$ and $C$ is the difference between the full trading surplus and the revenue that can be achieved by the intermediary via a simple no-learning mechanism, in which the buyer pays her lowest possible valuation and the seller receives her highest possible valuation, i.e.
\begin{equation*}
C \equiv \underbrace{\sum_{\theta\in\Theta} \left( u^b(\theta) - u^s(\theta) \right) \mu_0(\theta)}_{\text{Full trading surplus}} - \underbrace{\left( \min_{\theta\in\Theta} u^b (\theta) - \max_{\theta\in\Theta} u^s(\theta) \right)}_{\text{No-learning revenue}} \geq 0.
\end{equation*}
\end{lemma}

\paragraph{}
\hyperref[compactification_of_max_revenue_program_lemma]{Lemma \ref*{compactification_of_max_revenue_program_lemma}} guarantees that the compactified problem in \eqref{max_revenue_program_compactified} attains its supremum, but not necessarily at an \textit{interior solution}  with $\tau\in\mathcal{BP}^{+}(\mu_0)$.  In general, some beliefs induced by an optimal $\tau$ may not be full support.  If some optimal $\tau$ is supported on $\Delta^{+}(\Theta)$, then the original problem in \eqref{max_revenue_program_transformed} also attains its supremum, and the intermediary can implement the optimum with a price-coordination mechanism with termination fees. Otherwise, the optimal revenue can only be approached by a sequence of such mechanisms. Economically, this ``virtual'' implementation requires termination fees that become unbounded along the approximating sequence.

\subsection{Intermediation in symmetric binary environments}
\label{revenue_maximization_in_symmetric_binary_environments_section}

We now turn to the study of the role of intermediation in \hyperref[symmetric_binary_environment_definition]{symmetric binary environments}. First of all, we solve the intermediary's revenue maximization problem in \eqref{max_revenue_program_compactified} in this environment and characterize the optimal \hyperref[price_coordination_with_termination_fees_definition]{price coordination mechanism with termination fees} that implements its solution. We then explain how intermediation can enable efficient trade in cases where it is impossible for an unintermediated mechanism to do so. 

In order to simplify \eqref{max_revenue_program_compactified}, we prove the following technical lemma in \hyperref[proof_of_lemma:interior_attainment_in_symmetric_binary_environments]{Appendix~\ref*{proof_of_lemma:interior_attainment_in_symmetric_binary_environments}}.
\begin{lemma}[Interior attainment] \label{lemma:interior_attainment_in_symmetric_binary_environments}
  In a symmetric binary \hyperref[entropy_fcd_example]{Entropy-FCD} environment, problem \eqref{max_revenue_program_compactified} attains its supremum at an interior solution with $\tau\in\mathcal{BP}^{+}(\mu_0)$.
\end{lemma}

\paragraph{No-learning case.}
\hyperref[lemma:interior_attainment_in_symmetric_binary_environments]{Lemma \ref*{lemma:interior_attainment_in_symmetric_binary_environments}} allows us to restrict attention to interior solutions in symmetric binary environments. Consider first the case of $|\supp(\tau)| = 1$. In this case, Bayes-plausibility implies that $\supp(\tau) = \{\mu_0\}$, and thus there is no payoff-relevant learning. The intermediary's compactified problem in \eqref{max_revenue_program_compactified} then reduces to
\begin{equation}
\max_{\gamma^b, \gamma^s \in \Delta^{+}(\Theta)} \quad R(\mu_0,\gamma^b,\gamma^s),  \tag{$\textnormal{P}_{\textnormal{NL}}$} \label{max_revenue_program_transformed_single_posterior}
\end{equation}
where the revenue function evaluated at the prior $\mu_0$, and $\gamma^b$ and $\gamma^s$ is given by
\begin{align*}
R(\mu_0,\gamma^b,\gamma^s) &= \min_{\theta\in\Theta} \left\{u^b(\theta)-\chi\log\frac{1}{2\gamma^b(\theta)} \right\} + \min_{\theta\in\Theta} \left\{-u^s(\theta)-\chi\log\frac{1}{2\gamma^s(\theta)} \right\} \\
&= \textnormal{GFT} + 2\chi \log 2 + \chi \log \min\left\{ \gamma^b(\underline{\theta}),   \gamma^b(\overline{\theta}) e^\delta \right\} + \chi \log \min\left\{  \gamma^s(\underline{\theta}),   \gamma^s(\overline{\theta}) e^{-\delta} \right\}.
\end{align*}

Optimizing $R(\mu_0,\gamma^b,\gamma^s)$ over all $\gamma^b \in \Delta^{+}(\Theta)$ and $\gamma^s \in \Delta^{+}(\Theta)$, we obtain
\begin{equation}
\gamma^b_{*}(\underline{\theta}) = \gamma^s_*(\overline{\theta}) = \frac{e^{\delta}}{1+e^{\delta}}, \qquad \gamma^b_{*}(\overline{\theta}) = \gamma^s_*(\underline{\theta}) =\frac{1}{1+e^{\delta}}. \tag{$\textnormal{SOL}_{\textnormal{NL}}$}  \label{optimal_gamma_b_and_gamma_s_in_no_learning_case}
\end{equation}
It is straightforward to verify that $\gamma^b_{*} \in \mathcal{G}^b$ and $\gamma^s_{*} \in \mathcal{G}^s$. The corresponding optimal no-learning revenue is then given by the following expression:
\begin{equation}
  R(\mu_0,\gamma^b_{*},\gamma^s_{*}) = \textnormal{GFT} + \chi \left(2 \log 2 + \delta - 2 \log \left( 1 + e^{\delta} \right) \right) = \textnormal{GFT} + \chi R_{\textnormal{NL}}^*(\delta)  \tag{$\textnormal{REV}_{\textnormal{NL}}$} \label{optimal_revenue_in_no_learning_case}
\end{equation}

Recall the condition in \eqref{single_price_condition_for_no_learning_symmetric_binary_environment} and observe that it is satisfied whenever the optimal no-learning revenue in \eqref{optimal_revenue_in_no_learning_case} is non-negative. Hence, in this case, the players can achieve efficient trade through a single take-it-or-leave-it offer without any help from an intermediary. By contrast, if the optimal no-learning revenue in \eqref{optimal_revenue_in_no_learning_case} is negative, efficient trade can only be achieved with intermediation.

\paragraph{Non-trivial learning case.}

Consider now the case of $|\supp(\tau)| = 2$. For a fixed posterior $\mu \in \Delta^{+}(\Theta)$, the revenue function in \eqref{revenue_function_intermediated_trade} can be equivalently written as
\begin{align*}
R(\mu,\gamma^b,\gamma^s) &= \min_{\theta\in\Theta} \left\{u^b(\theta)-\chi\log\frac{\mu(\theta)}{\gamma^b(\theta)} \right\} + \min_{\theta\in\Theta} \left\{-u^s(\theta)-\chi\log\frac{\mu(\theta)}{\gamma^s(\theta)} \right\} \\
&= \textnormal{GFT} + \chi \left(\min \left\{ \log \frac{\gamma^b(\underline{\theta})}{\mu(\underline{\theta})}, \log \frac{\gamma^b(\overline{\theta})}{\mu(\overline{\theta})} + \delta \right\} + \min\left\{  \log \frac{\gamma^s(\underline{\theta})}{\mu(\underline{\theta})},  \log \frac{\gamma^s(\overline{\theta})}{\mu(\overline{\theta})} - \delta \right\} \right).
\end{align*}

Define the function $f: (0,1) \times \Delta^{+}(\Theta)^2 \to \mathbb{R}$ as follows:
\begin{equation*}
f(z,\gamma^b,\gamma^s) \equiv \min \left\{ \log \frac{\gamma^b(\underline{\theta})}{z}, \log \frac{\gamma^b(\overline{\theta})}{1-z} + \delta \right\} + \min\left\{  \log \frac{\gamma^s(\underline{\theta})}{z},  \log \frac{\gamma^s(\overline{\theta})}{1-z} - \delta \right\}. 
\end{equation*}

For any posterior $\mu \in \Delta^{+}(\Theta)$, we then have $R(\mu,\gamma^b,\gamma^s) = \textnormal{GFT} + \chi f(\mu(\underline{\theta}),\gamma^b,\gamma^s)$. Hence, for any $\tau\in\mathcal{BP}^{+}(\mu_0)$ with $|\supp(\tau)|=2$, we can equivalently write the intermediary's revenue maximization problem in \eqref{max_revenue_program_compactified} as follows:
\begin{equation}
\sup_{\substack{\tau\in\mathcal{BP}^{+}(\mu_0), \ |\textnormal{supp}(\tau)|=2 \\ \gamma^b, \gamma^s \in \Delta^{+}(\Theta) }} \quad \textnormal{GFT} + \chi \sum_{\mu \in \textnormal{supp}(\tau)} \tau(\mu) f(\mu(\underline{\theta}),\gamma^b,\gamma^s)  \tag{$\textnormal{P}_{\textnormal{L}}$} \label{max_revenue_program_transformed_two_posteriors}
\end{equation}

For a fixed pair of $\gamma^b,\gamma^s \in \Delta^{+}(\Theta)$, problem \eqref{max_revenue_program_transformed_two_posteriors} is a standard Bayesian persuasion problem in the spirit of \cite{KamenicaGentzkow2011}. The optimal solution is then given by the concavification of the function $f(\cdot,\gamma^b,\gamma^s)$ at the prior $\mu_0(\underline{\theta}) = 1/2$. 
Using concavification arguments, we obtain the following proposition:
\begin{proposition}[Optimality conditions for non-trivial learning]
\label{proposition:optimality_conditions_for_non_trivial_learning}
In a symmetric binary \hyperref[entropy_fcd_example]{Entropy-FCD} environment, suppose that the intermediary's problem in \eqref{max_revenue_program_compactified} attains its supremum at $\left(\tau,\gamma^b,\gamma^s\right) \in \mathcal{BP}^{+}(\mu_0) \times \Delta^{+}(\Theta) \times \Delta^{+}(\Theta)$ with $|\supp(\tau)|=2$. Suppose $\mu_1 \in \Delta^+(\Theta)$ and $\mu_2 \in \Delta^{+}(\Theta)$ satisfy the following conditions:
\begin{align}
& \log \gamma^b(\underline{\theta}) - \log \mu_1(\underline{\theta})  =  \log \gamma^b(\overline{\theta})  -\log\mu_1(\overline{\theta}) + \delta, \label{optimality_condition_for_buyer_in_non_trivial_learning_case}  \tag{$\textnormal{OPT}^b$}   \\
& \log \gamma^s(\underline{\theta}) - \log \mu_2(\underline{\theta})  =  \log \gamma^s(\overline{\theta})  -\log\mu_2(\overline{\theta}) - \delta, \label{optimality_condition_for_seller_in_non_trivial_learning_case} \tag{$\textnormal{OPT}^s$} 
\end{align} 
then the distribution of posteriors satisfies $\tau \in \Delta(\{\mu_1,\mu_2\})$.
\end{proposition}

\begin{proof}[Proof of Proposition \ref{proposition:optimality_conditions_for_non_trivial_learning}]

Let $\mu_1$ and $\mu_2$ be defined by \eqref{optimality_condition_for_buyer_in_non_trivial_learning_case} and \eqref{optimality_condition_for_seller_in_non_trivial_learning_case},
respectively, and define $z_- \equiv \min\{\mu_1(\underline{\theta}), \mu_2(\underline{\theta})\}$ 
 and  $z_+ \equiv \max\{\mu_1(\underline{\theta}), \mu_2(\underline{\theta})\}$. For fixed $(\gamma^b,\gamma^s)$, the function $f(\cdot,\gamma^b,\gamma^s)$, continuously extended to $[0,1]$, is given by
\begin{equation*}
f(z,\gamma^b,\gamma^s)=
\begin{cases}
-2\log(1-z)+C_1, & \textnormal{if } 0\leq z<z_-,\\
-\log z-\log(1-z)+C_2, & \textnormal{if } z_-\leq z\leq z_+,\\
-2\log z+C_3, & \textnormal{if } z_+<z\leq1,
\end{cases}
\end{equation*}
where $C_1,C_2,C_3$ depend on $(\gamma^b,\gamma^s)$ and $\delta$ but not on $z$. $f$ is illustrated by \hyperref[fig:concavification_geometry_nontrivial_learning]{Figure \ref*{fig:concavification_geometry_nontrivial_learning}}.

\begin{figure}[t]
\centering
\begin{tikzpicture}[scale=2]
    % Axes
    \draw[->] (-0.05,0) -- (5.4,0) node[right] {$z$};
    \draw[->] (0,-0.05) -- (0,2.5) node[above] {\large $\substack{{\color{blue}f(z,\gamma^b,\gamma^s)} \\ {\color{magenta} \cav f(z,\gamma^b,\gamma^s)}}$};

    % Key x-locations
    \coordinate (A) at (0.5,0.5);   % z=0
    \coordinate (B) at (1.8,1.8);   % z_-
    \coordinate (C) at (3.4,2.0);   % z_+
    \coordinate (D) at (5.0,0.6);   % z=1

    % Tick marks and labels
    \draw (0.5,0.06) -- (0.5,-0.06) node[below=4pt] {$0$};
    \draw (1.8,0.06) -- (1.8,-0.06) node[below=4pt] {$z_-$};
    \draw (3.4,0.06) -- (3.4,-0.06) node[below=4pt] {$z_+$};
    \draw (5.0,0.06) -- (5.0,-0.06) node[below=4pt] {$1$};

    % Piecewise-convex graph of f
    \draw[ultra thick,blue]
        plot[smooth] coordinates {(0.5,0.5) (1.0,0.75) (1.21,0.9) (1.4,1.09) (1.8,1.8)};
    \draw[ultra thick,blue]
        plot[smooth] coordinates {(1.8,1.8) (2.3,1.65) (2.8,1.65) (3.4,2.0)};
    \draw[ultra thick,blue]
        plot[smooth] coordinates {(3.4,2.0) (3.8,1.5) (4.4,0.9) (5.0,0.6)};

    % Concave closure
    \draw[ultra thick,magenta,dashed] (A) -- (B) -- (C) -- (D);

    % Contact points
    \filldraw[black] (A) circle (1.5pt);
    \filldraw[black] (B) circle (1.5pt);
    \filldraw[black] (C) circle (1.5pt);
    \filldraw[black] (D) circle (1.5pt);

\end{tikzpicture}
\caption{\textit{Schematic illustration of $f(\cdot,\gamma^b,\gamma^s)$ and its concave closure. 
The function $f$ is piecewise strictly convex, with possible contact points at 
$0$, $z_-$, $z_+$, and $1$. Since the optimal solution is interior, only $z_-$ and $z_+$ 
can receive positive probability}.}
\label{fig:concavification_geometry_nontrivial_learning}
\end{figure}
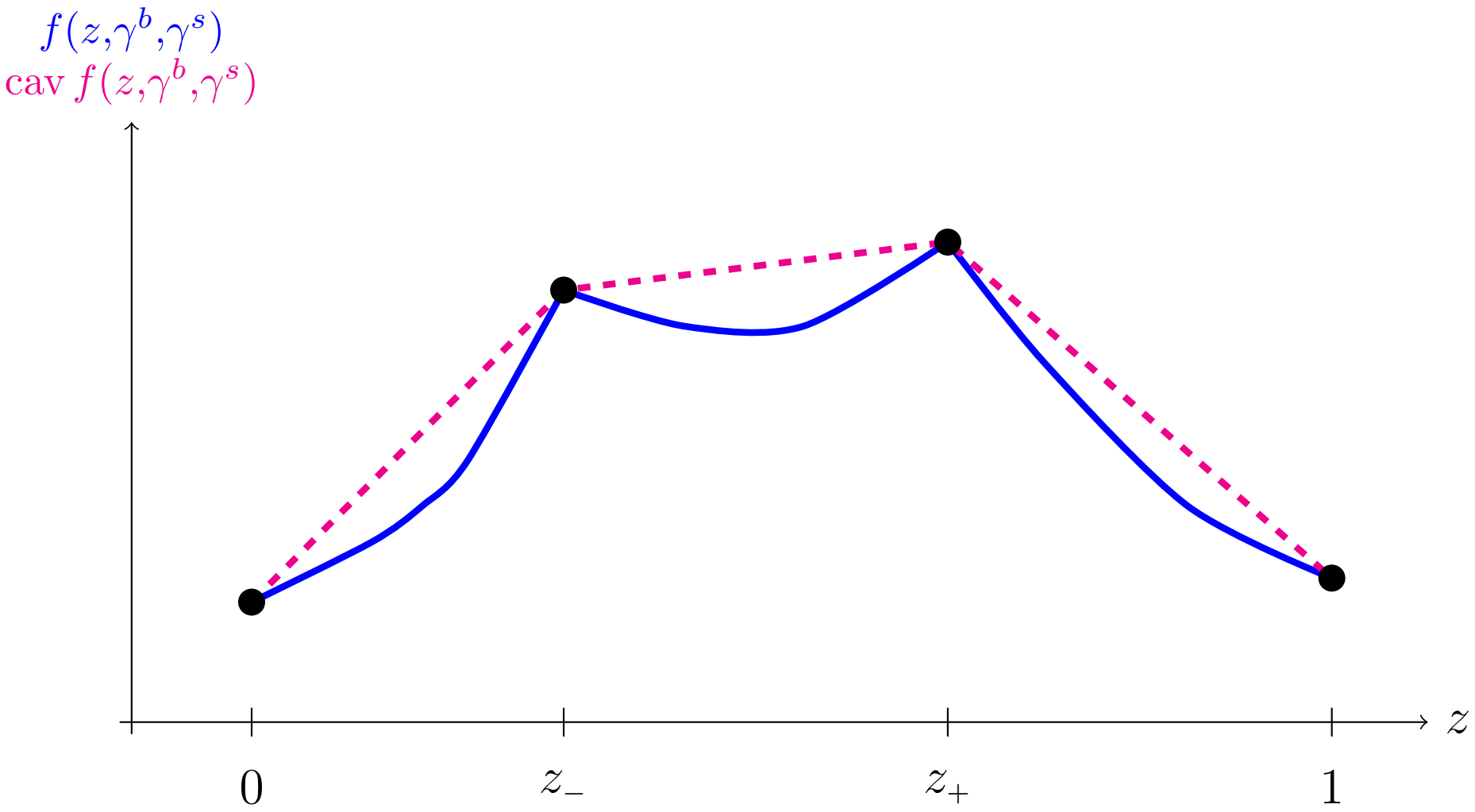

Consider $\cav f(\cdot,\gamma^b,\gamma^s)$, the concave closure of $f(\cdot,\gamma^b,\gamma^s)$. Observe that $f(\cdot,\gamma^b,\gamma^s)$ is strictly convex on each interval $[0,z_-]$, $[z_-,z_+]$, and $[z_+,1]$ whenever the respective interval is nondegenerate.  Consequently, $f(z,\gamma^b,\gamma^s) < \cav f(z,\gamma^b,\gamma^s)$ for all $z\notin\{0,z_-,z_+,1\}$. By the standard concavification argument from
Bayesian persuasion, an optimal distribution of posteriors can assign positive probability only to posteriors at which $f$ coincides with its concave closure. Since the hypothesized solution is optimal for the
intermediary's problem, its distribution of posteriors must also be optimal given $(\gamma^b,\gamma^s)$. Moreover, by assumption, $\tau\in\mathcal{BP}^{+}(\mu_0)$, so its support contains no boundary posteriors. It follows that $\tau\in\Delta(\{\mu_1,\mu_2\})$ as desired.
\end{proof}

Let us now parametrize the two posteriors as $x = \mu_1(\underline{\theta})$ and $y = \mu_2(\overline{\theta})$. By Bayes-plausibility and interiority, either (i) $0< 1-y < \frac{1}{2} < x < 1$, which implies $x+y>1$, or  (ii) $0< x < \frac{1}{2} < 1-y < 1$, which implies $x+y<1$. Moreover, $\tau(\mu_1) = \frac{1/2 - y}{1 - x - y} \equiv \tau_x(x, y)$ and $\tau(\mu_2) = \frac{1/2 - x}{1 - x - y} \equiv \tau_y(x, y)$. Observe that $\tau_x(x,y) = \tau_y(y, x)$. Fixing $(x,y)$, we can solve the optimality conditions \eqref{optimality_condition_for_buyer_in_non_trivial_learning_case} and \eqref{optimality_condition_for_seller_in_non_trivial_learning_case} for each $\gamma^p$:
\begin{equation*}
\gamma^b(\underline{\theta}) = \frac{xe^\delta}{1 -x + xe^\delta }, \ \gamma^b(\overline{\theta}) = \frac{1-x}{1 -x + xe^\delta }; \quad \gamma^s(\underline{\theta}) =  \frac{1-y}{1 -y + ye^\delta }, \ \gamma^s(\overline{\theta}) = \frac{ye^\delta}{1 -y + ye^\delta }.
\end{equation*}

We can now calculate the expected revenue as a function of $(x,y)$\footnote{See \hyperref[revenue_maximization_in_symmetric_binary_environments_calculation_of_expected_revenues_appendix]{Appendix \ref*{revenue_maximization_in_symmetric_binary_environments_calculation_of_expected_revenues_appendix}} for detailed calculations.}.

\paragraph{Expected revenue when $x+y>1$.} 

Direct calculation shows that the expected revenue is given by $\textnormal{GFT} + \chi ER_>(x,y)$, where $ER_>: (\frac{1}{2}, 1)^2 \to \mathbb{R}$ is defined as follows:
\begin{equation*}
ER_>(x,y) \equiv \delta - \log\left(\left(1-x + xe^\delta\right)\left(1-y + ye^\delta\right)\right) + \tau_x(x,y) \log\frac{1-y}{x} + \tau_y(x,y) \log\frac{1-x}{y}.
\end{equation*}

\paragraph{Expected revenue when $x+y<1$.} 

Direct calculation shows that the expected revenue is given by $\textnormal{GFT} + \chi ER_<(x,y)$, where $ER_<: (0, \frac{1}{2})^2 \to \mathbb{R}$ is defined as follows:
\begin{equation*}
ER_<(x,y) \equiv \delta - \log\left(\left(1-x + xe^\delta\right)\left(1-y + ye^\delta\right)\right) + \tau_x(x,y) \log\frac{y}{1-x} + \tau_y(x,y) \log\frac{x}{1-y}.
\end{equation*}

\paragraph{}

Observe that we have $\tau_x(1-x, 1-y) = \tau_x(x,y)$ and $\tau_y(1-x, 1-y) = \tau_y(x,y)$. For any $(x,y) \in (0, \frac{1}{2})^2$, we have $(x',y') =(1-x, 1-y) \in (\frac{1}{2}, 1)^2$, and therefore
\begin{equation*}
ER_<(x,y) - ER_>(1-x,1-y) =  \underbrace{\log\frac{x + (1-x)e^\delta}{1-x + xe^\delta}}_{>0} + \underbrace{\log\frac{y + (1-y)e^\delta}{1-y + ye^\delta}}_{>0} > 0,
\end{equation*}
implying that every candidate with $x+y>1$ can be strictly improved by switching to its reflected counterpart $(1-x, 1-y)$. Hence, we restrict attention to the case of $x+y<1$.  Our goal is thus to solve $\sup_{(x,y) \in (0, \frac{1}{2})^2} ER_<(x,y)$. The following lemma, proven in \hyperref[supermodularity lemma proof appendix]{Appendix \ref*{supermodularity lemma proof appendix}},  implies that it is without loss to look for solutions with $x=y$.

\begin{lemma}\label{lemma:supermodularity_of_expected_revenue}
  $ER_<(x,y)$ is symmetric and strictly supermodular in $(x,y) \in (0, \frac{1}{2})^2$.
\end{lemma}

Symmetric strictly supermodular functions attain their maxima at symmetric points, where $x=y$. Hence, we can restrict attention to the one-dimensional problem of maximizing $ER_<(x,x)$ over $x \in (0, \frac{1}{2})$. Let $ER: (0, \frac{1}{2}) \to \mathbb{R}$ be defined as follows:
\begin{equation}
ER(x) \equiv ER_<(x,x) = \delta - 2\log\left(1-x + xe^\delta\right) + \log{x} - \log(1-x). \label{normalized_expected_revenue_function_in_nontrivial_learning_case} \tag{ER}
\end{equation}

\paragraph{Optimal solution to the revenue maximization problem.} Combining the no-learning and non-trivial learning cases, we can obtain the solution to the intermediary's revenue maximization problem in symmetric binary \hyperref[entropy_fcd_example]{Entropy-FCD} environments. Observe first that $ER$ can be continuously extended to $(0, \frac{1}{2}]$, and moreover,
\begin{equation*}
R(\mu_0, \gamma_b^*, \gamma_s^*) = \textnormal{GFT} + \chi ER\left(\frac{1}{2}\right),
\end{equation*}
where $R(\mu_0, \gamma_b^*, \gamma_s^*)$ is the optimal no-learning revenue given by \eqref{optimal_revenue_in_no_learning_case}. Thus, to determine the optimal solution, we have to solve the following maximization problem:
\begin{equation*}
\max_{x\in(0,\frac{1}{2}]} \textnormal{GFT} + \chi ER(x), \tag{RM} \label{max_revenue_program_symmetric_binary_optimal_solution}
\end{equation*}

\begin{figure}[ht!]
\centering
\begin{tikzpicture}
\begin{axis}[
    width=12cm,
    height=8cm,
    xlabel={$x$},
    ylabel={$ER(x)$},
    xmin=0.01, xmax=0.57,
    ymin=-5, ymax=0.5,
    domain=0.01:0.55,
    samples=200,
    smooth,
    legend style={at={(0.97,0.03)}, anchor=south east},
    axis lines=left,
    enlargelimits=false,
    xtick={0.1,0.2,0.3,0.4,0.5},
    ytick distance=1,
    grid=major
]

% delta = 1
\addplot[ultra thick, blue] 
    {1 - 2*ln(1 - x + x*exp(1)) + ln(x) - ln(1-x)};
\addlegendentry{$\delta=1$}

% delta = 2
\addplot[ultra thick, color=Green] 
    {2 - 2*ln(1 - x + x*exp(2)) + ln(x) - ln(1-x)};
\addlegendentry{$\delta=2$}

% delta = 3
\addplot[ultra thick, color=magenta] 
    {3 - 2*ln(1 - x + x*exp(3)) + ln(x) - ln(1-x)};
\addlegendentry{$\delta=3$}

% delta = 4
\addplot[ultra thick, color=orange] 
    {4 - 2*ln(1 - x + x*exp(4)) + ln(x) - ln(1-x)};
\addlegendentry{$\delta=4$}

\end{axis}
\end{tikzpicture}
\caption{\textit{$ER$ for different values of $\delta$. For $\delta = 1$ and $\delta = 2$, it attains a global maximum at $\frac{1}{2}$, while for $\delta = 3$ and $\delta = 4$, it attains a global maximum on $(0, \frac{1}{2})$.}}
\label{fig:expected_revenue_function_illustration}
\end{figure}
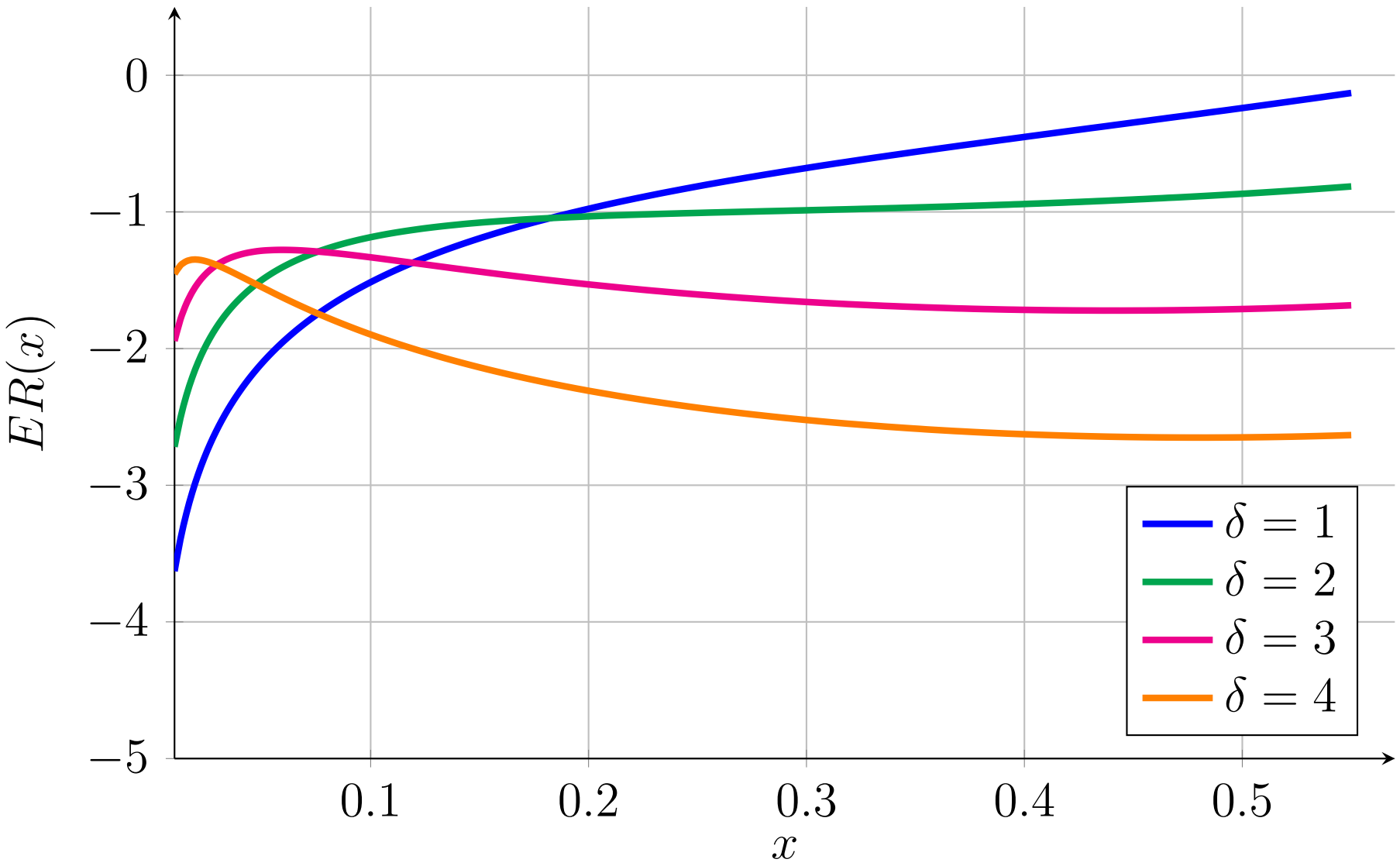

The existence of a solution to the problem in \eqref{max_revenue_program_symmetric_binary_optimal_solution} is guaranteed by \hyperref[lemma:interior_attainment_in_symmetric_binary_environments]{Lemma \ref*{lemma:interior_attainment_in_symmetric_binary_environments}}. The function $ER$ is illustrated in \hyperref[fig:expected_revenue_function_illustration]{Figure \ref*{fig:expected_revenue_function_illustration}} for different values of $\delta$. For sufficiently large values of $\delta$ it attains a global maximum at an interior point $x^* \in (0, \frac{1}{2})$. Direct calculation\footnote{See \hyperref[revenue_maximization_in_symmetric_binary_environments_optimal_solution_appendix]{Appendix \ref{revenue_maximization_in_symmetric_binary_environments_optimal_solution_appendix}} for the details. Strictly speaking, both $\frac{1}{2}$ and $\frac{2-\sqrt{2}}{4}$ solve \eqref{max_revenue_program_symmetric_binary_optimal_solution} when $\delta=\delta^*$. Thus, the solution to \eqref{max_revenue_program_symmetric_binary_optimal_solution} is a correspondence at $\delta=\delta^*$. For convenience, we select the no-learning solution $x^*(\delta^*)=\frac{1}{2}$ and henceforth use $x^*(\delta)$ to denote this single-valued selection. This selection is without consequence for optimal revenue, since the two solutions yield the same revenue at $\delta=\delta^*$.} shows that the solution to \eqref{max_revenue_program_symmetric_binary_optimal_solution} is given by $x^*(\delta)$, where
\begin{equation}
x^*(\delta)
\equiv \begin{cases}
\frac{1}{2} & \textnormal{if } \delta \leq \delta^* = \log(5+4\sqrt{2}), \\
\frac14\left( 1-\sqrt{\frac{e^\delta-9}{e^\delta-1}} \right) & \textnormal{if } \delta > \delta^* =\log(5+4\sqrt{2}),
\end{cases}
\tag{$x^*$}
\label{optimal_x_in_nontrivial_learning_case}
\end{equation}

\begin{figure}[ht!]
    \centering
        \begin{tikzpicture}
            \begin{axis}[
                width=12cm,
                height=8cm,
                xmin=0,xmax=5.5,
                ymin=0,ymax=1.2,
                axis x line=middle,
                axis y line=middle,
                axis line style=->,
                xlabel={$\delta$},
                ylabel={${\color{magenta} {\mu}_2^*(\underline{\theta})}, {\color{blue} {\mu}_2^*(\underline{\theta})}$},
                xtick = {0, 1, 2, 3, 4},
                ytick = {0, 0.25, 0.5, 0.75, 1}
                ]
                \addplot[no marks,magenta, thick] expression[domain=0:2.36630327,samples=200]{0.5+0.003}; 
                \addplot[no marks,blue, thick] expression[domain=0:2.36630327,samples=200]{0.5-0.003};
                \addplot[no marks, magenta, very thick] expression[domain=2.36630327:4,samples=200]{ 0.75+0.25*sqrt(9+8*exp(x)/(1-exp(x))) } 
                  node[pos=1,anchor=south west]{${\mu}_2^*(\underline{\theta})$};
                  \addplot[no marks, blue, very thick] expression[domain=2.36630327:4,samples=200]{ 1 - ( 0.75+0.25*sqrt(9+8*exp(x)/(1-exp(x))) ) } 
                  node[pos=1,anchor=south west]{${\mu}_1^*(\underline{\theta})$};
                  \addplot[no marks, black] expression[domain=0:4,samples=200]{ 1 };
            \end{axis}
          \end{tikzpicture}
          \caption{\textit{Optimal posteriors in symmetric binary \hyperref[entropy_fcd_example]{Entropy-FCD} environments.}}
          \label{fig:optimal_posteriors_in_symmetric_binary_environments}
    \end{figure}
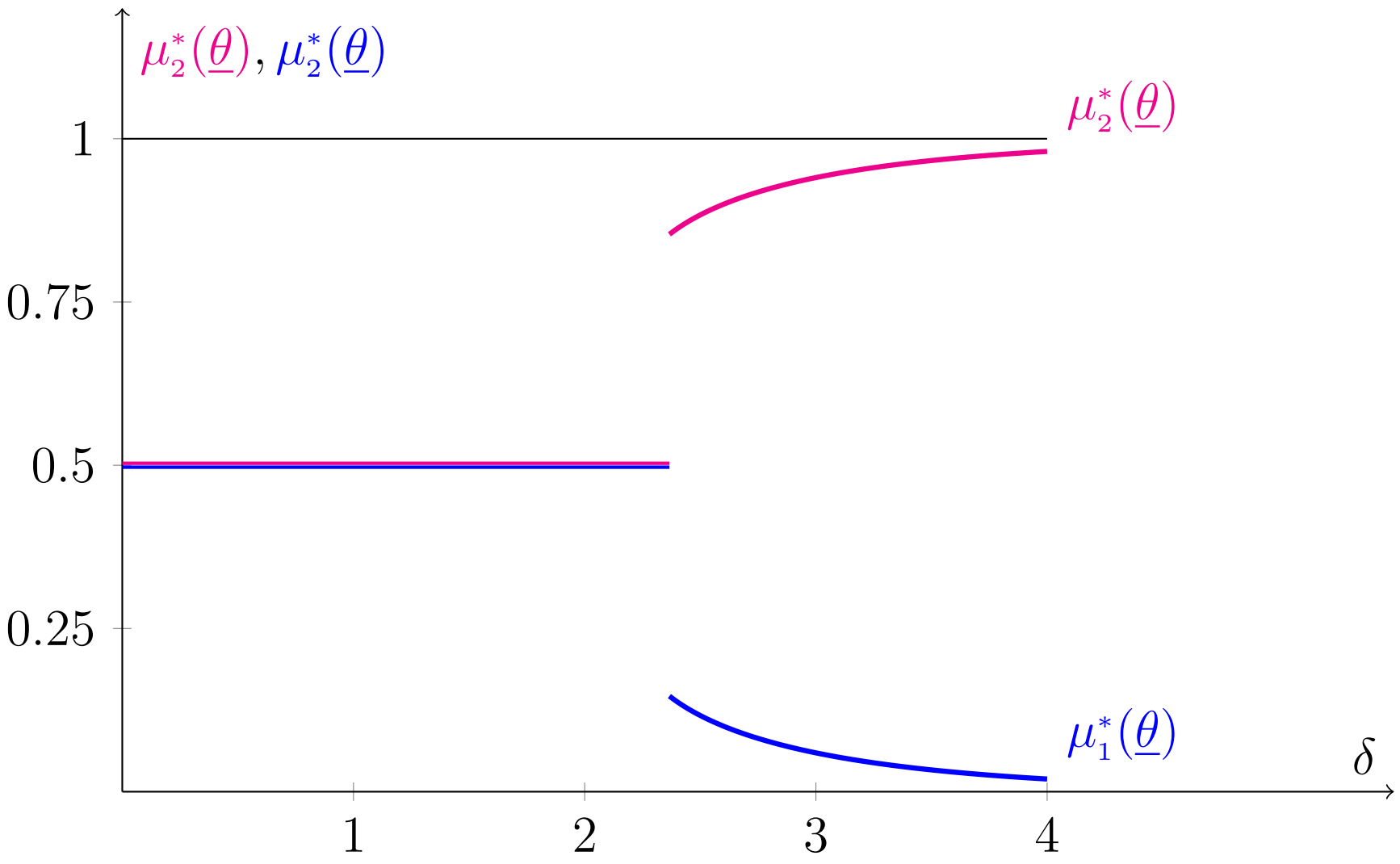

Whenever $x^*(\delta) = \frac{1}{2}$, the optimal solution to the intermediary's revenue maximization problem involves no payoff-relevant learning, and thus $\tau^*(\mu_0) = 1$. Otherwise, non-trivial learning is optimal, and the optimal posteriors are given by $\mu_1^*(\underline{\theta}) = \mu_2^*(\overline{\theta}) = x^*(\delta)$ and $\mu_1^*(\overline{\theta}) = \mu_2^*(\underline{\theta}) = 1-x^*(\delta)$. Since the posteriors are symmetric around the uniform prior, the optimal distribution of posteriors is given by $\tau^*(\mu_1^*) = \tau^*(\mu_2^*) = 1/2$. The optimal posteriors across both cases are illustrated by \hyperref[fig:optimal_posteriors_in_symmetric_binary_environments]{Figure \ref*{fig:optimal_posteriors_in_symmetric_binary_environments}}. In either of the two cases, the optimal $\gamma^b$ and $\gamma^s$ are given by
\begin{equation}
 \gamma^b_*(\underline{\theta}) = \gamma^s_*(\overline{\theta}) = \frac{x^{*}(\delta)e^\delta}{1 -x^{*}(\delta) + x^{*}(\delta)e^\delta }, \quad \gamma^b_*(\overline{\theta}) = \gamma^s_*(\underline{\theta}) = \frac{1-x^{*}(\delta)}{1 - x^{*}(\delta) + x^{*}(\delta)e^\delta }.  \tag{SOL}  \label{optimal_gamma_b_and_gamma_s_in_nontrivial_learning_case}
\end{equation}

We establish the following useful properties of $x^*$ in \hyperref[proof_of_proposition:properties_of_x_star]{Appendix \ref*{proof_of_proposition:properties_of_x_star}}.  
\begin{proposition}[Properties of $x^*$] \label{proposition:properties_of_x_star}
  $x^*$ satisfies the following properties:
  \begin{enumerate*}
  \item $x^*$ is continuous and strictly decreasing for all $\delta > \delta^*$,
  \item $\lim_{\delta \to \infty} x^*(\delta) = 0$.
  \item $\lim_{\delta \to \delta^*+} x^*(\delta) = \frac{2-\sqrt{2}}{4} \neq \frac{1}{2}$.
  \end{enumerate*}
\end{proposition}

The following comparative statics result immediately follows from \hyperref[proposition:properties_of_x_star]{Proposition \ref*{proposition:properties_of_x_star}}.

\begin{proposition}[Blackwell monotonicity] \label{proposition:blackwell_monotonicity_of_solution_in_symmetric_binary_environments}
  The solution to the intermediary's revenue maximization problem in symmetric binary \hyperref[entropy_fcd_example]{Entropy-FCD} environments is Blackwell monotone. More formally, take any $\delta > \tilde{\delta}>0$ and suppose that $\tau^* \in \mathcal{BP}^{+}(\mu_0)$ is optimal for $\delta$ and $\tilde{\tau}^* \in \mathcal{BP}^{+}(\mu_0)$ is optimal for $\tilde{\delta}$. Then $\tau^* \in \textnormal{MPS} (\tilde{\tau}^*)$.
\end{proposition}

 Indeed, the optimal distribution of posteriors is either equal to the prior for $\delta \leq \delta^*$ or places equal probability on $x^*(\delta)$ and $1-x^*(\delta)$, with $x^*(\delta)$ strictly decreasing in $\delta$ for $\delta > \delta^*$. Hence, as $\delta$ increases, the support of the optimal distribution moves symmetrically away from its fixed mean $\frac{1}{2}$, so the resulting distribution of posteriors is a mean-preserving spread of the optimal distribution associated with any lower $\tilde{\delta}$.

\paragraph{Optimal revenue and \textit{ex ante} budget surplus.} To investigate whether it is possible to implement the \textit{ex post} efficient allocation under \textit{ex ante} budget surplus, we study the properties of the optimal normalized expected revenue function $ER^*: \mathbb{R}_{++} \to \mathbb{R}$, defined as $ER^*(\delta) \equiv ER(x^*(\delta))$. The intermediary achieves non-negative expected revenue, and thus \textit{ex ante} budget surplus, if and only if $ER^*(\delta) \geq -\frac{\textnormal{GFT}}{\chi}$, i.e. whenever the normalized gains from trade $\frac{\textnormal{GFT}}{\chi}$ are large enough compared to the normalized expected revenue $ER^*(\delta)$. The function $ER^*$ is illustrated in \hyperref[fig:optimal_normalized_revenue_function]{Figure \ref*{fig:optimal_normalized_revenue_function}}.

\input{figures/efficiency_in_entropy_fcd/optimal_normalized_revenue.tex}

We formally establish the following proposition in \hyperref[proof_of_proposition:properties_of_ER_star]{Appendix \ref*{proof_of_proposition:properties_of_ER_star}}.
\begin{proposition}[Properties of $ER^*$] \label{proposition:properties_of_ER_star}
  $ER^*$ satisfies the following properties:
\begin{enumerate*}
\item $ER^*$ is continuous and strictly decreasing,
\item $\lim_{\delta \to 0^+} ER^*(\delta) = 0$,
\item $\lim_{\delta \to \infty} ER^*(\delta) = -2\log 2$.
\end{enumerate*}
\end{proposition}

 Observe that the term $-\chi ER^*(\delta)$ measures the minimum revenue loss from implementing efficient trade relative to the gains from trade. As the difference in valuations across states increases relative to information costs, this implementation cost increases, and the intermediary's maximal expected revenue therefore falls. When $\delta$ approaches zero, the states are nearly identical relative to the cost of information acquisition, so information is essentially irrelevant and the intermediary can extract almost the entire gains from trade. As $\delta$ becomes large, by contrast, the players' incentives to acquire and use information become increasingly important.

Importantly, however, the cost of implementation remains bounded. While the normalized revenue of the optimal no-learning mechanism converges to $-\infty$ as $\delta\to\infty$, optimal normalized revenue converges to $\textnormal{gft}^* \equiv 2\log 2$. The intermediary responds to greater valuation heterogeneity by inducing increasingly informative learning and conditioning transaction terms on the resulting information. In particular, if $\textnormal{gft}= \textnormal{GFT}/\chi\geq2\log2$, efficient trade can be implemented with non-negative expected intermediary revenue for every $\delta>0$. If $\textnormal{gft}<2\log2$, there exists a unique threshold for each $\delta$ beyond which efficient implementation requires an expected subsidy.

\paragraph{Indirect implementation and the role of intermediation.} Let us now explicitly construct a \hyperref[price_coordination_with_termination_fees_definition]{price coordination mechanism with termination fees} that implements the optimal solution to the intermediary's revenue maximization problem. We formally establish the following proposition in \hyperref[proof_of_proposition:indirect_implementation_of_optimal_mechanism_in_symmetric_binary_environments]{Appendix~\ref*{proof_of_proposition:indirect_implementation_of_optimal_mechanism_in_symmetric_binary_environments}}.
\begin{proposition}[Indirect implementation] 
  \label{proposition:indirect_implementation_of_optimal_mechanism_in_symmetric_binary_environments}
   In \hyperref[symmetric_binary_environment_definition]{symmetric binary} \hyperref[entropy_fcd_example]{Entropy-FCD} environments, the optimal solution to the intermediary's revenue maximization problem can be implemented by a \hyperref[price_coordination_with_termination_fees_definition]{price coordination mechanism with termination fees}. If $\delta \leq \delta^*$, the termination fees can be set arbitrarily and the prices are given by
  \begin{equation*}
    P^b_0(\delta) = u^b(\overline{\theta}) - \chi \log \frac{1 + e^\delta}{2}, \qquad P^s_0(\delta) = u^s(\underline{\theta})  + \chi \log \frac{1 + e^{\delta}}{2}.
  \end{equation*}

  If $\delta > \delta^*$, let $D^*(\delta) \equiv 1-x^*(\delta) + x^*(\delta)e^\delta$. The prices are then given by
  \begin{align*}
    &P^b_1(\delta) = u^b(\overline{\theta}) - \chi \log D^*(\delta), \qquad P^s_1(\delta) = u^s(\underline{\theta})  + \chi \log D^*(\delta) - \chi \log \frac{x^*(\delta)}{1 - x^*(\delta)}; \\
    &P_2^s(\delta) = u^s(\underline{\theta}) + \chi \log D^*(\delta), \qquad P_2^b(\delta) = u^b(\overline{\theta}) - \chi \log D^*(\delta) + \chi \log \frac{x^*(\delta)}{1 - x^*(\delta)};
  \end{align*}
  and the termination fees have to satisfy the following conditions:
  \begin{equation*}
    F^b(\delta) \geq \chi \delta - \chi \log D^*(\delta) > 0 \qquad \text{and} \qquad F^s(\delta) \leq \chi \log D^*(\delta) - \chi \delta < 0.
  \end{equation*}
\end{proposition}

It is clear that whenever $\delta \leq \delta^*$, we have $P_0^b(\delta) - P_0^s(\delta) = \textnormal{GFT} + \chi ER^*(\delta) = \textnormal{GFT}+\chi R_\textnormal{NL}^*(\delta)$ by construction.  The following corollary, which immediately follows from \hyperref[proposition:indirect_implementation_of_optimal_mechanism_in_symmetric_binary_environments]{Proposition \ref*{proposition:indirect_implementation_of_optimal_mechanism_in_symmetric_binary_environments}}, shows that the same is true for $\delta > \delta^*$ under either on-path offer. 
\begin{corollary}[Intermediary's payoff]
  \label{corollary:indirect_implementation_and_the_role_of_intermediation}
  Suppose $\delta > \delta^*$, then an optimal \textit{price-coordination mechanism with termination fees} satisfies the following property:
  \begin{equation*}
    P_1^b(\delta) - P_1^s(\delta) = P_2^b(\delta) - P_2^s(\delta) = \textnormal{GFT} + \chi ER^*(\delta).
  \end{equation*}
\end{corollary}

\begin{corollary}[Net termination fees]
  \label{corollary:net_termination_fees}
  Suppose $\delta > \delta^*$, then the net termination fees of an optimal \textit{price-coordination mechanism with termination fees} satisfy 
  \begin{equation*}
    F^b(\delta) - F^s(\delta) \geq 2\chi \delta - 2\chi \log D^*(\delta) > 0.
  \end{equation*}
\end{corollary}

Corollaries \ref{corollary:indirect_implementation_and_the_role_of_intermediation} and \ref{corollary:net_termination_fees} highlight two distinct economic roles of intermediation. The first is a \textit{commitment role}. Whenever $\delta>\delta^*$, both players pay a strictly positive termination fee \textit{to the intermediary}. These termination payments are of course never made on the equilibrium path. Instead, they serve as off-path punishments that make disagreement sufficiently unattractive to both players and thereby sustain coordination on the efficient outcome. The intermediary is essential for this purpose because it can absorb payments following disagreement: both players can be penalized without one player's payment having to become the other player's receipt. This is precisely what \textit{ex post} budget balance rules out in an \hyperref[unintermediated_mechanism_definition]{unintermediated mechanism}.

The second is a \textit{financing role}, which is governed by the intermediary's on-path payoff. Under either price offer $(P_k^b, P_k^s)$, the intermediary receives $\textnormal{GFT}+\chi ER^*(\delta)$. When normalized gains from trade, $\textnormal{gft} = \textnormal{GFT}/\chi$, are sufficiently large, this amount is positive and the intermediary extracts a surplus from the transaction. When normalized gains from trade are sufficiently small, the expression becomes negative, so implementing the efficient outcome requires the intermediary to subsidize the players.

Recall from \hyperref[table:unintermediated_trade_regions]{Table~\ref*{table:unintermediated_trade_regions}} that efficient unintermediated trade is possible if and only if $\textnormal{gft}\geq -R_{\textnormal{NL}}^*(\delta)$, and is particularly straightforward when $\textnormal{gft}\geq\delta$, since the buyer's lowest valuation is then at least as high as the seller's highest valuation. In the no-learning region, $\delta\leq\delta^*$, we have $-ER^*(\delta)=-R_{\textnormal{NL}}^*(\delta)$. Hence, the intermediary can implement efficient trade without running a deficit if and only if the players could already achieve efficient trade without an intermediary.

The picture changes when $\delta>\delta^*$. In this region, non-trivial learning raises the intermediary's maximal revenue, so that $-ER^*(\delta)<-R_{\textnormal{NL}}^*(\delta)$. Consequently, there is a range $-ER^*(\delta)\leq \textnormal{gft}< -R_{\textnormal{NL}}^*(\delta)$, in which efficient unintermediated trade is impossible, yet an intermediary can implement the \textit{ex post} efficient outcome without a subsidy. In this region, the intermediary is needed not to finance trade, but to provide the off-path commitment required to sustain it. Only when $\textnormal{gft}<-ER^*(\delta)$ does efficient implementation additionally require the intermediary to run a deficit and subsidize the players. All of those possibilities are illustrated in \hyperref[fig:role_of_intermediation_in_symmetric_binary_environments]{Figure~\ref*{fig:role_of_intermediation_in_symmetric_binary_environments}}.

\section{Concluding remarks}
\label{Concluding remarks section}

We have studied a mechanism design problem with two-sided flexible information acquisition in a bilateral trade environment. The buyer and the seller are initially uninformed and can acquire information about both the value of the good and each other's information. We primarily focus on the possibility of \textit{ex post} efficient trade.

Under fairly general assumptions on information costs, we show that any \textit{ex post} efficient equilibrium must induce common knowledge of the players' interim beliefs about the payoff-relevant state. Thus, when information acquisition is flexible, the requirement of \textit{ex post} efficiency imposes a strong restriction on equilibrium information structures, irrespective of the details of the trading mechanism.

In \hyperref[entropy_fcd_example]{Entropy environments with a Free Correlation Device}, we provide a tractable characterization of implementable allocations, transfers, and information structures. Combining this characterization with our common knowledge theorem, we show that any \textit{ex post} efficient equilibrium of any bilateral trade mechanism with \hyperref[voluntary_participation_definition]{voluntary participation} is payoff-equivalent to an equilibrium of a \hyperref[price_coordination_with_termination_fees_definition]{price coordination mechanism with termination fees}. Moreover, we show that, when the players' valuation ranges overlap, no \hyperref[unintermediated_mechanism_definition]{unintermediated} trading mechanism can sustain both nontrivial information acquisition and \textit{ex post} efficiency. Efficient  \hyperref[unintermediated_mechanism_definition]{unintermediated} trade is possible if and only if there exists a single transaction price that deters both players from acquiring information and selectively abstaining from trade.

We then study the problem of an intermediary who aims to maximize her revenue while implementing \textit{ex post} efficient trade and show that it can be represented as a family of Bayesian persuasion problems. In \hyperref[symmetric_binary_environment_definition]{symmetric binary environments}, we solve the intermediary's problem in closed form. Our analysis reveals two distinct roles of intermediation. An intermediary may facilitate efficient trade by subsidizing the transaction or by providing the commitment necessary to sustain common knowledge of beliefs. In particular, even when the gains from trade are sufficient to finance efficient implementation, intermediation may be indispensable.

%%%%%%%%%%%%%%%%%%%%%%%%%%%%%%%%%%%%%%%%%%%%%%%%%%%%%%%%%%%%%%%%%%%%%%%%%%%%%%%%%%%%%%%%%%%%%%%%%%%%%%%%%%%%
%%%%%%%%%%%%%%%%%%%%%%%%%%%%%%%%%%%%%%%%%%%%%%%%%%%%%%%%%%%%%%%%%%%%%%%%%%%%%%%%%%%%%%%%%%%%%%%%%%%%%%%%%%%%
%%%%%%%%%%%%%%%%%%%%%%%%%%%%%%%%%%%%%%%%%%%%%%%%%%%%%%%%%%%%%%%%%%%%%%%%%%%%%%%%%%%%%%%%%%%%%%%%%%%%%%%%%%%%
%%%%%%%%%%%%%%%%%%%%%%%%%%%%%%%%%%%%%%%%%%%%%%%%%%%%%%%%%%%%%%%%%%%%%%%%%%%%%%%%%%%%%%%%%%%%%%%%%%%%%%%%%%%%
%%%%%%%%%%%%%%%%%%%%%%%%%%%%%%%%%%%%%%%%%%%%%%%%%%%%%%%%%%%%%%%%%%%%%%%%%%%%%%%%%%%%%%%%%%%%%%%%%%%%%%%%%%%%
%%%%%%%%%%%%%%%%%%%%%%%%%%%%%%%%%%%%%%%%%%%%%%%%%%%%%%%%%%%%%%%%%%%%%%%%%%%%%%%%%%%%%%%%%%%%%%%%%%%%%%%%%%%%

\newpage
\pdfbookmark[0]{Appendix}{main-appendix}
\appendix

% REVELATION PRINCIPLE

\section{Proof of Proposition \ref{Revelation principle} (Revelation principle)}
\label{Revelation principle appendix proof}

\begin{proof}[Proof of Proposition \ref{Revelation principle}]

Let $(M,q,t)$ be a possibly indirect mechanism and suppose that $\left(\left(\sigma^b,\{\mathbf m^b[\hat\sigma^b]\}_{\hat\sigma^b\in\Sigma^b}\right),\left( \sigma^s,\{\mathbf m^s[\hat\sigma^s]\}_{\hat\sigma^s\in\Sigma^s} \right) \right)$ is its Nash equilibrium, where $\sigma^p$ has support $S^p$ for each player $p$. Reporting choices may be mixed, therefore we have  $\mathbf m^p[\hat\sigma^p]:
\operatorname{supp}(\hat\sigma^p)\to\Delta(M^p)$.  For each player $p$, let $\kappa^p(m^p\mid s^p) \equiv \mathbf m^p[\sigma^p](s^p)(m^p)
$ be the probability of reporting message $m^p$ conditional on signal realization $s^p$. $\kappa^p$ is a stochastic kernel from $S^p$ to $M^p$ that describes the distribution over on-path messages.

Define the direct message space as follows:
\begin{equation*}
M_{\mathrm D}^p=
\begin{cases}
S^p\cup\{m_\emptyset^p\}  &  \text{if $(M, q, t)$ admits \hyperref[voluntary_participation_definition]{voluntary participation}},\\
S^p     &\text{otherwise}.
\end{cases}
\end{equation*}

For $(s^b,s^s)\in S^b\times S^s$, let the allocations and transfers of the direct mechanism be
\begin{align*}
&q_{\mathrm D}^p(s^b,s^s) \equiv \sum_{m^b\in M^b} \sum_{m^s\in M^s} \kappa^b(m^b\mid s^b) \kappa^s(m^s\mid s^s) q^p(m^b,m^s), \\
&t_{\mathrm D}^p(s^b,s^s) \equiv \sum_{m^b\in M^b} \sum_{m^s\in M^s} \kappa^b(m^b\mid s^b) \kappa^s(m^s\mid s^s) t^p(m^b,m^s).
\end{align*}

If $(M, q, t)$ admits \hyperref[voluntary_participation_definition]{voluntary participation}, define the direct outcomes following $m_\emptyset^p$ as $q_{\mathrm D}^b(m_\emptyset^p,m^{-p}) = t_{\mathrm D}^b(m_\emptyset^p,m^{-p}) = q_{\mathrm D}^s(m_\emptyset^p,m^{-p}) = t_{\mathrm D}^s(m_\emptyset^p,m^{-p}) = 0$ for any $m^{-p}\in M_D^{-p}$. 

We claim that acquiring $(\sigma^b,\sigma^s)$ and truthfully reporting the resulting signal realizations constitutes a Nash equilibrium of the direct mechanism. Suppose for a contradiction that this is not the case. Then one of the players has a profitable deviation consisting of a possibly different signal and a pure reporting function\footnote{It is without loss of generality to consider a pure reporting function, since, conditional on any signal choice, a player's expected payoff is linear in her reporting strategy and her information-acquisition cost does not depend on her reporting choice.}. 

Suppose that it is the buyer who can profitably deviate to  some alternative signal $\tilde\sigma^b$, with support $\tilde S^b$, and a reporting  strategy $\tilde{\mathbf m}_{\mathrm D}^b: \tilde S^b \to M_{\mathrm D}^b$. Let $\tilde{\alpha} \equiv \alpha\left[\tilde\sigma^b, \sigma^s\right]$. The deviating payoff of the buyer is then given by:
\begin{equation} \label{revelation_principle_deviation_payoff_equation}
\sum_{\theta \in \Theta}\sum_{\tilde s^b\in \tilde S^b} \sum_{s^s\in S^s}  \tilde{\alpha}(\theta, \tilde s^b,s^s) \big{(}q_{\mathrm D}^b(\tilde{\mathbf m}_{\mathrm D}^b(\tilde s^b),s^s)u^b(\theta) - t_{\mathrm D}^b(\tilde{\mathbf m}_{\mathrm D}^b(\tilde s^b),s^s) \big{)} - c^b(\tilde{\sigma}^b, \sigma^s) \tag{DEV}
\end{equation}

Let $\alpha \equiv \alpha\left[\sigma^b, \sigma^s\right]$. The buyer's payoff from acquiring $\sigma^b$ and truthful reporting is
\begin{equation}\label{revelation_principle_truthful_payoff_equation}
\sum_{\theta \in \Theta}\sum_{s^b\in S^b} \sum_{s^s\in S^s}  \alpha(\theta, s^b,s^s) \big{(}q_{\mathrm D}^b(s^b,s^s)u^b(\theta) - t_{\mathrm D}^b(s^b,s^s) \big{)} - c^b(\sigma^b, \sigma^s). \tag{TRUTH}
\end{equation} 

Since the deviation is profitable, the payoff in  \eqref{revelation_principle_deviation_payoff_equation} exceeds that in \eqref{revelation_principle_truthful_payoff_equation}.

We construct a corresponding deviation for the buyer in the original mechanism $(M,q,t)$. The buyer acquires the same alternative signal $\tilde\sigma^b$ and, conditional on each realization $\tilde s^b\in\tilde S^b$, uses the following mixed reporting strategy
\begin{equation*} 
\tilde{\mathbf m}^b[\tilde\sigma^b](\tilde s^b)
\equiv
\begin{cases}
\kappa^b \left(\cdot \mid \tilde{\mathbf m}_{\mathrm D}^b(\tilde s^b)\right), & \textnormal{if } \tilde{\mathbf m}_{\mathrm D}^b(\tilde s^b)\in S^b \\
\delta_{m_\emptyset^b} & \textnormal{if } \tilde{\mathbf m}_{\mathrm D}^b(\tilde s^b)=m_\emptyset^b,
\end{cases}
\end{equation*}
where the second case applies only when $(M,q,t)$ admits \hyperref[voluntary_participation_definition]{voluntary participation} and $\delta_{m_\emptyset^b}$ denotes the degenerate distribution on the opt-out message. For all other signal choices $\hat\sigma^b\neq\tilde\sigma^b$, leave the buyer's reporting functions unchanged from the equilibrium strategy in $\left(M, q, t\right)$; these reporting choices do not affect the deviating payoff.

The payoff from this deviation in the indirect mechanism $(M,q,t)$ is  equal to that in \eqref{revelation_principle_deviation_payoff_equation}, and the equilibrium payoff from acquiring $\sigma^b$ and using the equilibrium reporting strategy $\mathbf m^b[\sigma^b]$ is equal to that in \eqref{revelation_principle_truthful_payoff_equation}. Therefore, the deviation to $\tilde\sigma^b$ and $\tilde{\mathbf m}^b[\tilde\sigma^b]$ is profitable in the indirect mechanism $(M,q,t)$. This contradicts the fact that $\left(\left(\sigma^b,\{\mathbf m^b[\hat\sigma^b]\}_{\hat\sigma^b\in\Sigma^b}\right),\left( \sigma^s,\{\mathbf m^s[\hat\sigma^s]\}_{\hat\sigma^s\in\Sigma^s} \right) \right)$ is a Nash equilibrium of $(M,q,t)$.

The argument for the seller is analogous. This completes the proof.
\end{proof}

%%%%%%%%%%%%%%%%%%%%%%%%%%%%%%%%%%%%%%%%%%%%%%%%%%%%%%%%%%%%%%%%%%%%%%%%%%%%%%%%%%%%%%%%%%%%%%%%%%%%%%%%%%%%
%%%%%%%%%%%%%%%%%%%%%%%%%%%%%%%%%%%%%%%%%%%%%%%%%%%%%%%%%%%%%%%%%%%%%%%%%%%%%%%%%%%%%%%%%%%%%%%%%%%%%%%%%%%%
%%%%%%%%%%%%%%%%%%%%%%%%%%%%%%%%%%%%%%%%%%%%%%%%%%%%%%%%%%%%%%%%%%%%%%%%%%%%%%%%%%%%%%%%%%%%%%%%%%%%%%%%%%%%

% CONDITIONAL INFORMATIVENESS IS WELL-DEFINED

\section{Proof of Lemma \ref{expected_entropy_lemma} (Conditional informativeness)}
\label{expected_entropy_lemma_proof}

\begin{proof}[Proof of Lemma \ref{expected_entropy_lemma}]
Take any Bayes-plausible $\tau^p \in \Delta\Delta(\Theta)$ and any $\Xi \subseteq \Theta$ with $|\Xi| \geq 2$. Let $\psi_{\Xi}^p$ and $\phi_{\Xi}^p$ be the corresponding distributions of pooled and conditional posterior beliefs induced by $\tau^p$. The function \eqref{expected_entropy_of_a_distribution_of_posteriors} can be decomposed as follows:
\begin{equation*}
\textnormal{EEnt}(\tau^p) = \mu_0(\Xi) \times \sum_{\pi \in \textnormal{supp}(\phi_{\Xi}^p)} \phi_{\Xi}^p(\pi) H(\pi) + \sum_{\rho \in \textnormal{supp}(\psi_{\Xi}^p)} \psi_{\Xi}^p(\rho) H(\rho),
\end{equation*}
where $\mu_0(\Xi)$ is the prior probability of $\Xi$, $H(\pi)$ is the entropy of a conditional posterior $\pi \in \Delta(\Xi)$, and $H(\rho)$ is the entropy of a pooled posterior $\rho \in \Delta\left((\Theta \setminus \Xi) \cup \{\xi\}\right)$.

Now suppose that $\tau^p \succ_{\textnormal{payoff}} \tilde{\tau}^p$. Then there exists a subset $\Xi \subseteq \Theta$ with $|\Xi| \geq 2$ such that $\psi_{\Xi}^p = \tilde{\psi}_{\Xi}^p$ and $\phi_{\Xi}^p \in \textnormal{SMPS}(\tilde{\phi}_{\Xi}^p)$. Since entropy is strictly concave, we get:
\begin{equation*}
\sum_{\pi \in \textnormal{supp}(\phi_{\Xi}^p)} \phi_{\Xi}^p(\pi) H(\pi) < \sum_{\pi \in \textnormal{supp}(\tilde{\phi}_{\Xi}^p)} \tilde{\phi}_{\Xi}^p(\pi) H(\pi).
\end{equation*}
Since $\psi_{\Xi}^p = \tilde{\psi}_{\Xi}^p$, we obviously have
$\sum_{\rho \in \textnormal{supp}(\psi_{\Xi}^p)} \psi_{\Xi}^p(\rho) H(\rho) = \sum_{\rho \in \textnormal{supp}(\tilde{\psi}_{\Xi}^p)} \tilde{\psi}_{\Xi}^p(\rho) H(\rho)$. Combining these observations, we conclude that $\textnormal{EEnt}(\tau^p) < \textnormal{EEnt}(\tilde{\tau}^p)$, as desired.
\end{proof}

%%%%%%%%%%%%%%%%%%%%%%%%%%%%%%%%%%%%%%%%%%%%%%%%%%%%%%%%%%%%%%%%%%%%%%%%%%%%%%%%%%%%%%%%%%%%%%%%%%%%%%%%%%%%
%%%%%%%%%%%%%%%%%%%%%%%%%%%%%%%%%%%%%%%%%%%%%%%%%%%%%%%%%%%%%%%%%%%%%%%%%%%%%%%%%%%%%%%%%%%%%%%%%%%%%%%%%%%%
%%%%%%%%%%%%%%%%%%%%%%%%%%%%%%%%%%%%%%%%%%%%%%%%%%%%%%%%%%%%%%%%%%%%%%%%%%%%%%%%%%%%%%%%%%%%%%%%%%%%%%%%%%%%

% INFORMATIONAL FINE TUNING OF EFFICIENT MECHANISMS

\section{Proof of Theorem \ref{perfect correlation of signal realizations lemma} (Informational fine-tuning)}
\label{proof_of_the_main_result_appendix}

\begin{proof}[Proof of Theorem \ref*{perfect correlation of signal realizations lemma}]
  Take any pair of states $\Xi = \{ \underline{\theta},\overline{\theta} \} \subseteq \Theta$ and consider the subsets of signal realizations observed with positive probability conditional on $\Xi$:
  \begin{equation*}
   S^b_{\Xi} \equiv \bigg{\{} i \in S^b \mid \sum_{j \in S^s} \left(\underline{\alpha}_{ij} + \overline{\alpha}_{ij}\right) > 0 \bigg{\}}, \quad S_\Xi^s \equiv \bigg{\{} j \in S^s \mid \sum_{i \in S^b} \left(\underline{\alpha}_{ij} + \overline{\alpha}_{ij}\right) > 0 \bigg{\}}.
  \end{equation*}
  Here, $\underline{\alpha}_{ij} \equiv \alpha_{ij}(\underline{\theta})$ and $\overline{\alpha}_{ij} \equiv \alpha_{ij}(\overline{\theta})$ denote the joint probabilities of the signal realizations $(s_i^b, s_j^s)$ and the respective state in $\Xi$. Observe that $S^b_{\Xi} \neq \emptyset$ and $S^s_{\Xi} \neq \emptyset$ since the emptiness of either set would contradict Bayes-plausibility of $\alpha$. Let $I = |S^b_{\Xi}|$ and $J = |S^s_{\Xi}|$. Consider conditional posterior beliefs of the buyer and the seller given $\Xi$:
  \begin{align*}
    &\underline{\pi}_i^b = \PP[\underline{\theta} | s_i^b, \Xi] = \frac{\sum_{j \in S^s_\Xi} \underline{\alpha}_{ij}}{\sum_{j \in S^s_\Xi} \left(\underline{\alpha}_{ij} + \overline{\alpha}_{ij}\right)}, \quad \overline{\pi}_i^b \equiv \PP[\overline{\theta} | s_i^b, \Xi] = \frac{\sum_{j \in S^s_\Xi}\overline{\alpha}_{ij}}{\sum_{j \in S^s_\Xi} \left(\underline{\alpha}_{ij} + \overline{\alpha}_{ij}\right)} \textnormal{ for } i \in S^b_{\Xi};\\
    &\underline{\pi}_j^s = \PP[\underline{\theta} | s_j^s, \Xi] = \frac{\sum_{i \in S^b_\Xi}\underline{\alpha}_{ij}}{\sum_{i \in S^b_\Xi} \left(\underline{\alpha}_{ij} + \overline{\alpha}_{ij}\right)}, \quad \overline{\pi}_j^s \equiv \PP[\overline{\theta} | s_j^s, \Xi] = \frac{\sum_{i \in S^b_\Xi}\overline{\alpha}_{ij}}{\sum_{i \in S^b_\Xi} \left(\underline{\alpha}_{ij} + \overline{\alpha}_{ij}\right)}  \textnormal{ for } j \in S^s_{\Xi}.
  \end{align*}
  In what follows, it will be convenient to reindex the signal realizations so that the first $I$ signal realizations for the buyer and the first $J$ signal realizations for the seller occur with strictly positive probability conditional on $\Xi$; and their conditional posteriors are ordered as follows: $\underline{\pi}^b_1 \leq  \dots \leq \underline{\pi}^b_I$  and $\underline{\pi}^s_1 \leq  \dots \leq \underline{\pi}^s_J$. Since the indices do not have any intrinsic payoff-relevant meaning, this reindexing is without loss of generality.

  We observe that the claim of \hyperref[perfect correlation of signal realizations lemma]{Theorem \ref*{perfect correlation of signal realizations lemma}} can be first established for conditional beliefs over the states in $\Xi$ and then extended to the entire state space $\Theta$. The former claim is formalized in the following proposition:
  \begin{proposition}[\textbf{Common knowledge of conditional beliefs}]

    \label{common knowledge of conditional beliefs: proposition}

    If $\alpha$ is efficient, then for any $i \in S^b_\Xi$ and $j \in S^s_\Xi$ we have $\left(\underline{\pi}_i^b, \overline{\pi}_i^b\right) \neq \left(\underline{\pi}_j^s, \overline{\pi}_j^s\right) \Rightarrow \underline{\alpha}_{ij} = \overline{\alpha}_{ij} = 0$.

  \end{proposition}
  
   Under our ordering convention, \hyperref[common knowledge of conditional beliefs: proposition]{Proposition \ref*{common knowledge of conditional beliefs: proposition}} says that any efficient information structure has the following block-diagonal form for the two states in $\Xi$:

     \begin{footnotesize}
    \begin{center}
         \begin{tabular}{c|ccc|c|ccc| c}
          State $\theta \in \Xi$       &  $s_1^s$    & $\dots$   &  $s_{k^s}^s$     &  $\dots$  & $s_{\ell^s}^s$   &  $\dots$       & $s_J^s$     &   \\ \hline
         $s_1^b$    &  ${\color{magenta}{\alpha}_{11}(\theta)}$ & $\dots$ &  ${\color{magenta}\alpha_{1k^s}(\theta)}$ &   $\dots$  &  $0$ & $\dots$ & $0$ & $0$ \\
         $\vdots$    &   $\vdots$  & $\ddots$ & $\vdots$ & $\ddots$  &  $\vdots$  & $\ddots$   & $\vdots$ & $\vdots$ \\
         $s_{k^b}^b$    &  ${\color{magenta}{\alpha}_{k^b1}(\theta)}$  & $\dots$ & ${\color{magenta}\alpha_{k^b k^s}(\theta)}$ &  $\dots$  & $0$ & $\dots$ & $0$ & $0$  \\
          \hline
          $\vdots$   &     $\vdots$  & $\ddots$ & $\vdots$   & $\ddots$  & $\vdots$  & $\ddots$  & $\vdots$ & $\vdots$  \\
          \hline
          $s_{ \ell^b }^b$    & $0$     & $\dots$     &  $0$ &  $\dots$  &  ${\color{magenta}{\alpha}_{\ell^b \ell^s}(\theta)}$  & $\dots$  &${\color{magenta}{\alpha}_{\ell^b J}(\theta)}$ & $0$   \\
          $ \vdots $                                       & $\vdots$  &  $\ddots$ &  $\vdots$  & $\ddots$ &  $\vdots$  & $\ddots$ & $\vdots$ & $\vdots$  \\ 
          $s_{I}^b$                                        & $0$    & $\dots$      & $0$  & $\dots$   &   ${\color{magenta}{\alpha}_{I \ell^s}(\theta)}$   & $\dots$ & ${\color{magenta}{\alpha}_{IJ}(\theta)}$ & $0$   \\ 
          \hline
                    & $0$    & $\dots$      & $0$  & $\dots$   &   $0$   & $\dots$ & $0$ & $0$   \\
        \end{tabular} 
    \end{center}
    \end{footnotesize}
    with the conditional posterior beliefs of both parties being equal within each block.

\begin{proof}[Proof of Proposition \ref*{common knowledge of conditional beliefs: proposition}]

Next is the key lemma that underpins \hyperref[common knowledge of conditional beliefs: proposition]{Proposition \ref*{common knowledge of conditional beliefs: proposition}}:

\begin{lemma}[\textbf{Agreement lemma}]

  \label{Agreement lemma}

  If $\alpha$ is efficient, then: 
  \begin{enumerate*}

  \item for any $j \in S^s_\Xi$ and any $i, i^* \in S^b_\Xi$ such that $\underline{\pi}_i^b < \underline{\pi}_{i^*}^b$, we have $\underline{\alpha}_{i^*j} > 0 \Rightarrow \overline{\alpha}_{ij} = 0$.

  \item for any $i \in S^b_\Xi$ and any $j, j^* \in S^s_\Xi$ such that $\underline{\pi}_j^s < \underline{\pi}_{j^*}^s$, we have $\underline{\alpha}_{ij^*} > 0 \Rightarrow \overline{\alpha}_{ij} = 0$.

  \end{enumerate*}

\end{lemma}

In words, the \hyperref[Agreement lemma]{Agreement lemma} states that if, conditional on the true state being in $\Xi$,  both parties agree that it is \textit{possible} for the seller to have a given type $j \in S^s_\Xi$ in a given state $\underline{\theta} \in \Xi$  and the buyer to have a relatively optimistic conditional belief $\underline{\pi}_{i^*}^b > \underline{\pi}_{i}^b$ about that state, then the two parties also have to agree that it is \textit{impossible} for the seller to have the same type in the other state of the world $\overline{\theta} \in \Xi$ and the buyer to have a more optimistic conditional belief $\overline{\pi}_{i}^b > \overline{\pi}_{i^*}^b$ about that other state. An analogous statement holds when the roles are reversed.

We will only prove the first part of the \hyperref[Agreement lemma]{Agreement lemma} as the proof of the second part is analogous. The claim of the first part can be illustrated as follows:

  \begin{center}
    \begin{footnotesize}
          \begin{tabular}{c|c c c }
          State $\underline{\theta} \in \Xi$    & $\dots$   &  $s_j^s$    &  $\dots$          \\ \hline
          $\vdots$ &  &  \vdots &   \\
          \hline
          $\vdots$ &  & \vdots &   \\  
          $s_i^b$  &  &  $\underline{\alpha}_{ij}$ &   \\
          $\vdots$ &  & \vdots & \\
          \hline
          $\vdots$ &  & \vdots &  \\
          \hline
          $\vdots$ &  & \vdots &  \\
          $s_{i^*}^b$ &   & {\color{magenta} Assume $\underline{\alpha}_{i^*j} > 0$ }     &  \\
          $\vdots$ &  & \vdots &  \\
          \hline
          $\vdots$ &  & \vdots & 
          \end{tabular}
          \qquad
          \begin{tabular}{c|c c c }
          State $\overline{\theta} \in \Xi$    & $\dots$   &  $s_j^s$    &  $\dots$          \\ \hline
          $\vdots$ &  &  \vdots &   \\
          \hline
          $\vdots$ &  & \vdots &   \\  
          $s_i^b$  &  & {\color{blue} Show $\overline{\alpha}_{ij} = 0$ } &   \\
          $\vdots$ &  & \vdots & \\
          \hline
          $\vdots$ &  & \vdots &  \\
          \hline
          $\vdots$ &  & \vdots &  \\
          $s_{i^*}^b$ &   & $\overline{\alpha}_{i^*j}$     &  \\
          $\vdots$ &  & \vdots &  \\
          \hline
          $\vdots$ &  & \vdots & 
          \end{tabular}
    \end{footnotesize}
      \end{center}
    
\begin{proof}[Proof of Lemma \ref*{Agreement lemma} (Part 1)]
Let  $\alpha \in \Delta(\Theta \times S^b \times S^s)$ be an efficient information structure. Since $\alpha$ is efficient, fix a direct mechanism $\left(M, q, t \right)$ and a truthful-revelation Nash equilibrium with on-path signal choices $\left( \sigma^b, \sigma^s \right)$ that induce $\alpha$ together with the payoff-relevant state $\mathbf{\Theta}$. Suppose for a contradiction that there is a signal realization $j \in S^s_\Xi$ and a pair of signal realizations $i, i^* \in S^b_\Xi$ such that $\underline{\pi}_i^b < \underline{\pi}_{i^*}^b$, $\underline{\alpha}_{i^*j} > 0$ and $\overline{\alpha}_{ij} > 0$. Define the sets $\hat{\mathcal{I}} \equiv \{ i' \in S^b_\Xi \mid (\underline{\pi}_{i'}^b, \overline{\pi}_{i'}^b ) = (\underline{\pi}_i^b, \overline{\pi}_i^b ) \}$ and $\mathcal{I}^* \equiv \{ i' \in S^b_\Xi \mid (\underline{\pi}_{i'}^b, \overline{\pi}_{i'}^b ) = (\underline{\pi}_{i^*}^b, \overline{\pi}_{i^*}^b ) \}$. Since $\underline{\pi}_i^b < \underline{\pi}_{i^*}^b$, we have $\min \mathcal{I}^* > \max \hat{\mathcal{I}}$.

 Now, consider $\alpha_{\epsilon} \in \Delta(\Theta \times S^b \times S^s)$, a perturbation of the information structure $\alpha$ that shifts a small probability mass $\epsilon > 0$ from the cell $(\underline{\theta}, s_{i^*}^b, s_j^s)$ to the cell $(\underline{\theta}, s_{i}^b, s_j^s)$, and shifts the same mass from the cell $(\overline{\theta}, s_{i}^b, s_j^s)$ to the cell $(\overline{\theta}, s_{i^*}^b, s_j^s)$, leaving the rest of the information structure unchanged. The perturbation is illustrated as follows:
  \begin{center}
    \begin{footnotesize}
          \begin{tabular}{c|c c c  }
           $\underline{\theta} \in \Xi$    & $\dots$   &  $s_j^s$    &  $\dots$        \\ \hline
          $\vdots$ &  &  \vdots &  \\
          \hline
          $\vdots$ &  & \vdots &  \\  
          $s_i^b$  &  &  $\underline{\alpha}_{ij} + \epsilon$ &   \\
          $\vdots$ &  & \vdots & \\
          \hline
          $\vdots$ &  & \vdots &  \\
          \hline
          $\vdots$ &  & \vdots &  \\
          $s_{i^*}^b$ &   & {\color{magenta} $\underline{\alpha}_{i^*j} - \epsilon$ }     &  \\
          $\vdots$ &  & \vdots &  \\
          \hline
          $\vdots$ &  & \vdots & 
          \end{tabular}
          \quad
          \begin{tabular}{c|c c c }
           $\overline{\theta} \in \Xi$    & $\dots$   &  $s_j^s$    &  $\dots$          \\ \hline
          $\vdots$ &  &  \vdots &   \\
          \hline
          $\vdots$ &  & \vdots &   \\  
          $s_i^b$  &  & {\color{blue} $\overline{\alpha}_{ij} - \epsilon$ } &   \\
          $\vdots$ &  & \vdots & \\
          \hline
          $\vdots$ &  & \vdots &  \\
          \hline
          $\vdots$ &  & \vdots &  \\
          $s_{i^*}^b$ &   & $\overline{\alpha}_{i^*j} + \epsilon$     &  \\
          $\vdots$ &  & \vdots &  \\
          \hline
          $\vdots$ &  & \vdots & 
          \end{tabular}
          \quad
          \begin{tabular}{c|c c c }
         $\theta \notin \Xi$    & $\dots$   &  $s_j^s$    &  $\dots$          \\ \hline
          $\vdots$ &  &  \vdots &   \\
          \hline
          $\vdots$ &  & \vdots &   \\  
          $s_i^b$  &  &  $\alpha_{ij}(\theta)$ &   \\
          $\vdots$ &  & \vdots & \\
          \hline
          $\vdots$ &  & \vdots &  \\
          \hline
          $\vdots$ &  & \vdots &  \\
          $s_{i^*}^b$ &   & $\alpha_{i^*j}(\theta)$     &  \\
          $\vdots$ &  & \vdots &  \\
          \hline
          $\vdots$ &  & \vdots & 
          \end{tabular}
    \end{footnotesize}
      \end{center}

\begin{claim}

  \label{claim: perturbation by unilateral deviation}

 Since $\marg_{\Theta \times S^s} \alpha = \marg_{\Theta \times S^s} \alpha_{\epsilon}$, there exists a signal $\sigma_{\epsilon}^b \in \Sigma^b$ for the buyer that induces $\alpha_{\epsilon}$ together with $\sigma^s$ and the payoff-relevant state $\mathbf{\Theta}$, thus $\alpha_{\epsilon}$ can be induced by a unilateral deviation of the buyer to another signal.
\end{claim}

\begin{claim}

  \label{claim: strategic posteriors unchanged by perturbation}

  Let $\zeta^b \in \Delta \Delta(S^s)$ be the distribution of strategic posteriors induced by $\sigma^b$ given $\sigma^s$ and $\zeta_{\epsilon}^b \in \Delta \Delta(S^s)$ be the distribution of strategic posteriors induced by $\sigma_{\epsilon}^b$ given $\sigma^s$. We then have $\zeta^b = \zeta_{\epsilon}^b$ since $\marg_{S^b \times S^s} \alpha = \marg_{S^b \times S^s} \alpha_{\epsilon}$.

\end{claim}

\begin{claim}
  \label{claim: pooled posteriors unchanged by perturbation}

  Let $\psi^b \in \Delta \Delta\left((\Theta \setminus \Xi) \cup \{ \xi \}\right)$ be the distribution of pooled payoff-posteriors  induced by $\sigma^b$ and $\psi_{\epsilon}^b \in \Delta \Delta\left((\Theta \setminus \Xi) \cup \{ \xi \}\right)$ be the distribution of pooled payoff-posteriors induced by $\sigma_{\epsilon}^b$. We have $\psi^b = \psi_{\epsilon}^b$ since 
  \begin{equation*}
  \alpha(\Xi \times \{s_i^b\} \times \{s_j^s\}) = \alpha_{\epsilon}(\Xi \times \{s_i^b\} \times \{s_j^s\}) \quad  \textnormal{for all $i \in S^b$, $j \in S^s$}.
  \end{equation*}
\end{claim}

\begin{claim}

  \label{claim: mean-preserving spread by perturbation}

  Let $\phi^b \in \Delta \Delta(\Xi)$ be the distribution of conditional payoff-posteriors induced by $\sigma^b$ and $\phi_{\epsilon}^b \in \Delta \Delta(\Xi)$ be the distribution of conditional payoff-posteriors induced by $\sigma_{\epsilon}^b$, conditional on the true state being in $\Xi$. We have $\phi^b \in \textnormal{SMPS}(\phi_{\epsilon}^b)$.

\end{claim}
\begin{proof}[Proof of Claim \ref*{claim: mean-preserving spread by perturbation}]

 Let $Z$ be the random conditional payoff-posterior on $\Xi$ induced by $\sigma^b$ and $Z_{\epsilon}$ be the random conditional payoff-posterior on $\Xi$ induced by $\sigma_{\epsilon}^b$. By definition, $Z \sim \phi^b$ and $Z_{\epsilon} \sim \phi_{\epsilon}^b$. To ease notation, let $p_{\hat{\mathcal{I}}} \equiv \sum_{i' \in \hat{\mathcal{I}}} \sum_{j' \in S^s} (\underline{\alpha}_{i'j'} + \overline{\alpha}_{i'j'})$ and $p_{\mathcal{I}^*} \equiv \sum_{i' \in \mathcal{I}^*} \sum_{j' \in S^s} (\underline{\alpha}_{i'j'} + \overline{\alpha}_{i'j'})$; and let $p_i \equiv  \sum_{j' \in S^s} (\underline{\alpha}_{ij'} + \overline{\alpha}_{ij'})$ and $p_{i^*} \equiv \sum_{j' \in S^s} (\underline{\alpha}_{i^*j'} + \overline{\alpha}_{i^*j'})$. Observe that we can choose a small enough $\epsilon >0 $ so that $\alpha_\epsilon$ is well-defined, $\PP[Z=z] = \PP[Z_{\epsilon} = z]$ for all $z \notin \mathcal{Z}$, where $\mathcal{Z}$ is defined as:
\begin{equation*}
\mathcal{Z} \equiv \left\{ \left(\underline{\pi}_i^b, \ \overline{\pi}_i^b\right), \left(\underline{\pi}_i^b + \frac{\epsilon}{p_i}, \ \overline{\pi}_i^b - \frac{\epsilon}{p_i}\right),  \left(\underline{\pi}_{i^*}^b - \frac{\epsilon}{p_{i^*}},  \ \overline{\pi}_{i^*}^b + \frac{\epsilon}{p_{i^*}}\right), \left(\underline{\pi}_{i^*}^b, \ \overline{\pi}_{i^*}^b\right) \right\},
\end{equation*}
and the two new posteriors in $\mathcal{Z}$ do not coincide with one another or any in $\textnormal{supp}(\phi^b)$.

For $z \in \mathcal{Z}$ and the chosen small enough $\epsilon$, we have the following probabilities:
\begin{small}
\begin{center}
    \begin{tabular}{c|c c c c }
     $z$    &  $\left(\underline{\pi}_i^b, \ \overline{\pi}_i^b\right)$   &  $\left(\underline{\pi}_i^b + \frac{\epsilon}{p_i}, \ \overline{\pi}_i^b - \frac{\epsilon}{p_i}\right)$    &  $\left(\underline{\pi}_{i^*}^b - \frac{\epsilon}{p_{i^*}},  \ \overline{\pi}_{i^*}^b + \frac{\epsilon}{p_{i^*}}\right)$   &  $\left(\underline{\pi}_{i^*}^b, \ \overline{\pi}_{i^*}^b\right)$        \\ \hline
    $\PP[Z=z]$ &  $\frac{p_{\hat{\mathcal{I}}}}{\mu_0(\Xi)}$   &  $0$   &  $0$   &  $\frac{p_{\mathcal{I}^*}}{\mu_0(\Xi)}$      \\ 
    $\PP[Z_{\epsilon}=z]$ &  $\frac{p_{\hat{\mathcal{I}}} - p_i}{\mu_0(\Xi)}$   &  $\frac{p_i}{\mu_0(\Xi)}$   &  $\frac{p_{i^*}}{\mu_0(\Xi)}$   &  $\frac{p_{\mathcal{I}^*} - p_{i^*}}{\mu_0(\Xi)}$      \\ 
    \end{tabular}
  \end{center}
\end{small}  

We clearly have $\phi^b \neq \phi_{\epsilon}^b$. To show that $\phi^b \in \textnormal{SMPS}(\phi_{\epsilon}^b)$, it therefore suffices to present a joint distribution of $Z$ and $Z_{\epsilon}$ such that $\E[Z | Z_{\epsilon}] = Z_{\epsilon}$. We will present such a joint distribution by specifying the conditional probabilities $\PP[Z=z | Z_{\epsilon} = z_{\epsilon}]$. Naturally, for $z_{\epsilon} \notin \mathcal{Z}$ we set $\PP[Z=z | Z_{\epsilon} = z_{\epsilon}] =  1 $ if and only if $z = z_{\epsilon}$. For $z_{\epsilon} \in \mathcal{Z}$ and the chosen small enough $\epsilon$, we set the conditional probabilities as follows:
\begin{footnotesize}
\begin{center}
    \begin{tabular}{r|c c c c }
       &  $\PP[ Z =  (\underline{\pi}_{i}^b, \ \overline{\pi}_{i}^b ) \mid Z_{\epsilon} = z_{\epsilon} ]$     &  $\PP[ Z = (\underline{\pi}_{i^*}^b, \ \overline{\pi}_{i^*}^b ) \mid Z_{\epsilon} = z_{\epsilon}] $        \\ \hline
    $z_{\epsilon} = \left(\underline{\pi}_i^b, \overline{\pi}_i^b\right) $ &  $1$   &  $0$       \\
    $z_{\epsilon} = \left(\underline{\pi}_i^b + \frac{\epsilon}{p_i}, \overline{\pi}_i^b - \frac{\epsilon}{p_i}\right)$ &  $1- \frac{\epsilon}{(\overline{\pi}_i^b - \overline{\pi}_{i^*}^b)p_i}$   &  $\frac{\epsilon}{(\overline{\pi}_i^b - \overline{\pi}_{i^*}^b)p_i}$    &        \\
    $z_{\epsilon} = \left(\underline{\pi}_{i^*}^b - \frac{\epsilon}{p_{i^*}},  \overline{\pi}_{i^*}^b + \frac{\epsilon}{p_{i^*}}\right)$ &  $ \frac{\epsilon}{(\overline{\pi}_i^b - \overline{\pi}_{i^*}^b)p_{i^*}}$    &  $1- \frac{\epsilon}{(\overline{\pi}_i^b - \overline{\pi}_{i^*}^b)p_{i^*}} $         \\
    $z_{\epsilon} = \left(\underline{\pi}_{i^*}^b, \overline{\pi}_{i^*}^b\right)$ &  $0$  & $1$      \\
    \end{tabular}
  \end{center}
\end{footnotesize}
It is straightforward to verify that the conditional probabilities all lie in $[0,1]$, that $\PP[Z = z] = \sum_{z_{\epsilon}} \PP[Z = z | Z_{\epsilon} = z_{\epsilon}] \PP[Z_{\epsilon} = z_{\epsilon}]$ for all $z$, and that $\E[Z | Z_{\epsilon}] = Z_{\epsilon}$.
\end{proof}

The buyer can always choose a finite cost signal against any signal of the seller, hence we must have $c^b(\sigma^b, \sigma^s)< + \infty$ in equilibrium. Claims \ref{claim: perturbation by unilateral deviation}, \ref{claim: strategic posteriors unchanged by perturbation}, \ref{claim: pooled posteriors unchanged by perturbation}, and \ref{claim: mean-preserving spread by perturbation}  together imply that $\sigma^b \succ \sigma^b_\epsilon \mid \sigma^s$ and therefore $c^b(\sigma_{\epsilon}^b, \sigma^s) < c^b(\sigma^b, \sigma^s)<+\infty$. Moreover, the gross payoff of the buyer under both information structures is the same due to efficiency and the fact that $\textnormal{marg}_{S^b \times S^s} \alpha = \textnormal{marg}_{S^b \times S^s} \alpha_{\epsilon}$. Indeed, we have:
\begin{small}
\begin{align*}
    \underbrace{\sum_{\theta \in \Theta} \mu_0(\theta)u^b(\theta) - \sum_{i \in S^b} \sum_{j \in S^s} t^b_{ij} \left(\sum_{\theta \in \Theta} \alpha_{ij}(\theta) \right)}_{\text{Gross payoff under } \alpha} = \underbrace{\sum_{\theta \in \Theta} \mu_0(\theta)u^b(\theta) - \sum_{i \in S^b} \sum_{j \in S^s} t^b_{ij} \left(\sum_{\theta \in \Theta} \alpha_{\epsilon, ij}(\theta) \right)}_{\text{Gross payoff under } \alpha_{\epsilon}}.
\end{align*}
\end{small}

Hence, choosing $\sigma_{\epsilon}^b$ along with truthful reporting is a profitable unilateral deviation for the buyer, contradicting the fact that $\sigma^b$ is chosen in a truthful-revelation Nash equilibrium of the direct mechanism $\left(M, q, t \right)$. 
\end{proof}

 For any $j \in S^s_{\Xi}$ such that $\underline{\pi}_j^s>0$ define $i^*(j) \equiv \max \{ i \in S^b_\Xi \mid \underline{\alpha}_{ij} > 0 \}$ and $\mathcal{I}^*(j) \equiv \{ i \in S_\Xi^b \mid (\underline{\pi}_i^b,  \overline{\pi}_i^b) = (\underline{\pi}_{i^*(j)}^b, \overline{\pi}_{i^*(j)}^b) \}$, for the remaining $j \in S^s_{\Xi}$ let $\mathcal{I}^*(j) \equiv \emptyset$. Likewise, for any $i \in S^b_\Xi$ such that $\underline{\pi}_i^b>0$ define $j^*(i) \equiv \max \{ j \in S^s_{\Xi} \mid \underline{\alpha}_{ij} > 0 \}$ and $\mathcal{J}^*(i) \equiv \{ j \in S^s_{\Xi} \mid (\underline{\pi}_j^s,  \overline{\pi}_j^s) = (\underline{\pi}_{j^*(i)}^s, \overline{\pi}_{j^*(i)}^s) \}$, for the remaining $i \in S^b_\Xi$ let $\mathcal{J}^*(i) \equiv \emptyset$. The following two lemmas follow immediately from \hyperref[Agreement lemma]{Lemma \ref*{Agreement lemma}}:
\begin{lemma} \label{existence of set I* lemma}
For all $j \in S^s_{\Xi}$ either $\mathcal{I}^*(j) = \emptyset$ or
\begin{enumerate*}
\item $\underline{\alpha}_{ij} = 0$ for all $i > \max \mathcal{I}^*(j) \equiv \overline{i}^*(j)$,
\item $\overline{\alpha}_{ij} = 0$ for all $i < \min \mathcal{I}^*(j) \equiv \underline{i}^*(j)$.
\end{enumerate*}
\end{lemma}
\begin{lemma} \label{existence of set J* lemma}
For all $i \in S^b_\Xi$ either $\mathcal{J}^*(i) = \emptyset$ or
\begin{enumerate*}
\item $\underline{\alpha}_{ij} = 0$ for all $j > \max \mathcal{J}^*(i) \equiv \overline{j}^*(i)$,
\item $\overline{\alpha}_{ij} = 0$ for all $j < \min \mathcal{J}^*(i) \equiv \underline{j}^*(i)$.
\end{enumerate*}
\end{lemma}

We proceed in the inductive manner. Define $\hat{\mathcal{I}}_1 \equiv \{i \in S_{\Xi}^b \mid (\underline{\pi}_i^b, \overline{\pi}_i^b) = (\underline{\pi}_1^b, \overline{\pi}_1^b) \}$ and $\hat{\mathcal{J}}_1 \equiv \{j \in S_{\Xi}^s \mid (\underline{\pi}_j^s, \overline{\pi}_j^s) = (\underline{\pi}_1^s, \overline{\pi}_1^s) \}$. The next lemma establishes the base case:

\begin{lemma}[\textbf{Base case of the induction}]

\label{perfect correlation appendix: base case of the induction lemma}

\hspace{1cm}

\begin{enumerate*}
\item For all $i \in \hat{\mathcal{I}}_1$ and $j \in S^s_{\Xi} \setminus \hat{\mathcal{J}}_1$, we have $\underline{\alpha}_{ij} = \overline{\alpha}_{ij}=0$.
\item For all $j \in \hat{\mathcal{J}}_1$ and $i \in S^b_{\Xi} \setminus \hat{\mathcal{I}}_1$,  we have $\underline{\alpha}_{ij} = \overline{\alpha}_{ij}=0$.
\end{enumerate*}
\end{lemma}

Under our ordering, \hyperref[perfect correlation appendix: base case of the induction lemma]{Lemma \ref*{perfect correlation appendix: base case of the induction lemma}} claims that $\alpha$ is of the 
following form:
\begin{center}
\begin{scriptsize}
\begin{tabular} {c|c c c | c c c  | c}
         $\underline{\theta} \in \Xi$ &  $s_1^s$   &  $\dots$   &  $s_{\overline{\hat{j}}}^s$  &  $s_{\overline{\hat{j}}+1 }^s$ &  $\dots$  & $s_J^s$   &     \\ \hline
         $s_1^b$    &  $\underline{\alpha}_{11}$ & $\dots$ &  $\underline{\alpha}_{1 \overline{\hat{j}}}$ & ${\color{magenta}0}$ &   $\dots$  &  ${\color{magenta}0}$ & 0  \\
         $\vdots$    &   $\vdots$  & $\ddots$ & $\vdots$ & $\vdots$ & $\ddots$  &  $\vdots$  & $\vdots$   \\
         $s_{\overline{\hat{i}}}^b$    &  $\underline{\alpha}_{\overline{\hat{i}}1}$  & $\dots$ & $\underline{\alpha}_{ \overline{\hat{i}}, \overline{\hat{j}}} $ &   ${\color{magenta}0}$ &  $\dots$  & ${\color{magenta}0}$  & $0$  \\
          \hline
          $s_{ \overline{\hat{i}} + 1 }^b$    & ${\color{magenta}0}$     & $\dots$     &  ${\color{magenta}0}$ &    & & &  $0$  \\
          $ \vdots $  & $\vdots$  &  $\ddots$ &  $\vdots$  &   & & &  $\vdots$   \\ 
          $s_{I}^b$   & ${\color{magenta}0}$    & $\dots$      & ${\color{magenta}0}$  & & & &  $0$   \\ 
          \hline
                      & $0$    & $\dots$      & $0$  &  $0$ &  $\dots$ &  $0$ & $0$ \\
  \end{tabular}
  \quad
  \begin{tabular} {c|c c c | c c c | c }
         $\overline{\theta} \in \Xi$ &  $s_1^s$   &  $\dots$   &  $s_{\overline{\hat{j}}}^s$  &  $s_{\overline{\hat{j}}+1 }^s$ &  $\dots$  & $s_J^s$    &    \\ \hline
         $s_1^b$    &  $\overline{\alpha}_{11}$ & $\dots$ &  $\overline{\alpha}_{1 \overline{\hat{j}}}$ & ${\color{magenta}0}$ &   $\dots$  &  ${\color{magenta}0}$  & $0$ \\
         $\vdots$    &   $\vdots$  & $\ddots$ & $\vdots$ & $\vdots$ & $\ddots$  &  $\vdots$  & $\vdots$  \\
         $s_{\overline{\hat{i}}}^b$    &  $\overline{\alpha}_{\overline{\hat{i}}1}$  & $\dots$ & $\overline{\alpha}_{ \overline{\hat{i}}, \overline{\hat{j}}} $ &   ${\color{magenta}0}$ &  $\dots$  & ${\color{magenta}0}$   & $0$ \\
          \hline
          $s_{ \overline{\hat{i}} + 1 }^b$    & ${\color{magenta}0}$     & $\dots$     &  ${\color{magenta}0}$ &   & & &  $0$   \\
          $ \vdots $  & $\vdots$  &  $\ddots$ &  $\vdots$  &  & & &  $\vdots$     \\ 
          $s_{I}^b$   & ${\color{magenta}0}$    & $\dots$      & ${\color{magenta}0}$  &  & & &  $0$  \\
          \hline
                      & $0$    & $\dots$      & $0$  &  $0$ &  $\dots$ &  $0$ & $0$ \\
  \end{tabular}
  \end{scriptsize}
  \end{center}
  where $\overline{\hat{i}} \equiv \max \hat{\mathcal{I}}_1$ and $\overline{\hat{j}} \equiv \max \hat{\mathcal{J}}_1$.

\begin{proof}[Proof of Lemma \ref*{perfect correlation appendix: base case of the induction lemma}]

We first establish that if one party rules out a state completely at its most pessimistic conditional posterior, then the other party must also rule out that state completely at its most pessimistic conditional posterior. 

\begin{claim}

  \label{claim: one party rules out then other party rules out}
 
  $(\underline{\pi}_1^b , \overline{\pi}_1^b) = (0, 1) \Leftrightarrow (\underline{\pi}_1^s , \overline{\pi}_1^s) = (0, 1)$

\end{claim}
\begin{proof}[Proof of Claim \ref*{claim: one party rules out then other party rules out}]

  We only prove the ``$\Rightarrow$"-direction as the proof for the ``$\Leftarrow$"-direction is analogous. Suppose for a contradiction that $(\underline{\pi}_1^b , \overline{\pi}_1^b) = (0, 1)$ and $(\underline{\pi}_1^s , \overline{\pi}_1^s) \neq (0, 1)$. From $\underline{\pi}_1^b = 0$, we get $\underline{\alpha}_{ij} = 0$ for all $(i, j) \in \hat{\mathcal{I}}_1 \times S^s$. Observe that  $S^b_{\Xi} \setminus \hat{\mathcal{I}}_1 \neq \emptyset$ since otherwise we would have $\underline{\alpha}_{ij} = 0$ for all $(i, j) \in S^b \times S^s$, which would contradict Bayes-plausibility of $\alpha$. From the ordering convention, we get $0 < \underline{\pi}_1^s \leq \underline{\pi}_j^s $ for all $j \in S^s_\Xi$, hence for any $j \in S^s_\Xi$ there exists $i \in S^b_{\Xi} \setminus \hat{\mathcal{I}}_1$ such that $\underline{\alpha}_{ij} > 0$, which implies $i^*(j) = \max \{ i \in S_{\Xi}^b \mid \underline{\alpha}_{ij} > 0 \} \notin \hat{\mathcal{I}}_1$ for all $j \in S^s_{\Xi}$, and thus $\min \mathcal{I}^*(j) > \max \hat{\mathcal{I}}_1$ for all $j \in S^s_{\Xi}$. \hyperref[existence of set I* lemma]{Lemma \ref*{existence of set I* lemma}} then implies $\overline{\alpha}_{ij} = 0$ for all $i \in \hat{\mathcal{I}}_1$ and $j \in S^s_{\Xi}$.
  \begin{center}
\begin{footnotesize}
\begin{tabular} {c|c c c | c c c | c }
          $\underline{\theta} \in \Xi$ &  $s_1^s$   &  $\dots$   &  $s_{\overline{\hat{j}}}^s$  &  $s_{\overline{\hat{j}}+1 }^s$ &  $\dots$  & $s_J^s$    &     \\ \hline
         $s_1^b$    &  $0$ & $\dots$ &  $0$ & $0$ &   $\dots$  &  $0$  & $0$ \\
         $\vdots$    &   $\vdots$  & $\ddots$ & $\vdots$ & $\vdots$ & $\ddots$  &  $\vdots$  & $\vdots$   \\
         $s_{\overline{\hat{i}}}^b$    &  $0$  & $\dots$ & $0$ &   $0$ &  $\dots$  & $0$  & $0$  \\
          \hline
          $s_{ \overline{\hat{i}} + 1 }^b$    &      &    &   &  & & &  $0$  \\
          $ \vdots $  &      &    &   &  & & &  $\vdots$     \\ 
          $s_{I}^b$  &      &    &   &  & & &  $0$    \\
          \hline
                     &  $0$ & $\dots$ &  $0$ & $0$ &   $\dots$  &  $0$  & $0$ \\
  \end{tabular}
  \quad
  \begin{tabular} {c|c c c | c c c | c }
         $\overline{\theta} \in \Xi$ &  $s_1^s$   &  $\dots$   &  $s_{\overline{\hat{j}}}^s$  &  $s_{\overline{\hat{j}}+1 }^s$ &  $\dots$  & $s_J^s$    &    \\ \hline
         $s_1^b$    &  $0$ & $\dots$ &  $0$ & $0$ &   $\dots$  &  $0$ & $0$ \\
         $\vdots$    &   $\vdots$  & $\ddots$ & $\vdots$ & $\vdots$ & $\ddots$  &  $\vdots$ & $\vdots$    \\
         $s_{\overline{\hat{i}}}^b$    &  $0$  & $\dots$ & $0$ &   $0$ &  $\dots$  & $0$ & $0$   \\
          \hline
          $s_{ \overline{\hat{i}} + 1 }^b$    &      &    &   &  & & &  $0$    \\
          $ \vdots $   &      &    &   &  & & &  $\vdots$    \\ 
          $s_{I}^b$    &      &    &   &  & & &  $0$   \\
          \hline
          &  $0$ & $\dots$ &  $0$ & $0$ &   $\dots$  &  $0$  & $0$ \\
  \end{tabular}
  \end{footnotesize}
  \end{center}
  which implies that none of the signal realizations in $\hat{\mathcal{I}}_1$ has positive mass, which contradicts the fact that they induce a well-defined conditional posterior on $\Xi$. 
\end{proof}

\hyperref[claim: one party rules out then other party rules out]{Claim \ref*{claim: one party rules out then other party rules out}} therefore allows us to consider the following two cases only.

\begin{case}[\textbf{1}]
$(\underline{\pi}_1^b , \overline{\pi}_1^b) = (\underline{\pi}_1^s , \overline{\pi}_1^s) = (0, 1)$.
\end{case}
\begin{proof}[Proof of Case (1)] 

  We must have $\underline{\alpha}_{ij} = 0$ for all $(i, j) \in \hat{\mathcal{I}}_1 \times S^s$ and all $(i, j) \in S^b \times \hat{\mathcal{J}}_1$. Also, $S^b_\Xi \setminus \hat{\mathcal{I}}_1 \neq \emptyset$ and $S^s_\Xi \setminus \hat{\mathcal{J}}_1 \neq \emptyset$ since $\alpha$ could not be Bayes-plausible otherwise.
    \begin{center}
\begin{footnotesize}
\begin{tabular} {c|c c c | c c c | c}
         $\underline{\theta} \in \Xi$ &  $s_1^s$   &  $\dots$   &  $s_{\overline{\hat{j}}}^s$  &  $s_{\overline{\hat{j}}+1 }^s$ &  $\dots$  & $s_J^s$  &      \\ \hline
         $s_1^b$    &  $0$ & $\dots$ &  $0$ & $0$ &   $\dots$  &  $0$ & $0$\\
         $\vdots$    &   $\vdots$  & $\ddots        $ & $\vdots$ & $\vdots$ & $\ddots$  &  $\vdots$  & $\vdots$  \\
         $s_{\overline{\hat{i}}}^b$    &  $0$  & $\dots$ & $0$ &   $0$ &  $\dots$  & $0$ & $0$   \\
          \hline
          $s_{ \overline{\hat{i}} + 1 }^b$    & $0$     & $\dots$     &  $0$ &   & & & $0$   \\
          $ \vdots $  & $\vdots$  &  $\ddots$ &  $\vdots$  &   & & & $\vdots$     \\ 
          $s_{I}^b$   & $0$    & $\dots$      & $0$  &   & & & $0$   \\
          \hline
                    & $0$    & $\dots$      & $0$  & $0$  & $\dots$ & $0$ & $0$   \\
  \end{tabular}
  \quad
  \begin{tabular} {c|c c c | c c c  | c}
         $\overline{\theta} \in \Xi$ &  $s_1^s$   &  $\dots$   &  $s_{\overline{\hat{j}}}^s$  &  $s_{\overline{\hat{j}}+1 }^s$ &  $\dots$  & $s_J^s$    &   \\ \hline
         $s_1^b$    &  $\overline{\alpha}_{11}$ & $\dots$ &  $\overline{\alpha}_{1 \overline{\hat{j}}}$ & & & & $0$  \\
         $\vdots$    &   $\vdots$  & $\ddots$ & $\vdots$ & & & & $\vdots$     \\
         $s_{\overline{\hat{i}}}^b$    &  $\overline{\alpha}_{\overline{\hat{i}}1}$  & $\dots$ & $\overline{\alpha}_{ \overline{\hat{i}}, \overline{\hat{j}}} $ & & & & $0$    \\
          \hline
          $s_{ \overline{\hat{i}} + 1 }^b$    & $0$     & $\dots$     &  $0$ &   & & & $0$   \\
          $ \vdots $  & $\vdots$  &  $\ddots$ &  $\vdots$  &   & & & $\vdots$     \\ 
          $s_{I}^b$   & $0$    & $\dots$      & $0$  &   & & & $0$   \\
          \hline
                    & $0$    & $\dots$      & $0$  & $0$  & $\dots$ & $0$ & $0$   \\
  \end{tabular}
  \end{footnotesize}
  \end{center}

  Let us establish that $\overline{\alpha}_{ij} = 0$ for all $(i, j)$ such that $i \in \hat{\mathcal{I}}_1$ and $j \in S^s_\Xi \setminus \hat{\mathcal{J}}_1$. Suppose for a contradiction that there is $(i, j)$ such that $i \in \hat{\mathcal{I}}_1$, $j \in S^s_\Xi \setminus \hat{\mathcal{J}}_1$ and $\overline{\alpha}_{ij} > 0$, i.e. 
  \begin{center}
  \begin{scriptsize}
\begin{tabular} {c|c c c | c c c  | c }
         $\underline{\theta} \in \Xi$ &  $s_1^s$   &  $\dots$   &  $s_{\overline{\hat{j}} }^s$  & $\dots$ & $s_{j}^s$ &  $\dots$  &    \\ \hline
         $\vdots$    &   $\vdots$  & $\ddots$ &  $\vdots$ & & $\vdots$ & & $\vdots$  \\
         $s_i^b$    &  $0$ & $\dots$ &  $0$ & & $0$ &  & $0$   \\
         $\vdots$    &   $\vdots$  & $\ddots$ &  $\vdots$ & & $\vdots$ &  & $\vdots$   \\
          \hline
          $s_{ \overline{\hat{i}} + 1 }^b$    & $0$     & $\dots$     &  $0$ &  & & & $0$   \\
          $ \vdots $  & $\vdots$  &  $\ddots$ &  $\vdots$  & & & & $\vdots$       \\ 
          $s_{I}^b$   & $0$    & $\dots$      & $0$  & & & & $0$   \\
          \hline
                      & $0$    & $\dots$      & $0$  & $\dots$  & $0$ & $\dots$ & $0$   \\
  \end{tabular}
  \qquad
  \begin{tabular} {c|c c c | c c c | c }
         $\overline{\theta} \in \Xi$ &  $s_1^s$   &  $\dots$   &  $s_{\overline{\hat{j}} }^s$  & $\dots$ & $s_j^s$ &  $\dots$   &   \\ \hline
         $\vdots$    &   $\vdots$  & $\ddots$ &  $\vdots$ & & $\vdots$ & & $\vdots$   \\
         $s_i^b$    &  $\overline{\alpha}_{i1}$ & $\dots$ &  $\overline{\alpha}_{i, \overline{\hat{j}}}$ & & ${\color{blue}\overline{\alpha}_{ij}>0}$ &  & $0$   \\
         $\vdots$    &   $\vdots$  & $\ddots$ &  $\vdots$ & & $\vdots$ &  & $\vdots$   \\
          \hline
          $s_{ \overline{\hat{i}} + 1 }^b$    &      &      &  &  & & & $0$    \\
          $ \vdots $  &      &      &  &  & & & $\vdots$    \\ 
          $s_{I}^b$   &      &      &  &  & & & $0$    \\
          \hline
                      & $0$    & $\dots$      & $0$  & $\dots$  & $0$ & $\dots$ & $0$   \\
  \end{tabular}
  \end{scriptsize}
  \end{center}

  From the ordering of the conditional posteriors, we have $\underline{\pi}_j^s > \underline{\pi}_1^s = 0$ since $j \in S_\Xi^s \setminus\hat{\mathcal{J}}_1$. Thus, there must be $i^* \in S^b_\Xi \setminus \hat{\mathcal{I}}_1$ such that $\underline{\alpha}_{i^*j} > 0$, i.e. $\alpha$ is of the form:
     \begin{center}
  \begin{scriptsize}
\begin{tabular} {c|c c c | c c c | c }
         $\underline{\theta} \in \Xi$ &  $s_1^s$   &  $\dots$   &  $s_{\overline{\hat{j}} }^s$  & $\dots$ & $s_{j}^s$ &  $\dots$     \\ \hline
         $\vdots$    &   $\vdots$  & $\ddots$ &  $\vdots$ & & $\vdots$ &  & $\vdots$  \\
         $s_i^b$    &  $0$ & $\dots$ &  $0$ & & $0$ &  & $0$   \\
         $\vdots$    &   $\vdots$  & $\ddots$ &  $\vdots$ & & $\vdots$ &  & $\vdots$  \\
          \hline
          $ \vdots $  & $\vdots$  &  $\ddots$ &  $\vdots$  &  & & & $\vdots$    \\
          $s_{ i^* }^b$    & $0$     & $\dots$     &  $0$ & & $\color{magenta}\underline{\alpha}_{i^* j} > 0$ &  & $0$   \\
          $ \vdots $  & $\vdots$  &  $\ddots$ &  $\vdots$  &  & & & $\vdots$    \\ 
          \hline
                      & $0$    & $\dots$      & $0$  & $\dots$  & $0$ & $\dots$ & $0$   \\
          
  \end{tabular}
  \quad
  \begin{tabular} {c|c c c | c c c | c }
         $\overline{\theta} \in \Xi$ &  $s_1^s$   &  $\dots$   &  $s_{\overline{\hat{j}} }^s$  & $\dots$ & $s_j^s$ &  $\dots$     \\ \hline
         $\vdots$    &   $\vdots$  & $\ddots$ &  $\vdots$ & & $\vdots$ &  & $\vdots$  \\
         $s_i^b$    &  $\overline{\alpha}_{i1}$ & $\dots$ &  $\overline{\alpha}_{i, \overline{\hat{j}}}$ & & ${\color{blue}\overline{\alpha}_{ij}>0}$ & & $0$    \\
         $\vdots$    &   $\vdots$  & $\ddots$ &  $\vdots$ & & $\vdots$ & & $\vdots$    \\
          \hline
          $ \vdots $  &   &  &   &   & & & $\vdots$   \\ 
          $s_{ i^* }^b$    &   &  &   &   & & & $0$    \\
          $ \vdots $ &   &  &   &   & & & $\vdots$     \\     
           \hline
                      & $0$    & $\dots$      & $0$  & $\dots$  & $0$ & $\dots$ & $0$   \\
  \end{tabular}
  \end{scriptsize}
  \end{center}

  By the ordering convention, we have $\underline{\pi}_{i^*}^b > \underline{\pi}_1^b$ since $i^* \in S_\Xi^b \setminus \hat{\mathcal{I}}_1$. We thus have found $j \in S^s_{\Xi}$ and $i, i^* \in S^b_{\Xi}$ such that $\underline{\alpha}_{i^* j} > 0$ and $\overline{\alpha}_{ij} > 0$ with $\underline{\pi}_{i^*}^b > \underline{\pi}_i^b$, contradicting \hyperref[Agreement lemma]{Lemma \ref*{Agreement lemma}}. The proof of $\overline{\alpha}_{ij} = 0$ for all $i \in S_\Xi^b \setminus \hat{\mathcal{I}}_1$ and $j \in \hat{\mathcal{J}}_1$ is analogous. 
\end{proof}

\begin{case}[\textbf{2}]
$(\underline{\pi}_1^b , \overline{\pi}_1^b) \neq (0, 1)$ and $(\underline{\pi}_1^s , \overline{\pi}_1^s) \neq (0, 1)$.
\end{case}
\begin{proof}[Proof of Case (2)]  
  In this case, we have $\underline{\pi}_i^b \geq \underline{\pi}_1^b > 0$ for all $i \in S^b_\Xi$ and $\underline{\pi}_j^s \geq \underline{\pi}_1^s > 0$ for all $j \in S^s_\Xi$, thus $\mathcal{I}^*(j) \neq \emptyset$ for all $j \in S^s_\Xi$ and $\mathcal{J}^*(i) \neq \emptyset$ for all $i \in S^b_\Xi$. Define the sets $\tilde{\mathcal{I}}_1 \equiv \{ i \in S^b_\Xi \mid \mathcal{J}^*(i) = \hat{\mathcal{J}}_1 \}$ and $\tilde{\mathcal{J}}_1 \equiv \{ j \in S^s_\Xi \mid \mathcal{I}^*(j) = \hat{\mathcal{I}}_1 \}$. 
\begin{lemma}\label{set tildeI1 is non-empty}
$\tilde{\mathcal{I}}_1  \neq \emptyset$.
\end{lemma}
\begin{lemma}\label{set tildeJ1 is non-empty}
$\tilde{\mathcal{J}}_1  \neq \emptyset$.
\end{lemma}
Lemmas \hyperref[set tildeI1 is non-empty]{\ref*{set tildeI1 is non-empty}} and \hyperref[set tildeJ1 is non-empty]{\ref*{set tildeJ1 is non-empty}} have analogous proofs, hence we only prove \hyperref[set tildeI1 is non-empty]{Lemma \ref*{set tildeI1 is non-empty}} here.
\begin{proof}[Proof of Lemma \ref*{set tildeI1 is non-empty}]
Suppose for a contradiction that $\tilde{\mathcal{I}}_1 = \emptyset$, i.e.  for all $i \in S^b_\Xi$ we have   $\mathcal{J}^*(i) \neq \hat{\mathcal{J}}_1$. Since $\mathcal{J}^*(i)$ and $\hat{\mathcal{J}}_1$ are sets of signal realizations of equal conditional posteriors, we have $\mathcal{J}^*(i) \cap \hat{\mathcal{J}}_1 = \emptyset$ for every $i \in S^b_\Xi$. Since $\mathcal{J}^*(i) \neq \emptyset$ for every $i \in S^b_\Xi$, we have $\hat{\mathcal{J}}_1 \neq S^s_\Xi$ and $\min \mathcal{J}^*(i) > \max \hat{\mathcal{J}}_1$ for all $i \in S^b_\Xi$ from the ordering convention. \hyperref[existence of set J* lemma]{Lemma \ref*{existence of set J* lemma}} then implies $\overline{\alpha}_{i1} = 0$ for all $i \in S^b_\Xi$, which implies $\overline{\pi}_1^s = 0$. 

  \begin{center}
  \begin{footnotesize}
  \begin{tabular} {c|c c c | c | c c c | c | c }
        $\overline{\theta} \in \Xi$ &  $s_1^s$   &  $\dots$   &  $s_{\overline{\hat{j}} }^s$  & $\dots$ & $s_{\underline{j}^*(i)}^s$ &  $\dots$ & $s_{\overline{j}^*(i)}^s$  & $\dots$   &  \\ \hline
         $\vdots$    &   $\vdots$  & $\ddots$ &  $\vdots$ & & & &  &  & $\vdots$ \\
         $s_i^b$    &  $\underbrace{0}_{\textnormal{by \hyperref[existence of set J* lemma]{L\ref*{existence of set J* lemma}}}}$ & $\dots$ &  $0 $ & &  &  & & & $0$  \\
         $\vdots$    &   $\vdots$  & $\ddots$ &  $\vdots$ & &  &  &  &  & $\vdots$\\
         \hline
                     &   $0$  & $\dots$ &  $0$ & $\dots$ & $0$  & $\dots$  & $0$  & $\dots$  & $0$\\
  \end{tabular}
  \end{footnotesize}
  \end{center}
From the ordering convention, we have $0 = \overline{\pi}_1^s \geq \overline{\pi}_j^s$ for all $j \in S^s_\Xi$, hence $\overline{\pi}_j^s = 0$ for all $j \in S^s_\Xi$, implying that $\hat{\mathcal{J}}_1 = S^s_\Xi$, which is the desired contradiction.
\end{proof}

If $i' \in S_\Xi^b$ but $i' \notin \tilde{\mathcal{I}}_1$, then $\mathcal{J}^*(i') \neq \hat{\mathcal{J}}_1$. Since $\mathcal{J}^*(i')$ and $\hat{\mathcal{J}}_1$ are sets of signal realizations of equal conditional posteriors and the conditional posteriors are ordered, we have  $\min \mathcal{J}^*(i') > \max \hat{\mathcal{J}}_1$. \hyperref[existence of set J* lemma]{Lemma \ref*{existence of set J* lemma}} implies that $\overline{\alpha}_{i'j}=0$ for all $j \in \hat{\mathcal{J}}_1$. 

  \begin{center}
  \begin{footnotesize}
  \begin{tabular} {c|c c c | c | c c c | c  | c}
         $\overline{\theta} \in \Xi$ &  $s_1^s$   &  $\dots$   &  $s_{\overline{\hat{j}} }^s$  & $\dots$ & $s_{\underline{j}^*(i')}^s$ &  $\dots$ & $s_{\overline{j}^*(i')}^s$  & $\dots$   & \\ \hline
         $\vdots$    &     &  &  & & &  & & & $\vdots$ \\
         $s_{i'}^b$    &  $\underbrace{0}_{\textnormal{by \hyperref[existence of set J* lemma]{L\ref*{existence of set J* lemma}}}}$ & $\dots$ &  $\underbrace{0}_{\textnormal{by \hyperref[existence of set J* lemma]{L\ref*{existence of set J* lemma}}}}$ & &  &  & & & $0$   \\
         $\vdots$    &   & &  & &  & & & & $\vdots$  \\
         \hline
                     & $0$  & $\dots$ & $0$  & $\dots$ & $0$  & $\dots$ & $0$& $\dots$ & $0$  \\
  \end{tabular}
  \end{footnotesize}
  \end{center}

Since $1 \in \hat{\mathcal{J}}_1$ and the conditional posteriors of all signal realizations in $\hat{\mathcal{J}}_1$ are the same,  $\overline{\pi}_1^s$ is equal to the weighted average of those conditional posteriors:
\begin{align}
\overline{\pi}_1^s & = \frac{ \sum_{j \in \hat{\mathcal{J}}_1} \overline{\pi}_j^s \sum_{i \in S_\Xi^b} (\overline{\alpha}_{ij} + \underline{\alpha}_{ij}) }{ \sum_{j \in \hat{\mathcal{J}}_1}  \sum_{i \in S_\Xi^b} (\overline{\alpha}_{ij} + \underline{\alpha}_{ij}) }  = \frac{ \sum_{j \in \hat{\mathcal{J}}_1}  \sum_{i \in S_\Xi^b} \overline{\alpha}_{ij} }{ \sum_{j \in \hat{\mathcal{J}}_1}  \sum_{i \in S_\Xi^b} (\overline{\alpha}_{ij} + \underline{\alpha}_{ij}) } \nonumber  \\
& = \frac{  \sum_{ j \in \hat{\mathcal{J}}_1 } \bigg{[} \sum_{ i \in \tilde{\mathcal{I}}_1 } \overline{\alpha}_{ij}  + \sum_{ i \notin \tilde{\mathcal{I}}_1 } \overbrace{\cancel{\overline{\alpha}_{ij}}}^{=0 \textnormal{ by \hyperref[existence of set J* lemma]{L\ref*{existence of set J* lemma}}}}  \bigg{]}    } { \sum_{ j \in \hat{\mathcal{J}}_1 } \bigg{[} \sum_{ i \in \tilde{\mathcal{I}}_1 } (\overline{\alpha}_{ij} +  \underline{\alpha}_{ij})  + \sum_{ i \notin \tilde{\mathcal{I}}_1 } (\underbrace{ \cancel{\overline{\alpha}_{ij}} }_{=0 \textnormal{ by \hyperref[existence of set J* lemma]{L\ref*{existence of set J* lemma}}}} + \underline{\alpha}_{ij})  \bigg{]}  } \nonumber \\
& = \frac{  \sum_{ j \in \hat{\mathcal{J}}_1 }  \sum_{ i \in \tilde{\mathcal{I}}_1 } \overline{\alpha}_{ij}      } { \sum_{ j \in \hat{\mathcal{J}}_1 } \sum_{ i \in \tilde{\mathcal{I}}_1 } (\overline{\alpha}_{ij} +  \underline{\alpha}_{ij})  + \sum_{ j \in \hat{\mathcal{J}}_1 } \sum_{ i \notin \tilde{\mathcal{I}}_1 } \underline{\alpha}_{ij} }  \leq  \frac{  \sum_{ j \in \hat{\mathcal{J}}_1 }  \sum_{ i \in \tilde{\mathcal{I}}_1 } \overline{\alpha}_{ij}      } { \sum_{ j \in \hat{\mathcal{J}}_1 } \sum_{ i \in \tilde{\mathcal{I}}_1 } (\overline{\alpha}_{ij} +  \underline{\alpha}_{ij})    }. \label{eqn: upper bound on mu1s}
\end{align}

Suppose now $i' \in \tilde{\mathcal{I}}_1$, i.e. $\mathcal{J}^*(i') = \hat{\mathcal{J}}_1$. \hyperref[set tildeI1 is non-empty]{Lemma \ref*{set tildeI1 is non-empty}} guarantees that such $i'$ exist. \hyperref[existence of set J* lemma]{Lemma \ref*{existence of set J* lemma}} implies that $\underline{\alpha}_{i'j}=0$ for all $ j > \max \mathcal{J}^*(i') $, i.e. for all $j \notin \hat{\mathcal{J}}_1 = \mathcal{J}^*(i')$.
  \begin{center}
  \begin{footnotesize}
  \begin{tabular} {c|c c c | c  c c | c }
         $\underline{\theta} \in \Xi$ &  $s_1^s = s_{\underline{j}^{*}(i')}^s$   &  $\dots$   &  $s_{\overline{\hat{j}} }^s = s_{\overline{j}^{*}(i')}^s$  & $s_{\overline{j}^{*}(i')+1}^s$ &  $\dots$ & $s_J^s$  &   \\ \hline
         $\vdots$    &    & &   & & & & $\vdots$  \\
         $s_{i'}^b$    &   &  &  & $\underbrace{0}_{\textnormal{by \hyperref[existence of set J* lemma]{L\ref*{existence of set J* lemma}}}}$ & \dots & $\underbrace{0}_{\textnormal{by \hyperref[existence of set J* lemma]{L\ref*{existence of set J* lemma}}}}$  & $0$  \\
         $\vdots$    &    & &   & & & & $\vdots$    \\
         \hline
                      & $0$  & $\dots$ & $0$  & $\dots$ & $0$  & $\dots$ & $0$  \\
  \end{tabular}
  \end{footnotesize}
  \end{center}

From the ordering convention, it follows that  $\overline{\pi}_1^b$ is weakly  higher than the weighted average of the conditional posteriors of the signal realizations from $\tilde{\mathcal{I}}_1$:
\begin{align}
\overline{\pi}_1^b \geq \frac{\sum_{i \in \tilde{\mathcal{I}}_1} \overline{\pi}_i^b\sum_{j \in S^s_\Xi} (\overline{\alpha}_{ij} + \underline{\alpha}_{ij}) }{ \sum_{i \in \tilde{\mathcal{I}}_1} \sum_{j \in S^s_\Xi}(\overline{\alpha}_{ij} + \underline{\alpha}_{ij}) } &=  \frac{\sum_{i \in \tilde{\mathcal{I}}_1} \sum_{j \in S^s_\Xi}\overline{\alpha}_{ij} }{ \sum_{i \in \tilde{\mathcal{I}}_1} \sum_{j \in S^s_\Xi}(\overline{\alpha}_{ij} + \underline{\alpha}_{ij}) } \nonumber \\
& =  \frac{\sum_{i \in \tilde{\mathcal{I}}_1} \big{[} \sum_{j \in \hat{\mathcal{J}}_1}\overline{\alpha}_{ij}  +\sum_{j \notin \hat{\mathcal{J}}_1}\overline{\alpha}_{ij} \big{]} }{ \sum_{i \in \tilde{\mathcal{I}}_1} \bigg{[} \sum_{j \in \hat{\mathcal{J}}_1} (\overline{\alpha}_{ij} + \underline{\alpha}_{ij})  +\sum_{j \notin \hat{\mathcal{J}}_1}(\overline{\alpha}_{ij} + \underbrace{\cancel{\underline{\alpha}_{ij}}}_{= 0 \textnormal{ by \hyperref[existence of set J* lemma]{L\ref*{existence of set J* lemma}}}})\bigg{]} } \nonumber \\
&=  \frac{\sum_{i \in \tilde{\mathcal{I}}_1}  \sum_{j \in \hat{\mathcal{J}}_1}\overline{\alpha}_{ij}  + \sum_{i \in \tilde{\mathcal{I}}_1} \sum_{j \notin \hat{\mathcal{J}}_1}\overline{\alpha}_{ij} }{ \sum_{i \in \tilde{\mathcal{I}}_1}  \sum_{j \in \hat{\mathcal{J}}_1} (\overline{\alpha}_{ij} + \underline{\alpha}_{ij})  + \sum_{i \in \tilde{\mathcal{I}}_1}\sum_{j \notin \hat{\mathcal{J}}_1} \overline{\alpha}_{ij}  } \nonumber \\
& \geq \frac{\sum_{i \in \tilde{\mathcal{I}}_1}  \sum_{j \in \hat{\mathcal{J}}_1}\overline{\alpha}_{ij}  }{ \sum_{i \in \tilde{\mathcal{I}}_1}  \sum_{j \in \hat{\mathcal{J}}_1} (\overline{\alpha}_{ij} + \underline{\alpha}_{ij})    }. \label{eqn: lower bound on mu1b}
\end{align}
Combining the conclusions from \eqref{eqn: upper bound on mu1s} and \eqref{eqn: lower bound on mu1b}, we obtain
\begin{equation}
\overline{\pi}_1^s \leq \frac{\sum_{i \in \tilde{\mathcal{I}}_1}  \sum_{j \in \hat{\mathcal{J}}_1}\overline{\alpha}_{ij}  }{ \sum_{i \in \tilde{\mathcal{I}}_1}  \sum_{j \in \hat{\mathcal{J}}_1} (\overline{\alpha}_{ij} + \underline{\alpha}_{ij})    } \leq \overline{\pi}_1^b \ \Rightarrow \ \overline{\pi}_1^s \leq \overline{\pi}_1^b. \label{eqn: mu1s less than mu1b}
\end{equation}

If $j' \in S^s_\Xi$ but $j' \notin \tilde{\mathcal{J}}_1$, then $\mathcal{I}^*(j') \neq \hat{\mathcal{I}}_1$. Since $\mathcal{I}^*(j')$ and $\hat{\mathcal{I}}_1$ are sets of signal realizations of equal conditional posteriors, and the conditional posteriors are ordered, we have $\min \mathcal{I}^*(j') > \max \hat{\mathcal{I}}_1$. \hyperref[existence of set I* lemma]{Lemma \ref*{existence of set I* lemma}} implies that $\overline{\alpha}_{ij'}=0$ for all $i \in \hat{\mathcal{I}}_1$. 

\begin{center}
  \begin{footnotesize}
  \begin{tabular} {c|c c c  c | c}
         $\overline{\theta} \in \Xi$ & $\dots$ &  $s_{j'}^s$   &  $\dots$  &    \\ \hline
         $s_1^b$   &  & $\underbrace{0}_{\textnormal{by \hyperref[existence of set I* lemma]{L\ref*{existence of set I* lemma}}}}$  & & & $0$    \\
         $\vdots$    &  & $\vdots$  & &  & $\vdots$      \\
         $s_{\overline{\hat{i}}}^b$    &  & $\underbrace{0}_{\textnormal{by \hyperref[existence of set I* lemma]{L\ref*{existence of set I* lemma}}}}$   & & & $0$  \\
         \hline
         $\vdots$ &     &   & & &   $\vdots$     \\
         \hline
         $s_{\underline{i}^{*}(j')}^b$  &     &   & & &   $0$      \\
         $\vdots$    &     &   & & &   $\vdots$     \\
         $s_{\overline{i}^{*}(j')}^b$  &     &   & & &   $0$    \\
         \hline
         $\vdots$   &    &       &   &   &  $\vdots$  \\
         \hline
          & $\dots$ &  $0$   &  $\dots$  &    & $0$   \\
  \end{tabular}
  \end{footnotesize}
  \end{center}

Since $1 \in \hat{\mathcal{I}}_1$ and the conditional posteriors of all signal realizations in $\mathcal{\hat{I}}_1$ are the same,  $\overline{\pi}_1^b$ is equal to the weighted average of those conditional posteriors:
\begin{align}
\overline{\pi}_1^b & = \frac{ \sum_{i \in \hat{\mathcal{I}}_1} \overline{\pi}_i^b \sum_{j \in S^s_\Xi} (\overline{\alpha}_{ij} + \underline{\alpha}_{ij}) }{ \sum_{i \in \hat{\mathcal{I}}_1}  \sum_{j \in S^s_\Xi} (\overline{\alpha}_{ij} + \underline{\alpha}_{ij}) }  = \frac{ \sum_{i \in \hat{\mathcal{I}}_1}  \sum_{j \in S^s_\Xi}\overline{\alpha}_{ij} }{ \sum_{i \in \hat{\mathcal{I}}_1}  \sum_{j \in S^s_\Xi} (\overline{\alpha}_{ij} + \underline{\alpha}_{ij}) } \nonumber  \\
& = \frac{  \sum_{ i \in \hat{\mathcal{I}}_1 } \bigg{[} \sum_{ j \in \tilde{\mathcal{J}}_1 } \overline{\alpha}_{ij}  + \sum_{ j \notin \tilde{\mathcal{J}}_1 } \overbrace{\cancel{\overline{\alpha}_{ij}}}^{=0 \textnormal{ by \hyperref[existence of set I* lemma]{L\ref*{existence of set I* lemma}}}}  \bigg{]}    } { \sum_{ i \in \hat{\mathcal{I}}_1 } \bigg{[} \sum_{ j \in \tilde{\mathcal{J}}_1 } (\overline{\alpha}_{ij} +  \underline{\alpha}_{ij})  + \sum_{ j \notin \tilde{\mathcal{J}}_1 } (\underbrace{ \cancel{\overline{\alpha}_{ij}} }_{=0 \textnormal{ by \hyperref[existence of set I* lemma]{L\ref*{existence of set I* lemma}}}} + \underline{\alpha}_{ij})  \bigg{]}  } \nonumber \\
& = \frac{  \sum_{ i \in \hat{\mathcal{I}}_1 }  \sum_{ j \in \tilde{\mathcal{J}}_1 } \overline{\alpha}_{ij}      } { \sum_{ i \in \hat{\mathcal{I}}_1 } \sum_{ j \in \tilde{\mathcal{J}}_1 } (\overline{\alpha}_{ij} +  \underline{\alpha}_{ij})  + \sum_{ i \in \hat{\mathcal{I}}_1 } \sum_{ j \notin \tilde{\mathcal{J}}_1 } \underline{\alpha}_{ij} }  \leq  \frac{  \sum_{ i \in \hat{\mathcal{I}}_1 }  \sum_{ j \in \tilde{\mathcal{J}}_1 } \overline{\alpha}_{ij}      } { \sum_{ i \in \hat{\mathcal{I}}_1 } \sum_{ j \in \tilde{\mathcal{J}}_1 } (\overline{\alpha}_{ij} +  \underline{\alpha}_{ij})    }. \label{eqn: upper bound on mu1b}
\end{align} 

Suppose now  $j' \in \tilde{\mathcal{J}}_1$, i.e. $\mathcal{I}^*(j') = \hat{\mathcal{I}}_1$. \hyperref[set tildeJ1 is non-empty]{Lemma \ref*{set tildeJ1 is non-empty}} guarantees that such $j'$ exist. \hyperref[existence of set I* lemma]{Lemma \ref*{existence of set I* lemma}} implies that $\underline{\alpha}_{ij'}=0$ for all $ i > \max \mathcal{I}^*(j') $, i.e. for all $i \notin \hat{\mathcal{I}}_1 = \mathcal{I}^*(j')$. 

\begin{center}
  \begin{footnotesize}
  \begin{tabular} {c|c c c c | c}
        $\underline{\theta} \in \Xi$ & $\dots$ &  $s_{j'}^s$   &  $\dots$  &     \\ \hline
         $s_1^b = s_{\underline{i}^*(j')}^b$   &  & &  & & $0$   \\
         $\vdots$   &  & &  & & $\vdots$        \\
         $s_{\overline{\hat{i}}}^b = s_{\overline{i}^*(j')}^b$    &  & &  & & $0$       \\
         \hline
         $s_{\overline{i}^*(j')+ 1}^b$ & & $\underbrace{0}_{\textnormal{by \hyperref[existence of set I* lemma]{L\ref*{existence of set I* lemma}}}}$  &  & & $0$   \\
         $\vdots$     &  &  $\vdots$  &  & &  $\vdots$  \\
         $s_{I}^b$ & & $\underbrace{0}_{\textnormal{by \hyperref[existence of set I* lemma]{L\ref*{existence of set I* lemma}}}}$  &  & & $0$  \\
         \hline
                 &  $\dots$  &  $0$      &   $\dots$    & $0$   & $0$             
  \end{tabular}
  \end{footnotesize}
  \end{center}

From the ordering convention, it follows that $\overline{\pi}_1^s$ is weakly higher than the weighted average of the posteriors of signal realizations from $\tilde{\mathcal{J}}_1$:
\begin{align}
\overline{\pi}_1^s \geq \frac{\sum_{j \in \tilde{\mathcal{J}}_1} \overline{\pi}_j^s\sum_{i \in S^b_\Xi}(\overline{\alpha}_{ij} + \underline{\alpha}_{ij}) }{ \sum_{j \in \tilde{\mathcal{J}}_1} \sum_{i \in S^b_\Xi} (\overline{\alpha}_{ij} + \underline{\alpha}_{ij}) } &=  \frac{\sum_{j \in \tilde{\mathcal{J}}_1} \sum_{i \in S^b_\Xi}\overline{\alpha}_{ij} }{ \sum_{j \in \tilde{\mathcal{J}}_1} \sum_{i \in S^b_\Xi}(\overline{\alpha}_{ij} + \underline{\alpha}_{ij}) } \nonumber \\
& =  \frac{\sum_{j \in \tilde{\mathcal{J}}_1} \big{[} \sum_{i \in \hat{\mathcal{I}}_1}\overline{\alpha}_{ij}  +\sum_{i \notin \hat{\mathcal{I}}_1}\overline{\alpha}_{ij} \big{]} }{ \sum_{j \in \tilde{\mathcal{J}}_1} \bigg{[} \sum_{i \in \hat{\mathcal{I}}_1} (\overline{\alpha}_{ij} + \underline{\alpha}_{ij})  +\sum_{i \notin \hat{\mathcal{I}}_1}(\overline{\alpha}_{ij} + \underbrace{\cancel{\underline{\alpha}_{ij}}}_{= 0 \textnormal{ by \hyperref[existence of set I* lemma]{L\ref*{existence of set I* lemma}}}})\bigg{]} } \nonumber \\
&=  \frac{\sum_{j \in \tilde{\mathcal{J}}_1}  \sum_{i \in \hat{\mathcal{I}}_1}\overline{\alpha}_{ij}  + \sum_{j \in \tilde{\mathcal{J}}_1} \sum_{i \notin \hat{\mathcal{I}}_1}\overline{\alpha}_{ij} }{ \sum_{j \in \tilde{\mathcal{J}}_1}  \sum_{i \in \hat{\mathcal{I}}_1} (\overline{\alpha}_{ij} + \underline{\alpha}_{ij})  + \sum_{j \in \tilde{\mathcal{J}}_1}\sum_{i \notin \hat{\mathcal{I}}_1} \overline{\alpha}_{ij}  } \nonumber \\
& \geq \frac{\sum_{j \in \tilde{\mathcal{J}}_1}  \sum_{i \in \hat{\mathcal{I}}_1}\overline{\alpha}_{ij}  }{ \sum_{j \in \tilde{\mathcal{J}}_1}  \sum_{i \in \hat{\mathcal{I}}_1} (\overline{\alpha}_{ij} + \underline{\alpha}_{ij})    }. \label{eqn: lower bound on mu1s}
\end{align}
Combining the conclusions from \eqref{eqn: upper bound on mu1b} and \eqref{eqn: lower bound on mu1s}, we obtain
\begin{equation}
 \overline{\pi}_1^b \leq \frac{\sum_{j \in \tilde{\mathcal{J}}_1}  \sum_{i \in \hat{\mathcal{I}}_1}\overline{\alpha}_{ij}  }{ \sum_{j \in \tilde{\mathcal{J}}_1}  \sum_{i \in \hat{\mathcal{I}}_1} (\overline{\alpha}_{ij} + \underline{\alpha}_{ij})    } \leq \overline{\pi}_1^s \ \Rightarrow \overline{\pi}_1^b \leq \overline{\pi}_1^s . \label{eqn: mu1b less than mu1s}
\end{equation}
Combining \eqref{eqn: mu1s less than mu1b} and \eqref{eqn: mu1b less than mu1s}, we get $\overline{\pi}_1^s = \overline{\pi}_1^b$, and moreover:
\begin{equation}
 \overline{\pi}_1^b = \frac{\sum_{i \in \tilde{\mathcal{I}}_1}  \sum_{j \in \hat{\mathcal{J}}_1}\overline{\alpha}_{ij}  }{ \sum_{i \in \tilde{\mathcal{I}}_1}  \sum_{j \in \hat{\mathcal{J}}_1} (\overline{\alpha}_{ij} + \underline{\alpha}_{ij})    } = \frac{\sum_{j \in \tilde{\mathcal{J}}_1}  \sum_{i \in \hat{\mathcal{I}}_1}\overline{\alpha}_{ij}  }{ \sum_{j \in \tilde{\mathcal{J}}_1}  \sum_{i \in \hat{\mathcal{I}}_1} (\overline{\alpha}_{ij} + \underline{\alpha}_{ij})    } = \overline{\pi}_1^s. \label{eqn: mu1b equals mu1s}
\end{equation}

The next claim is almost immediate:

\begin{claim} \label{claim: set tildeIJ1 is a subset of hatIJ1}
$\tilde{\mathcal{I}}_1 \subseteq \hat{\mathcal{I}}_1$  and $\tilde{\mathcal{J}}_1 \subseteq \hat{\mathcal{J}}_1$.
\end{claim}
\begin{proof}
To see that $\tilde{\mathcal{I}}_1 \subseteq \hat{\mathcal{I}}_1$, recall that we have shown above that 
\begin{align*}
\overline{\pi}_1^b \geq \frac{\sum_{i \in \tilde{\mathcal{I}}_1} \overline{\pi}_i^b\sum_{j \in S_\Xi^s}(\overline{\alpha}_{ij} + \underline{\alpha}_{ij}) }{ \sum_{i \in \tilde{\mathcal{I}}_1} \sum_{j \in S^s_\Xi}(\overline{\alpha}_{ij} + \underline{\alpha}_{ij}) } \geq \frac{\sum_{i \in \tilde{\mathcal{I}}_1}  \sum_{j \in \hat{\mathcal{J}}_1}\overline{\alpha}_{ij}  }{ \sum_{i \in \tilde{\mathcal{I}}_1}  \sum_{j \in \hat{\mathcal{J}}_1} (\overline{\alpha}_{ij} + \underline{\alpha}_{ij})    } = \overline{\pi}_1^s = \overline{\pi}_1^b,
\end{align*}
hence the weighted average of the conditional posteriors in $\tilde{\mathcal{I}}_1$ is equal to $\overline{\pi}_1^b$. From the ordering convention, it follows that $\overline{\pi}_1^b \geq \overline{\pi}_{i'}^b$ for any $i' \in \tilde{\mathcal{I}}_1$, which then implies $\overline{\pi}_1^b = \overline{\pi}_{i'}^b$ for any $i' \in \tilde{\mathcal{I}}_1$ and therefore $\tilde{\mathcal{I}}_1 \subseteq \hat{\mathcal{I}}_1$. The proof of $\tilde{\mathcal{J}}_1 \subseteq \hat{\mathcal{J}}_1$ is analogous.
\end{proof}

\begin{claim} \label{part_1_low_state_alphas_are_zero_for_i_in_hatI1_and_j_outside_hatJ1}
  $\underline{\alpha}_{ij} = 0$ for all $i \in \hat{\mathcal{I}}_1$ and $j \in S_\Xi^s \setminus \hat{\mathcal{J}}_1$.
\end{claim}
\begin{claim} \label{part_2_low_state_alphas_are_zero_for_i_outside_hatI1_and_j_in_hatJ1}
  $\underline{\alpha}_{ij} = 0$ for all $j \in \hat{\mathcal{J}}_1$ and $i \in S^b_\Xi \setminus \hat{\mathcal{I}}_1$.
\end{claim}
The proofs of Claims \ref{part_1_low_state_alphas_are_zero_for_i_in_hatI1_and_j_outside_hatJ1} and \ref{part_2_low_state_alphas_are_zero_for_i_outside_hatI1_and_j_in_hatJ1} are analogous, so we only prove \hyperref[part_1_low_state_alphas_are_zero_for_i_in_hatI1_and_j_outside_hatJ1]{Claim \ref*{part_1_low_state_alphas_are_zero_for_i_in_hatI1_and_j_outside_hatJ1}}.
\begin{proof}
  Combining \eqref{eqn: mu1b equals mu1s} with \eqref{eqn: upper bound on mu1b}, we get
  \begin{equation*}
  \overline{\pi}_1^b = \frac{  \sum_{ i \in \hat{\mathcal{I}}_1 }  \sum_{ j \in \tilde{\mathcal{J}}_1 } \overline{\alpha}_{ij}      } { \sum_{ i \in \hat{\mathcal{I}}_1 } \sum_{ j \in \tilde{\mathcal{J}}_1 } (\overline{\alpha}_{ij} +  \underline{\alpha}_{ij})  + \sum_{ i \in \hat{\mathcal{I}}_1 } \sum_{ j \notin \tilde{\mathcal{J}}_1 } \underline{\alpha}_{ij} }  = \frac{  \sum_{ i \in \hat{\mathcal{I}}_1 }  \sum_{ j \in \tilde{\mathcal{J}}_1 } \overline{\alpha}_{ij}      } { \sum_{ i \in \hat{\mathcal{I}}_1 } \sum_{ j \in \tilde{\mathcal{J}}_1 } (\overline{\alpha}_{ij} +  \underline{\alpha}_{ij})    }.
  \end{equation*}

  Observe that $\sum_{ i \in \hat{\mathcal{I}}_1 }  \sum_{ j \in \tilde{\mathcal{J}}_1 } \overline{\alpha}_{ij}>0$ since otherwise $\overline{\pi}_1^b = 0$, which is impossible since $\overline{\pi}_1^b = 0$ would imply that $\overline{\pi}_i^b = 0$ for all $i \in S^b_\Xi$ by the ordering convention, which would in turn imply that $\overline{\alpha}_{ij} = 0$ for all $i \in S^b_\Xi$ and $j \in S^s_\Xi$, contradicting Bayes-plausibility of $\alpha$. It then follows that $\sum_{ i \in \hat{\mathcal{I}}_1 } \sum_{ j \notin \tilde{\mathcal{J}}_1 } \underline{\alpha}_{ij} = 0$, which implies that $\underline{\alpha}_{ij} = 0$ for all $i \in \hat{\mathcal{I}}_1$ and $j \notin \tilde{\mathcal{J}}_1$. Since $\tilde{\mathcal{J}}_1 \subseteq \hat{\mathcal{J}}_1$ by \hyperref[claim: set tildeIJ1 is a subset of hatIJ1]{ Claim \ref*{claim: set tildeIJ1 is a subset of hatIJ1}}, we have $S_\Xi^s \setminus \hat{\mathcal{J}}_1 \subseteq S_\Xi^s \setminus \tilde{\mathcal{J}}_1$, which implies that $\underline{\alpha}_{ij} = 0$ for all $i \in \hat{\mathcal{I}}_1$ and $j \in S_\Xi^s\setminus\hat{\mathcal{J}}_1$.
\end{proof}

It thus remains to show the following two claims:

\begin{claim}\label{claim: alphas in high state are zero for i in hatI1 and j outside hatJ1}
$\overline{\alpha}_{ij} = 0$ for all $i \in \hat{\mathcal{I}}_1$ and $j \in S_\Xi^s \setminus \hat{\mathcal{J}}_1$.
\end{claim}
\begin{claim}\label{claim: alphas in high state are zero for i outside hatI1 and j in hatJ1}
$\overline{\alpha}_{ij} = 0$ for all $j \in \hat{\mathcal{J}}_1$ and $i \in S_\Xi^b \setminus \hat{\mathcal{I}}_1$.
\end{claim}
The proofs of Claims  \hyperref[claim: alphas in high state are zero for i in hatI1 and j outside hatJ1]{\ref*{claim: alphas in high state are zero for i in hatI1 and j outside hatJ1}} and \hyperref[claim: alphas in high state are zero for i outside hatI1 and j in hatJ1]{\ref*{claim: alphas in high state are zero for i outside hatI1 and j in hatJ1}} are analogous, hence we only prove \hyperref[claim: alphas in high state are zero for i in hatI1 and j outside hatJ1]{Claim \ref*{claim: alphas in high state are zero for i in hatI1 and j outside hatJ1}}.
\begin{proof}[Proof of Claim \ref*{claim: alphas in high state are zero for i in hatI1 and j outside hatJ1}]
Let $j' \in S_\Xi^s \setminus \hat{\mathcal{J}}_1$. Since $\tilde{\mathcal{J}}_1 \subseteq \hat{\mathcal{J}}_1$ by \hyperref[claim: set tildeIJ1 is a subset of hatIJ1]{Claim \ref*{claim: set tildeIJ1 is a subset of hatIJ1}} we have $j' \in S^s_\Xi \setminus \tilde{\mathcal{J}}_1$, then $\min \mathcal{I}^*(j') > \max \hat{\mathcal{I}}_1$ and therefore $\overline{\alpha}_{ij'} = 0$ by \hyperref[existence of set I* lemma]{Lemma \ref*{existence of set I* lemma}}.
\end{proof}
This concludes the proof of Case (2) of the base case of our induction. \qedhere
\end{proof}
Since Cases (1) and (2) exhaust all possibilities, we have proven \hyperref[perfect correlation appendix: base case of the induction lemma]{Lemma \ref*{perfect correlation appendix: base case of the induction lemma}}.
\end{proof}

 Observe that one side cannot be exhausted without the other side being exhausted as well after the base case.  Indeed, if \(\hat{\mathcal I}_1=S_\Xi^b\) but \(\hat{\mathcal J}_1\neq S_\Xi^s\), then for any \(j\in S_\Xi^s\setminus\hat{\mathcal J}_1\), \hyperref[perfect correlation appendix: base case of the induction lemma]{Lemma \ref*{perfect correlation appendix: base case of the induction lemma}} implies \(\underline{\alpha}_{ij}=\overline{\alpha}_{ij}=0\) for all \(i\in S_\Xi^b\), contradicting \(j\in S_\Xi^s\); the reverse implication is analogous. Hence either both sides are exhausted, in which case \hyperref[common knowledge of conditional beliefs: proposition]{Proposition \ref*{common knowledge of conditional beliefs: proposition}} is already established, or neither side is exhausted. In the latter case, define $k^b \equiv \max\hat{\mathcal I}_1+1, k^s \equiv \max\hat{\mathcal J}_1+1$ and proceed to the induction step. The proof of the base case establishes that the conditional posteriors in the first buyer and seller blocks coincide. Together with the ordering convention, \hyperref[perfect correlation appendix: base case of the induction lemma]{Lemma \ref*{perfect correlation appendix: base case of the induction lemma}} then implies that $k^b$ and $k^s$ so defined satisfy the induction hypothesis below.

\begin{inductionhypothesis}\label{perfect correlation proof induction hypothesis}

There exist $k^b \in S^b_\Xi \setminus \hat{\mathcal{I}}_1$ and $k^s \in S^s_\Xi \setminus \hat{\mathcal{J}_1}$ such that $\underline{\pi}_i^b < \underline{\pi}_{k^b}^b$ for all $i < k^b$ and $\underline{\pi}_j^s < \underline{\pi}_{k^s}^s$ for all $j < k^s$. For any $i<k^b$ there exists $j < k^s$ such that $(\underline{\pi}_i^b, \overline{\pi}_i^b) = (\underline{\pi}_j^s, \overline{\pi}_j^s)$, and for any $j<k^s$ there exists $i < k^b$ such that $(\underline{\pi}_i^b, \overline{\pi}_i^b) = (\underline{\pi}_j^s, \overline{\pi}_j^s)$.  Moreover, the following two properties hold:
\begin{enumerate*}
\item For any $i < k^b$ and any $j \in S^s_\Xi$  we have $(\underline{\pi}_i^b, \overline{\pi}_i^b) \neq (\underline{\pi}_j^s, \overline{\pi}_j^s) \Rightarrow \underline{\alpha}_{ij} = \overline{\alpha}_{ij} = 0$. 

\item For any $i \in S^b_\Xi$ and any $j < k^s$  we have $(\underline{\pi}_i^b, \overline{\pi}_i^b) \neq (\underline{\pi}_j^s, \overline{\pi}_j^s) \Rightarrow \underline{\alpha}_{ij} = \overline{\alpha}_{ij} = 0$. 
\end{enumerate*}
\end{inductionhypothesis}

Define the sets $\hat{\mathcal{I}}_{k^b} = \{ i \in S^b_\Xi \mid (\underline{\pi}_i^b, \overline{\pi}_i^b) = (\underline{\pi}_{k^b}^b, \overline{\pi}_{k^b}^b) \}$ and $\hat{\mathcal{J}}_{k^s} = \{ j \in S^s_\Xi \mid (\underline{\pi}_j^s, \overline{\pi}_j^s) = (\underline{\pi}_{k^s}^s, \overline{\pi}_{k^s}^s) \}$. It follows  that $k^b = \min \hat{\mathcal{I}}_{k^b}$ and $k^s = \min \hat{\mathcal{J}}_{k^s}$. Under this convention, \hyperref[perfect correlation proof induction hypothesis]{Induction hypothesis \ref*{perfect correlation proof induction hypothesis}} assumes $\alpha$ is of the following form for states in $\Xi$:
\begin{footnotesize}
\begin{center}
     \begin{tabular}{c|ccc | ccc |c}
    $\underline{\theta} \in \Xi$       &       $s_1^s$    & \dots   & $s_{k^s-1}^s$     &  $s_{k^s}^s$   &  $\dots$       & $s_J^s$  &     \\ \hline
     $s_1^b$    &   &  &   & $0$ & $\dots$ &  $0$ & $0$ \\
     $ \vdots $   & &   &  &  $\vdots$ & $\ddots$ & $\vdots$ & $\vdots$ \\
      $s_{k^b-1}^b$ &   &  &  &  $0$ & $\dots$ &  $0$ & $0$ \\
      \hline
      $s_{k^b}^b$ & $0$ & $\dots$ & $0$ &    &  &  & $0$  \\
      $ \vdots $   &    $\vdots$ & $\ddots$ & $\vdots$ &   &  & & $\vdots$ \\ 
      $s_{I}^b$ &   $0$ & $\dots$ & $0$ &     &  &  & $0$ \\
      \hline
              &   $0$ & $\dots$ & $0$ &  $0$   & $\dots$ & $0$  & $0$ 
    \end{tabular}
    \quad
     \begin{tabular}{c|ccc | ccc | c}
      $\overline{\theta} \in \Xi$       &       $s_1^s$    & \dots   & $s_{k^s-1}^s$     &  $s_{k^s}^s$   &  $\dots$       & $s_J^s$       \\ \hline
     $s_1^b$    &   &  &   & $0$ & $\dots$ &  $0$ & $0$ \\
     $ \vdots $   & &   &  &  $\vdots$ & $\ddots$ & $\vdots$  & $\vdots$\\
      $s_{k^b-1}^b$ &   &  &  &  $0$ & $\dots$ &  $0$ & $0$ \\
      \hline
      $s_{k^b}^b$ & $0$ & $\dots$ & $0$ &    &  &  & $0$   \\
      $ \vdots $   &    $\vdots$ & $\ddots$ & $\vdots$ &   &  & & $\vdots$ \\ 
      $s_{I}^b$ &   $0$ & $\dots$ & $0$ &     &  &  & $0$ \\
      \hline
              &   $0$ & $\dots$ & $0$ &  $0$   & $\dots$ & $0$  & $0$ 
    \end{tabular}
\end{center}
\end{footnotesize}

\begin{lemma}[\textbf{Step case of the induction}]

\label{perfect correlation appendix: step case of the induction lemma}

\hspace{1cm}

\begin{enumerate*}
\item For all $i \in \hat{\mathcal{I}}_{k^b}$ and $j \in S_\Xi^s \setminus \hat{\mathcal{J}}_{k^s}$ we have $\underline{\alpha}_{ij} = \overline{\alpha}_{ij}=0$.
\item For all  $j \in \hat{\mathcal{J}}_{k^s}$ and $i \in S_\Xi^b \setminus \hat{\mathcal{I}}_{k^b}$ we have $\underline{\alpha}_{ij} = \overline{\alpha}_{ij}=0$.
\end{enumerate*}
\end{lemma}
\begin{proof}[Proof of Lemma \ref*{perfect correlation appendix: step case of the induction lemma}]

Observe that $k^b \in S^b_\Xi \setminus \hat{\mathcal{I}}_1$ and $k^s \in S^s_\Xi \setminus \hat{\mathcal{J}}_1$ imply that $(\underline{\pi}_{k^b}^b, \overline{\pi}_{k^b}^b) \neq (0, 1)$ and $(\underline{\pi}_{k^s}^s, \overline{\pi}_{k^s}^s) \neq (0, 1)$; thus $\mathcal{I}^* (j) \neq \emptyset$ for all $j \in S^s_\Xi$ such that $j \geq k^s$ and $\mathcal{J}^* (i) \neq \emptyset$ for all $i \in S^b_\Xi$ such that $i \geq k^b$. Moreover $\min \mathcal{I}^* (j) \geq k^b$ for all $j \in S^s_\Xi$ such that $j \geq k^s$ and $\min \mathcal{J}^* (i) \geq k^s$ for all $i \in S_\Xi^b$ such that $i \geq k^b$ by  \hyperref[perfect correlation proof induction hypothesis]{Induction hypothesis \ref*{perfect correlation proof induction hypothesis}}. Let  $\tilde{\mathcal{I}}_{k^b} \equiv \{ i \in S^b_\Xi \mid i \geq k^b, \ \mathcal{J}^*(i) = \hat{\mathcal{J}}_{k^s} \}$ and $\tilde{\mathcal{J}}_{k^s} \equiv \{ j \in S^s_\Xi \mid j \geq k^s, \ \mathcal{I}^*(j) = \hat{\mathcal{I}}_{k^b} \}$.

\begin{lemma}\label{set tildeIk is non-empty}
$\tilde{\mathcal{I}}_{k^b} \neq \emptyset$.
\end{lemma}
\begin{lemma}\label{set tildeJk is non-empty}
$\tilde{\mathcal{J}}_{k^s} \neq \emptyset$.
\end{lemma}
Lemmas \hyperref[set tildeIk is non-empty]{\ref*{set tildeIk is non-empty}} and \hyperref[set tildeJk is non-empty]{\ref*{set tildeJk is non-empty}} have analogous proofs, hence we only prove \hyperref[set tildeIk is non-empty]{Lemma \ref*{set tildeIk is non-empty}} here.
\begin{proof}[Proof of Lemma \ref*{set tildeIk is non-empty}]
Suppose for a contradiction that $\tilde{\mathcal{I}}_{k^b} = \emptyset$, i.e. for any $i \in S^b_\Xi$ with $i\geq k^b$ we have $\mathcal{J}^*(i) \neq \hat{\mathcal{J}}_{k^s}$. Since $\min \mathcal{J}^*(i) \geq k^s$ for any $i\in S^b_\Xi$ with $i \geq k^b$ by  \hyperref[perfect correlation proof induction hypothesis]{Induction hypothesis \ref*{perfect correlation proof induction hypothesis}}, the only possibility is $\min \mathcal{J}^*(i) > \max \hat{\mathcal{J}}_{k^s}$, 
which implies that $\max \hat{\mathcal{J}}_{k^s} < \max S^s_\Xi$ since $\mathcal{J}^*(i) \neq \emptyset$ for all $i \in S^b_\Xi$ with $i \geq k^b$.  \hyperref[existence of set J* lemma]{Lemma \ref*{existence of set J* lemma}} further implies that $\overline{\alpha}_{i{k^s}} = 0$ for all $i \geq k^b$. From \hyperref[perfect correlation proof induction hypothesis]{Induction hypothesis \ref*{perfect correlation proof induction hypothesis}}, it follows that $\overline{\alpha}_{i{k^s}} = 0$ for all $i \leq k^b-1$, which in turn implies $\overline{\pi}_{k^s}^s = 0$.
\begin{center}
  \begin{footnotesize}
  \begin{tabular} {c|c |c c | c |c c c | c | c }
         $\overline{\theta} \in \Xi$ & $\dots$ &  $s_{k^s}^s$   &  $\dots$  & $\dots$ & $s_{\underline{j}^*(i)}^s$ &  $\dots$ & $s_{\overline{j}^*(i)}^s$  & $\dots$   &  \\ \hline
         $s_1^b$   &  & $\underbrace{0}_{\textnormal{by \hyperref[perfect correlation proof induction hypothesis]{IH\ref*{perfect correlation proof induction hypothesis}}}}$   & & & & &  & & $0$\\
         $\vdots$    &  & $\vdots$  & &  &  & & & & $\vdots$  \\
         $s_{k^b-1}^b$    &  & $\underbrace{0}_{\textnormal{by \hyperref[perfect correlation proof induction hypothesis]{IH\ref*{perfect correlation proof induction hypothesis}}}}$  & &  & &  & & & $0$\\
         \hline
         $\vdots$ & & $\vdots$  & & & & & & & $\vdots$\\
         $s_i^b$  & & $\underbrace{0}_{\textnormal{by \hyperref[existence of set J* lemma]{L\ref*{existence of set J* lemma}}}}$   & & & & & & & $0$ \\
         $\vdots$  & & $\vdots$   &  & & & & & & $\vdots$ \\
         \hline
         & $\dots$  &  $0$      &   $\dots$    & $\dots$ & $0$ &  $\dots$ & $0$  & $\dots$   & $0$
  \end{tabular}
  \end{footnotesize}
  \end{center}
  From the ordering convention, we get $0 =  \overline{\pi}_{k^s}^s \geq \overline{\pi}_j^s$ for all $j \in S^s_\Xi$ with $j \geq k^s$, implying $\overline{\pi}_j^s = 0$ for all $j \in S^s_\Xi$ with $j \geq k^s$,  implying $\max \hat{\mathcal{J}}_{k^s} = \max S^s_\Xi$, a contradiction.
\end{proof}

Let $i' \in S_\Xi^b$ and $i' \geq k^b $ but $i'\notin \tilde{\mathcal{I}}_{k^b}$, then $\mathcal{J}^*(i') \neq \hat{\mathcal{J}}_{k^s}$. The only possibility is $\min \mathcal{J}^*(i') > \max \hat{\mathcal{J}}_{k^s}$. \hyperref[existence of set J* lemma]{Lemma \ref*{existence of set J* lemma}} then implies $\overline{\alpha}_{i'j}=0$ for any $j \in \hat{\mathcal{J}}_{k^s}$. Moreover, $\overline{\alpha}_{i'j} = 0$ for all $j \leq k^s-1$ by  \hyperref[perfect correlation proof induction hypothesis]{Induction hypothesis \ref*{perfect correlation proof induction hypothesis}}. 

\begin{center}
  \begin{footnotesize}
  \begin{tabular} {c|c c c |c c c | c |c c c | c  | c }
         $\overline{\theta} \in \Xi$ & $s_1^s$ & \dots & $s_{k^s-1}^s$  &  $s_{k^s}^s$   &  $\dots$ & $s_{\max \hat{\mathcal{J}}_{k^s}}^s$ & $\dots$  & $s_{\underline{j}^*(i')}^s$ &  $\dots$ & $s_{\overline{j}^*(i')}^s$  & $\dots$   &    \\ \hline
         $s_1^b$   &  &   & & $\underbrace{0}_{\textnormal{by \hyperref[perfect correlation proof induction hypothesis]{IH\ref*{perfect correlation proof induction hypothesis}}}}$ & $\dots$ & $\underbrace{0}_{\textnormal{by \hyperref[perfect correlation proof induction hypothesis]{IH\ref*{perfect correlation proof induction hypothesis}}}}$ & & & & & &  $0$\\
         $\vdots$    &  &  & & $\vdots$  & $\ddots$ & $\vdots$ &  & & &  & &  $\vdots$   \\
         $s_{k^b-1}^b$    &  &   & & $\underbrace{0}_{\textnormal{by \hyperref[perfect correlation proof induction hypothesis]{IH\ref*{perfect correlation proof induction hypothesis}}}}$ & $\dots$ & $\underbrace{0}_{\textnormal{by \hyperref[perfect correlation proof induction hypothesis]{IH\ref*{perfect correlation proof induction hypothesis}}}}$ & & & & & & $0$ \\
         \hline
         $\vdots$ & &  & & & & & & & & & & $\vdots$ \\
         $s_{i'}^b$  & $\underbrace{0}_{\textnormal{by \hyperref[perfect correlation proof induction hypothesis]{IH\ref*{perfect correlation proof induction hypothesis}}}}$ & $\dots$ & $\underbrace{0}_{\textnormal{by \hyperref[perfect correlation proof induction hypothesis]{IH\ref*{perfect correlation proof induction hypothesis}}}}$ & $\underbrace{0}_{\textnormal{by \hyperref[existence of set J* lemma]{L\ref*{existence of set J* lemma}}}}$   & $\dots$ & $\underbrace{0}_{\textnormal{by \hyperref[existence of set J* lemma]{L\ref*{existence of set J* lemma}}}}$  & & & &  & & $0$ \\
         $\vdots$  & &   &  & & & &  & & & & & $\vdots$\\
         \hline
                  & $0$ & $\dots$   &  $0$ & $0$ & $\dots$ & $0$ & $\dots$  & $0$ & $\dots$ & $0$ & $\dots$ & $0$\\
  \end{tabular}
  \end{footnotesize}
  \end{center}

Since $k^s \in \hat{\mathcal{J}}_{k^s}$ and the conditional posteriors of all signal realizations in $\hat{\mathcal{J}}_{k^s}$ are the same, $\overline{\pi}_{k^s}^s$ is equal to the weighted average of those conditional posteriors:
\begin{small}
\begin{align}
\overline{\pi}_{k^s}^s & = \frac{ \sum_{j \in \hat{\mathcal{J}}_{k^s}} \overline{\pi}_j^s \sum_{i \in S^b_\Xi} (\overline{\alpha}_{ij} + \underline{\alpha}_{ij}) }{ \sum_{j \in \hat{\mathcal{J}}_{k^s}}  \sum_{i \in S^b_\Xi} (\overline{\alpha}_{ij} + \underline{\alpha}_{ij}) }  = \frac{ \sum_{j \in \hat{\mathcal{J}}_{k^s}}  \sum_{i \in S^b_\Xi}\overline{\alpha}_{ij} }{ \sum_{j \in \hat{\mathcal{J}}_{k^s}}  \sum_{i \in S^b_\Xi} (\overline{\alpha}_{ij} + \underline{\alpha}_{ij}) } \nonumber \\
& = \frac{  \sum_{ j \in \hat{\mathcal{J}}_{k^s} } \bigg{[} \sum_{ i \leq k^b-1 } \overbrace{\cancel{\overline{\alpha}_{ij}}}^{=0 \textnormal{ by \hyperref[perfect correlation proof induction hypothesis]{IH\ref*{perfect correlation proof induction hypothesis}}}  } + \sum_{ i \in \tilde{\mathcal{I}}_{k^b} } \overline{\alpha}_{ij}  + \sum_{i \in S^b_\Xi \mid i \geq k^b, i \notin \tilde{\mathcal{I}}_{k^b} } \overbrace{\cancel{\overline{\alpha}_{ij}}}^{=0 \textnormal{ by \hyperref[existence of set J* lemma]{L\ref*{existence of set J* lemma}}}}  \bigg{]}    } { \sum_{ j \in \hat{\mathcal{J}}_{k^s} } \bigg{[} \sum_{ i \leq k^b-1 } \underbrace{(\cancel{\overline{\alpha}_{ij} +  \underline{\alpha}_{ij}})}_{=0 \textnormal{ by \hyperref[perfect correlation proof induction hypothesis]{IH\ref*{perfect correlation proof induction hypothesis}}}} + \sum_{ i \in \tilde{\mathcal{I}}_{k^b} } (\overline{\alpha}_{ij} +  \underline{\alpha}_{ij})  + \sum_{ i \in S^b_\Xi \mid i \geq k^b, i \notin \tilde{\mathcal{I}}_{k^b} } (\underbrace{ \cancel{\overline{\alpha}_{ij}} }_{=0 \textnormal{ by \hyperref[existence of set J* lemma]{L\ref*{existence of set J* lemma}}}} + \underline{\alpha}_{ij})  \bigg{]}  } \nonumber \\
& = \frac{  \sum_{ j \in \hat{\mathcal{J}}_{k^s} }  \sum_{ i \in \tilde{\mathcal{I}}_{k^b} } \overline{\alpha}_{ij}      } { \sum_{ j \in \hat{\mathcal{J}}_{k^s} } \sum_{ i \in \tilde{\mathcal{I}}_{k^b} } (\overline{\alpha}_{ij} +  \underline{\alpha}_{ij})  + \sum_{ j \in \hat{\mathcal{J}}_{k^s} } \sum_{ i \in S^b_\Xi \mid i \geq k^b, i \notin \tilde{\mathcal{I}}_{k^b} } \underline{\alpha}_{ij} } \nonumber  \\
& \leq  \frac{  \sum_{ j \in \hat{\mathcal{J}}_{k^s} }  \sum_{i \in \tilde{\mathcal{I}}_{k^b} } \overline{\alpha}_{ij}      } { \sum_{ j \in \hat{\mathcal{J}}_{k^s} } \sum_{ i \in \tilde{\mathcal{I}}_{k^b} } (\overline{\alpha}_{ij} +  \underline{\alpha}_{ij})    }. \label{eqn: upper bound on muks}
\end{align}
\end{small}

If $i' \in \tilde{\mathcal{I}}_{k^b}$, then  $i' \geq k^b$ and $\mathcal{J}^*(i') = \hat{\mathcal{J}}_{k^s}$. \hyperref[set tildeIk is non-empty]{Lemma \ref*{set tildeIk is non-empty}} guarantees that such $i'$ exist. \hyperref[existence of set J* lemma]{Lemma \ref*{existence of set J* lemma}} and \hyperref[perfect correlation proof induction hypothesis]{Induction hypothesis \ref*{perfect correlation proof induction hypothesis}}  imply that $\underline{\alpha}_{i'j} = 0$ for all $j \notin \hat{\mathcal{J}}_{k^s} = \mathcal{J}^*(i') $. 
\begin{center}
  \begin{footnotesize}
  \begin{tabular} {c|c c c |c c c | c c c | c }
         $\underline{\theta} \in \Xi$ & $s_1^s$ & \dots & $s_{k^s-1}^s$  &  $s_{k^s}^s = s_{\underline{j}^*(i')}^s$   &  $\dots$ & $s_{\max \hat{\mathcal{J}}_{k^s}}^s = s_{\overline{j}^*(i')}^s$ &    $s_{\overline{j}^*(i')+1}^s$ &  $\dots$ & $s_J^s$      \\ \hline
         $s_1^b$   &  &   & & $\underbrace{0}_{\textnormal{by \hyperref[perfect correlation proof induction hypothesis]{IH\ref*{perfect correlation proof induction hypothesis}}}}$ & $\dots$ & $\underbrace{0}_{\textnormal{by \hyperref[perfect correlation proof induction hypothesis]{IH\ref*{perfect correlation proof induction hypothesis}}}}$ & & & & $0$ \\
         $\vdots$    &  &  & & $\vdots$  & $\ddots$ & $\vdots$ &  & & &  $\vdots$      \\
         $s_{k^b-1}^b$    &  &   & & $\underbrace{0}_{\textnormal{by \hyperref[perfect correlation proof induction hypothesis]{IH\ref*{perfect correlation proof induction hypothesis}}}}$ & $\dots$ & $\underbrace{0}_{\textnormal{by \hyperref[perfect correlation proof induction hypothesis]{IH\ref*{perfect correlation proof induction hypothesis}}}}$ & & & & $0$ \\
         \hline
         $\vdots$ & &  & & & & & & & &  $\vdots$ \\
         $s_{i'}^b$  & $\underbrace{0}_{\textnormal{by \hyperref[perfect correlation proof induction hypothesis]{IH\ref*{perfect correlation proof induction hypothesis}}}}$ & $\dots$ & $\underbrace{0}_{\textnormal{by \hyperref[perfect correlation proof induction hypothesis]{IH\ref*{perfect correlation proof induction hypothesis}}}}$ & & & & $\underbrace{0}_{\textnormal{by \hyperref[existence of set J* lemma]{L\ref*{existence of set J* lemma}}}}$   & $\dots$ & $\underbrace{0}_{\textnormal{by \hyperref[existence of set J* lemma]{L\ref*{existence of set J* lemma}}}}$  & $0$   \\
         $\vdots$  & &   &  & & & &  & & & $\vdots$ \\
         \hline
                  & $0$ & $\dots$   &  $0$ & $0$ & $\dots$ & $0$ & $0$ & $\dots$ & $0$  & $0$
  \end{tabular}
  \end{footnotesize}
  \end{center}

From the ordering convention, it follows that $\overline{\pi}_{k^b}^b$ is weakly higher than the weighted average of the conditional posteriors of signal realizations from $\tilde{\mathcal{I}}_{k^b}$:
\begin{footnotesize}
\begin{align}
\overline{\pi}_{k^b}^b \geq \frac{\sum_{i \in \tilde{\mathcal{I}}_{k^b}} \overline{\pi}_i^b\sum_{j \in S^s_\Xi}(\overline{\alpha}_{ij} + \underline{\alpha}_{ij}) }{ \sum_{i \in \tilde{\mathcal{I}}_{k^b}} \sum_{j \in S^s_\Xi}(\overline{\alpha}_{ij} + \underline{\alpha}_{ij}) } &=  \frac{\sum_{i \in \tilde{\mathcal{I}}_{k^b}} \sum_{j \in S^s_\Xi}\overline{\alpha}_{ij} }{ \sum_{i \in \tilde{\mathcal{I}}_{k^b}} \sum_{j \in S^s_\Xi}(\overline{\alpha}_{ij} + \underline{\alpha}_{ij}) } \nonumber \\
& =  \frac{\sum_{i \in \tilde{\mathcal{I}}_{k^b}} \big{[} \sum_{j \in \hat{\mathcal{J}}_{k^s}}\overline{\alpha}_{ij}  +\sum_{j \notin \hat{\mathcal{J}}_{k^s}}\overline{\alpha}_{ij} \big{]} }{ \sum_{i \in \tilde{\mathcal{I}}_{k^b}} \bigg{[} \sum_{j \in \hat{\mathcal{J}}_{k^s}} (\overline{\alpha}_{ij} + \underline{\alpha}_{ij})  +\sum_{j \notin \hat{\mathcal{J}}_{k^s}}(\overline{\alpha}_{ij} + \underbrace{\cancel{\underline{\alpha}_{ij}}}_{= 0 \textnormal{ by \hyperref[existence of set J* lemma]{L\ref*{existence of set J* lemma}} \&  \hyperref[perfect correlation proof induction hypothesis]{IH\ref*{perfect correlation proof induction hypothesis}} }})\bigg{]} }  \nonumber \\
&=  \frac{\sum_{i \in \tilde{\mathcal{I}}_{k^b}}  \sum_{j \in \hat{\mathcal{J}}_{k^s}}\overline{\alpha}_{ij}  + \sum_{i \in \tilde{\mathcal{I}}_{k^b}} \sum_{j \notin \hat{\mathcal{J}}_{k^s}}\overline{\alpha}_{ij} }{ \sum_{i \in \tilde{\mathcal{I}}_{k^b}}  \sum_{j \in \hat{\mathcal{J}}_{k^s}} (\overline{\alpha}_{ij} + \underline{\alpha}_{ij})  + \sum_{i \in \tilde{\mathcal{I}}_{k^b}}\sum_{j \notin \hat{\mathcal{J}}_{k^s}} \overline{\alpha}_{ij}  } \nonumber \\
& \geq \frac{\sum_{i \in \tilde{\mathcal{I}}_{k^b}}  \sum_{j \in \hat{\mathcal{J}}_{k^s}}\overline{\alpha}_{ij}  }{ \sum_{i \in \tilde{\mathcal{I}}_{k^b}}  \sum_{j \in \hat{\mathcal{J}}_{k^s}} (\overline{\alpha}_{ij} + \underline{\alpha}_{ij})    }. \label{eqn: lower bound on mukb}
\end{align}
\end{footnotesize}

Combining the conclusions from \eqref{eqn: upper bound on muks} and \eqref{eqn: lower bound on mukb}, we obtain
\begin{equation}
\overline{\pi}_{k^s}^s \leq \frac{\sum_{i \in \tilde{\mathcal{I}}_{k^b}}  \sum_{j \in \hat{\mathcal{J}}_{k^s}}\overline{\alpha}_{ij}  }{ \sum_{i \in \tilde{\mathcal{I}}_{k^b}}  \sum_{j \in \hat{\mathcal{J}}_{k^s}} (\overline{\alpha}_{ij} + \underline{\alpha}_{ij})    } \leq \overline{\pi}_{k^b}^b \ \Rightarrow \ \overline{\pi}_{k^s}^s \leq \overline{\pi}_{k^b}^b. \label{eqn: muks less than mukb}
\end{equation}

Let $j' \in S^s_\Xi$  and $j' \geq k^s$ but $j'\notin \tilde{\mathcal{J}}_{k^s}$, then $\mathcal{I}^*(j') \neq \hat{\mathcal{I}}_{k^b}$.  The only remaining possibility is $\min \mathcal{I}^*(j') > \max \hat{\mathcal{I}}_{k^b}$. \hyperref[existence of set I* lemma]{Lemma \ref*{existence of set I* lemma}} then implies $\overline{\alpha}_{ij'}=0$ for any $i \in \hat{\mathcal{I}}_{k^b}$. Moreover, $\overline{\alpha}_{ij'} = 0$ for all $i \leq k^b-1$ by  \hyperref[perfect correlation proof induction hypothesis]{Induction hypothesis \ref*{perfect correlation proof induction hypothesis}}. 
\begin{center}
  \begin{footnotesize}
  \begin{tabular} {c|c c c |c c c | c }
         $\overline{\theta} \in \Xi$ & $s_1^s$ & $\dots$ & $s_{k^s-1}^s$  &  $\dots$   &  $s_{j'}^s$ &   $\dots$  &    \\ \hline
         $s_1^b$    &  &  & &  & $\underbrace{0}_{\textnormal{by \hyperref[perfect correlation proof induction hypothesis]{IH\ref*{perfect correlation proof induction hypothesis}}}}$  & & $0$  \\
         $\vdots$    &  &  & & &  $\vdots$  & & $\vdots$  \\
         $s_{k^b-1}^b$    &  &  & &  & $\underbrace{0}_{\textnormal{by \hyperref[perfect correlation proof induction hypothesis]{IH\ref*{perfect correlation proof induction hypothesis}}}}$  & & $0$  \\
         \hline
         $s_{k^b}^b$  & $\underbrace{0}_{\textnormal{by \hyperref[perfect correlation proof induction hypothesis]{IH\ref*{perfect correlation proof induction hypothesis}}}}$ & $\dots$ & $\underbrace{0}_{\textnormal{by \hyperref[perfect correlation proof induction hypothesis]{IH\ref*{perfect correlation proof induction hypothesis}}}}$  &   &  $\underbrace{0}_{\textnormal{by \hyperref[existence of set I* lemma]{L\ref*{existence of set I* lemma}}}}$ & & $0$\\
         $\vdots$ & $\vdots$ & $\ddots$ &  $\vdots$ & & $\vdots$  & & $\vdots$ \\
         $s_{\max \hat{\mathcal{I}}_{k^b}}^b$  & $\underbrace{0}_{\textnormal{by \hyperref[perfect correlation proof induction hypothesis]{IH\ref*{perfect correlation proof induction hypothesis}}}}$ & $\dots$ & $\underbrace{0}_{\textnormal{by \hyperref[perfect correlation proof induction hypothesis]{IH\ref*{perfect correlation proof induction hypothesis}}}}$  &   &  $\underbrace{0}_{\textnormal{by \hyperref[existence of set I* lemma]{L\ref*{existence of set I* lemma}}}}$ & & $0$\\
         \hline
         $\vdots$  & &   & & & &  &  $\vdots$  \\
         \hline
         $s_{\underline{i}^*(j')}^b$ &  & & & & & & $0$\\
         $\vdots$ &  & & & & & & $\vdots$ \\
         $s_{\overline{i}^*(j')}^b$  &  & & & & & & $0$    \\ 
         \hline
          $\vdots$  &  & & & & & & $\vdots$    \\
        \hline
        &    $0$      &   $\dots$    & $0$ &  $\dots$ & $0$ & $\dots$  & $0$
  \end{tabular}
  \end{footnotesize}
  \end{center}

Since  $k^b \in \hat{\mathcal{I}}_{k^b}$ and the conditional posteriors of all signal realizations in $\hat{\mathcal{I}}_{k^b}$ are the same, $\overline{\pi}_{k^b}^b$ is equal to the weighted average of those conditional posteriors:
\begin{footnotesize}
\begin{align}
\overline{\pi}_{k^b}^b & = \frac{ \sum_{i \in \hat{\mathcal{I}}_{k^b}} \overline{\pi}_i^b \sum_{j \in S^s_\Xi} (\overline{\alpha}_{ij} + \underline{\alpha}_{ij}) }{ \sum_{i \in \hat{\mathcal{I}}_{k^b}}  \sum_{j \in S_\Xi^s} (\overline{\alpha}_{ij} + \underline{\alpha}_{ij}) }  = \frac{ \sum_{i \in \hat{\mathcal{I}}_{k^b}}  \sum_{j \in S^s_\Xi}\overline{\alpha}_{ij} }{ \sum_{i \in \hat{\mathcal{I}}_{k^b}}  \sum_{j \in S^s_\Xi} (\overline{\alpha}_{ij} + \underline{\alpha}_{ij}) } \nonumber \\
& = \frac{  \sum_{ i \in \hat{\mathcal{I}}_{k^b} } \bigg{[} \sum_{ j \leq k^s-1 } \overbrace{\cancel{\overline{\alpha}_{ij}}}^{=0 \textnormal{ by \hyperref[perfect correlation proof induction hypothesis]{IH\ref*{perfect correlation proof induction hypothesis}}}  } + \sum_{ j \in \tilde{\mathcal{J}}_{k^s} } \overline{\alpha}_{ij}  + \sum_{j \in S^s_\Xi \mid j \geq k^s, j \notin \tilde{\mathcal{J}}_{k^s} } \overbrace{\cancel{\overline{\alpha}_{ij}}}^{=0 \textnormal{ by \hyperref[existence of set I* lemma]{L\ref*{existence of set I* lemma}}}}  \bigg{]}    } { \sum_{ i \in \hat{\mathcal{I}}_{k^b} } \bigg{[} \sum_{ j \leq k^s-1 } \underbrace{(\cancel{\overline{\alpha}_{ij} +  \underline{\alpha}_{ij}})}_{=0 \textnormal{ by \hyperref[perfect correlation proof induction hypothesis]{IH\ref*{perfect correlation proof induction hypothesis}}}} + \sum_{ j \in \tilde{\mathcal{J}}_{k^s} } (\overline{\alpha}_{ij} +  \underline{\alpha}_{ij})  + \sum_{ j \in S^s_\Xi \mid j \geq k^s, j \notin \tilde{\mathcal{J}}_{k^s} } (\underbrace{ \cancel{\overline{\alpha}_{ij}} }_{=0 \textnormal{ by \hyperref[existence of set I* lemma]{L\ref*{existence of set I* lemma}}}} + \underline{\alpha}_{ij})  \bigg{]}  } \nonumber \\
& = \frac{  \sum_{ i \in \hat{\mathcal{I}}_{k^b} }  \sum_{ j \in \tilde{\mathcal{J}}_{k^s} } \overline{\alpha}_{ij}      } { \sum_{ i \in \hat{\mathcal{I}}_{k^b} } \sum_{ j \in \tilde{\mathcal{J}}_{k^s} } (\overline{\alpha}_{ij} +  \underline{\alpha}_{ij})  + \sum_{ i \in \hat{\mathcal{I}}_{k^b} } \sum_{ j \in S^s_\Xi \mid j \geq k^s, j \notin \tilde{\mathcal{J}}_{k^s} } \underline{\alpha}_{ij} }  \nonumber \\
&\leq  \frac{  \sum_{ i \in \hat{\mathcal{I}}_{k^b} }  \sum_{ j \in \tilde{\mathcal{J}}_{k^s} } \overline{\alpha}_{ij}      } { \sum_{ i \in \hat{\mathcal{I}}_{k^b} } \sum_{ j \in \tilde{\mathcal{J}}_{k^s} } (\overline{\alpha}_{ij} +  \underline{\alpha}_{ij})    }. \label{eqn: upper bound on mukb}
\end{align}
\end{footnotesize}

If  $j' \in \tilde{\mathcal{J}}_{k^s}$, then $j' \geq k^s$ and $\mathcal{I}^*(j') = \hat{\mathcal{I}}_{k^b}$. \hyperref[set tildeJk is non-empty]{Lemma \ref*{set tildeJk is non-empty}} guarantees that such $j'$ exist. \hyperref[existence of set I* lemma]{Lemma \ref*{existence of set I* lemma}} and \hyperref[perfect correlation proof induction hypothesis]{Induction hypothesis \ref*{perfect correlation proof induction hypothesis}}  imply that $\underline{\alpha}_{ij'} = 0$ for all $i \notin \hat{\mathcal{I}}_{k^b} = \mathcal{I}^*(j') $.  
\begin{center}
  \begin{footnotesize}
  \begin{tabular} {c|c c c |c c c  |c }
         $\underline{\theta} \in \Xi$ & $s_1^s$ & \dots & $s_{k^s-1}^s$  &  $\dots$   &  $s_{j'}^s$ &   $\dots$     \\ \hline
         $s_1^b$    &  &  & &  & $\underbrace{0}_{\textnormal{by \hyperref[perfect correlation proof induction hypothesis]{IH\ref*{perfect correlation proof induction hypothesis}}}}$  & & $0$  \\
         $\vdots$    &  &  & & &  $\vdots$  & & $\vdots$  \\
         $s_{k^b-1}^b$    &  &  & &  & $\underbrace{0}_{\textnormal{by \hyperref[perfect correlation proof induction hypothesis]{IH\ref*{perfect correlation proof induction hypothesis}}}}$ & & $0$  \\
         \hline
         $s_{k^b}^b = s_{\underline{i}^*(j')}^b$  & $\underbrace{0}_{\textnormal{by \hyperref[perfect correlation proof induction hypothesis]{IH\ref*{perfect correlation proof induction hypothesis}}}}$  &  $\dots$  &  $\underbrace{0}_{\textnormal{by \hyperref[perfect correlation proof induction hypothesis]{IH\ref*{perfect correlation proof induction hypothesis}}}}$ & & & & $0$  \\
         $\vdots$ & $\vdots$ & $\ddots$ &  $\vdots$ & & & & $\vdots$ \\
         $s_{\max \hat{\mathcal{I}}_{k^b}}^b = s_{\overline{i}^*(j')}^b$  & $\underbrace{0}_{\textnormal{by \hyperref[perfect correlation proof induction hypothesis]{IH\ref*{perfect correlation proof induction hypothesis}}}}$ & $\dots$ & $\underbrace{0}_{\textnormal{by \hyperref[perfect correlation proof induction hypothesis]{IH\ref*{perfect correlation proof induction hypothesis}}}}$ & & & & $0$    \\
         \hline
         $s_{\overline{i}^*(j')+1}^b$ & & & & &  $\underbrace{0}_{\textnormal{by \hyperref[existence of set I* lemma]{L\ref*{existence of set I* lemma}}}}$ & & $0$   \\
         $\vdots$ & &  &  & & $\vdots$ & & $\vdots$  \\
         $s_I^b$  & & & & &   $\underbrace{0}_{\textnormal{by \hyperref[existence of set I* lemma]{L\ref*{existence of set I* lemma}}}}$ &  & $0$   \\
         \hline
          & $0$ & $\dots$   &  $0$ &  $\dots$ & $0$ & $\dots$  & $0$  
  \end{tabular}
  \end{footnotesize}
  \end{center}

From the ordering convention, it follows that  $\overline{\pi}_{k^s}^s$ is  weakly higher than the weighted average of the posteriors of signal realizations from $\tilde{\mathcal{J}}_{k^s}$:
\begin{footnotesize}
\begin{align}
\overline{\pi}_{k^s}^s \geq \frac{\sum_{j \in \tilde{\mathcal{J}}_{k^s}} \overline{\pi}_j^s\sum_{i \in S^b_\Xi}(\overline{\alpha}_{ij} + \underline{\alpha}_{ij}) }{ \sum_{j \in \tilde{\mathcal{J}}_{k^s}} \sum_{i \in S^b_\Xi}(\overline{\alpha}_{ij} + \underline{\alpha}_{ij}) } &=  \frac{\sum_{j \in \tilde{\mathcal{J}}_{k^s}} \sum_{i \in S^b_\Xi} \overline{\alpha}_{ij} }{ \sum_{j \in \tilde{\mathcal{J}}_{k^s}} \sum_{i \in S^b_\Xi}(\overline{\alpha}_{ij} + \underline{\alpha}_{ij}) } \nonumber \\
& =  \frac{\sum_{j \in \tilde{\mathcal{J}}_{k^s}} \big{[} \sum_{i \in \hat{\mathcal{I}}_{k^b}}\overline{\alpha}_{ij}  +\sum_{i \notin \hat{\mathcal{I}}_{k^b}}\overline{\alpha}_{ij} \big{]} }{ \sum_{j \in \tilde{\mathcal{J}}_{k^s}} \bigg{[} \sum_{i \in \hat{\mathcal{I}}_{k^b}} (\overline{\alpha}_{ij} + \underline{\alpha}_{ij})  +\sum_{i \notin \hat{\mathcal{I}}_{k^b}}(\overline{\alpha}_{ij} + \underbrace{\cancel{\underline{\alpha}_{ij}}}_{= 0 \textnormal{ by \hyperref[existence of set I* lemma]{L\ref*{existence of set I* lemma}} \&  \hyperref[perfect correlation proof induction hypothesis]{IH\ref*{perfect correlation proof induction hypothesis}} }})\bigg{]} } \nonumber \\
&=  \frac{\sum_{j \in \tilde{\mathcal{J}}_{k^s}}  \sum_{i \in \hat{\mathcal{I}}_{k^b}}\overline{\alpha}_{ij}  + \sum_{j \in \tilde{\mathcal{J}}_{k^s}} \sum_{i \notin \hat{\mathcal{I}}_{k^b}}\overline{\alpha}_{ij} }{ \sum_{j \in \tilde{\mathcal{J}}_{k^s}}  \sum_{i \in \hat{\mathcal{I}}_{k^b}} (\overline{\alpha}_{ij} + \underline{\alpha}_{ij})  + \sum_{j \in \tilde{\mathcal{J}}_{k^s}}\sum_{i \notin \hat{\mathcal{I}}_{k^b}} \overline{\alpha}_{ij}  } \nonumber \\
& \geq \frac{\sum_{j \in \tilde{\mathcal{J}}_{k^s}}  \sum_{i \in \hat{\mathcal{I}}_{k^b}}\overline{\alpha}_{ij}  }{ \sum_{j \in \tilde{\mathcal{J}}_{k^s}}  \sum_{i \in \hat{\mathcal{I}}_{k^b}} (\overline{\alpha}_{ij} + \underline{\alpha}_{ij})    }. \label{eqn: lower bound on muks}
\end{align}
\end{footnotesize}

Combining the conclusions from \eqref{eqn: upper bound on mukb} and \eqref{eqn: lower bound on muks}, we obtain
\begin{equation}
\overline{\pi}_{k^b}^b \leq \frac{\sum_{j \in \tilde{\mathcal{J}}_{k^s}}  \sum_{i \in \hat{\mathcal{I}}_{k^b}}\overline{\alpha}_{ij}  }{ \sum_{j \in \tilde{\mathcal{J}}_{k^s}}  \sum_{i \in \hat{\mathcal{I}}_{k^b}} (\overline{\alpha}_{ij} + \underline{\alpha}_{ij})    } \leq \overline{\pi}_{k^s}^s \ \Rightarrow \ \overline{\pi}_{k^b}^b \leq \overline{\pi}_{k^s}^s. \label{eqn: mukb less than muks}
\end{equation}

Combining \eqref{eqn: muks less than mukb} and \eqref{eqn: mukb less than muks}, we get $\overline{\pi}_{k^s}^s = \overline{\pi}_{k^b}^b$, and moreover:
\begin{equation}
\overline{\pi}_{k^b}^b = \frac{  \sum_{ j \in \hat{\mathcal{J}}_{k^s} }  \sum_{i \in \tilde{\mathcal{I}}_{k^b} } \overline{\alpha}_{ij}      } { \sum_{ j \in \hat{\mathcal{J}}_{k^s} } \sum_{ i \in \tilde{\mathcal{I}}_{k^b} } (\overline{\alpha}_{ij} +  \underline{\alpha}_{ij})    } = \frac{\sum_{j \in \tilde{\mathcal{J}}_{k^s}}  \sum_{i \in \hat{\mathcal{I}}_{k^b}}\overline{\alpha}_{ij}  }{ \sum_{j \in \tilde{\mathcal{J}}_{k^s}}  \sum_{i \in \hat{\mathcal{I}}_{k^b}} (\overline{\alpha}_{ij} + \underline{\alpha}_{ij})    } = \overline{\pi}_{k^s}^s . \label{eqn: mukb equals muks}
\end{equation}

\begin{claim} \label{claim: set tildeIJk is subset of set hatIJk}
$\tilde{\mathcal{I}}_{k^b} \subseteq \hat{\mathcal{I}}_{k^b}$ and $ \tilde{\mathcal{J}}_{k^s} \subseteq \hat{\mathcal{J}}_{k^s}$.
\end{claim} 
\begin{proof}
To see that $\tilde{\mathcal{I}}_{k^b} \subseteq \hat{\mathcal{I}}_{k^b}$, recall that we have shown above that
\begin{equation*}
 \overline{\pi}_{k^b}^b \geq \frac{\sum_{i \in \tilde{\mathcal{I}}_{k^b}} \overline{\pi}_i^b\sum_{j \in S^s_\Xi}(\overline{\alpha}_{ij} + \underline{\alpha}_{ij}) }{ \sum_{i \in \tilde{\mathcal{I}}_{k^b}} \sum_{j \in S^s_\Xi}(\overline{\alpha}_{ij} + \underline{\alpha}_{ij}) }  \geq \frac{\sum_{i \in \tilde{\mathcal{I}}_{k^b}}  \sum_{j \in \hat{\mathcal{J}}_{k^s}}\overline{\alpha}_{ij}  }{ \sum_{i \in \tilde{\mathcal{I}}_{k^b}}  \sum_{j \in \hat{\mathcal{J}}_{k^s}} (\overline{\alpha}_{ij} + \underline{\alpha}_{ij})    } =\overline{\pi}_{k^s}^s = \overline{\pi}_{k^b}^b,
\end{equation*}
i.e. that the weighted average of the posteriors in $\tilde{\mathcal{I}}_{k^b}$ is equal to $\overline{\pi}_{k^b}^b$.  If $i' \in \tilde{\mathcal{I}}_{k^b}$, then $i' \geq k^b$ by definition, but then we know from the ordering convention that $\overline{\pi}_{k^b}^b \geq \overline{\pi}_{i'}^b$ for any $i' \in \tilde{\mathcal{I}}_{k^b}$, which then immediately implies $\overline{\pi}^b_{k^b} = \overline{\pi}_{i'}^b$ for any $i' \in \tilde{\mathcal{I}}_{k^b}$, and therefore $\tilde{\mathcal{I}}_{k^b} \subseteq \hat{\mathcal{I}}_{k^b}$. The proof of $\tilde{\mathcal{J}}_{k^s} \subseteq \hat{\mathcal{J}}_{k^s}$ follows exactly the same lines. 
\end{proof}

\begin{claim} \label{claim: alphas in low state are zero for i in hatIk and j outside hatJk}
  $\underline{\alpha}_{ij} = 0$ for all $i \in \hat{\mathcal{I}}_{k^b}$ and $j \in S_\Xi^s \setminus \hat{\mathcal{J}}_{k^s}$.
\end{claim}
\begin{claim} \label{claim: alphas in low state are zero for i outside hatIk and j in hatJk}
  $\underline{\alpha}_{ij} = 0$ for all $j \in \hat{\mathcal{J}}_{k^s}$ and $i \in S^b_\Xi \setminus \hat{\mathcal{I}}_{k^b}$.
\end{claim}

The proofs of Claims  \hyperref[claim: alphas in low state are zero for i in hatIk and j outside hatJk]{\ref*{claim: alphas in low state are zero for i in hatIk and j outside hatJk}} and \hyperref[claim: alphas in low state are zero for i outside hatIk and j in hatJk]{\ref*{claim: alphas in low state are zero for i outside hatIk and j in hatJk}} are analogous, hence we only prove \hyperref[claim: alphas in low state are zero for i in hatIk and j outside hatJk]{Claim \ref*{claim: alphas in low state are zero for i in hatIk and j outside hatJk}}.
\begin{proof}[Proof of Claim \ref*{claim: alphas in low state are zero for i in hatIk and j outside hatJk}]

If $j' \in S^s_\Xi \setminus \hat{\mathcal{J}}_{k^s}$, then either $j' \leq k^s-1$ or $j' \geq k^s$. If $j' \leq k^s-1$, then $\underline{\alpha}_{ij'} = 0$ for all $i \in \hat{\mathcal{I}}_{k^b}$ by  \hyperref[perfect correlation proof induction hypothesis]{Induction hypothesis \ref*{perfect correlation proof induction hypothesis}}. To see that the same is true for $j' \geq k^s$, combine \eqref{eqn: upper bound on mukb} and \eqref{eqn: mukb equals muks} to obtain
\begin{small}
\begin{equation*}
\overline{\pi}^b_{k^b} = \frac{  \sum_{ i \in \hat{\mathcal{I}}_{k^b} }  \sum_{ j \in \tilde{\mathcal{J}}_{k^s} } \overline{\alpha}_{ij}      } { \sum_{ i \in \hat{\mathcal{I}}_{k^b} } \sum_{ j \in \tilde{\mathcal{J}}_{k^s} } (\overline{\alpha}_{ij} +  \underline{\alpha}_{ij})  + \sum_{ i \in \hat{\mathcal{I}}_{k^b} } \sum_{ j \in S^s_\Xi \mid j \geq k^s, j \notin \tilde{\mathcal{J}}_{k^s} } \underline{\alpha}_{ij} } =  \frac{  \sum_{ i \in \hat{\mathcal{I}}_{k^b} }  \sum_{ j \in \tilde{\mathcal{J}}_{k^s} } \overline{\alpha}_{ij}      } { \sum_{ i \in \hat{\mathcal{I}}_{k^b} } \sum_{ j \in \tilde{\mathcal{J}}_{k^s} } (\overline{\alpha}_{ij} +  \underline{\alpha}_{ij})    }.
\end{equation*}
\end{small}
If the numerator $\sum_{ i \in \hat{\mathcal{I}}_{k^b} }  \sum_{ j \in \tilde{\mathcal{J}}_{k^s} } \overline{\alpha}_{ij} = 0$, then $\overline{\pi}^b_{k^b} = 0$ and $\left(S^s_\Xi  \setminus \hat{\mathcal{J}}_{k^s} \right)\cap \{ j \geq k^s\} = \emptyset$, so there is nothing to prove. If the numerator is strictly positive, then the equality above implies that $\sum_{ i \in \hat{\mathcal{I}}_{k^b} } \sum_{ j \in S^s_\Xi \mid j \geq k^s, j \notin \tilde{\mathcal{J}}_{k^s} } \underline{\alpha}_{ij} = 0$, which in turn implies that $\underline{\alpha}_{ij'} = 0$ for all $i \in \hat{\mathcal{I}}_{k^b}$ and $j' \geq k^s$ such that $j' \notin \tilde{\mathcal{J}}_{k^s}$. Since $\tilde{\mathcal{J}}_{k^s} \subseteq \hat{\mathcal{J}}_{k^s}$ by \hyperref[claim: set tildeIJk is subset of set hatIJk]{Claim \ref*{claim: set tildeIJk is subset of set hatIJk}}, we have $j' \notin \hat{\mathcal{J}}_{k^s} \implies j' \notin \tilde {\mathcal{J}}_{k^s}$, which concludes the proof.
\end{proof}

We conclude the proof of the step case by establishing the following two claims:
\begin{claim}\label{claim: alphas in high state are zero for i in hatIk and j outside hatJk}
$\overline{\alpha}_{ij} = 0$ for all $i \in \hat{\mathcal{I}}_{k^b}$ and $j \in S^s_\Xi \setminus \hat{\mathcal{J}}_{k^s}$.
\end{claim}
\begin{claim}\label{claim: alphas in high state are zero for i outside hatIk and j in hatJk}
$\overline{\alpha}_{ij} = 0$ for all $j \in \hat{\mathcal{J}}_{k^s}$ and $i \in S^b_\Xi \setminus \hat{\mathcal{I}}_{k^b}$.
\end{claim}
The proofs of Claims  \hyperref[claim: alphas in high state are zero for i in hatIk and j outside hatJk]{\ref*{claim: alphas in high state are zero for i in hatIk and j outside hatJk}} and \hyperref[claim: alphas in high state are zero for i outside hatIk and j in hatJk]{\ref*{claim: alphas in high state are zero for i outside hatIk and j in hatJk}} are analogous, hence we only prove \hyperref[claim: alphas in high state are zero for i in hatIk and j outside hatJk]{Claim \ref*{claim: alphas in high state are zero for i in hatIk and j outside hatJk}}.
\begin{proof}[Proof of Claim \ref*{claim: alphas in high state are zero for i in hatIk and j outside hatJk}]
Let $j' \in S^s_\Xi \setminus \hat{\mathcal{J}}_{k^s}$. If $j' \leq k^s-1$, then $\overline{\alpha}_{ij'} = 0$ for all $i \in \hat{\mathcal{I}}_{k^b}$ by  \hyperref[perfect correlation proof induction hypothesis]{Induction hypothesis \ref*{perfect correlation proof induction hypothesis}}. Let $j' > \max \hat{\mathcal{J}}_{k^s}$.  Since $\tilde{\mathcal{J}}_{k^s} \subseteq \hat{\mathcal{J}}_{k^s}$ by \hyperref[claim: set tildeIJk is subset of set hatIJk]{Claim \ref*{claim: set tildeIJk is subset of set hatIJk}}, we have $j' \notin \tilde{\mathcal{J}}_{k^s}$, then $\mathcal{I}^*(j') \neq \hat{\mathcal{I}}_{k^b}$. The only possibility is $\min \mathcal{I}^*(j') > \max \hat{\mathcal{I}}_{k^b}$. \hyperref[existence of set I* lemma]{Lemma \ref*{existence of set I* lemma}} then implies $\overline{\alpha}_{ij'} = 0$ for all $i \in \hat{\mathcal{I}}_{k^b}$.
\end{proof}
This concludes the proof of the step case in \hyperref[perfect correlation appendix: step case of the induction lemma]{Lemma \ref*{perfect correlation appendix: step case of the induction lemma}}.
\end{proof}

To complete the induction, observe first that the two sides must be exhausted simultaneously. Suppose, for a contradiction, that $\max \hat{\mathcal{I}}_{k^b}=I$ but $\max \hat{\mathcal{J}}_{k^s}<J$ at a given step. For any $j>\max \hat{\mathcal{J}}_{k^s}$, the ordering convention implies that its conditional posterior differs from the conditional posterior of every seller signal realization $j'\leq \max \hat{\mathcal{J}}_{k^s}$. By \hyperref[perfect correlation proof induction hypothesis]{Induction hypothesis \ref*{perfect correlation proof induction hypothesis}}, the conditional posterior beliefs attained by both sides before the current blocks coincide, while the proof of the step case establishes that $(\underline{\pi}_{k^b}^b,\overline{\pi}_{k^b}^b) = (\underline{\pi}_{k^s}^s,\overline{\pi}_{k^s}^s)$. Hence the posterior of $j$ differs from that of every $i\in S_\Xi^b$. \hyperref[perfect correlation proof induction hypothesis]{Induction hypothesis \ref*{perfect correlation proof induction hypothesis}} together with \hyperref[perfect correlation appendix: step case of the induction lemma]{Lemma \ref*{perfect correlation appendix: step case of the induction lemma}} therefore implies $\underline{\alpha}_{ij}=\overline{\alpha}_{ij}=0$ for all $i\in S_\Xi^b$, contradicting $j\in S_\Xi^s$. Thus the buyer's side cannot be exhausted before the seller's side. The reverse claim follows analogously. 

If neither side is exhausted, define the next blocks via $k^{b\prime}=\max\hat{\mathcal{I}}_{k^b}+1$ and $k^{s\prime}=\max\hat{\mathcal{J}}_{k^s}+1$. By the ordering convention, the equality of conditional posteriors in the current blocks, and the proof of the step case, \hyperref[perfect correlation proof induction hypothesis]{Induction hypothesis \ref*{perfect correlation proof induction hypothesis}} continues to hold with $k^{b\prime}$ and $k^{s\prime}$ in place of $k^b$ and $k^s$. Since $S_\Xi^b$ and $S_\Xi^s$ are finite, the induction terminates after finitely many steps and establishes \hyperref[common knowledge of conditional beliefs: proposition]{Proposition \ref*{common knowledge of conditional beliefs: proposition}}.
\end{proof} %end of proof of \hyperref[common knowledge of conditional beliefs: proposition]{Proposition \ref*{common knowledge of conditional beliefs: proposition}}

 Since $\Xi = \{ \underline{\theta}, \overline{\theta} \} \subseteq \Theta$ was chosen arbitrarily, we can apply \hyperref[common knowledge of conditional beliefs: proposition]{Proposition \ref*{common knowledge of conditional beliefs: proposition}} to any pair of states. Observe that the conditional posteriors induced by the $k$-th signal realization of player $p$ can be obtained from the unconditional posteriors as follows:
\begin{equation*}
\left( \frac{\mu_k^p(\underline{\theta})}{\mu_k^p(\underline{\theta}) + \mu_k^p(\overline{\theta})}, \ \frac{\mu_k^p(\overline{\theta})}{\mu_k^p(\underline{\theta}) + \mu_k^p(\overline{\theta})} \right) \textnormal{ for each } k \in S^p.
\end{equation*}
as long as $\mu_k^p(\underline{\theta}) + \mu_k^p(\overline{\theta}) > 0$. 

We establish the contrapositive statement to \hyperref[perfect correlation of signal realizations lemma]{Theorem \ref*{perfect correlation of signal realizations lemma}}. Pick a pair of signal realizations $i \in S^b$ and $j \in S^s$ and suppose that there is a state $\hat{\theta} \in \Theta$ such that $\alpha_{ij}(\hat{\theta}) > 0$. This implies $\mu_i^b(\hat{\theta}) > 0$ and $\mu_j^s(\hat{\theta}) > 0$, and thus the corresponding conditional posteriors are well-defined for any pair $\{\theta, \hat{\theta} \}$ for all $\theta \in \Theta \setminus \{ \hat{\theta} \}$. \hyperref[common knowledge of conditional beliefs: proposition]{Proposition \ref*{common knowledge of conditional beliefs: proposition}} implies that the conditional posteriors of the two parties are equal:
\begin{equation*}
\frac{\mu_i^b(\hat{\theta})}{\mu_i^b(\hat{\theta}) + \mu_i^b(\theta)} = \frac{\mu_j^s(\hat{\theta})}{\mu_j^s(\hat{\theta}) + \mu_j^s(\theta)} \textnormal{ for all } \theta \in \Theta \setminus \{ \hat{\theta} \},
\end{equation*}
which in turn implies that the likelihood ratios are equal:
\begin{equation}
  \label{eqn: likelihood ratios equal}
\frac{\mu_i^b(\theta)}{\mu_i^b(\hat{\theta})} = \frac{\mu_j^s(\theta)}{\mu_j^s(\hat{\theta})} \textnormal{ for all } \theta \in \Theta. \tag{LR}
\end{equation}

Summing both sides of  \eqref{eqn: likelihood ratios equal} over all $\theta \in \Theta$ yields:
\begin{equation*}
\sum_{\theta \in \Theta}  \frac{\mu_i^b(\theta)}{\mu_i^b(\hat{\theta})} = \sum_{\theta \in \Theta}  \frac{\mu_j^s(\theta)}{\mu_j^s(\hat{\theta})} \Rightarrow \frac{1}{\mu_i^b(\hat{\theta})} = \frac{1}{\mu_j^s(\hat{\theta})} \Rightarrow \mu_i^b(\hat{\theta}) = \mu_j^s(\hat{\theta}),
\end{equation*}
which implies that $\mu_i^b(\theta) = \mu_j^s(\theta) \textnormal{ for all } \theta \in \Theta$ by \eqref{eqn: likelihood ratios equal}, i.e. $\mu_i^b = \mu_j^s$.

This concludes the proof of \hyperref[perfect correlation of signal realizations lemma]{Theorem \ref*{perfect correlation of signal realizations lemma}}.
\end{proof} %end of proof of Theorem \ref*{common knowledge of beliefs: theorem}

%%%%%%%%%%%%%%%%%%%%%%%%%%%%%%%%%%%%%%%%%%%%%%%%%%%%%%%%%%%%%%%%%%%%%%%%%%%%%%%%%%%%%%%%%%%%%%%%%%%%%%%%%%%%
%%%%%%%%%%%%%%%%%%%%%%%%%%%%%%%%%%%%%%%%%%%%%%%%%%%%%%%%%%%%%%%%%%%%%%%%%%%%%%%%%%%%%%%%%%%%%%%%%%%%%%%%%%%%
%%%%%%%%%%%%%%%%%%%%%%%%%%%%%%%%%%%%%%%%%%%%%%%%%%%%%%%%%%%%%%%%%%%%%%%%%%%%%%%%%%%%%%%%%%%%%%%%%%%%%%%%%%%%

% RESTRICTED EX ANTE INCENTIVE COMPATIBILITY IS WITHOUT LOSS OF GENERALITY

\section{Proof of Lemma \ref{restricted ex ante incentive compatibility is without loss of generality lemma} (Restricted deviations are wlog)}
\label{restricted ex ante incentive compatibility is without loss of generality proof}

\begin{proof}[Proof of Lemma \ref{restricted ex ante incentive compatibility is without loss of generality lemma}]

We establish the claim for the buyer. The argument for the seller is identical. The ``only if'' direction is trivial: if there is a profitable restricted deviation, then there is a profitable deviation. To establish the ``if'' direction, we show that if there is a profitable deviation, then there is a profitable restricted deviation. 

To that end, suppose there is $\tilde{S}^b \subset \mathbb{N}$ and $|\tilde{S}^b| < \infty$,  $\tilde{\alpha} \in \Delta \big{(}\Theta \times  \tilde{S}^b \times S^s  \big{)}$ with $\marg_{\Theta \times S^s} \tilde{\alpha} = \marg_{\Theta \times S^s} \alpha$, and $ \tilde{\mathbf{m}}^b: \tilde{S}^b \rightarrow S^b \cup \{ m_{ \emptyset }^b\}$, such that
\begin{align*}
 \sum_{\theta \in \Theta} \sum_{s^b \in \tilde{S}^b} \sum_{s^s \in S^s}  &\tilde{\alpha}(\theta, s^b, s^s) U^b(\theta, \tilde{\mathbf{m}}^b(s^b), s^s)  - {\entcost}^b(\tilde{\alpha})   \\
 & > \sum_{\theta \in \Theta} \sum_{s^b \in S^b} \sum_{s^s \in S^s}  \alpha(\theta, s^b, s^s) U^b(\theta, s^b, s^s)  - {\entcost}^b(\alpha).
\end{align*}

Define $\tilde{\mathcal{X}}^b(s^b) \equiv \{x^b \in \tilde{S}^b | \tilde{\mathbf{m}}^b(x^b) = s^b \}$ and $\tilde{\mathcal{X}}^b(m_{\emptyset}^b) \equiv \{x^b \in \tilde{S}^b | \tilde{\mathbf{m}}^b(x^b) = m_{\emptyset}^b \}$, the sets that collect the deviating signal realizations that induce each report under $\tilde{\mathbf{m}}^b$. Define the restricted information structure as:
\begin{align*}
\tilde{\alpha}_R (\theta, s^b, s^s) &\equiv \sum_{x^b \in \tilde{\mathcal{X}}^b(s^b) } \tilde{\alpha} (\theta, x^b, s^s)  \quad  \forall \ s^b \in S^b, \\
 \tilde{\alpha}_R (\theta, s^b_{\emptyset}, s^s) &\equiv \sum_{x^b \in \tilde{\mathcal{X}}^b(m_{\emptyset}^b) } \tilde{\alpha} (\theta, x^b, s^s).
\end{align*}

The restricted information structure preserves the joint marginal over $\Theta \times S^s$, and therefore satisfies the marginal constraints. Indeed, 
\begin{align*}
\sum_{s^b \in S^b} \tilde{\alpha}_R (\theta, s^b, s^s) + \tilde{\alpha}_R (\theta, s^b_{\emptyset}, s^s) &= \sum_{s^b \in S^b}  \sum_{x^b \in \tilde{\mathcal{X}}^b(s^b) } \tilde{\alpha} (\theta, x^b, s^s) +    \sum_{x^b \in \tilde{\mathcal{X}}^b(m_{\emptyset}^b) } \tilde{\alpha} (\theta, x^b, s^s)    \\
&= \sum_{x^b \in \tilde{S}^b}  \tilde{\alpha} (\theta, x^b, s^s) \quad \textnormal{for every $\theta \in \Theta$ and $s^s \in S^s$.}
\end{align*}

 By construction, we also obtain
 \begin{equation*}
  \sum_{\theta \in \Theta} \sum_{s^b \in S^b} \sum_{s^s \in S^s}  \tilde{\alpha}_R(\theta, s^b, s^s) U^b(\theta, s^b, s^s) =  \sum_{\theta \in \Theta} \sum_{x^b \in \tilde{S}^b} \sum_{s^s \in S^s}  \tilde{\alpha}(\theta, x^b, s^s) U^b(\theta, \tilde{\mathbf{m}}^b(x^b), s^s),
 \end{equation*}
 i.e. the  gross payoff of the buyer under the restricted information structure is equal to the gross payoff of the buyer under the original deviating information structure.

By construction, $\tilde{\alpha}_R$ is obtained from $\tilde{\alpha}$ by a deterministic garbling: all realizations inducing the same report are pooled into a single realization. It follows that the expected entropy of the buyer's distribution of posteriors over $\Theta$ is weakly higher under $\tilde{\alpha}_R$ than under $\tilde{\alpha}$, and therefore $\entcost^b(\tilde{\alpha}_R)\leq \entcost^b(\tilde{\alpha})$. Since the two deviations induce the same gross payoff, the buyer's net payoff under the restricted deviation is weakly higher than under the original deviation. The latter is strictly profitable by assumption, so the restricted deviation is strictly profitable as well.
\end{proof}

%%%%%%%%%%%%%%%%%%%%%%%%%%%%%%%%%%%%%%%%%%%%%%%%%%%%%%%%%%%%%%%%%%%%%%%%%%%%%%%%%%%%%%%%%%%%%%%%%%%%%%%%%%%%
%%%%%%%%%%%%%%%%%%%%%%%%%%%%%%%%%%%%%%%%%%%%%%%%%%%%%%%%%%%%%%%%%%%%%%%%%%%%%%%%%%%%%%%%%%%%%%%%%%%%%%%%%%%%
%%%%%%%%%%%%%%%%%%%%%%%%%%%%%%%%%%%%%%%%%%%%%%%%%%%%%%%%%%%%%%%%%%%%%%%%%%%%%%%%%%%%%%%%%%%%%%%%%%%%%%%%%%%%

% STRICTLY POSITIVE POSTERIORS

\section{Proof of Lemma \ref{all posteriors must be strictly positive lemma} (Strictly positive posteriors)}

\label{all posteriors must be strictly positive proof}

\begin{proof}[Proof of Lemma \ref{all posteriors must be strictly positive lemma}]
We prove the lemma for the buyer only (the proof for the seller is analogous) and under the normalization $\chi^b=1$. The normalization is for notational simplicity and without loss. Indeed, since $\chi^b>0$, dividing the buyer's objective by $\chi^b$ and applying the argument below to the normalized payoffs $u^b/\chi^b$ and transfers $t^b/\chi^b$ yields the general result. We distinguish two cases. \textbf{Case 1.} $|S^b|=1$:  by Bayes-plausibility we have $\mu_1^b(\theta)=\mu_0(\theta)>0$ for any $\theta \in \Theta$, hence the statement of the lemma holds trivially.  \textbf{Case 2.} $|S^b|>1$: suppose for a contradiction that there is $\theta' \in \Theta$ such that after receiving signal realization $s_1^b$ the buyer puts probability zero on state $\theta'$, i.e. $\mu_1^b(\theta')=0$.  Since the labels of signal realizations do not have any payoff-relevant meaning in our analysis, picking $s_1^b$ is without loss. Let $|S^b|=I$ and $|S^s| = J$. Since $s_1^b$ leads to a zero posterior on $\theta'$, we have $\alpha_{1j}(\theta')=0$ for all $s_j^s \in S^s$.

Observe that at least one of the $\alpha_{ij}(\theta')$  for some $i \neq 1$ must be strictly positive. Otherwise Bayes-plausibility would imply $\mu_0(\theta')=0$ contradicting the full support assumption. Assume without loss that $\alpha_{r\ell}(\theta')>0$ and consider now an alternative information structure $\tilde{\alpha}$, in which every $\tilde{\alpha}_{ij}(\theta)=\alpha_{ij}(\theta)$ for all pairs $(s_i^b, s_j^s) \in S^b \times S^s $ in all states $\theta \neq \theta'$. In state $\theta'$, we transfer a small probability mass from $(s_r^b, s_{\ell}^s )$ to $(s_1^b, s_{\ell}^s)$, i.e. we have $\tilde{\alpha}_{1\ell}(\theta') = \epsilon$ and $\tilde{\alpha}_{r\ell}(\theta') = \alpha_{r\ell}(\theta') - \epsilon$ for some small $0 <\epsilon<\alpha_{r\ell}(\theta')$, with the rest of the entries in state $\theta'$ unchanged.  Observe that $\marg_{\Theta \times S^s} \tilde{\alpha} = \marg_{\Theta \times S^s} \alpha  $, and hence $\tilde{\alpha}$ can be a feasible deviation for the buyer in \eqref{incentive_compatibility_in_terms_of_information_structure_restricted_same_signal_set_buyer}.
\begin{footnotesize}
\begin{center}
    \begin{tabular}{c|cccccc}
    State $\theta' \in \Theta$       &       $s_1^s$       & $s_2^s$              &        $\dots$  & $s_{\ell}^s$                 &    $\dots$     & $s_J^s$ \\ \hline
    $s_1^b$        & $0$                     & $ 0$                      &        $\dots$  & ${\color{red}\epsilon}$                          &  $\dots$  &           $0$ \\
    $s_2^b$        & $\alpha_{21}(\theta')$ & $\alpha_{22}(\theta')$  &         $\dots$  & $\alpha_{2\ell}(\theta')$   &    $\dots$  & $\alpha_{2J}(\theta')$ \\
    $\vdots$        & $\vdots$              & $\vdots$              &          $\ddots$ &   $\vdots$              &   $\ddots$               & $\vdots$ \\
    $s_r^b$        & $\alpha_{r1}(\theta')$ & $\alpha_{r2}(\theta')$  &         $\dots$  & ${\color{red}\alpha_{r\ell}(\theta')-\epsilon}$   &    $\dots$  & $\alpha_{rJ}(\theta')$ \\
    $\vdots$        & $\vdots$              & $\vdots$              &          $\ddots$ &   $\vdots$              &   $\ddots$               & $\vdots$ \\
    $s_I^b$        & $\alpha_{I1}(\theta')$ & $\alpha_{I2}(\theta')$  &         $\dots$  & $\alpha_{I\ell}(\theta')$   &    $\dots$  & $\alpha_{IJ}(\theta')$ 
    \end{tabular}  
\end{center}
\end{footnotesize}

The  buyer's payoff from the original information structure is given by:
\begin{equation}
\sum_{j=1}^J \sum_{\theta \in \Theta \setminus \{ \theta'\}} \alpha_{1j}(\theta)\big{(}q_{1j}^bu^b(\theta) -t_{1j}^b   \big{)} + \sum_{i=2}^I \sum_{j=1}^J \sum_{\theta \in \Theta} \alpha_{ij}(\theta)\left(q_{ij}^bu^b(\theta) -t_{ij}^b   \right) - {\entcost}^b(\alpha), \label{eq:payoff_original_info_appendix_lemma_strictly_positive}
\end{equation}
where $\entcost^b(\alpha)$ is the cost of the information structure for the buyer:
\begin{align*}
{\entcost}^b(\alpha) = H(\mu_0) &+ \sum_{\theta \in \Theta \setminus \{ \theta'\}}   A_1^b(\theta) \log A_1^b(\theta) - A_1^b \log A_1^b  \\ 
& + \sum_{i \neq 1, r} \left( \sum_{\theta \in \Theta }  A_i^b(\theta) \log A_i^b(\theta) - A_i^b \log A_i^b \right) \\
& + A_r^b(\theta') \log A_r^b(\theta') + \sum_{\theta \in \Theta \setminus \{ \theta'\} }  A_r^b(\theta) \log A_r^b(\theta) - A_r^b \log A_r^b .
\end{align*}

The buyer's payoff from the alternative information structure is given by:
\begin{align}
\epsilon\big{(} q_{1\ell}^b u^b(\theta') - t_{1\ell}^b   \big{)} &+ \sum_{j=1}^J \sum_{\theta \in \Theta \setminus \{ \theta'\}} \alpha_{1j}(\theta)\big{(}q_{1j}^bu^b(\theta) -t_{1j}^b   \big{)} \label{eq:payoff_alternative_info_appendix_lemma_strictly_positive} \\
& + \sum_{i=2}^I \sum_{j=1}^J \sum_{\theta \in \Theta} \alpha_{ij}(\theta)\big{(}q_{ij}^bu^b(\theta) -t_{ij}^b   \big{)} -  \epsilon\big{(} q_{r\ell}^b u^b(\theta') -t_{r\ell}^b   \big{)}  - {\entcost}^b(\tilde{\alpha}),   \nonumber
\end{align}
where ${\entcost}^b(\tilde{\alpha})$ is the cost of the alternative information structure for the buyer:
\begin{align*}
{\entcost}^b(\tilde{\alpha}) = H(\mu_0) &+  \epsilon \log \epsilon + \sum_{\theta \in \Theta \setminus \{ \theta'\}}   A_1^b(\theta) \log A_1^b(\theta) - \left(A_1^b + \epsilon\right) \log \left(A_1^b + \epsilon\right)  \\
& + \sum_{i \neq 1, r} \left( \sum_{\theta \in \Theta }  A_i^b(\theta) \log A_i^b(\theta) - A_i^b \log A_i^b \right) \\
 &+ \left(A_r^b(\theta') - \epsilon\right) \log \left(A_r^b(\theta') - \epsilon\right) + \sum_{\theta \in \Theta \setminus \{ \theta'\}}   A_r^b(\theta) \log A_r^b(\theta)  \\
 &- \left(A_r^b - \epsilon\right) \log \left(A_r^b - \epsilon\right).
\end{align*}

To obtain the gain from this deviation, we subtract \eqref{eq:payoff_original_info_appendix_lemma_strictly_positive} from \eqref{eq:payoff_alternative_info_appendix_lemma_strictly_positive}:
\begin{equation*}
G(\epsilon) \equiv \epsilon\big{(} q_{1\ell}^b u^b(\theta') - t_{1\ell}^b   \big{)} -  \epsilon\big{(} q_{r\ell}^b u^b(\theta') -t_{r\ell}^b   \big{)} + {\entcost}^b(\alpha) - {\entcost}^b(\tilde{\alpha}),
\end{equation*}
The normalized gain from this deviation is $g(\epsilon) \equiv \frac{1}{\epsilon}G(\epsilon)$, and can be written as:
\begin{equation*}
g(\epsilon) = \big{(} q_{1\ell}^b u^b(\theta') - t_{1\ell}^b   \big{)} -  \big{(} q_{r\ell}^b u^b(\theta') -t_{r\ell}^b   \big{)} + \frac{ {\entcost}^b(\alpha) - {\entcost}^b(\tilde{\alpha})}{\epsilon},
\end{equation*}
where the normalized difference in the cost of information is given by:
\begin{align*}
\frac{ {\entcost}^b(\alpha) - {\entcost}^b(\tilde{\alpha})}{\epsilon} = - \log \epsilon &+ \frac{(A_1^b + \epsilon) \log (A_1^b + \epsilon) - A_1^b \log A_1^b}{\epsilon}  \\
&- \frac{(A_r^b(\theta') - \epsilon) \log (A_r^b(\theta') - \epsilon) - A_r^b(\theta') \log A_r^b(\theta')}{\epsilon} \\
&+ \frac{(A_r^b - \epsilon) \log (A_r^b - \epsilon) - A_r^b \log A_r^b}{\epsilon}.
\end{align*}

Observe that we have $A_1^b>0$ since $s_1^b \in \textnormal{supp}(\sigma^b)$ and $A_r^b>0$, $A_r^b(\theta')>0$ by the fact that  $\alpha_{r\ell}(\theta')>0$. Therefore, we obtain the following limits:
\begin{align*}
&\lim_{\epsilon \to 0^+} \frac{(A_1^b + \epsilon) \log (A_1^b + \epsilon) - A_1^b \log A_1^b}{\epsilon} = \log A_1^b + 1, \\
 &\lim_{\epsilon \to 0^+} \frac{(A_r^b(\theta') - \epsilon) \log (A_r^b(\theta') - \epsilon) - A_r^b(\theta') \log A_r^b(\theta')}{\epsilon} = - \log A_r^b(\theta') - 1, \\
 &\lim_{\epsilon \to 0^+} \frac{(A_r^b - \epsilon) \log (A_r^b - \epsilon) - A_r^b \log A_r^b}{\epsilon} = - \log A_r^b - 1,
\end{align*}
and the right-limit of the normalized gain is given by $\lim_{\epsilon \to 0^+} g(\epsilon) = + \infty$. Hence  $g(\epsilon)>0$ for all  small enough $\epsilon>0$, and  therefore $G(\epsilon) = \epsilon g(\epsilon) >0$. Thus, $\tilde{\alpha}$ yields the buyer a strictly higher payoff than $\alpha$, contradicting the optimality of $\alpha$ in \eqref{incentive_compatibility_in_terms_of_information_structure_restricted_same_signal_set_buyer}. It follows that $\mu_1^b(\theta')>0$, and all buyer posteriors thus have full support.
\end{proof}

%%%%%%%%%%%%%%%%%%%%%%%%%%%%%%%%%%%%%%%%%%%%%%%%%%%%%%%%%%%%%%%%%%%%%%%%%%%%%%%%%%%%%%%%%%%%%%%%%%%%%%%%%%%%
%%%%%%%%%%%%%%%%%%%%%%%%%%%%%%%%%%%%%%%%%%%%%%%%%%%%%%%%%%%%%%%%%%%%%%%%%%%%%%%%%%%%%%%%%%%%%%%%%%%%%%%%%%%%
%%%%%%%%%%%%%%%%%%%%%%%%%%%%%%%%%%%%%%%%%%%%%%%%%%%%%%%%%%%%%%%%%%%%%%%%%%%%%%%%%%%%%%%%%%%%%%%%%%%%%%%%%%%%

% GLOBAL IMPLEMENTABILITY LEMMA

\section{Proof of Lemma \ref{global implementability lemma} (Implementability conditions)}
\label{proof of global implementability lemma}

\begin{proof}[Proof of Lemma \ref{global implementability lemma}]
  
We prove the lemma for the buyer only (the proof for the seller is analogous) and under the normalization $\chi^b=1$. The normalization is for notational simplicity and without loss. Indeed, since $\chi^b>0$, dividing the buyer's objective by $\chi^b$ and applying the argument below to the normalized payoffs $u^b/\chi^b$ and transfers $t^b/\chi^b$ yields the general result. Returning to the original units amounts to multiplying the associated multipliers by $\chi^b$, which gives the general conditions stated in the lemma.

Suppose $\alpha \in \Delta(\Theta \times S^b \times S^s)$ and $|S^b| = I$, $|S^s| = J$, and consider the ``if''-direction.

\textbf{``If''.} We prove the contrapositive statement. Suppose that $\alpha$ does not satisfy the restricted incentive compatibility condition in \eqref{incentive_compatibility_in_terms_of_information_structure_restricted} for the buyer. Consider the class of deviations $\alpha^\epsilon \in \Delta(\Theta \times (S^b\cup\{s_\emptyset^b\}) \times S^s)$ from $\alpha$, parametrized by $\epsilon \in (0,1]$ and a vector $\beta=\left(\beta_{ij}(\theta)\right)_{(\theta,s_i^b,s_j^s)\in\Theta\times S^b\times S^s}$, represented in the following table:
\begin{small}
 \begin{center}
    \begin{tabular}{c|cccc}
    State $\theta \in \Theta$       &       $s_1^s$       & $s_2^s$                     &    $\dots$     & $s_J^s$ \\ \hline
     $s_1^b$        & $\alpha_{11}(\theta) - \epsilon\beta_{11}(\theta)$ & $\alpha_{12}(\theta) - \epsilon\beta_{12}(\theta)$     &    $\dots$     & $\alpha_{1J}(\theta) - \epsilon\beta_{1J}(\theta)$ \\
    $s_2^b$        & $\alpha_{21}(\theta)- \epsilon\beta_{21}(\theta)$ & $\alpha_{22}(\theta)  - \epsilon\beta_{22}(\theta)$      &    $\dots$     & $\alpha_{2J}(\theta) - \epsilon\beta_{2J}(\theta)$ \\
    $\vdots$        & $\vdots$              & $\vdots$                    &    $\ddots$   & $\vdots$ \\
    $s_I^b$        & $\alpha_{I1}(\theta) - \epsilon\beta_{I1}(\theta)$ & $\alpha_{I2}(\theta) - \epsilon\beta_{I2}(\theta)$       &    $\dots$  & $\alpha_{IJ}(\theta) -  \epsilon\beta_{IJ}(\theta)$ \\ 
    \hline
    ${\color{magenta}s_{\emptyset}^b}$        & ${\color{magenta}\epsilon\sum_{i=1}^I \beta_{i1}(\theta)}$ & ${\color{magenta}\epsilon\sum_{i=1}^I \beta_{i2}(\theta)}$       &    $\dots$  & ${\color{magenta}\epsilon\sum_{i=1}^I \beta_{iJ}(\theta)}$ \\
    \end{tabular}  
\end{center}
\end{small}

We \textit{do not} require $\beta_{ij}(\theta)\geq 0$. Feasibility requires all entries of $\alpha^\epsilon$ to be non-negative. By construction, we also obtain:
\begin{equation*}
\sum_{i=1}^I\alpha_{ij}^\epsilon(\theta) + \alpha_{\emptyset j}^\epsilon(\theta) = \sum_{i=1}^I\alpha_{ij}(\theta) \qquad \textnormal{for all $(\theta,s_j^s)\in\Theta\times S^s$},
\end{equation*}
so every feasible $\alpha^\epsilon$ of this form satisfies the buyer's marginal constraints.

Since $\alpha$ does not satisfy the restricted incentive compatibility conditions in \eqref{incentive_compatibility_in_terms_of_information_structure_restricted}, there exists a profitable deviation $\tilde{\alpha} \in \Delta(\Theta \times (S^b\cup\{s_\emptyset^b\}) \times S^s)$ that satisfies the buyer's marginal constraints in \eqref{incentive_compatibility_in_terms_of_information_structure_restricted}. From now on, set $\beta_{ij}(\theta) \equiv \alpha_{ij}(\theta)-\tilde{\alpha}_{ij}(\theta)$ for all $(\theta,s_i^b,s_j^s)\in\Theta\times S^b\times S^s$ and observe that $\beta$ and $\epsilon=1$ then yield a profitable deviation in the class of deviations described above.  Feasibility implies $\alpha_{ij}(\theta) \geq \beta_{ij}(\theta)$ for all $\left(\theta, s_i^b,s_j^s \right) \in \Theta \times S^b \times S^s$ and $\sum_{i=1}^I \beta_{ij}(\theta) \geq 0$ for all $\left(\theta, s_j^s \right) \in \Theta \times S^s$.

 Denote $B_i(\theta) \equiv \sum_{j=1}^J \beta_{ij}(\theta)$,  $B_i \equiv \sum_{\theta \in \Theta} B_i(\theta)$, and $B(\theta) \equiv \sum_{i=1}^I B_i(\theta)$ and $B \equiv \sum_{\theta \in \Theta} B(\theta)$. Feasibility implies $B \geq 0$. If $B=0$, then the deviation puts zero mass on $s_\emptyset^b$. Since $\alpha$ satisfies the KKT conditions for \eqref{incentive_compatibility_in_terms_of_information_structure_restricted_same_signal_set_buyer}, it is optimal against all deviations that put zero mass on $s_\emptyset^b$.  We must therefore have $B>0$.

Observe that any $\alpha^\epsilon \in \Delta(\Theta \times (S^b\cup\{s_\emptyset^b\}) \times S^s)$ with $\epsilon \in (0,1]$ and the same $\beta$ also satisfies the buyer's marginal constraints in \eqref{incentive_compatibility_in_terms_of_information_structure_restricted} and is thus a feasible deviation from $\alpha$. For any such $\alpha^\epsilon$, the buyer's payoff is given by:
\begin{equation} \label{eq:payoff_alternative_info_appendix_lemma_global_implementability}
\sum_{i=1}^I \sum_{j=1}^J \sum_{\theta \in \Theta}  \big{(} \alpha_{ij}(\theta)  - \epsilon\beta_{ij}(\theta)  \big{)}   \big{(}q_{ij}^bu^b(\theta) -t_{ij}^b   \big{)} - {\entcost}^b(\alpha^\epsilon).
\end{equation}   
where the cost is defined on  $\Delta(\Theta \times \left(S^b \cup \{s_{\emptyset}^b \}\right) \times S^s)$ and is given by:
\begin{align*}
{\entcost}^b(\alpha^\epsilon) = \overline{\entcost}^b(\alpha - \epsilon\beta) + \epsilon \sum_{\theta \in \Theta}  B(\theta) \log \bigg{(} \frac{ B(\theta)}{B} \bigg{)},
\end{align*}
where $\overline{\entcost}^b: \R^{|\Theta| \times |S^b| \times |S^s|}_{+} \to \R$ is the extension of the entropy cost function to $\R^{|\Theta| \times |S^b| \times |S^s|}_{+}$ defined in \eqref{extended_entropy_cost_function_as_function_of_information_structure_appendix}.  Evaluated at $\alpha - \epsilon\beta$, $\overline{\entcost}^b$ is given by:
\begin{align*}
\overline{\entcost}^b(\alpha - \epsilon\beta) = H(\mu_0) &+ \sum_{i=1}^I \sum_{\theta \in \Theta }  \left(A_i^b(\theta) - \epsilon B_i(\theta)\right) \log \left(A_i^b(\theta) - \epsilon B_i(\theta)\right) \\ 
&- \sum_{i=1}^I \left(A_i^b - \epsilon B_i\right) \log \left(A_i^b - \epsilon B_i\right).
\end{align*}

To obtain the  gain from this deviation, we subtract the buyer's payoff from $\alpha$ in \eqref{incentive_compatibility_in_terms_of_information_structure_restricted_same_signal_set_buyer} from the buyer's deviating payoff in \eqref{eq:payoff_alternative_info_appendix_lemma_global_implementability}:
\begin{equation*}
G(\epsilon \beta) \equiv - \epsilon\sum_{i=1}^I \sum_{j=1}^J \sum_{\theta \in \Theta} \beta_{ij}(\theta)  \big{(}q_{ij}^bu^b(\theta) -t_{ij}^b   \big{)} + {\entcost}^b(\alpha) - {\entcost}^b(\alpha^{\epsilon}).
\end{equation*}

 The normalized gain from this deviation is $g(\epsilon\beta) \equiv \frac{1}{\epsilon}G(\epsilon \beta)$, and is given by:
\begin{align*}
g(\epsilon\beta) = - \sum_{i=1}^I \sum_{j=1}^J \sum_{\theta \in \Theta} \beta_{ij}(\theta)  \big{(}q_{ij}^bu^b(\theta) -t_{ij}^b   \big{)} & + \frac{1}{\epsilon} \left(\overline{\entcost}^b(\alpha)- \overline{\entcost}^b(\alpha - \epsilon\beta)  \right) \\
& - \sum_{\theta \in \Theta}  B(\theta) \log \bigg{(} \frac{ B(\theta)}{B} \bigg{)}.
\end{align*}

\begin{claim} \label{claim:normalized_gain_decreasing_in_epsilon_lemma_implementability}
  $g(\epsilon\beta)$ is weakly decreasing in $\epsilon$ on $(0,1]$.
\end{claim} 
\begin{proof}[Proof of Claim \ref{claim:normalized_gain_decreasing_in_epsilon_lemma_implementability}]
  It suffices to show that $\epsilon \mapsto \frac{1}{\epsilon}\left(\overline{\entcost}^b(\alpha)- \overline{\entcost}^b(\alpha - \epsilon\beta)\right)$ is weakly decreasing in $\epsilon$ on $(0,1]$.  Take any $0<\epsilon'<\epsilon''\leq 1$ and observe that $\alpha - \epsilon'\beta = \left(1-\frac{\epsilon'}{\epsilon''}\right)\alpha  + \frac{\epsilon'}{\epsilon''}(\alpha - \epsilon''\beta)$. By \hyperref[extended cost function convexity lemma]{Lemma \ref*{extended cost function convexity lemma}}, $\overline{\entcost}^b$ is convex, hence we have:
  \begin{align*}
  &\overline{\entcost}^b(\alpha - \epsilon'\beta) \leq \left(1-\frac{\epsilon'}{\epsilon''}\right)\overline{\entcost}^b(\alpha)  + \frac{\epsilon'}{\epsilon''}\overline{\entcost}^b(\alpha - \epsilon''\beta) \\
  \Rightarrow &\frac{1}{\epsilon'}\left(\overline{\entcost}^b(\alpha)- \overline{\entcost}^b(\alpha - \epsilon'\beta)\right) \geq  \frac{1}{\epsilon''}\left(\overline{\entcost}^b(\alpha)- \overline{\entcost}^b(\alpha - \epsilon''\beta)\right). \qedhere
  \end{align*}
\end{proof}

Let $MG(\beta) \equiv \lim_{\epsilon \to 0^+} g(\epsilon \beta)$ be the marginal gain from deviation. Since $\alpha$ induces strictly positive posteriors for the buyer, we have $A_i^b(\theta) = A_i^b \mu_i^b(\theta)>0$ for all $(\theta,s_i^b)\in\Theta\times S^b$, hence the directional derivative of $\overline{\entcost}^b$ is well-defined and given by:
\begin{align*}
  \lim_{\epsilon \to 0^+} \frac{\overline{\entcost}^b(\alpha)- \overline{\entcost}^b(\alpha - \epsilon\beta) }{\epsilon} &= \sum_{i=1}^I \sum_{\theta \in \Theta }  B_i(\theta) \log A_i^b(\theta) - \sum_{i=1}^I B_i \log A_i^b \\
  &= \sum_{i=1}^I \sum_{\theta \in \Theta }  B_i(\theta) \log \mu_i^b(\theta),
\end{align*}
and therefore the marginal gain from deviation is given by:
\begin{equation*}
MG(\beta) = - \sum_{i=1}^I \sum_{j=1}^J \sum_{\theta \in \Theta} \beta_{ij}(\theta)  \left(q_{ij}^bu^b(\theta) -t_{ij}^b   - \log \mu_i^b(\theta) \right) - \sum_{\theta \in \Theta}  B(\theta) \log \bigg{(} \frac{ B(\theta)}{B} \bigg{)}.
\end{equation*}

Since the deviation with $\epsilon=1$ is profitable, we have $G(1\beta)>0$, and therefore $g(1\beta) = \frac{1}{1}G(1\beta) >0$. By \hyperref[claim:normalized_gain_decreasing_in_epsilon_lemma_implementability]{Claim \ref{claim:normalized_gain_decreasing_in_epsilon_lemma_implementability}}, we have $g(\epsilon\beta) \geq g(1 \beta)>0$ for all $\epsilon \in (0,1]$, and therefore $MG(\beta) \geq g(1\beta)>0$, thus the marginal gain is strictly positive.

We decompose the marginal deviation into two parts, $\beta'$ and $\beta''$, as follows:
\begin{equation*}
\beta_{ij}'(\theta) \equiv \begin{cases} \beta_{ij}(\theta)- \frac{\sum_{i=1}^I \beta_{ij}(\theta)}{z_j(\theta)}  & \textnormal{if } \alpha_{ij}(\theta)>0, \\ \beta_{ij}(\theta),  & \textnormal{otherwise},  \end{cases}
\qquad
\beta_{ij}''(\theta) \equiv \begin{cases}  \frac{\sum_{i=1}^I \beta_{ij}(\theta)}{z_j(\theta)}  & \textnormal{if } \alpha_{ij}(\theta)>0 \\ 0,  & \textnormal{otherwise}, \end{cases}
\end{equation*}
where $z_j(\theta)$ is the number of non-zero elements in the vector $\left( \alpha_{1j}(\theta),  \dots, \alpha_{Ij}(\theta) \right)$. Since $\alpha$ induces strictly positive posteriors for the seller as well, at least one element of that vector  is strictly positive, hence $z_j(\theta)>0$.  Observe that by construction we have:
\begin{align*}
&  \sum_{i=1}^I \beta_{ij}'(\theta) = \sum_{i=1}^I \beta_{ij}(\theta) - z_{j}(\theta) \frac{1}{z_j(\theta)} \sum_{i=1}^I \beta_{ij}(\theta) = 0 \qquad  \textnormal{for all $(\theta,s_j^s)\in \Theta\times S^s$,} \\
&  \sum_{i=1}^I \beta_{ij}''(\theta) = z_{j}(\theta) \frac{1}{z_j(\theta)} \sum_{i=1}^I \beta_{ij}(\theta) = \sum_{i=1}^I \beta_{ij}(\theta) \qquad \textnormal{for all $(\theta,s_j^s)\in \Theta\times S^s$.}
\end{align*}
By construction, we also have $\beta_{ij}''(\theta) \geq 0$ for all $(\theta,s_i^b,s_j^s)\in \Theta\times S^b\times S^s$. Moreover, we have:
$B''(\theta) \equiv \sum_{i=1}^I \sum_{j=1}^J \beta_{ij}''(\theta) = \sum_{i=1}^I \sum_{j=1}^J \beta_{ij}(\theta) = B(\theta)$ for all $\theta \in \Theta$ and $B'' \equiv \sum_{\theta \in \Theta} B''(\theta) = \sum_{\theta \in \Theta} B(\theta) = B$. We can thus rewrite the marginal gain as:
\begin{align*}
MG(\beta) = &- \sum_{i=1}^I \sum_{j=1}^J \sum_{\theta \in \Theta} \beta_{ij}'(\theta)  \left(q_{ij}^bu^b(\theta) -t_{ij}^b   - \log \mu_i^b(\theta) \right)  \\
& - \sum_{i=1}^I \sum_{j=1}^J \sum_{\theta \in \Theta} \beta_{ij}''(\theta)  \left(q_{ij}^bu^b(\theta) - t_{ij}^b   - \log \mu_i^b(\theta) \right) - \sum_{\theta \in \Theta}  B''(\theta) \log \left( \frac{ B''(\theta)}{B''} \right).
\end{align*}

Observe that $MG(\beta') \equiv - \sum_{i=1}^I \sum_{j=1}^J \sum_{\theta \in \Theta} \beta_{ij}'(\theta)  \left(q_{ij}^bu^b(\theta) -t_{ij}^b   - \log \mu_i^b(\theta) \right) \leq 0$  since $MG(\beta')$ is the directional derivative of the objective function in \eqref{incentive_compatibility_in_terms_of_information_structure_restricted_same_signal_set_buyer} at $\alpha$ in the direction of $-\beta'$, and $\alpha$ is optimal for that problem while $-\beta'$ is a feasible direction. It follows that $MG(\beta'')$ defined below is strictly positive:
\begin{align*}
MG(\beta'') \equiv - \sum_{i=1}^I \sum_{j=1}^J \sum_{\theta \in \Theta} \beta_{ij}''(\theta)  \left(q_{ij}^bu^b(\theta) - t_{ij}^b   - \log \mu_i^b(\theta) \right) - \sum_{\theta \in \Theta}  B''(\theta) \log \left( \frac{ B''(\theta)}{B''} \right).
\end{align*}

By definition, $\beta_{ij}''(\theta)$ can only be strictly positive when the corresponding $\alpha_{ij}(\theta)>0$. If $\alpha_{ij}(\theta)>0$, then complementary slackness in \eqref{complementary_slackness} implies that the corresponding Lagrange multiplier $\phi_{ij}^b(\theta) = 0$. The stationarity condition in \eqref{stationary_condition_buyer} then gives:
\begin{equation*}
q_{ij}^bu^b(\theta) - t_{ij}^b - \log \mu_i^b(\theta) = \lambda_j^b(\theta),
\end{equation*}
and the marginal gain $MG(\beta'')$ can thus be rewritten as:
\begin{align*}
0<MG(\beta'') &= - \sum_{i=1}^I \sum_{j=1}^J \sum_{\theta \in \Theta} \beta_{ij}''(\theta)  \lambda_j^b(\theta) - \sum_{\theta \in \Theta}  B''(\theta) \log \left( \frac{ B''(\theta)}{B''} \right) \\
& \leq -  \sum_{i=1}^I \sum_{j=1}^J \sum_{\theta \in \Theta} \beta_{ij}''(\theta)  \min_{s_k^s \in S^s} \{ \lambda_k^b(\theta) \} - \sum_{\theta \in \Theta}  B''(\theta) \log \left( \frac{ B''(\theta)}{B''} \right) \\
&= -  \sum_{\theta \in \Theta}  B''(\theta) \min_{s_k^s \in S^s} \{ \lambda_k^b(\theta) \} - \sum_{\theta \in \Theta}  B''(\theta) \log \left( \frac{ B''(\theta)}{B''} \right).
\end{align*}

Letting $\Lambda^b(\theta) \equiv \min_{s_k^s \in S^s} \{ \lambda_k^b(\theta) \}$, we have:
\begin{equation*}
-  \sum_{\theta \in \Theta}  \frac{B''(\theta)}{B''} \Lambda^b(\theta) - \sum_{\theta \in \Theta}  \frac{B''(\theta)}{B''} \log \left( \frac{ B''(\theta)}{B''} \right) > 0,
\end{equation*}
which implies in particular that 
\begin{equation*}
\max_{\rho \in \Delta(\Theta)} \bigg{\{} - \sum_{\theta \in \Theta}  \rho(\theta) \Lambda^b(\theta) - \sum_{\theta \in \Theta}  \rho(\theta) \log \rho(\theta) \bigg{\}}  = \log \left( \sum_{\theta \in \Theta}  \exp\left(-\Lambda^b(\theta)\right) \right) > 0,
\end{equation*}
thus $\sum_{\theta \in \Theta}  \exp\left(-\Lambda^b(\theta)\right) > 1$, establishing the contrapositive to the no-abstention condition in \eqref{no_abstention} for the buyer. This completes the proof of the ``if'' direction.

\textbf{``Only if.''} We again prove the contrapositive. Suppose that the buyer's no-abstention condition in \eqref{no_abstention} fails, i.e.  the following inequality holds:
\begin{equation*}
\sum_{\theta\in\Theta}\exp\left(-\Lambda^b(\theta)\right)>1 \qquad \textnormal{where } \Lambda^b(\theta)\equiv\min_{s_j^s\in S^s}\{\lambda_j^b(\theta)\}.
\end{equation*}

Define the following probability distribution over $\Theta$:
\begin{equation*}
\rho(\theta) \equiv \frac{\exp(-\Lambda^b(\theta))}{\sum_{\hat\theta\in\Theta}\exp(-\Lambda^b(\hat\theta))}\qquad \textnormal{for all } \theta\in\Theta.
\end{equation*}

For each $\theta\in\Theta$, choose $s_{j(\theta)}^s\in S^s$ such that $\lambda_{j(\theta)}^b(\theta)=\Lambda^b(\theta)$. Since $\alpha$ induces strictly positive posteriors for the seller, we must have $\sum_{i=1}^I\alpha_{i ,j(\theta)}(\theta)>0$, hence there is $s_{i(\theta)}^b\in S^b$ such that $\alpha_{i(\theta), j(\theta)}(\theta)>0$. Define vector $\beta$ as follows:

\begin{equation*}
\beta_{ij}(\theta) =
\begin{cases}
\rho(\theta), & \text{if }(i,j)=(i(\theta),j(\theta)),\\
0, & \text{otherwise}.
\end{cases}
\end{equation*}

Then $B(\theta) \equiv \sum_{i=1}^I\sum_{j=1}^J\beta_{ij}(\theta) = \rho(\theta)$ and $B \equiv \sum_{\theta\in\Theta}B(\theta) = 1$.  Moreover, since $\beta$ places positive mass only on cells with $\alpha_{ij}(\theta)>0$ and the marginal constraints in \eqref{incentive_compatibility_in_terms_of_information_structure_restricted} are satisfied by construction, the associated deviation $\alpha^\epsilon$ is feasible for all sufficiently small $\epsilon>0$. By the complementary slackness condition in \eqref{complementary_slackness}, we have $\phi_{i(\theta), j(\theta)}^b(\theta)=0$, and hence the stationarity condition \eqref{stationary_condition_buyer} implies
\begin{equation*}
q_{i(\theta), j(\theta)}^bu^b(\theta) -t_{i(\theta), j(\theta)}^b-\log\mu_{i(\theta)}^b(\theta) = \Lambda^b(\theta).
\end{equation*}
 
 The marginal gain from this deviation is then given by:
\begin{equation*}
MG(\beta) = -\sum_{\theta\in\Theta}\rho(\theta)\Lambda^b(\theta) -\sum_{\theta\in\Theta}\rho(\theta)\log\rho(\theta) = \log\left(\sum_{\theta\in\Theta} \exp(-\Lambda^b(\theta)) \right)> 0.
\end{equation*}
Since $g(\epsilon\beta)\to MG(\beta)>0$ as $\epsilon\to0^+$, we have $g(\epsilon\beta)>0$ for all sufficiently small $\epsilon>0$. Hence $G(\epsilon\beta)=\epsilon g(\epsilon\beta)>0$ for such $\epsilon$, so $\alpha^\epsilon$ is a profitable restricted deviation. Therefore $\alpha$ does not satisfy the buyer's restricted incentive compatibility condition in \eqref{incentive_compatibility_in_terms_of_information_structure_restricted}. This completes the proof of the ``only if'' direction.
\end{proof}

%%%%%%%%%%%%%%%%%%%%%%%%%%%%%%%%%%%%%%%%%%%%%%%%%%%%%%%%%%%%%%%%%%%%%%%%%%%%%%%%%%%%%%%%%%%%%%%%%%%%%%%%%%%%
%%%%%%%%%%%%%%%%%%%%%%%%%%%%%%%%%%%%%%%%%%%%%%%%%%%%%%%%%%%%%%%%%%%%%%%%%%%%%%%%%%%%%%%%%%%%%%%%%%%%%%%%%%%%
%%%%%%%%%%%%%%%%%%%%%%%%%%%%%%%%%%%%%%%%%%%%%%%%%%%%%%%%%%%%%%%%%%%%%%%%%%%%%%%%%%%%%%%%%%%%%%%%%%%%%%%%%%%%

% ON-PATH TRANSFER IDENTITIES LEMMA

\section{Proof of Lemma \ref{lemma:transfers_for_common_posteriors} (On-path transfer identities)}
\label{proof_of_lemma:transfers_for_common_posteriors}

  \begin{proof}[Proof of Lemma \ref{lemma:transfers_for_common_posteriors}]
    We only show the claim for the buyer, as the proof for the seller is analogous. $\sum_{\theta \in \Theta}\alpha_{ij}(\theta)>0$ implies that there exists $\underline{\theta} \in \Theta$ such that $\alpha_{ij}(\underline{\theta})>0$. Efficiency of $\alpha$ implies that $q_{ij}^b=1$, and complementary slackness  in \eqref{complementary_slackness} implies that $\phi_{ij}^b(\underline{\theta})=0$. Stationarity in \eqref{stationary_condition_buyer} then gives $t_{ij}^b = u^b(\underline{\theta}) - \chi^b\log \mu(\underline{\theta}) - \lambda_j^b(\underline{\theta})$. Take any other state $\overline{\theta} \in \Theta$. We show that $u^b(\underline{\theta}) - \chi^b \log \mu(\underline{\theta}) - \lambda_j^b(\underline{\theta}) = u^b(\overline{\theta}) - \chi^b \log \mu(\overline{\theta}) - \lambda_j^b(\overline{\theta})$.

    Observe first that the stationarity conditions for the buyer in \eqref{stationary_condition_buyer} imply
\begin{align*}
  &u^b(\underline{\theta}) - t_{ij}^b - \chi^b\log \mu(\underline{\theta})  -\lambda_{j}^b(\underline{\theta})   = 0,  \tag{$\textnormal{ST}^b_{ij}$} \\
  &u^b(\overline{\theta}) - t_{ij}^b - \chi^b\log \mu(\overline{\theta}) - \lambda_{j}^b(\overline{\theta})  = - \phi_{ij}^b(\overline{\theta}) \leq 0,
\end{align*}
where the inequality follows dual feasibility  in \eqref{dual_feasibility}. It follows that
\begin{equation}
u^b(\overline{\theta}) - \chi^b \log \mu(\overline{\theta}) - \lambda_{j}^b(\overline{\theta}) \leq u^b(\underline{\theta}) -  \chi^b\log \mu(\underline{\theta}) - \lambda_{j}^b(\underline{\theta}) \label{eq:inequality_for_transfers_1_on_path_transfer_identities_lemma}
\end{equation}

 Observe that \hyperref[all posteriors must be strictly positive lemma]{Lemma \ref*{all posteriors must be strictly positive lemma}} implies that the seller's $j$-th posterior on $\overline{\theta}$ is $\mu_j^s(\overline{\theta}) >0$, hence there exists $s_{i'}^b \in S^b$ (possibly with $i'=i$) such that $\alpha_{i'j}(\overline{\theta})>0$. The common knowledge of beliefs property of \hyperref[perfect correlation of signal realizations lemma]{Theorem~\ref*{perfect correlation of signal realizations lemma}} then implies that $\mu_{i'}^b = \mu_j^s = \mu $. Efficiency of $\alpha$ implies that $q_{i'j}^b=1$ as well, and complementary slackness in \eqref{complementary_slackness} implies that $\phi_{i'j}^b(\overline{\theta})=0$.  The stationarity condition for the buyer in \eqref{stationary_condition_buyer} then implies
\begin{align*}
&  u^b(\underline{\theta}) - t_{i'j}^b - \chi^b\log  \mu(\underline{\theta}) - \lambda_{j}^b(\underline{\theta})  = - \phi_{i'j}^b(\underline{\theta}) \leq 0, \tag{$\textnormal{ST}^b_{i'j}$} \\
&   u^b(\overline{\theta}) - t_{i'j}^b - \chi^b\log  \mu(\overline{\theta}) - \lambda_{j}^b(\overline{\theta})  = 0,
\end{align*}
where the inequality follows from dual feasibility in \eqref{dual_feasibility}. It follows that
\begin{equation}
u^b(\underline{\theta}) - \chi^b \log  \mu(\underline{\theta}) - \lambda_{j}^b(\underline{\theta}) \leq u^b(\overline{\theta}) - \chi^b \log  \mu(\overline{\theta}) - \lambda_{j}^b(\overline{\theta}). \label{eq:inequality_for_transfers_2_on_path_transfer_identities_lemma}
\end{equation}

Combining \eqref{eq:inequality_for_transfers_1_on_path_transfer_identities_lemma} and \eqref{eq:inequality_for_transfers_2_on_path_transfer_identities_lemma} yields the desired equality, and the proof is complete.
\end{proof}

%%%%%%%%%%%%%%%%%%%%%%%%%%%%%%%%%%%%%%%%%%%%%%%%%%%%%%%%%%%%%%%%%%%%%%%%%%%%%%%%%%%%%%%%%%%%%%%%%%%%%%%%%%%%
%%%%%%%%%%%%%%%%%%%%%%%%%%%%%%%%%%%%%%%%%%%%%%%%%%%%%%%%%%%%%%%%%%%%%%%%%%%%%%%%%%%%%%%%%%%%%%%%%%%%%%%%%%%%
%%%%%%%%%%%%%%%%%%%%%%%%%%%%%%%%%%%%%%%%%%%%%%%%%%%%%%%%%%%%%%%%%%%%%%%%%%%%%%%%%%%%%%%%%%%%%%%%%%%%%%%%%%%%

% PAYOFF EQUIVALENCE THEOREM

\section{Proof of Theorem \ref{payoff_equivalence_theorem} (Payoff equivalence)}
\label{payoff_equivalence_theorem_proof}

\begin{proof}[Proof of Theorem \ref{payoff_equivalence_theorem}]

  By the \hyperref[Revelation principle]{revelation principle}, any implementable \textit{ex post} efficient mechanism satisfying \hyperref[voluntary_participation_definition]{voluntary participation} has an equivalent truthful direct mechanism $(M,q,t)$ that also satisfies \hyperref[voluntary_participation_definition]{voluntary participation}. Let $\alpha\in\Delta(\Theta\times S^b\times S^s)$ denote its equilibrium information structure. By \hyperref[perfect correlation of signal realizations lemma]{Theorem~\ref*{perfect correlation of signal realizations lemma}}, $\alpha$ induces common knowledge of beliefs, so $\mu_i^b=\mu_j^s$ whenever $\alpha_{ij}(\theta)>0$ for at least one $\theta \in \Theta$, or, equivalently, $\sum_{\theta \in \Theta}\alpha_{ij}(\theta)>0$. Since $u^b(\theta)>u^s(\theta)$ for all $\theta$, \textit{ex post} efficiency implies $q_{ij}^b=q_{ij}^s=1$ whenever $\sum_{\theta \in \Theta}\alpha_{ij}(\theta)>0$.  \hyperref[global implementability conditions proposition]{Theorem~\ref*{global implementability conditions proposition}} implies that all induced posteriors have full support and that there exist multipliers satisfying the stationarity conditions in \eqref{stationary_condition_buyer} and \eqref{stationary_condition_seller}, the dual feasibility conditions in \eqref{dual_feasibility}, the complementary slackness conditions in \eqref{complementary_slackness}, and the no-abstention conditions in \eqref{no_abstention}.

  Let $|S^b| = I$ and $|S^s| = J$. Take  $\mu_1^b \in \Delta(\Theta)$ and let $\hat{\mathcal{I}}_1 \equiv \{ i \in S^b \mid \mu_i^b = \mu_1^b\}$. Let $\hat{I} = |\hat{\mathcal{I}}_1|$. Since the buyer's signal realizations can be relabeled without loss of generality, we can assume that $\hat{\mathcal{I}}_1 = \{1, \dots, \hat{I}\}$. \hyperref[perfect correlation of signal realizations lemma]{Theorem~\ref*{perfect correlation of signal realizations lemma}} implies that there exists a signal realization $s_j^s \in S^s$ such that $\mu_j^s = \mu_1^b \equiv \mu_1$. Since the seller's signal realizations can also be relabeled without loss of generality, we can assume that $j=1$. Let $\hat{\mathcal{J}}_1 \equiv \{ j \in S^s \mid \mu_j^s = \mu_1^b\}$ and $\hat{J} = |\hat{\mathcal{J}}_1|$. We can assume that $\hat{\mathcal{J}}_1 = \{1, \dots, \hat{J}\}$ without loss.   \hyperref[perfect correlation of signal realizations lemma]{Theorem \ref*{perfect correlation of signal realizations lemma}} then implies that $\alpha_{ij}(\theta) = 0$ for all $i \in \hat{\mathcal{I}}_1$ and $j \notin \hat{\mathcal{J}}_1$, and for all $j \in \hat{\mathcal{J}}_1$ and $i \notin \hat{\mathcal{I}}_1$. \hyperref[lemma:transfers_for_common_posteriors]{Lemma \ref*{lemma:transfers_for_common_posteriors}} implies for all $i \in \hat{\mathcal{I}}_1$ and $j \in \hat{\mathcal{J}}_1$ with $\sum_{\theta \in \Theta}\alpha_{ij}(\theta)>0$:
    \begin{equation*}
      t_{ij}^b = u^b(\theta) - \chi^b\log \mu_1(\theta) - \lambda_j^b(\theta) \quad \textnormal{ and } \quad t_{ij}^s = u^s(\theta) + \chi^s\log \mu_1(\theta) + \lambda_i^s(\theta) \quad \forall \theta \in \Theta.
    \end{equation*}

 We can now merge  the buyer's and the seller's signal realizations in $\hat{\mathcal{I}}_1$ and $\hat{\mathcal{J}}_1$ respectively, and still achieve the same expected payoffs conditional on every posterior belief. More formally, define a new information structure $\tilde{\alpha} \in \Delta(\Theta \times \hat{S}^b \times \hat{S}^s)$, where $\hat{S}^b = \{ \hat{1}, \hat{I} + 1, \dots, I\}$ and $\hat{S}^s = \{ \hat{1}, \hat{J} + 1, \dots, J\}$, such that $\tilde{\alpha}_{\hat{1}\hat{1}}(\theta) \equiv \sum_{i=1}^{\hat{I}}\sum_{j=1}^{\hat{J}} \alpha_{ij}(\theta)$ for all $\theta \in \Theta$, while $\tilde{\alpha}_{\hat{1}j}(\theta)  \equiv 0$ for all $j \neq \hat{1}$ and $\theta \in \Theta$, and $\tilde{\alpha}_{i\hat{1}}(\theta) \equiv 0$ for all $i \neq \hat{1}$ and $\theta \in \Theta$; and the remaining probabilities are the same: $\tilde{\alpha}_{ij}(\theta) \equiv \alpha_{ij}(\theta)$  for $(i, j) \in \{ \hat{I} + 1 , \dots, I \} \times \{  \hat{J} +1 , \dots, J \}$ and all $\theta \in \Theta$. $\tilde{\alpha}$ can be illustrated as follows:
\begin{footnotesize}
\begin{center}
     \begin{tabular}{c|c|ccc}
      State $\theta \in \Theta$        &       $s_{\hat{1}}^s$       &  $s_{\hat{J} + 1}^s$   &  $\dots$       & $s_J^s$       \\ \hline
     $s_{\hat{1}}^b$    &  $ \sum\limits_{i=1}^{\hat{I}}\sum\limits_{j=1}^{\hat{J}} \alpha_{ij}(\theta)$   & $0$ & $\dots$ & $0$ \\
      \hline
      $s_{\hat{I} + 1 }^b$    & $0$          &   $\alpha_{\hat{I} + 1, \hat{J} + 1}(\theta)$  & $\dots$  &$\alpha_{\hat{I} + 1, J}(\theta)$  \\
      $ \vdots $                                       & $\vdots$  &   $\vdots$  & $\ddots$ & $\vdots$   \\ 
      $s_{I}^b$                                        & $0$           &   $\alpha_{I, \hat{J} + 1}(\theta)$   & $\dots$ & $\alpha_{IJ}(\theta)$  \\
    \end{tabular}
\end{center}
\end{footnotesize}

Observe that we have $\tilde{\mu}_{\hat{1}}^b = \tilde{\mu}_{\hat{1}}^s = \mu_1$ by construction, and the remaining posteriors are preserved: $\tilde{\mu}_i^b = \mu_i^b$ for all $i \in \{ \hat{I} + 1, \dots, I\}$ and $\tilde{\mu}_j^s = \mu_j^s$ for all $j \in \{ \hat{J} + 1, \dots, J\}$.

Define new allocations $\tilde{q}_{ij}^p \equiv q_{ij}^p$ for all $(i, j) \in \{ \hat{I}+ 1, \dots, I \} \times \{  \hat{J} +1 , \dots, J \}$ and each player $p$, and set $\tilde{q}_{\hat{1}j}^b = \tilde{q}_{i\hat{1}}^b \equiv 0$ and  $\tilde{q}_{\hat{1}j}^s = \tilde{q}_{i\hat{1}}^s \equiv 0$ for all $i \neq \hat{1}$ and $j \neq \hat{1}$, while $\tilde{q}_{\hat{1}\hat{1}}^b = \tilde{q}_{\hat{1}\hat{1}}^s \equiv 1$. By construction, the new allocation function is efficent under truthful reporting of the merged signal realizations.

Define new transfers $\tilde{t}_{ij}^p \equiv t_{ij}^p$   for all $(i, j) \in \{ \hat{I}+ 1, \dots, I \} \times \{  \hat{J} +1 , \dots, J \}$ and each player $p$, and set $\tilde{t}_{\hat{1}j}^b = \tilde{t}_{i\hat{1}}^b \equiv T^b$  and  $\tilde{t}_{\hat{1}j}^s = \tilde{t}_{i\hat{1}}^s \equiv T^s$ for all $i \neq \hat{1}$ and $j \neq \hat{1}$, where $T^b$ and $T^s$ are to be pinned down later.  Define further for each player $p$:
\begin{equation*}
\tilde{t}_{\hat{1}\hat{1}}^p \equiv \frac{  \sum_{ i \in \hat{\mathcal{I}}_1} \sum_{ j \in \hat{\mathcal{J}}_1 } \sum_{\theta \in \Theta} \alpha_{ij}(\theta) t_{ij}^p   }{  \sum_{ i \in \hat{\mathcal{I}}_1} \sum_{ j \in \hat{\mathcal{J}}_1 } \sum_{\theta \in \Theta} \alpha_{ij}(\theta) }.
\end{equation*}

Under truthful reporting of signal realizations, the new mechanism $(\tilde{M}, \tilde{q}, \tilde{t})$, where $\tilde{M}^p \equiv \hat{S}^p \cup \{m_\emptyset^p\}$, induces an \textit{ex post} efficient outcome and the same expected gross payoffs conditional on every posterior belief as the original mechanism $(M, q, t)$. It also preserves the distribution of posteriors and hence, under the \hyperref[entropy_fcd_example]{Entropy-FCD} assumption, both players' information costs. It remains to show that $(\tilde\alpha,\tilde q,\tilde t)$ is implementable by constructing multipliers satisfying the conditions of \hyperref[global implementability conditions proposition]{Theorem~\ref*{global implementability conditions proposition}}.

 Define $\tilde{\lambda}_{\hat{1}}^b(\theta) \equiv {u}^b(\theta) - \tilde{t}_{\hat{1}\hat{1}}^b - \chi^b\log\mu_1(\theta)$ and $\tilde{\lambda}_{\hat{1}}^s(\theta) \equiv \tilde{t}_{\hat{1}\hat{1}}^s - {u}^s(\theta) -  \chi^s \log \mu_1(\theta)$; and $\tilde{\phi}_{\hat{1}\hat{1}}^b(\theta) \equiv 0$ and $\tilde{\phi}_{\hat{1}\hat{1}}^s(\theta) \equiv 0$ for all $\theta \in \Theta$. That makes sure that the stationarity conditions in \eqref{stationary_condition_buyer} and \eqref{stationary_condition_seller}, the  dual feasibility conditions in \eqref{dual_feasibility}, and the complementary slackness conditions in \eqref{complementary_slackness} all hold for $(i, j) = (\hat{1}, \hat{1})$ and all $\theta \in \Theta$.

 Choosing $T^b$ large enough ensures  that $\tilde{\phi}_{ij}^b(\theta) \equiv  T^b + \chi^b\log\tilde{\mu}_i(\theta) + \tilde{\lambda}_j^b(\theta) \geq 0 $  for every $\theta\in\Theta$ and every pair $(i,j)$ such that either $i=\hat1$ and $j\neq\hat1$, or $i\neq\hat1$ and $j=\hat1$, thus satisfying the respective \eqref{stationary_condition_buyer}, \eqref{dual_feasibility}, and \eqref{complementary_slackness} conditions of the buyer.  In turn, choosing $T^s$ small enough ensures that $\tilde{\phi}_{ij}^s(\theta) \equiv  -  T^s + \chi^s \log\tilde{\mu}_j(\theta) + \tilde{\lambda}_i^s(\theta) \geq 0 $  for every $\theta\in\Theta$ and every pair $(i,j)$ such that either $i=\hat1$ and $j\neq\hat1$, or $i\neq\hat1$ and $j=\hat1$, thus satisfying the respective \eqref{stationary_condition_seller}, \eqref{dual_feasibility}, and \eqref{complementary_slackness} conditions of the seller.

Setting the remaining values of $\tilde{\lambda}$ and $\tilde{\phi}$ equal to their respective values in $\lambda$ and $\phi$, ensures that that the remaining \eqref{stationary_condition_buyer}, \eqref{stationary_condition_seller}, \eqref{dual_feasibility}, and \eqref{complementary_slackness} conditions are left unchanged under the new mechanism and information structure. 

It remains to show that the no-abstention conditions in \eqref{no_abstention} are satisfied. 

\begin{lemma}\label{NAb_is_satisfied_by_the_new_structure}
The \eqref{no_abstention} condition for the buyer is satisfied, i.e.
\begin{equation*}
\sum_{\theta \in \Theta}\exp\left(  -\frac{1}{\chi^b}\min_{j \in (S^s \setminus \hat{\mathcal{J}}_1) \cup \{ \hat{1} \} } \{  \tilde{\lambda}^b_j(\theta) \}  \right)  \leq 1.
\end{equation*}
\end{lemma}
\begin{lemma}\label{NAs_is_satisfied_by_the_new_structure}
The \eqref{no_abstention} condition for the seller is satisfied, i.e.
\begin{equation*}
\sum_{\theta \in \Theta}\exp\left(  -\frac{1}{\chi^s}\min_{i \in (S^b \setminus \hat{\mathcal{I}}_1) \cup \{ \hat{1} \} } \{  \tilde{\lambda}^s_i(\theta) \}  \right)  \leq 1.
\end{equation*}
\end{lemma}
Lemmas \hyperref[NAb_is_satisfied_by_the_new_structure]{\ref*{NAb_is_satisfied_by_the_new_structure}} and \hyperref[NAs_is_satisfied_by_the_new_structure]{\ref*{NAs_is_satisfied_by_the_new_structure}} have analogous proofs, hence we only prove \hyperref[NAb_is_satisfied_by_the_new_structure]{Lemma \ref*{NAb_is_satisfied_by_the_new_structure}} here.
\begin{proof}[Proof of Lemma \ref*{NAb_is_satisfied_by_the_new_structure}]
Observe that for each $\theta \in \Theta$, either we have $S^s \setminus \hat{\mathcal{J}}_1 \neq \emptyset$ and
\begin{equation*}
\min_{j \in (S^s \setminus \hat{\mathcal{J}}_1) \cup \{ \hat{1} \} } \{  \tilde{\lambda}^b_j(\theta) \} = \min_{j \in S^s \setminus \hat{\mathcal{J}}_1 } \{  \tilde{\lambda}^b_j(\theta) \} = \min_{j \in S^s \setminus \hat{\mathcal{J}}_1 } \{  \lambda^b_j(\theta) \} \geq \min_{j \in S^s} \{  \lambda^b_j(\theta) \},
\end{equation*}
or $\min_{j \in (S^s \setminus \hat{\mathcal{J}}_1) \cup \{ \hat{1} \} } \{  \tilde{\lambda}^b_j(\theta) \}  = \tilde{\lambda}_{\hat{1}}^b(\theta)$. We will show that $\tilde{\lambda}_{\hat{1}}^b(\theta) \geq \min_{j \in S^s} \{  \lambda^b_j(\theta) \}$ too:
\begin{align*}
\tilde{\lambda}_{\hat{1}}^b(\theta) &= u^b(\theta) - \tilde{t}_{\hat{1}\hat{1}}^b - \chi^b\log \mu_1(\theta)   \\
 &= u^b(\theta) - \frac{  \sum_{ i \in \hat{\mathcal{I}}_1} \sum_{ j \in \hat{\mathcal{J}}_1 } \sum_{\theta' \in \Theta} \alpha_{ij}(\theta') t_{ij}^b   }{  \sum_{ i \in \hat{\mathcal{I}}_1} \sum_{ j \in \hat{\mathcal{J}}_1 } \sum_{\theta' \in \Theta} \alpha_{ij}(\theta') } - \chi^b \log \mu_1(\theta)   \\
 & =  u^b(\theta) - \frac{  \sum_{ i \in \hat{\mathcal{I}}_1} \sum_{ j \in \hat{\mathcal{J}}_1 } \sum_{\theta' \in \Theta} \alpha_{ij}(\theta') \overbrace{\left(u^b(\theta) - \chi^b\log \mu_1^b(\theta) - \lambda_j^b(\theta)\right)}^{\textnormal{by \hyperref[lemma:transfers_for_common_posteriors]{Lemma \ref*{lemma:transfers_for_common_posteriors}} }}   }{  \sum_{ i \in \hat{\mathcal{I}}_1} \sum_{ j \in \hat{\mathcal{J}}_1 } \sum_{\theta' \in \Theta} \alpha_{ij}(\theta') } - \chi^b\log \mu_1(\theta) \\[0.2cm]
 & = \frac{  \sum_{ i \in \hat{\mathcal{I}}_1} \sum_{ j \in \hat{\mathcal{J}}_1 } \sum_{\theta' \in \Theta} \alpha_{ij}(\theta') \lambda_j^b(\theta)  }{  \sum_{ i \in \hat{\mathcal{I}}_1} \sum_{ j \in \hat{\mathcal{J}}_1 } \sum_{\theta' \in \Theta} \alpha_{ij}(\theta') }  \\
  & \geq \frac{  \sum_{ i \in \hat{\mathcal{I}}_1} \sum_{ j \in \hat{\mathcal{J}}_1 } \sum_{\theta' \in \Theta} \alpha_{ij}(\theta') \min_{k \in S^s} \{  \lambda^b_k(\theta) \}  }{  \sum_{ i \in \hat{\mathcal{I}}_1} \sum_{ j \in \hat{\mathcal{J}}_1 } \sum_{\theta' \in \Theta} \alpha_{ij}(\theta') }  = \min_{j \in S^s} \{  \lambda^b_j(\theta) \}.
 \end{align*}
 We therefore have the following inequality:
 \begin{equation*}
\sum_{\theta \in \Theta}\exp\left(  -\frac{1}{\chi^b}\min_{j \in (S^s \setminus \hat{\mathcal{J}}_1) \cup \{ \hat{1} \} } \{  \tilde{\lambda}^b_j(\theta) \}  \right)  \leq  \sum_{\theta \in \Theta}\exp\left(  -\frac{1}{\chi^b}\min_{j \in S^s} \{  {\lambda}^b_j(\theta) \}  \right)  \leq 1. \qedhere
 \end{equation*}
\end{proof}

The preceding construction can be repeated for every distinct posterior belief. Since each merger of signal realizations preserves implementability, \textit{ex post} efficiency, the distribution of posteriors, information costs, and expected gross payoffs conditional on every posterior, after finitely many steps we obtain an implementable mechanism $(\check{M},\check{q},\check{t})$ and information structure $\check{\alpha} \in \Delta \left( \Theta \times \check{S}^b \times \check{S}^s \right)$ with signal sets $\check{S}^{b}=\check{S}^{s}=\{1,\ldots,K\}$, where signal $k$ induces the same posterior $\mu_k$ for both players and there is common knowledge of beliefs, i.e. $\check{\alpha}_{k\ell}(\theta)=0$ for all $k\neq\ell$ and  $\theta\in\Theta$. Moreover, we have $\check{q}_{kk}^b=\check{q}_{kk}^s=1$ for all $k$ and $\check{q}_{k\ell}^b=\check{q}_{k\ell}^s=0$ for all $k\neq\ell$.

For each $k$, define the prices $P_k^b\equiv \check{t}_{kk}^{b}$ and $P_k^s\equiv \check{t}_{kk}^{s}$. Since each $\mu_k$ has full support, $\check{\alpha}_{kk}(\theta)>0$ for every $\theta\in \Theta$ and every $k$, so the complementary slackness conditions in \eqref{complementary_slackness} and the  stationarity conditions in \eqref{stationary_condition_buyer} and \eqref{stationary_condition_seller} imply
\begin{equation*}
\check{\lambda}_k^{b}(\theta)=u^b(\theta)-P_k^b-\chi^b\log\mu_k(\theta) \quad \textnormal{and} \quad \check{\lambda}_k^{s}(\theta)= P_k^s-u^s(\theta)-\chi^s\log\mu_k(\theta).
\end{equation*}

Observe that dual feasibility in \eqref{dual_feasibility} and stationarity in \eqref{stationary_condition_buyer} and \eqref{stationary_condition_seller} further imply for all signal realizations $k\neq\ell$ and all $\theta\in\Theta$:
\begin{equation*}
\check{t}_{k\ell}^b \geq P_\ell^b - u^b(\theta) + \chi^b\log\frac{\mu_\ell(\theta)}{\mu_k(\theta)}  \quad \textnormal{and} \quad
\check{t}_{k\ell}^s \leq P_k^s - u^s(\theta) + \chi^s\log\frac{\mu_\ell(\theta)}{\mu_k(\theta)},
\end{equation*}
hence we can choose termination fees $F^b$ and $F^s$ such that
\begin{equation*}
F^b \geq \max_{\substack{k\neq\ell\\\theta\in\Theta}}
\left\{
P_\ell^b-u^b(\theta)
+\chi^b\log\frac{\mu_\ell(\theta)}{\mu_k(\theta)}
\right\}
\quad \textnormal{and} \quad
F^s \leq \min_{\substack{k\neq\ell\\\theta\in\Theta}}
\left\{
P_k^s-u^s(\theta)
+\chi^s\log\frac{\mu_\ell(\theta)}{\mu_k(\theta)}
\right\}.
\end{equation*}
Such finite fees exist because the posterior support and state space are finite and all posteriors have full support. If $K=1$, the termination fees may be chosen arbitrarily.

Now replace every off-diagonal outcome in $\left( \check{M}, \check{q}, \check{t} \right)$ by no trade with transfers $(F^b,F^s)$, while retaining the diagonal outcomes $(P_k^b,P_k^s)$ and the opt-out outcomes. Retaining the multipliers $\check\lambda$, the bounds above allow nonnegative off-diagonal slack multipliers $\check{\phi}$ to be redefined so that stationarity in \eqref{stationary_condition_buyer} and \eqref{stationary_condition_seller} and dual feasibility in \eqref{dual_feasibility} hold; complementary slackness in \eqref{complementary_slackness} is immediate because $\check\alpha_{k\ell}(\theta)=0$ for $k\neq\ell$. The no-abstention conditions are unchanged since the $\check\lambda$'s are unchanged. Hence, by \hyperref[global implementability conditions proposition]{Theorem~\ref*{global implementability conditions proposition}}, the resulting price coordination mechanism implements $\check\alpha$.

Since the successive mergers of signal realizations preserved expected gross payoffs conditional on every posterior and both players' information costs, while the final modification affects only zero probability  outcomes, the resulting price coordination mechanism with termination fees is payoff-equivalent to the original mechanism.
\end{proof}

%%%%%%%%%%%%%%%%%%%%%%%%%%%%%%%%%%%%%%%%%%%%%%%%%%%%%%%%%%%%%%%%%%%%%%%%%%%%%%%%%%%%%%%%%%%%%%%%%%%%%%%%%%%%
%%%%%%%%%%%%%%%%%%%%%%%%%%%%%%%%%%%%%%%%%%%%%%%%%%%%%%%%%%%%%%%%%%%%%%%%%%%%%%%%%%%%%%%%%%%%%%%%%%%%%%%%%%%%
%%%%%%%%%%%%%%%%%%%%%%%%%%%%%%%%%%%%%%%%%%%%%%%%%%%%%%%%%%%%%%%%%%%%%%%%%%%%%%%%%%%%%%%%%%%%%%%%%%%%%%%%%%%%

% IMPOSSIBILITY OF UNINTERMEDIATED TRADE THEOREM

\section{Proof of Theorem~\ref{impossibility_of_unintermediated_trade_theorem} (Impossibility of efficient trade)}
\label{proof_of_impossibility_of_unintermediated_trade_theorem}

\begin{proof}[Proof of Theorem~\ref{impossibility_of_unintermediated_trade_theorem}]

By the \hyperref[Revelation principle]{revelation principle}, it is without loss to consider an unintermediated truthful direct mechanism $(M,q,t)$ attaining \textit{ex post} efficiency in an equilibrium with non-trivial learning. Indeed, the revelation construction preserves the pointwise equalities $q^b=q^s$ and $t^b=t^s$. Let $\alpha\in\Delta(\Theta\times S^b\times S^s)$ denote the corresponding equilibrium information structure. Since $u^b(\theta)>u^s(\theta)$ for every $\theta$, \textit{ex post} efficiency implies $
q_{ij}^b=q_{ij}^s=1$ whenever $\sum_{\theta\in\Theta}\alpha_{ij}(\theta)>0$.

Take any pair of signal profiles $(i, j) \in S^b \times S^s$ and $(i', j') \in S^b \times S^s$ such that. 
  $\sum_{\theta \in \Theta} \alpha_{ij}(\theta) > 0$ and $\sum_{\theta \in \Theta} \alpha_{i'j'}(\theta) > 0$; and $\mu_i^b = \mu_j^s \equiv  \mu \in \Delta\left(\Theta\right)$ and $\mu_{i'}^b = \mu_{j'}^s \equiv \nu \in \Delta\left(\Theta\right)$, with $\mu \neq \nu$. Since learning is non-trivial, such pairs of signal profiles exist.

  By \hyperref[perfect correlation of signal realizations lemma]{Theorem~\ref*{perfect correlation of signal realizations lemma}}, $\alpha$ must induce common knowledge of beliefs, so $\alpha_{i'j}(\theta) = \alpha_{ij'}(\theta) = 0$ for all $\theta \in \Theta$. By the implementability conditions in \hyperref[global implementability conditions proposition]{Theorem~\ref*{global implementability conditions proposition}}, there exist multipliers $\lambda_j^b(\theta)$, $\lambda_i^s(\theta)$, $\phi_{ij}^b(\theta)$, and $\phi_{ij}^s(\theta)$ such that the stationarity conditions in \eqref{stationary_condition_buyer} and \eqref{stationary_condition_seller}, the dual feasibility conditions in \eqref{dual_feasibility}, and the complementary slackness conditions in \eqref{complementary_slackness} hold. Moreover, by \hyperref[lemma:transfers_for_common_posteriors]{Lemma~\ref*{lemma:transfers_for_common_posteriors}} we have:
    \begin{align*}
      t_{ij} = u^b(\theta) - \chi^b\log \mu(\theta) - \lambda_j^b(\theta) \quad \textnormal{and} \quad  t_{i'j'} = u^b(\theta) - \chi^b\log \nu(\theta) - \lambda_{j'}^b(\theta) \qquad  \forall \theta \in \Theta,\\
      t_{ij} = u^s(\theta) + \chi^s\log \mu(\theta) + \lambda_i^s(\theta) \quad \textnormal{and} \quad  t_{i'j'} = u^s(\theta) + \chi^s\log \nu(\theta) + \lambda_{i'}^s(\theta) \qquad \forall \theta \in \Theta,
    \end{align*}
    where the transfers are the same for both players because $(M,q,t)$ is unintermediated.

    Take any pair of states $\underline{\theta}, \overline{\theta} \in \Theta$ and consider the crossed profile $(i, j') \in S^b \times S^s$. 
    
    By stationarity \eqref{stationary_condition_buyer} and dual feasibility \eqref{dual_feasibility} for the buyer, we have
    \begin{align}
      t_{ij'} \geq  q_{ij'} u^b(\underline{\theta}) - \chi^b\log \mu(\underline{\theta}) - \lambda_{j'}^b(\underline{\theta})  &=  q_{ij'} u^b(\underline{\theta}) - \chi^b\log \mu(\underline{\theta}) - \left(u^b(\underline{\theta})-  t_{i'j'} - \chi^b\log \nu(\underline{\theta}) \right) \nonumber \\
      & = t_{i'j'} - \left(1-q_{ij'}\right) u^b(\underline{\theta}) + \chi^b\log \frac{\nu(\underline{\theta})}{\mu(\underline{\theta})}. \label{first_crossed_profile_inequality_buyer_impossibility_of_unintermediated_trade_theorem}
    \end{align}

    By stationarity \eqref{stationary_condition_seller} and dual feasibility \eqref{dual_feasibility} for the seller, we have
    \begin{align}
      t_{ij'} \leq  q_{ij'}^s u^s(\overline{\theta}) + \chi^s\log \nu(\overline{\theta}) + \lambda_i^s(\overline{\theta}) &=  q_{ij'}^s u^s(\overline{\theta}) + \chi^s\log \nu(\overline{\theta}) + \left(t_{ij} - u^s(\overline{\theta}) - \chi^s\log \mu(\overline{\theta})\right) \nonumber \\
      &= t_{ij} - \left(1-q_{ij'}\right) u^s(\overline{\theta}) + \chi^s\log \frac{\nu(\overline{\theta})}{\mu(\overline{\theta})}. \label{first_crossed_profile_inequality_seller_impossibility_of_unintermediated_trade_theorem}
    \end{align}

    Combining \eqref{first_crossed_profile_inequality_buyer_impossibility_of_unintermediated_trade_theorem} and \eqref{first_crossed_profile_inequality_seller_impossibility_of_unintermediated_trade_theorem}, we obtain
   \begin{equation}
      t_{i'j'} - t_{ij} + \chi^b\log \frac{\nu(\underline{\theta})}{\mu(\underline{\theta})} - \chi^s\log \frac{\nu(\overline{\theta})}{\mu(\overline{\theta})} \leq \left(1-q_{ij'}\right) \left(u^b(\underline{\theta}) - u^s(\overline{\theta})\right) \quad  \forall\underline{\theta}, \overline{\theta} \in \Theta. \label{first_crossed_profile_inequality_impossibility_of_unintermediated_trade_theorem}
    \end{equation}

  Now consider the same states $\underline{\theta}, \overline{\theta} \in \Theta$ crossed profile $(i', j) \in S^b \times S^s$. 
  
  By stationarity \eqref{stationary_condition_buyer} and dual feasibility \eqref{dual_feasibility} for the buyer, we have
    \begin{align}
      t_{i'j} \geq  q_{i'j} u^b(\underline{\theta}) - \chi^b\log \nu(\underline{\theta}) - \lambda_{j}^b(\underline{\theta}) &= q_{i'j} u^b(\underline{\theta}) - \chi^b\log \nu(\underline{\theta}) - \left(u^b(\underline{\theta})-  t_{ij} - \chi^b\log \mu(\underline{\theta}) \right) \nonumber \\
      &= t_{ij} - \left(1-q_{i'j}\right) u^b(\underline{\theta}) - \chi^b\log \frac{\nu(\underline{\theta})}{\mu(\underline{\theta})}. \label{second_crossed_profile_inequality_buyer_impossibility_of_unintermediated_trade_theorem}
    \end{align}

    By stationarity \eqref{stationary_condition_seller} and dual feasibility \eqref{dual_feasibility} for the seller, we have
    \begin{align}
      t_{i'j} \leq  q_{i'j} u^s(\overline{\theta}) + \chi^s\log \mu(\overline{\theta}) + \lambda_{i'}^s(\overline{\theta}) &= q_{i'j} u^s(\overline{\theta}) + \chi^s\log \mu(\overline{\theta}) + \left(t_{i'j'} - u^s(\overline{\theta}) - \chi^s\log \nu(\overline{\theta})\right) \nonumber \\
      & = t_{i'j'} - \left(1-q_{i'j}\right) u^s(\overline{\theta}) - \chi^s\log \frac{\nu(\overline{\theta})}{\mu(\overline{\theta})}. \label{second_crossed_profile_inequality_seller_impossibility_of_unintermediated_trade_theorem}
    \end{align}

    Combining \eqref{second_crossed_profile_inequality_buyer_impossibility_of_unintermediated_trade_theorem} and \eqref{second_crossed_profile_inequality_seller_impossibility_of_unintermediated_trade_theorem}, we obtain
    \begin{equation}
      t_{ij} - t_{i'j'} - \chi^b\log \frac{\nu(\underline{\theta})}{\mu(\underline{\theta})} + \chi^s\log \frac{\nu(\overline{\theta})}{\mu(\overline{\theta})} \leq \left(1-q_{i'j}\right) \left(u^b(\underline{\theta}) - u^s(\overline{\theta})\right) \quad  \forall\underline{\theta}, \overline{\theta} \in \Theta. \label{second_crossed_profile_inequality_impossibility_of_unintermediated_trade_theorem}
    \end{equation}

    Adding \eqref{first_crossed_profile_inequality_impossibility_of_unintermediated_trade_theorem} and \eqref{second_crossed_profile_inequality_impossibility_of_unintermediated_trade_theorem}, we obtain
    \begin{equation}
      0 \leq \left(2 - q_{ij'} - q_{i'j}\right) \left(u^b(\underline{\theta}) - u^s(\overline{\theta})\right) \qquad \textnormal{for any $\underline{\theta}, \overline{\theta} \in \Theta$}. \label{inequality_of_allocations_and_valuations_impossibility_of_unintermediated_trade_theorem}
    \end{equation}

    Note we must have $q_{ij'} + q_{i'j} \leq 2$ by physical feasibility. Consider two cases. 
   \begin{enumerate}
     \item $q_{ij'} + q_{i'j} = 2$. This implies $q_{ij'} = q_{i'j} = 1$, then \eqref{first_crossed_profile_inequality_impossibility_of_unintermediated_trade_theorem} and \eqref{second_crossed_profile_inequality_impossibility_of_unintermediated_trade_theorem} imply that 

     \begin{equation}
      t_{ij} - t_{i'j'} - \chi^b\log \frac{\nu(\underline{\theta})}{\mu(\underline{\theta})} + \chi^s\log \frac{\nu(\overline{\theta})}{\mu(\overline{\theta})} = 0 \quad  \forall\underline{\theta}, \overline{\theta} \in \Theta.  \label{crossed_profile_equality_impossibility_of_unintermediated_trade_theorem}
    \end{equation}

    Exchanging the states in \eqref{crossed_profile_equality_impossibility_of_unintermediated_trade_theorem} yields
    \begin{equation*}
      t_{ij} - t_{i'j'} - \chi^b\log \frac{\nu(\overline{\theta})}{\mu(\overline{\theta})} + \chi^s\log \frac{\nu(\underline{\theta})}{\mu(\underline{\theta})} = 0 \quad  \forall\underline{\theta}, \overline{\theta} \in \Theta,
    \end{equation*}
    which, together with \eqref{crossed_profile_equality_impossibility_of_unintermediated_trade_theorem}, implies that
    \begin{equation*}
      \left(\chi^b + \chi^s\right) \log \frac{\nu(\overline{\theta})}{\mu(\overline{\theta})} = \left(\chi^b + \chi^s\right) \log \frac{\nu(\underline{\theta})}{\mu(\underline{\theta})} \quad  \forall\underline{\theta}, \overline{\theta} \in \Theta.
    \end{equation*}
    Since $\chi^b + \chi^s > 0$, this implies $\frac{\nu(\overline{\theta})}{\mu(\overline{\theta})} = \frac{\nu(\underline{\theta})}{\mu(\underline{\theta})}$ for all $\underline{\theta}, \overline{\theta} \in \Theta$, which contradicts the fact that $\mu \neq \nu$, hence this case cannot occur.

    \item $q_{ij'} + q_{i'j} < 2$. Then \eqref{inequality_of_allocations_and_valuations_impossibility_of_unintermediated_trade_theorem} implies $u^b(\underline{\theta}) \geq u^s(\overline{\theta})$ for all $\underline{\theta}, \overline{\theta} \in \Theta$, which contradicts $\min_{\theta\in\Theta}u^b(\theta) < \max_{\theta\in\Theta}u^s(\theta)$, hence this case cannot occur either.  \qedhere
   \end{enumerate}
\end{proof}

%%%%%%%%%%%%%%%%%%%%%%%%%%%%%%%%%%%%%%%%%%%%%%%%%%%%%%%%%%%%%%%%%%%%%%%%%%%%%%%%%%%%%%%%%%%%%%%%%%%%%%%%%%%%
%%%%%%%%%%%%%%%%%%%%%%%%%%%%%%%%%%%%%%%%%%%%%%%%%%%%%%%%%%%%%%%%%%%%%%%%%%%%%%%%%%%%%%%%%%%%%%%%%%%%%%%%%%%%
%%%%%%%%%%%%%%%%%%%%%%%%%%%%%%%%%%%%%%%%%%%%%%%%%%%%%%%%%%%%%%%%%%%%%%%%%%%%%%%%%%%%%%%%%%%%%%%%%%%%%%%%%%%%

%   ATTAINMENT LEMMA

\section{Proof of Lemma \ref{compactification_of_max_revenue_program_lemma} (Attainment)}
\label{proof_of_lemma:compactification_of_max_revenue_program}

\begin{proof}[Proof of Lemma \ref{compactification_of_max_revenue_program_lemma}]

Let us first establish attainment in the compactified problem in \eqref{max_revenue_program_compactified}. We start by establishing the following claim:
\begin{claim} \label{claim:underline_gamma_p_is_strictly_positive}
  Program \eqref{definition_of_the_lower_bound_on_gamma_p} attains its infimum, and $\underline{\gamma}^p(\theta) > 0$ for any $\theta \in \Theta$.
\end{claim}
\begin{proof}[Proof of Claim \ref{claim:underline_gamma_p_is_strictly_positive}]
  Recall that $C \geq 0$, and therefore the feasible set of program \eqref{definition_of_the_lower_bound_on_gamma_p} is non-empty. Indeed, pick $\gamma^p = \mu_0 \in \Delta^{+}(\Theta)$, and observe that $\chi^p\kl(\mu_0 || \mu_0) = 0 \leq C$. For any state $\theta' \in \Theta$, and any feasible $\gamma^p \in \Delta^{+}(\Theta)$, we have
  \begin{align*}
    \frac{C}{\chi^p} \geq \kl(\mu_0 || \gamma^p) &= \sum_{\theta'' \in \Theta} \mu_0(\theta'') \log \mu_0(\theta'') - \sum_{\theta'' \neq \theta'} \mu_0(\theta'') \log \gamma^p(\theta'') - \mu_0(\theta') \log \gamma^p(\theta') \\
    & \geq - H(\mu_0) - \mu_0(\theta') \log \gamma^p(\theta'),
  \end{align*}
  hence $\gamma^p(\theta') \geq \exp\left( - \frac{C}{\chi^p \mu_0(\theta')} - \frac{H(\mu_0)}{\mu_0(\theta')} \right) > 0$. Thus every feasible $\gamma^p$ is uniformly bounded away from  $\partial \Delta(\Theta)$. The feasible set of \eqref{definition_of_the_lower_bound_on_gamma_p} is therefore contained in a compact subset of $\Delta^+(\Theta)$ on which $\kl(\mu_0 || \cdot)$ is continuous, and hence is itself compact. Attainment then follows from Weierstrass, and the infimum is strictly positive.
\end{proof}

Consider $\tau = \delta_{\mu_0} \in \mathcal{BP}^{+}(\mu_0)$, the Dirac mass on the prior $\mu_0$, and $\gamma^b = \gamma^s = \mu_0 \in \Delta^{+}(\Theta)$. These values are feasible in the compactified problem \eqref{max_revenue_program_compactified}, hence
\begin{align}
  \overline{\mathscr{R}} \geq \overline{R}(\mu_0, \mu_0, \mu_0) &= \min_{\theta \in \Theta} \left\{ u^b(\theta) - \chi^b\log \frac{\mu_0(\theta)}{\mu_0(\theta)} \right\} + \min_{\theta \in \Theta} \left\{ -u^s(\theta) - \chi^s\log \frac{\mu_0(\theta)}{\mu_0(\theta)} \right\} \nonumber \\
  & = \underbrace{\min_{\theta \in \Theta} u^b(\theta) - \max_{\theta \in \Theta} u^s(\theta)}_{\text{No-learning revenue}} \equiv \textnormal{NL} %\label{no_learning_revenue_inequality}
\end{align}

We now establish the following claim:

\begin{claim}\label{claim:gamma_p_in_G_p}
Suppose $\left(\tau, \gamma^b, \gamma^s \right) \in \Delta \Delta(\Theta) \times \Delta^+(\Theta)^2$ is feasible for the compactified problem \eqref{max_revenue_program_compactified} and achieves the objective value of at least $\textnormal{NL}$, then $\gamma^b \in \mathcal{G}^b$ and $\gamma^s \in \mathcal{G}^s$.
\end{claim}
\begin{proof}
  Observe first that for any $\mu \in \Delta^{+}(\Theta)$, $\gamma^b \in \Delta^{+}(\Theta)$ and $\gamma^s \in \Delta^{+}(\Theta)$, we can establish the following bound on the uncompactified revenue:
\begin{align}
  R(\mu, \gamma^b, \gamma^s) & = \min_{\theta \in \Theta} \left\{ u^b(\theta) - \chi^b\log \frac{\mu(\theta)}{\gamma^b(\theta)} \right\} + \min_{\theta \in \Theta} \left\{ - u^s(\theta) - \chi^s\log \frac{\mu(\theta)}{\gamma^s(\theta)} \right\} \nonumber \\
  & \leq \sum_{\theta \in \Theta} \mu(\theta) \left[ u^b(\theta) - \chi^b\log \frac{\mu(\theta)}{\gamma^b(\theta)} \right] + \sum_{\theta \in \Theta} \mu(\theta) \left[ - u^s(\theta) - \chi^s\log \frac{\mu(\theta)}{\gamma^s(\theta)} \right] \nonumber \\
  & = \sum_{\theta \in \Theta} \mu(\theta) \left[ u^b(\theta) - u^s(\theta) \right] - \chi^b \sum_{\theta \in \Theta} \mu(\theta) \log \frac{\mu(\theta)}{\gamma^b(\theta)} - \chi^s \sum_{\theta \in \Theta} \mu(\theta) \log \frac{\mu(\theta)}{\gamma^s(\theta)} \nonumber \\
  & = \sum_{\theta \in \Theta} \mu(\theta) \left[ u^b(\theta) - u^s(\theta) \right] - \chi^b \kl(\mu || \gamma^b) - \chi^s \kl(\mu || \gamma^s). \label{uncompactified_revenue_upper_bound}
\end{align}

Observe that the right-hand side of \eqref{uncompactified_revenue_upper_bound} can be extended continuously to $\mu \in \Delta(\Theta)$, for a fixed $\gamma^b \in \Delta^{+}(\Theta)$ and $\gamma^s \in \Delta^{+}(\Theta)$, hence we obtain for any $\mu \in \Delta(\Theta)$, $\gamma^b \in \Delta^{+}(\Theta)$ and $\gamma^s \in \Delta^{+}(\Theta)$ the following bound on the compactified revenue:

\begin{equation*}
  \overline{R}(\mu, \gamma^b, \gamma^s) \leq \sum_{\theta \in \Theta} \mu(\theta) \left[ u^b(\theta) - u^s(\theta) \right] - \chi^b \kl(\mu || \gamma^b) - \chi^s \kl(\mu || \gamma^s).
\end{equation*}

Thus, for any $\left(\tau, \gamma^b, \gamma^s \right) \in \Delta \Delta(\Theta) \times \Delta^+(\Theta)^2$ feasible in \eqref{max_revenue_program_compactified}, we have
\begin{align*}
  \sum_{\mu \in \supp (\tau)} \tau(\mu) \overline{R}(\mu, \gamma^b, \gamma^s)  \leq \sum_{\mu \in \supp (\tau)} \tau(\mu) \left[ \sum_{\theta \in \Theta} \mu(\theta) \left[ u^b(\theta) - u^s(\theta) \right] - \sum_{p} \chi^p \kl(\mu || \gamma^p) \right].
\end{align*}
By Bayes-plausibility of $\tau$, we obtain:
\begin{equation}
\sum_{\mu \in \supp (\tau)} \tau(\mu) \left[ \sum_{\theta \in \Theta} \mu(\theta) \left( u^b(\theta) - u^s(\theta) \right)  \right] = \underbrace{\sum_{\theta \in \Theta}  \left( u^b(\theta) - u^s(\theta) \right) \mu_0(\theta)}_{\textnormal{Full trading surplus}} \equiv \textnormal{FS} \label{full_trading_surplus_equality}
\end{equation}
We also obtain the following bounds on the expected divergences of each $p$
\begin{align}
  \sum_{\mu \in \supp (\tau)} \tau(\mu)\kl(\mu || \gamma^p)  &= \sum_{\mu \in \supp (\tau)} \tau(\mu) \sum_{\theta \in \Theta} \mu(\theta) \log \frac{\mu(\theta)}{\gamma^p(\theta)} \nonumber \\
  &= \sum_{\theta \in \Theta} \sum_{\mu \in \supp (\tau)} \tau(\mu) \mu(\theta) \left( \log \frac{\mu(\theta)}{\mu_0(\theta)} + \log \frac{\mu_0(\theta)}{\gamma^p(\theta)}  \right) \nonumber \\
  & = \sum_{\mu \in \supp (\tau)}  \tau(\mu) \kl(\mu || \mu_0) + \sum_{\theta \in \Theta} \left(\sum_{\mu \in \supp (\tau)} \tau(\mu) \mu(\theta) \right) \log \frac{\mu_0(\theta)}{\gamma^p(\theta)}  \nonumber \\
   & \geq  \sum_{\theta \in \Theta}  \mu_0(\theta) \log \frac{\mu_0(\theta)}{\gamma^p(\theta)}  = \kl(\mu_0 || \gamma^p). \label{kl_divergence_lower_bound}
\end{align}

Combining \eqref{full_trading_surplus_equality} and \eqref{kl_divergence_lower_bound}, we obtain the following bound on the expected revenue:
\begin{equation}
  \sum_{\mu \in \supp (\tau)} \tau(\mu) \overline{R}(\mu, \gamma^b, \gamma^s)  \leq \textnormal{FS} -  \chi^b \kl(\mu_0 || \gamma^b) - \chi^s \kl(\mu_0 || \gamma^s). \label{expected_revenue_upper_bound}
\end{equation}

For any feasible $\left(\tau, \gamma^b, \gamma^s \right)$ in \eqref{max_revenue_program_compactified} that achieves the objective value of at least $\textnormal{NL}$ in the compactified problem, we obtain the following bound:
\begin{equation*}
  \chi^b \kl(\mu_0 || \gamma^b) + \chi^s \kl(\mu_0 || \gamma^s) \leq \textnormal{FS} - \textnormal{NL} = C,
\end{equation*}
which in turn implies that $\chi^p \kl(\mu_0 || \gamma^p) \leq C$ and therefore $\gamma^p \in \mathcal{G}^p$ for each $p$. 
\end{proof}

We can now establish attainment in the compactified problem \eqref{max_revenue_program_compactified}. Recall first that $\overline{\mathscr R}\geq \textnormal{NL}$, since $(\delta_{\mu_0},\mu_0,\mu_0)$ is feasible for \eqref{max_revenue_program_compactified}. By \hyperref[claim:gamma_p_in_G_p]{Claim \ref*{claim:gamma_p_in_G_p}}, every feasible solution of \eqref{max_revenue_program_compactified} that yields an objective value of at least $\textnormal{NL}$ satisfies
$\gamma^b\in\mathcal G^b$ and $\gamma^s\in\mathcal G^s$. Hence candidates
outside $\mathcal G^b\times\mathcal G^s$ cannot affect the supremum, and
therefore
\begin{equation}
\overline{\mathscr R}
= \sup_{\substack{
\tau\in\Delta\Delta(\Theta),\ |\supp(\tau)|\leq|\Theta|\\
\gamma^b\in\mathcal G^b,\ \gamma^s\in\mathcal G^s}} \left\{ \sum_{\mu\in\supp(\tau)} \tau(\mu)\overline R(\mu,\gamma^b,\gamma^s) : \sum_{\mu\in\supp(\tau)}\tau(\mu)\mu=\mu_0 \right\}. \label{max_revenue_program_compactified_restricted}
\end{equation}

The right-hand side of \eqref{max_revenue_program_compactified_restricted} maximizes a continuous function over a compact set: indeed, a distribution $\tau$ with support of at most $|\Theta|$ can be parameterized by at most $|\Theta|$ posterior-weight pairs. Thus, its supremum is attained by the Weierstrass theorem. This establishes attainment in the compactified problem \eqref{max_revenue_program_compactified}.

\begin{claim} \label{claim:compactification_of_max_revenue_program_lemma_leq_bar}
  $\mathscr{R} \leq \overline{\mathscr{R}}$.
\end{claim}
\begin{proof}[Proof of Claim \ref{claim:compactification_of_max_revenue_program_lemma_leq_bar}]
 Take any $\left(\tau, \gamma^b, \gamma^s\right) \in \mathcal{BP}^{+}(\mu_0) \times \Delta^+(\Theta) \times \Delta^+(\Theta)$ and thus feasible in \eqref{max_revenue_program_transformed}. Let $\supp(\tau) = \{\mu_1, \ldots, \mu_K\}$, and consider the following linear program:
\begin{equation}
  \tilde{\mathscr{R}} \equiv \max_{(x_k)_{k=1}^K \in [0, 1]^K} \quad \sum_{k=1}^K x_k R(\mu_k, \gamma^b, \gamma^s) \quad \textnormal{s.t.} \quad \sum_{k=1}^K x_k \mu_k = \mu_0. \label{linear_program_for_convex_combination_of_posteriors} \tag{LP}
\end{equation}

Since $x_k = \tau(\mu_k) \ \forall k$ is feasible in \eqref{linear_program_for_convex_combination_of_posteriors}, we have $\tilde{\mathscr{R}} \geq \sum_{k=1}^K \tau(\mu_k) R(\mu_k, \gamma^b, \gamma^s)$. By the Fundamental Theorem of Linear Programming, there exists a optimal solution $x^*$ to \eqref{linear_program_for_convex_combination_of_posteriors} that is an extreme point of its feasible set. Any exreme point of the feasible set of \eqref{linear_program_for_convex_combination_of_posteriors} has at most $|\Theta|$ non-zero components, hence we can define $\tau^* \in \mathcal{BP}^{+}(\mu_0)$ such that $\supp(\tau^*) = \{\mu_k : x_k^* > 0\}$ and $\tau^*(\mu_k) = x_k^*$ for every $k$ with $x_k^* > 0$. Observe that $\left(\tau^*, \gamma^b, \gamma^s\right)$ is feasible in \eqref{max_revenue_program_transformed}, thus any feasible solution of \eqref{max_revenue_program_transformed} can be improved by another feasible solution of \eqref{max_revenue_program_transformed} with at most $|\Theta|$ posteriors in its support. Moreover, $\left(\tau^*, \gamma^b, \gamma^s\right)$ is feasible in \eqref{max_revenue_program_compactified} as well and therefore we conclude $\mathscr{R} \leq \overline{\mathscr{R}}$.
\end{proof}

\begin{claim} \label{claim:compactification_of_max_revenue_program_lemma_geq_bar}
  $\mathscr{R} \geq \overline{\mathscr{R}}$.
\end{claim}
\begin{proof}[Proof of Claim \ref{claim:compactification_of_max_revenue_program_lemma_geq_bar}]

  Take any $\left(\tau, \gamma^b, \gamma^s\right) \in \Delta \Delta(\Theta) \times \Delta^+(\Theta) \times \Delta^+(\Theta)$ such that $\tau$ is Bayes-plausible and $|\supp(\tau)| \leq |\Theta|$. Then $\left(\tau, \gamma^b, \gamma^s\right)$ is feasible in the compactified problem \eqref{max_revenue_program_compactified}. Let $\supp(\tau) = \{\mu_1, \ldots, \mu_K\}$. For every $\epsilon \in (0,1)$, define $\mu_k^\epsilon \equiv (1-\epsilon) \mu_k + \epsilon \mu_0$. Let $\tau^{\epsilon}(\mu_k^\epsilon) \equiv \tau(\mu_k)$. The prior is full support, hence each $\mu_k^\epsilon$ is also full support. Moreover, $\tau^\epsilon$ is Bayes-plausible by construction, hence we have $\tau^\epsilon \in \mathcal{BP}^{+}(\mu_0)$, and therefore $\left(\tau^\epsilon, \gamma^b, \gamma^s\right)$ is feasible in the uncompactified problem \eqref{max_revenue_program_transformed}. 

  Since $\overline{R}(\cdot, \gamma^b, \gamma^s)$ is continuous on $\Delta(\Theta)$, we have
  \begin{equation*}
    \mathscr{R} \geq \lim_{\epsilon \to 0} \sum_{k=1}^K \tau^\epsilon(\mu_k^\epsilon) R(\mu_k^\epsilon, \gamma^b, \gamma^s) = \lim_{\epsilon \to 0} \sum_{k=1}^K \tau(\mu_k) \overline{R}(\mu_k^\epsilon, \gamma^b, \gamma^s) = \sum_{k=1}^K \tau(\mu_k) \overline{R}(\mu_k, \gamma^b, \gamma^s).
  \end{equation*}
  Since $\left(\tau, \gamma^b, \gamma^s\right)$ was an arbitrarily chosen feasible solution of the compactified problem \eqref{max_revenue_program_compactified}, we conclude that $\mathscr{R} \geq \overline{\mathscr{R}}$.
\end{proof}

Combining Claims \ref{claim:compactification_of_max_revenue_program_lemma_leq_bar} and \ref{claim:compactification_of_max_revenue_program_lemma_geq_bar}, we conclude that $\mathscr{R} = \overline{\mathscr{R}}$.
\end{proof}

\pdfbookmark[0]{References}{references}
\bibliographystyle{ier} 
\bibliography{references/bilateral_trade_references.bib}

%%%%%%%%%%%%%%%%%%%%%%%%%%%%%%%%%%%%%%%%%%%%%%%%%%%%%%%%%%%%%%%%%%%%%%%%%%%%%%%%%%%%%%%%%%%%%%%%%%%%%%%%%%%%
%%%%%%%%%%%%%%%%%%%%%%%%%%%%%%%%%%%%%%%%%%%%%%%%%%%%%%%%%%%%%%%%%%%%%%%%%%%%%%%%%%%%%%%%%%%%%%%%%%%%%%%%%%%%
%%%%%%%%%%%%%%%%%%%%%%%%%%%%%%%%%%%%%%%%%%%%%%%%%%%%%%%%%%%%%%%%%%%%%%%%%%%%%%%%%%%%%%%%%%%%%%%%%%%%%%%%%%%%
%%%%%%%%%%%%%%%%%%%%%%%%%%%%%%%%%%%%%%%%%%%%%%%%%%%%%%%%%%%%%%%%%%%%%%%%%%%%%%%%%%%%%%%%%%%%%%%%%%%%%%%%%%%%
%%%%%%%%%%%%%%%%%%%%%%%%%%%%%%%%%%%%%%%%%%%%%%%%%%%%%%%%%%%%%%%%%%%%%%%%%%%%%%%%%%%%%%%%%%%%%%%%%%%%%%%%%%%%
%%%%%%%%%%%%%%%%%%%%%%%%%%%%%%%%%%%%%%%%%%%%%%%%%%%%%%%%%%%%%%%%%%%%%%%%%%%%%%%%%%%%%%%%%%%%%%%%%%%%%%%%%%%%

\newpage

% ======================================
% SUPPLEMENTARY APPENDIX
% ======================================

\pdfbookmark[0]{Supplementary Appendix}{supp-appendix}
\begin{titlepage}
    \centering

    \vspace*{3cm}

    {\LARGE\bfseries Supplementary Appendix\par}

    \vspace{1cm}

    {\LARGE Bilateral Trade with Costly Information Acquisition\par}

    \vspace{0.5cm}

    \begingroup
\renewcommand{\thefootnote}{\ensuremath{\dagger}}

{\large
Daniil Larionov\footnote{
    University of M\"unster.
    \href{mailto:daniil.larionov@wiwi.uni-muenster.de}
    {daniil.larionov@wiwi.uni-muenster.de}.
    $^{\ddagger}$Institute of Social and Economic Research,
    University of Osaka.
    \href{mailto:yamashita@iser.osaka-u.ac.jp}
    {yamashita@iser.osaka-u.ac.jp}.
}
\qquad
Takuro Yamashita$^{\ddagger}$
\par}
\endgroup

\vspace{0.5cm}

{\large  December 24, 2026 \par}

\end{titlepage}

\section{Mixed and correlated signal choices}
\label{mixed strategies wlog appendix}

\subsection{Motivation} Our goal is to provide an argument suggesting that the treatment of mixed and correlated signal choices might require altogether different methods.  More precisely, we explore a natural approach one could take to prove that mixed and correlated signal choices are outcome-equivalent to pure signal choices, and show, by providing a counterexample, that this approach does not yield the desired result.

Suppose that the players randomize over the sets of signals $\mathcal{R}^b = \{ \sigma_1^b, \sigma_2^b , \dots , \sigma_{N^b}^b \}$ and $\mathcal{R}^s = \{ \sigma_1^s, \sigma_2^s , \dots , \sigma_{N^s}^s \}$. For simplicity, assume that both sets are finite. Suppose also that  their strategy profile gives rise to the following joint distribution over signals (with $\mathcal{P}[\sigma^b, \sigma^s]$ denoting the probability of the signal profile $(\sigma^b, \sigma^s)$ being played):
\begin{small}
\begin{center}
\begin{tabular}{c|cccc}
           &       $\sigma_1^s$       & $\sigma_2^s$   & $\dots$  & $\sigma_{N^s}^s$  \\ \hline
    $\sigma_1^b$        & $\mathcal{P}[\sigma_1^b, \sigma_1^s]$                     & $\mathcal{P}[\sigma_1^b, \sigma_2^s]$   & $\dots$  & $\mathcal{P}[\sigma_1^b, \sigma_{N^s}^s]$               \\
        $\sigma_2^b$        & $\mathcal{P}[\sigma_2^b, \sigma_1^s]$                     & $\mathcal{P}[\sigma_2^b, \sigma_2^s]$   & $\dots$  & $\mathcal{P}[\sigma_2^b, \sigma_{N^s}^s]$               \\    
        $\vdots$   & $\vdots$   & $\vdots$  & $\ddots$  & $\vdots$ \\
        $\sigma_{N^b}^b$        & $\mathcal{P}[\sigma_{N^b}^b, \sigma_1^s]$                     & $\mathcal{P}[\sigma_{N^b}^b, \sigma_2^s]$   & $\dots$  & $\mathcal{P}[\sigma_{N^b}^b, \sigma_{N^s}^s]$               \\   
    \end{tabular}
\end{center}
\end{small}  

Note that these randomizations could in principle be correlated if we enriched our setup with an additional communication stage at the beginning of the interaction, in which the mechanism  would issue correlated recommendations to the players. We show below, however, that even independent randomizations cause difficulties.

If one wanted to prove that our restriction to pure signal choices is without loss of generality, one could define a new information structure by finding the average over the information structures induced by each signal profile $(\sigma^b, \sigma^s)$ as follows:
\begin{equation} \label{average_information_structure_mixed_and_correlated_signal_choices}
\hat{\alpha} (\theta, s_i^b, s_j^s)  \equiv \sum_{\sigma^b \in \mathcal{R}^b} \sum_{\sigma^s \in \mathcal{R}^s} \mathcal{P}[\sigma^b, \sigma^s]  \alpha[\sigma^b, \sigma^s] (\theta, s_i^b, s_j^s). \tag{AVG} 
\end{equation}

Observe that the information structure $\hat{\alpha}$ in \eqref{average_information_structure_mixed_and_correlated_signal_choices} is Bayes-plausible, since it is a convex combination of Bayes-plausible information structures.   We can then find a profile of pure signals choices $\big{(}  \hat{\sigma}^b, \hat{\sigma}^s \big{)}$ that induces  $\hat{\alpha}$. One could then hope that if the original distribution of the information structures arises in some equilibrium of some mechanism, then the averaged information structure could also arise in an outcome-equivalent equilbrium of a possibly different mechanism.  The next counterexample shows that this will not work: it may be possible to construct a deviation from the resulting pure signal choice profile $\big{(}  \hat{\sigma}^b, \hat{\sigma}^s \big{)}$ that induces an information structure that cannot be induced by a unilateral deviation from the original mixed/correlated strategy profile.  \cite{GentzkowKamenica2017} and \cite{LiNorman2018}  point out that a similar difficulty arises in the context of multisender Bayesian persuasion.

\subsection{Counterexample}

Let $\Omega = [0,1]$, $\mathbb{P}$ be uniform on $\Omega$, and $\Theta = \{\underline{\theta}, \overline{\theta}\}$. Let  the random payoff-relevant state $\mathbf{\Theta}: \Omega \to \Theta$ be as follows:

\begin{equation*}
\mathbf{\Theta}(\omega)=\begin{cases} \underline{\theta} & \textnormal{ if } \omega \in [0, 0.5], \\ \overline{\theta}  & \textnormal{ if } \omega \in  (0.5, 1]. \end{cases}
\end{equation*}

The corresponding partition of $\Omega$ is illustrated by:
     \begin{center}
        \begin{tikzpicture}[x=10cm, y=1cm]
            \draw[thick, magenta] (0,0) -- (1/2,0);
            \draw[thick, blue] (1/2,0) -- (1,0);
            \filldraw (0,0) circle (2pt) node[above] {$0$};
            \filldraw (1,0) circle (2pt) node[above] {$1$};
            \filldraw (1/2,0) circle (1pt) node[above] {$\frac{1}{2}$};
            \node[above] at ({1/4}, 0) {$\color{magenta}\underline{\theta}$};
            \node[above] at ({3/4}, 0) {$\color{blue}\overline{\theta}$};
        \end{tikzpicture}
    \end{center}

 Consider the following simple mixed signal profile:
\begin{center}
\begin{tabular}{c|cc}
           &       $\sigma_1^s$       & $\sigma_2^s$   \\ \hline
    $\sigma^b$        & $\frac{1}{2}$   & $\frac{1}{2}$  
\end{tabular}
\end{center}

In words, the seller mixes between $\sigma_1^s$  and $\sigma_2^s$ with equal probabilities. The buyer chooses $\sigma^b$ with probability $1$. The signals themselves are defined as follows:  
\begin{itemize}
\item $\sigma^b : \Omega \to S^b$, where $S^b=\{s_1^b, s_2^b \}$, is given by:
\begin{equation*}
\sigma^b(\omega)=\begin{cases} s_1^b & \textnormal{ if } \omega \in [0, 0.25] \cup (0.5, 0.75] , \\ s_2^b  & \textnormal{ if } \omega \in (0.25, 0.5] \cup (0.75, 1]. \end{cases}
\end{equation*}
The corresponding partition of $\Omega=[0,1]$ is illustrated by:

\includegraphics[width=\linewidth]{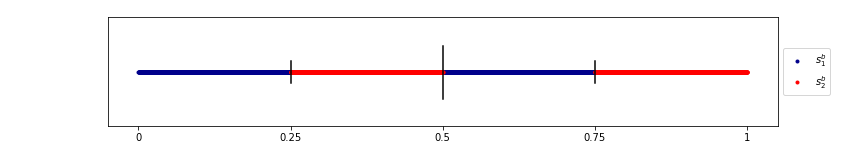}

\item $\sigma_1^s: \Omega \to S^s$, where $S^s = \{s_1^s, s_2^s\}$, is given by
\begin{equation*}
\sigma^s_1(\omega)=\begin{cases} s_1^s & \textnormal{ if } \omega \in [0, 0.25] \cup (0.5, 0.75] , \\ s_2^s  & \textnormal{ if } \omega \in (0.25, 0.5] \cup (0.75, 1]. \end{cases}
\end{equation*}

The corresponding partition of $\Omega=[0,1]$ is illustrated by:

\includegraphics[width=\linewidth]{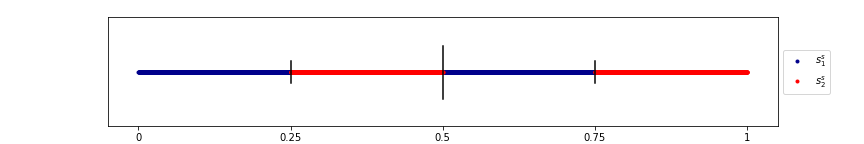}

\item $\sigma_2^s: \Omega \to S^s$, where $S^s = \{s_1^s, s_2^s \}$, is given by:
\begin{equation*}
\sigma^s_2(\omega)=\begin{cases} s_1^s & \textnormal{ if }   \omega \in (0.25, 0.5] \cup (0.75, 1], \\ s_2^s  & \textnormal{ if } \omega \in [0, 0.25] \cup (0.5, 0.75].  \end{cases}
\end{equation*}

The corresponding partition of $\Omega=[0,1]$ is illustrated by:

\includegraphics[width=\linewidth]{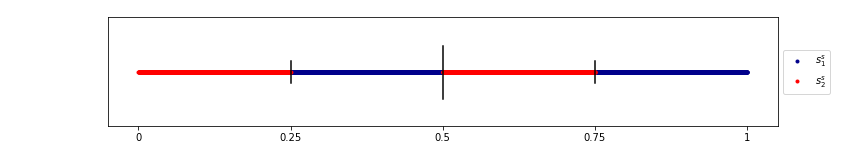}
\end{itemize}

If the players play the signal profile  $\big{(}  \sigma^b, \sigma_1^s  \big{)}$, they induce $\alpha[ \sigma^b, \sigma_1^s ]$ given by:
\begin{center}
    \begin{tabular}{c|cc}
    State $\underline{\theta}$       &       $s_1^s$       & $s_2^s$     \\ \hline
    $s_1^b$                        & $\frac{1}{4}$                     & $ 0$              \\
    $s_2^b$                        & $0$                     & $\frac{1}{4}$    
    \end{tabular}
    \qquad
    \begin{tabular}{c|cc}
    State $\overline{\theta}$       &       $s_1^s$       & $s_2^s$     \\ \hline
    $s_1^b$                        & $\frac{1}{4}$                     & $ 0$              \\
    $s_2^b$                        & $0$                     & $\frac{1}{4}$    
    \end{tabular} 
\end{center}

Likewise, if they play the signal profile  $\big{(}  \sigma^b, \sigma_2^s  \big{)}$, they induce $\alpha[ \sigma^b, \sigma_2^s ]$ given by
\begin{center}
    \begin{tabular}{c|cc}
    State $\underline{\theta}$       &       $s_1^s$       & $s_2^s$     \\ \hline
    $s_1^b$                        & $0$                     & $ \frac{1}{4}$              \\
    $s_2^b$                        & $\frac{1}{4}$                     & $0$    
    \end{tabular}
    \qquad
    \begin{tabular}{c|cc}
    State $\overline{\theta}$       &       $s_1^s$       & $s_2^s$     \\ \hline
    $s_1^b$                        & $0$                     & $\frac{1}{4}$              \\
    $s_2^b$                        & $\frac{1}{4}$                     & $ 0 $    
    \end{tabular} 
\end{center}

The averaged information structure is $\frac{1}{2}\alpha[ \sigma^b, \sigma_1^s ] + \frac{1}{2}\alpha[ \sigma^b, \sigma_2^s ] $, given by:
\begin{center}
    \begin{tabular}{c|cc}
    State $\underline{\theta}$       &       $s_1^s$       & $s_2^s$     \\ \hline
    $s_1^b$                        & $\frac{1}{8}$                     & $ \frac{1}{8}$              \\
    $s_2^b$                        & $\frac{1}{8}$                     & $\frac{1}{8}$    
    \end{tabular}
    \qquad
    \begin{tabular}{c|cc}
    State $\overline{\theta}$       &       $s_1^s$       & $s_2^s$     \\ \hline
    $s_1^b$                        & $\frac{1}{8}$                     & $\frac{1}{8}$              \\
    $s_2^b$                        & $\frac{1}{8}$                     & $ \frac{1}{8} $    
    \end{tabular} 
\end{center}

Bayes-plausibility of  $\frac{1}{2}\alpha[ \sigma^b, \sigma_1^s ] + \frac{1}{2}\alpha[ \sigma^b, \sigma_2^s ] $ ensures that it can be induced by a profile of pure signals. Let $\big{(} \hat{\sigma}^b,  \hat{\sigma}^s \big{)}$ be such a profile of pure signals. Lemma 1 in the main text shows that, by unilaterally deviating to some ${\color{red}\tilde{\sigma}^b}$ (i.e. to the pure signal profile $\left( {\color{red}\tilde{\sigma}^b},  \hat{\sigma}^s \right)$), the buyer can induce any information structure that has the same marginal on $\Theta \times S^s$ as $\frac{1}{2}\alpha[ \sigma^b, \sigma_1^s ] + \frac{1}{2}\alpha[ \sigma^b, \sigma_2^s ] $. In particular, there exists ${\color{red}\tilde{\sigma}^b: \Omega \to \tilde{S}^b}$ such that $\left( {\color{red}\tilde{\sigma}^b},  \hat{\sigma}^s \right)$ induces $\alpha[ \sigma^b, \sigma_1^s ]$ since $\alpha[ \sigma^b, \sigma_1^s ]$ has the same marginal on $\Theta \times S^s$ as $\frac{1}{2}\alpha[ \sigma^b, \sigma_1^s ] + \frac{1}{2}\alpha[ \sigma^b, \sigma_2^s ] $. The next proposition, however, shows that it's impossible to obtain $\alpha[ \sigma^b, \sigma_1^s ]$ by averaging over the information structures induced by any unilateral deviation from $\sigma^b$ when the seller plays her original mixed strategy $\frac{1}{2}\sigma_1^s + \frac{1}{2}\sigma_2^s$:

\begin{proposition}
There is no ${\color{red}\tilde{\sigma}^b: \Omega \to \tilde{S}^b}$ such that $\alpha[ \sigma^b, \sigma_1^s ]=\frac{1}{2}\alpha[ {\color{red}\tilde{\sigma}^b}, \sigma_1^s ] + \frac{1}{2}\alpha[ {\color{red}\tilde{\sigma}^b}, \sigma_2^s ] $.
\end{proposition}
\begin{proof}
Suppose for a contradiction that such ${\color{red}\tilde{\sigma}^b}$ exists, and recall that $\alpha[ \sigma^b, \sigma_1^s ]$ is:
\begin{center}
    \begin{tabular}{c|cc}
    State $\underline{\theta}$       &       $s_1^s$       & $s_2^s$     \\ \hline
    $s_1^b$                        & $\frac{1}{4}$                     & $ 0$              \\
    $s_2^b$                        & $0$                     & $\frac{1}{4}$    
    \end{tabular}
    \qquad
    \begin{tabular}{c|cc}
    State $\overline{\theta}$       &       $s_1^s$       & $s_2^s$     \\ \hline
    $s_1^b$                        & $\frac{1}{4}$                     & $ 0$              \\
    $s_2^b$                        & $0$                     & $\frac{1}{4}$    
    \end{tabular} 
      
\end{center}

 Equality of the averaged information structure with $\alpha[\sigma^b, \sigma_1^s]$ implies that ${\color{red} \tilde{\sigma}^b}$ assigns zero probability to every signal realization outside $\{s_1^b, s_2^b\}$, since the target information structure assigns zero mass to all such realizations, hence ${\color{red} \tilde{\sigma}^b} \in \{s_1^b, s_2^b\}$ $\PP$-almost surely. To obtain a contradiction, observe the following:
\begin{itemize*}
\item   $\alpha[ \sigma^b, \sigma_1^s ](\underline{\theta}, s_1^b, s_2^s)=0$, hence we have $\alpha[ {\color{red}\tilde{\sigma}^b}, \sigma_1^s ](\underline{\theta}, s_1^b, s_2^s) = \alpha[ {\color{red}\tilde{\sigma}^b}, \sigma_2^s ](\underline{\theta}, s_1^b, s_2^s) = 0$. Given the above definitions of $\sigma_1^s$ and $\sigma_2^s$, these imply that 
\begin{center}
  $\PP\big{[} \ [{\color{red}\tilde{\sigma}^b}]^{-1}(s_1^b) \cap (0.25, 0.5] \ \big{]} = 0 \quad \textnormal{and} \quad   \PP\big{[} \ [{\color{red}\tilde{\sigma}^b}]^{-1}(s_1^b)  \cap [0, 0.25]  \ \big{]} = 0$,
\end{center}
which in turn means that $\PP\big{[} \ [{\color{red}{\tilde{\sigma}^b}}]^{-1}(s_1^b)  \cap [0, 0.5] \ \big{]}= 0$.

\item   $\alpha[ \sigma^b, \sigma_1^s ](\underline{\theta}, s_2^b, s_1^s)=0$, hence we have $\alpha[ {\color{red}\tilde{\sigma}^b}, \sigma_1^s ](\underline{\theta}, s_2^b, s_1^s) = \alpha[ {\color{red}\tilde{\sigma}^b}, \sigma_2^s ](\underline{\theta}, s_2^b, s_1^s) = 0$. Given the above definitions of $\sigma_1^s$ and $\sigma_2^s$ these imply that 
\begin{center}
$\PP\big{[} \ [{\color{red}{\tilde{\sigma}^b}}]^{-1}(s_2^b) \cap [0, 0.25] \ \big{]} = 0 \quad \textnormal{and}  \quad \PP\big{[} \ [{\color{red}{\tilde{\sigma}^b}}]^{-1}(s_2^b)  \cap (0.25, 0.5] \ \big{]} = 0$,
\end{center}
which in turn means that $\PP\big{[} \ [{\color{red}{\tilde{\sigma}^b}}]^{-1}(s_2^b)  \cap [0, 0.5] \ \big{]}= 0$.
\end{itemize*}

We therefore conclude that  $\PP\big{[} \ \big{(}  \ [{\color{red}{\tilde{\sigma}^b}}]^{-1}(s_1^b) \cup [{\color{red} {\tilde{\sigma}^b}}]^{-1}(s_2^b) \ \big{)} \cap [0, 0.5] \ \big{]} = 0$. We also have $\PP \big{[} \ [{\color{red}{\tilde{\sigma}^b}}]^{-1}(s_1^b) \cup [{\color{red}{\tilde{\sigma}^b}}]^{-1}(s_2^b) \ \big{]}= 1$. Letting $ E \equiv [{\color{red}{\tilde{\sigma}^b}}]^{-1}(s_1^b) \cup [{\color{red}{\tilde{\sigma}^b}}]^{-1}(s_2^b) $, we obtain:
\begin{equation*}
0 = \PP\big{[} \ E  \cap [0, 0.5] \ \big{]} = \PP [E] + \PP\big{[} \  [0, 0.5] \ \big{]} - \PP\big{[} \ E  \cup [0, 0.5] \ \big{]} = 1+ \frac{1}{2} - 1 = \frac{1}{2},
\end{equation*}
which is a contradiction.
\end{proof}

%%%%%%%%%%%%%%%%%%%%%%%%%%%%%%%%%%%%%%%%%%%%%%%%%%%%%%%%%%%%%%%%%%%%%%%%%%%%%%%%%%%%%%%%%%%%%%%%%%%%%%%%%%%%
%%%%%%%%%%%%%%%%%%%%%%%%%%%%%%%%%%%%%%%%%%%%%%%%%%%%%%%%%%%%%%%%%%%%%%%%%%%%%%%%%%%%%%%%%%%%%%%%%%%%%%%%%%%%
%%%%%%%%%%%%%%%%%%%%%%%%%%%%%%%%%%%%%%%%%%%%%%%%%%%%%%%%%%%%%%%%%%%%%%%%%%%%%%%%%%%%%%%%%%%%%%%%%%%%%%%%%%%%

% COST FUNCTION CONVEXITY

\section{Proof of Lemma \ref{cost function convexity lemma} (Entropy cost convexity)}
\label{cost function convexity lemma proof}

We establish a stronger statement by extending the definition of the cost function in \eqref{extended_entropy_cost_function_as_function_of_information_structure} to the entire nonnegative orthant. Define $\overline{\entcost}^p: \R^{|\Theta| \times |S^b| \times |S^s|}_+ \to \R$ as:
\begin{equation}\label{extended_entropy_cost_function_as_function_of_information_structure_appendix}
\overline{\entcost}^p(x) \equiv \chi^p \left(H(\mu_0) + \sum_{s^p_k \in S^p} \sum_{\theta \in \Theta} X_k^p(\theta) \log X_k^p(\theta)  - \sum_{s^p_k \in S^p} X_k^p \log X_k^p\right), \tag{EEC-A}
\end{equation}
where $X_k^p(\theta) \equiv \sum_{s^{-p} \in S^{-p}}x(\theta, s^p_k, s^{-p})$ and $X_k^p \equiv \sum_{\theta \in \Theta} X_k^p(\theta)$.

\begin{lemma}
\label{extended cost function convexity lemma}
$\overline{\entcost}^p$ is continuous and convex on $\R^{|\Theta| \times |S^b| \times |S^s|}_+$ for any player $p$.
\end{lemma}

\begin{proof}[Proof of Lemma \ref{extended cost function convexity lemma}]
  Continuity of $\overline{\entcost}^p$ follows from the continuity of $x\mapsto x\log x$ on $\R_+$ under the convention $0\log0=0$ and the fact that $X_k^p(\theta)$ and $X_k^p$ are linear in $x$. To see that $\overline{\entcost}^p$ is convex, let $\mathscr{X}_k^p = \left(X_k^p(\theta)\right)_{\theta \in \Theta}$ and  define  $f: \R^{|\Theta|}_+ \to \R$ as:
  \begin{equation*}
    f(x) \equiv \sum_{\theta \in \Theta} x_\theta \log x_\theta - \left(\sum_{\theta \in \Theta} x_\theta\right) \log \left(\sum_{\theta \in \Theta} x_\theta\right).
  \end{equation*}

  Then, $\overline{\entcost}^p(x) = \chi^p \left(H(\mu_0) + \sum_{s^p_k \in S^p} f(\mathscr{X}_k^p)\right)$. Observe that each $X_k^p(\theta)$ is linear in $x$, hence to show that $\overline{\entcost}^p$ is convex, it suffices to show that $f$ is convex. 
  \begin{lemma}
    \label{f_convexity_lemma_appendix}
     $f$ is convex.
  \end{lemma}
  \begin{proof}[Proof of Lemma \ref*{f_convexity_lemma_appendix}]

    For any $x \in \R^{|\Theta|}_{++}$, compute the partial derivative of $f$ w.r.t. $x_\theta$:
    \begin{equation*}
      \frac{\partial f(x)}{\partial x_\theta} = \log x_\theta + 1 - \log \left(\sum_{\tilde{\theta} \in \Theta} x_{\tilde{\theta}}\right) - 1 = \log x_\theta - \log \left(\sum_{\tilde{\theta} \in \Theta} x_{\tilde{\theta}}\right).
    \end{equation*}
    Let $X \equiv \sum_{\tilde{\theta} \in \Theta} x_{\tilde{\theta}}$, then the corresponding second partial derivatives are given by:
    \begin{equation*}
      \frac{\partial^2 f(x)}{\partial x_\theta \partial x_{\hat{\theta}}} =
      \begin{cases}
        \frac{1}{x_\theta} - \frac{1}{X} & \text{if } \theta = \hat{\theta},\\
        -\frac{1}{X} & \text{if } \theta \neq \hat{\theta}.
      \end{cases}
    \end{equation*}
    The Hessian matrix of $f$ is $\nabla^2 f(x) = \text{diag}\left(\frac{1}{x_\theta}\right)_{\theta \in \Theta} - \frac{1}{X} \mathbf{1}_{|\Theta|\times|\Theta|}$, where $\mathbf{1}_{|\Theta| \times |\Theta|}$ is the $|\Theta| \times |\Theta|$-dimensional matrix of ones. To show that $f$ is convex, we need to show that $\nabla^2 f(x)$ is positive semidefinite. For any $y \in \R^{|\Theta|}$, we have:
    \begin{equation*}
      y^\top \nabla^2 f(x) y = \sum_{\theta \in \Theta} \frac{y_\theta^2}{x_\theta} - \frac{1}{X} \left(\sum_{\theta \in \Theta} y_\theta\right)^2 = \sum_{\theta \in \Theta} \frac{y_\theta^2}{x_\theta} - \frac{\left(\sum_{\theta \in \Theta} y_\theta \right)^2}{\sum_{\theta \in \Theta} x_\theta}.
    \end{equation*}

    By the Cauchy-Schwarz inequality, we have
    \begin{equation*}
      \left(\sum_{\theta \in \Theta} y_\theta\right)^2 = \left(\sum_{\theta \in \Theta} \sqrt{x_\theta} \frac{y_\theta}{\sqrt{x_\theta}}\right)^2 \leq \left(\sum_{\theta \in \Theta} x_\theta\right) \left(\sum_{\theta \in \Theta} \frac{y_\theta^2}{x_\theta}\right).
    \end{equation*}
    This implies that $y^\top \nabla^2 f(x) y \geq 0$ for all $y \in \R^{|\Theta|}$, hence $f$ is convex on $\R^{|\Theta|}_{++}$. Since $f$ extends continuously to $\R^{|\Theta|}_+$ under the convention $0 \log 0 = 0$, it is convex on $\R^{|\Theta|}_+$. 
  \end{proof}
  $\overline{\entcost}^p$ is convex as a sum of convex functions multiplied by a positive scalar. \qedhere
\end{proof}
$\entcost^p$ is the restriction of $\overline{\entcost}^p$ to the probability simplex, hence it follows that  $\entcost^p$ is continuous and convex on $\Delta(\Theta \times S^b \times S^s)$, which proves \hyperref[cost function convexity lemma]{Lemma \ref*{cost function convexity lemma}}.

%%%%%%%%%%%%%%%%%%%%%%%%%%%%%%%%%%%%%%%%%%%%%%%%%%%%%%%%%%%%%%%%%%%%%%%%%%%%%%%%%%%%%%%%%%%%%%%%%%%%%%%%%%%%
%%%%%%%%%%%%%%%%%%%%%%%%%%%%%%%%%%%%%%%%%%%%%%%%%%%%%%%%%%%%%%%%%%%%%%%%%%%%%%%%%%%%%%%%%%%%%%%%%%%%%%%%%%%%
%%%%%%%%%%%%%%%%%%%%%%%%%%%%%%%%%%%%%%%%%%%%%%%%%%%%%%%%%%%%%%%%%%%%%%%%%%%%%%%%%%%%%%%%%%%%%%%%%%%%%%%%%%%%

% DERIVATION OF CONDITION (SINGLE PRICE CONDITION FOR NO LEARNING) IN SECTION (SYMMETRIC BINARY ENVIRONMENT IMPOSSIBILITY OF EFFICIENCY SECTION)

\section{Derivation of condition \eqref{single_price_condition_for_no_learning_symmetric_binary_environment} in Section \ref{symmetric_binary_environment_impossibility_of_efficiency_section}}
\label{derivation_of_condition_single_price_condition_for_no_learning_symmetric_binary_environment}

In a \hyperref[symmetric_binary_environment_definition]{symmetric binary environment}, the condition in \eqref{single_price_condition_for_no_learning} can be satisfied iff
\begin{equation*}
  \underbrace{\log \left( \frac{1}{2} \exp\left(\frac{u^s(\underline{\theta})}{\chi} \right)+ \frac{1}{2}\exp\left(\frac{u^s(\overline{\theta})}{\chi} \right) \right)}_{\textnormal{LHS}} \leq \underbrace{- \log \left( \frac{1}{2}\exp\left(-\frac{u^b(\underline{\theta})}{\chi} \right)+\frac{1}{2}\exp\left(-\frac{u^b(\overline{\theta})}{\chi} \right) \right)}_{\textnormal{RHS}}.
\end{equation*}

The left-hand side of the above inequality can be simplified as follows:
\begin{align*}
  \textnormal{LHS} &= \log \left(  \exp\left(\frac{u^s(\underline{\theta})}{\chi} \right)+ \exp\left(\frac{u^s(\overline{\theta})}{\chi} \right) \right) - \log 2 \\
  &= \log \left(  \exp\left(\frac{u^s(\underline{\theta})}{\chi} \right) \left( 1 + \exp \frac{u^s(\overline{\theta}) - u^s(\underline{\theta})}{\chi} \right) \right) - \log 2 \\
  &= \frac{u^s(\underline{\theta})}{\chi} + \log \left( 1 + e^\delta \right) - \log 2.
\end{align*}

The right-hand side of the above inequality can be simplified as follows:
\begin{align*}
  \textnormal{RHS} &= - \log \left(  \exp\left(-\frac{u^b(\underline{\theta})}{\chi} \right)+ \exp\left(-\frac{u^b(\overline{\theta})}{\chi} \right) \right) + \log 2 \\
  &= - \log \left(  \exp\left(-\frac{u^b(\overline{\theta})}{\chi} \right) \left( 1 + \exp \frac{u^b(\overline{\theta}) - u^b(\underline{\theta})}{\chi} \right) \right) + \log 2 \\
  &=  \frac{u^b(\overline{\theta})}{\chi} - \log \left( 1 + e^{\delta} \right) + \log 2.
\end{align*}

The above inequality is equivalent to $\chi(\textnormal{RHS}-{LHS}) \geq 0$, and we have
\begin{align*}
  \chi(\textnormal{RHS}-{LHS}) &= \chi\left(\frac{u^b(\overline{\theta})}{\chi} - \log \left( 1 + e^{\delta} \right) + \log 2 - \left( \frac{u^s(\underline{\theta})}{\chi} + \log \left( 1 + e^\delta \right) - \log 2 \right)\right) \\
  &= u^b(\overline{\theta}) - u^s(\underline{\theta}) - 2\chi \log \left( 1 + e^\delta \right) + 2\chi \log 2 \\
  &= u^b(\underline{\theta}) + \chi \delta - u^s(\underline{\theta}) - 2\chi \log \left( 1 + e^\delta \right) + 2\chi \log 2 \\
  &= \textnormal{GFT} + \chi \left( 2\log2 + \delta - 2\log \left( 1 + e^\delta \right) \right).
\end{align*}

%%%%%%%%%%%%%%%%%%%%%%%%%%%%%%%%%%%%%%%%%%%%%%%%%%%%%%%%%%%%%%%%%%%%%%%%%%%%%%%%%%%%%%%%%%%%%%%%%%%%%%%%%%%%
%%%%%%%%%%%%%%%%%%%%%%%%%%%%%%%%%%%%%%%%%%%%%%%%%%%%%%%%%%%%%%%%%%%%%%%%%%%%%%%%%%%%%%%%%%%%%%%%%%%%%%%%%%%%
%%%%%%%%%%%%%%%%%%%%%%%%%%%%%%%%%%%%%%%%%%%%%%%%%%%%%%%%%%%%%%%%%%%%%%%%%%%%%%%%%%%%%%%%%%%%%%%%%%%%%%%%%%%%

% INTERIOR ATTAINMENT LEMMA

\section{Proof of Lemma \ref{lemma:interior_attainment_in_symmetric_binary_environments} (Interior attainment)}

\label{proof_of_lemma:interior_attainment_in_symmetric_binary_environments}

\begin{proof}[Proof of Lemma \ref{lemma:interior_attainment_in_symmetric_binary_environments}]
 Parameterize the posterior probability with $z \equiv \mu(\underline{\theta}) \in [0,1]$. Without loss, we can focus on $\tau$ with at most two posteriors in its support. If $\tau$ has only one posterior in its support, then it must be $\tau = \delta_{\mu_0} \in \mathcal{BP}^{+}(\mu_0)$ by Bayes-plausibility, which is trivially interior. From now on, we focus on the case where $\tau$ has two posteriors in its support, $\mu_1$ and $\mu_2$, with $\mu_1(\underline{\theta}) \equiv x$ and $\mu_2(\underline{\theta}) \equiv y$. Without loss, assume $x < \frac{1}{2} < y$. By Bayes-plausibility, we have $\tau(\mu_1) = \frac{y - 1/2}{y - x} \equiv  \tau_x(x, y)$ and $\tau(\mu_2) = \frac{1/2- x}{y - x} \equiv \tau_y(x, y)$. Furthemore, parametrize $r^p \equiv \gamma^p(\underline{\theta}) \in (0,1)$ for each $p$.

The buyer's component of revenue at a given posterior $\mu$ and given $\gamma^b$ is
\begin{align*}
  \min_{\theta \in \Theta} \left\{ u^b(\theta) - \chi\log \frac{\mu(\theta)}{\gamma^b(\theta)} \right\} &= \min\left\{ u^b(\underline{\theta}) - \chi\log \frac{\mu(\underline{\theta})}{\gamma^b(\underline{\theta})}, u^b(\overline{\theta}) - \chi\log \frac{\mu(\overline{\theta})}{\gamma^b(\overline{\theta})}  \right\} \\
  &= u^b(\underline{\theta}) + \chi \min \left\{ \log \frac{r^b}{z}, \ \delta + \log \frac{1-r^b}{1-z}  \right\}. 
\end{align*}
Define $R^b: [0, 1] \times (0, 1) \to \R$ as $R^b(z, r) \equiv \min \left\{ \log \frac{r}{z}, \ \delta +\log \frac{1-r}{1-z}  \right\}$, continuously extended to $R^b(0, r) \equiv \delta + \log (1-r)$ and $R^b(1, r) \equiv \log r$. 

The seller's component of revenue at a given posterior $\mu$ and given $\gamma^s$ is 
\begin{align*}
  \min_{\theta \in \Theta} \left\{ - u^s(\theta) - \chi\log \frac{\mu(\theta)}{\gamma^s(\theta)} \right\} &= \min\left\{ - u^s(\underline{\theta}) - \chi\log \frac{\mu(\underline{\theta})}{\gamma^s(\underline{\theta})}, - u^s(\overline{\theta}) - \chi\log \frac{\mu(\overline{\theta})}{\gamma^s(\overline{\theta})}  \right\} \\
  &= - u^s(\underline{\theta}) + \chi \min \left\{ \log \frac{r^s}{z}, \ - \delta + \log \frac{1-r^s}{1-z}  \right\}.
\end{align*}
Define $R^s: [0, 1] \times (0, 1) \to \R$ as $R^s(z, r) \equiv \min \left\{ \log \frac{r}{z}, \ -\delta +\log \frac{1-r}{1-z}  \right\}$, continuously extended to $R^s(0, r) \equiv -\delta + \log (1-r)$ and $R^s(1, r) \equiv \log r$.

Direct calculation shows that $R^b$ and $R^s$ satisfy reflection symmetry:
\begin{align}
  &R^b(1-z, 1-r) = R^s(z, r) + \delta \qquad \forall (z, r) \in [0, 1] \times (0, 1), \tag{$\textnormal{SYM}^b$}  \label{eq:reflection_symmetry_b}  \\
  &R^s(1-z, 1-r) = R^b(z, r) - \delta \qquad \forall (z, r) \in [0, 1] \times (0, 1). \tag{$\textnormal{SYM}^s$} \label{eq:reflection_symmetry_s} 
\end{align}

Further define the function $ER: [0, \frac{1}{2}) \times (\frac{1}{2}, 1] \times (0, 1)^2 \to \R$ as:
\begin{equation*}
  ER(x, y, r^b, r^s) \equiv \tau_x(x, y) \left[ R^b(x, r^b) + R^s(x, r^s) \right] + \tau_y(x, y) \left[ R^b(y, r^b) + R^s(y, r^s) \right].
\end{equation*}

Under our parametrization, the expected revenue from $\left(\tau, \gamma^b, \gamma^s\right)$ is given by
\begin{equation*}
  \sum_{\mu \in \supp(\tau)} \tau(\mu) R(\mu, \gamma^b, \gamma^s) = \underbrace{u^b(\underline{\theta}) - u^s(\underline{\theta})}_{\textnormal{GFT}} + \chi ER(x, y, r^b, r^s).
\end{equation*}

Since $\textnormal{GFT} = u^b(\underline{\theta})-u^s(\underline{\theta})$ is a constant term and $\chi>0$, maximizing expected revenue over $\left(\tau, \gamma^b, \gamma^s\right)$ is equivalent to maximizing $ER(x,y,r^b,r^s)$ over $(x, y, r^b, r^s)$.

Direct calculation shows that $ER$ also satisfies a useful reflection symmetry property. More precisely, for any $(x, y) \in [0, \frac{1}{2}) \times (\frac{1}{2}, 1]$ and $(r^b, r^s) \in (0, 1)^2$, we have
\begin{equation}
  ER(x, \ y, \ r^b, \ r^s) = ER(1-y, \ 1-x, \ 1-r^s, \ 1-r^b)    \tag{SYM} \label{eq:reflection_symmetry_ER}
\end{equation}

We are interested in ruling out boundary solutions to the maximization of $ER$. Observe that there are only two possible cases: (i) $x=0$ and $y \in (\frac{1}{2}, 1]$, or (ii) $x \in [0, \frac{1}{2})$ and $y=1$. Observe that the symmetry condition \eqref{eq:reflection_symmetry_ER} implies that for any $(x, y, r^b, r^s)$ with $x=0$ and $y \in (\frac{1}{2}, 1]$, there exists a symmetric point $(1-y, 1-x, 1-r^s, 1-r^b)$ with $x' = 1-y \in [0, \frac{1}{2})$ and $y' = 1-x = 1 \in (\frac{1}{2}, 1]$ that achieves the same value of $ER$. Therefore, it suffices to rule out the boundary solutions where $y=1$ and $x \in [0, \frac{1}{2})$. To that end, define the function $\widehat{ER}: [0, \frac{1}{2}) \times (0, 1)^2 \to \R$ as
\begin{align*}
  \widehat{ER}(x, r^b, r^s) &\equiv ER(x, 1, r^b, r^s)  \\
  &= \tau_x(x, 1) \left[ R^b(x, r^b) + R^s(x, r^s) \right] + \tau_y(x, 1) \left[ R^b(1, r^b) + R^s(1, r^s) \right] \\
  &= \hat{\tau}_x(x) \left[ R^b(x, r^b) + R^s(x, r^s) \right] + \hat{\tau}_y(x) \left[ \log r^b + \log r^s \right],
\end{align*}
where $\hat{\tau}_x(x) \equiv \tau_x(x, 1) = \frac{1}{2(1-x)}$ and $\hat{\tau}_y(x) \equiv \tau_y(x, 1) = \frac{1-2x}{2(1-x)}$.

 Note that $\hat{\tau}_y$ is continuous and is strictly decreasing in $x$ on $[0, \frac{1}{2})$. Indeed,
\begin{equation}
  \frac{d \hat{\tau}_y}{dx} = \frac{-2(2-2x) - (1-2x)(-2)}{4(1-x)^2} = \frac{-4 + 4x + 2 - 4x}{4(1-x)^2} = \frac{-1}{2(1-x)^2} < 0. \tag{MON} \label{eq:monotonicity_of_tau_y_hat}
\end{equation}

Since $\hat{\tau}_y(0) = \frac{1}{2}$, we have $\hat{\tau}_y(x) \in (0, \frac{1}{2})$ for all $x \in (0, \frac{1}{2})$.

%%%%%%%%%%%%%%%%%%%%%%%%%%%%%%%%%%%%%%%%%%%%%%%%%%%%%%%%%%%%%%%%%%%%%%%%%%%%%%%%%%%%%%%%%%%%%%%%%%%%%%%%%%%%

% INTERIOR ATTAINMENT LEMMA Case 0: rule out x=0

\paragraph{Case 0: rule out $x=0$.} Suppose $x=0$. Then $\hat{\tau}_x(0) = \hat{\tau}_y(0) = \frac{1}{2}$, and we have
\begin{align*}
  \widehat{ER}(0, r^b, r^s) &= \hat{\tau}_x(0) \left[ R^b(0, r^b) + R^s(0, r^s) \right] + \hat{\tau}_y(0) \left[ \log r^b + \log r^s \right] \\
  &= \frac{1}{2} \left[ \delta + \log(1-r^b) - \delta + \log(1-r^s) \right] + \frac{1}{2} \left[ \log r^b + \log r^s \right] \\
  &= \frac{1}{2} \left[ \log r^b + \log(1-r^b) + \log r^s + \log(1-r^s) \right].
\end{align*}
Optimizing over $(r^b, r^s) \in (0, 1)^2$, we obtain the optimal solution $r^b = r^s = \frac{1}{2}$, which yields $\widehat{ER}(0, \frac{1}{2}, \frac{1}{2}) = -2\log 2$. Consider $\widehat{ER}(x, \frac{1}{2}, \frac{1}{2})$ for a sufficiently small $x>0$. 
\begin{align*}
  \widehat{ER}\left(x, \frac{1}{2}, \frac{1}{2}\right) &= \hat{\tau}_x(x) \left[ R^b\left(x, \frac{1}{2}\right) + R^s\left(x, \frac{1}{2}\right) \right] + \hat{\tau}_y(x) \left[ \log \frac{1}{2} + \log \frac{1}{2} \right] \\
  & = \hat{\tau}_x(x) \left[ \delta + \log \frac{1}{2(1-x)} - \delta + \log \frac{1}{2(1-x)}   \right] - 2 \hat{\tau}_y(x) \log 2 \\
  & = - 2\underbrace{\hat{\tau}_x(x)}_{>0} \underbrace{\log(1-x)}_{<0} - 2 \log 2 \quad >  \quad- 2 \log 2 = \widehat{ER}\left(0, \frac{1}{2}, \frac{1}{2}\right),
\end{align*}
hence $x=0$ cannot be optimal. From now on, we restrict attention to $x \in (0, \frac{1}{2})$.

\paragraph{Optimize over $(r^b, r^s)$ for a given $x \in (0, \frac{1}{2})$.}  Observe that for a fixed $x$, the function $\widehat{ER}(x, r^b, r^s)$ can be decomposed into two separated  terms:
\begin{equation*}
  \widehat{ER}(x, r^b, r^s) = \left[\hat{\tau}_x(x)  R^b(x, r^b) + \hat{\tau}_y(x)  \log r^b \right] + \left[\hat{\tau}_x(x)  R^s(x, r^s) + \hat{\tau}_y(x)  \log r^s \right].
\end{equation*}
Define the functions $\widehat{ER}^p: (0, \frac{1}{2}) \times (0, 1) \to \R$ for each $p$ as follows:
\begin{equation*}
  \widehat{ER}^p(x, r^p) \equiv \hat{\tau}_x(x)  R^p(x, r^p) + \hat{\tau}_y(x)  \log r^p.
\end{equation*}
Then $\widehat{ER}(x, r^b, r^s) = \widehat{ER}^b(x, r^b) + \widehat{ER}^s(x, r^s)$, and for a given $x \in (0, \frac{1}{2})$, we can optimize each function over the respective  $r^p$ separately.

\paragraph{Optimize $\widehat{ER}^b(x, \cdot)$.} For the buyer's component, we have
\begin{align*}
  \widehat{ER}^b(x, r^b) &= \hat{\tau}_x(x)  \min\left\{  \log\frac{r^b}{x}, \ \delta + \log\frac{1-r^b}{1-x} \right\} + \hat{\tau}_y(x)  \log r^b \\
  &=\begin{cases}
    \log r^b -  \hat{\tau}_x(x)  \log x & \textnormal{if } r^b \leq \hat{r}^b(x), \\
    \hat{\tau}_x(x)  \left[ \delta - \log(1-x) \right] + \hat{\tau}_x(x) \log(1-r^b) + \hat{\tau}_y(x)  \log r^b & \textnormal{if } r^b > \hat{r}^b(x),
  \end{cases} 
\end{align*}
where $\hat{r}^b(x) \equiv \frac{x e^{\delta}}{1-x + x e^{\delta}}$ is the point where the two branches of $\widehat{ER}^b(x, r^b)$ intersect. Observe that $\hat{r}^b$ is continuous on $[0, \frac{1}{2})$ and $\hat{r}^b(0) = 0$. Direct calculation shows that $\hat{r}^b$ is strictly increasing in $x$. Indeed, taking its derivative with respect to $x$, we have
\begin{equation*}
  \frac{d\hat{r}^b}{dx} = \frac{e^{\delta}(1-x + x e^{\delta}) - x e^{\delta}(-1 + e^{\delta})}{(1-x + x e^{\delta})^2} = \frac{e^{\delta}}{(1-x + x e^{\delta})^2} > 0.
\end{equation*}
Optimizing  $\widehat{ER}^b(x, \cdot)$ yields $r^{b}_*(x) = \max\left\{ \hat{r}^b(x), \ \hat{\tau}_y(x) \right\} = \max\left\{  \frac{x e^{\delta}}{1-x + x e^{\delta}}, \ \frac{1-2x}{2(1-x)} \right\}$.

\paragraph{Optimize $\widehat{ER}^s(x, \cdot)$} For the seller's component, we have
\begin{align*}
  \widehat{ER}^s(x, r^s)&= \hat{\tau}_x(x)  \min\left\{  \log\frac{r^s}{x}, \ -\delta + \log\frac{1-r^s}{1-x} \right\} + \hat{\tau}_y(x)  \log r^s \\
  &=\begin{cases}
    \log r^s -  \hat{\tau}_x(x)  \log x & \textnormal{if } r^s \leq \hat{r}^s(x), \\
    -\hat{\tau}_x(x)  \left[ \delta + \log(1-x) \right] + \hat{\tau}_x(x)  \log(1-r^s) + \hat{\tau}_y(x)  \log r^s & \textnormal{if } r^s > \hat{r}^s(x),
  \end{cases}
\end{align*}
where $\hat{r}^s(x) \equiv \frac{x}{x + (1-x)e^{\delta}}$ is the point where the two branches of $\widehat{ER}^s(x, r^s)$ intersect. Observe that $\hat{r}^s$ is continuous on $[0, \frac{1}{2})$ and $\hat{r}^s(0) = 0$.Direct calculation shows that $\hat{r}^s$ is strictly increasing in $x$. Indeed, taking its derivative with respect to $x$, we have
\begin{equation*} 
  \frac{d\hat{r}^s}{dx} = \frac{(x + (1-x)e^{\delta}) - x(1-e^{\delta})}{(x + (1-x)e^{\delta})^2} = \frac{e^{\delta}}{(x + (1-x)e^{\delta})^2} > 0.
\end{equation*}

Optimizing  $\widehat{ER}^s(x, \cdot)$ yields $r^{s}_*(x) = \max\left\{ \hat{r}^s(x), \ \hat{\tau}_y(x) \right\} = \max\left\{ \frac{x}{x + (1-x)e^{\delta}}, \ \frac{1-2x}{2(1-x)} \right\}$.

\paragraph{Possible remaining boundary cases.} Observe that for any $x \in (0, \frac{1}{2})$, we have 
\begin{equation*}
  0 < \hat{r}^s(x) = \frac{x}{x + (1-x)e^{\delta}} < x < \frac{x e^{\delta}}{1-x + x e^{\delta}} = \hat{r}^b(x) < 1.
\end{equation*}
hence there are only three cases to consider:
\begin{enumerate}
  \item $\hat{r}^s(x) < \hat{r}^b(x) < \hat{\tau}_y(x)$, in which case $r^b_*(x) = r^s_*(x) = \hat{\tau}_y(x)$; \label{case:both_r_star_equal_tau_y_hat}
  \item $\hat{r}^s(x) < \hat{\tau}_y(x) \leq \hat{r}^b(x)$, in which case $r^b_*(x) = \hat{r}^b(x)$ and $r^s_*(x) = \hat{\tau}_y(x)$; \label{case:r_s_star_equal_tau_y_hat_r_b_star_not_equal_tau_y_hat}
  \item $\hat{\tau}_y(x) \leq \hat{r}^s(x) < \hat{r}^b(x)$, in which case $r^b_*(x) = \hat{r}^b(x)$ and $r^s_*(x) = \hat{r}^s(x)$. \label{case:both_r_star_not_equal_tau_y_hat}
\end{enumerate}

%%%%%%%%%%%%%%%%%%%%%%%%%%%%%%%%%%%%%%%%%%%%%%%%%%%%%%%%%%%%%%%%%%%%%%%%%%%%%%%%%%%%%%%%%%%%%%%%%%%%%%%%%%%%

% INTERIOR ATTAINMENT LEMMA Case 1

\paragraph{Case \ref{case:both_r_star_equal_tau_y_hat}: $r^b_*(x) = r^s_*(x) = \hat{\tau}_y(x)$.} In this case, the expected revenue is
\begin{equation}
  \widehat{ER}(x, r^b_*(x), r^s_*(x)) = 2 \left[ \hat{\tau}_x(x) \log \hat{\tau}_x(x) + \hat{\tau}_y(x) \log \hat{\tau}_y(x) - \hat{\tau}_x(x) \log(1-x) \right]. \label{eq:expected_revenue_in_case_1_interior_attainment_lemma}
\end{equation}

Consider the function $f: (0, \frac{1}{2}) \to \R$ defined as
\begin{equation*}
  f(w) \equiv  2(1-w)\log(1-w) + w\log w + (1-w)\log2.
\end{equation*}

The derivative of $f$ is  $f'(w) = \log\frac{w}{2(1-w)^2} - 1$ and satisfies $f'(w) < 0$ for all $w \in (0, \frac{1}{2})$. Observe that \eqref{eq:expected_revenue_in_case_1_interior_attainment_lemma} can be rewritten as $\widehat{ER}(x, r^b_*(x), r^s_*(x)) = 2f(\hat{\tau}_y(x))$. Hence,
\begin{equation*}
  \frac{d}{dx} \widehat{ER}(x, r^b_*(x), r^s_*(x)) = 2 \underbrace{f'(\hat{\tau}_y(x))}_{< 0} \underbrace{\frac{d \hat{\tau}_y}{dx}}_{< 0} > 0.
\end{equation*}
where the second inequality follows from \eqref{eq:monotonicity_of_tau_y_hat}. Since $x \mapsto \hat{r}^b(x) - \hat{\tau}_y(x)$ is continuous in $x$ on $(0, \frac{1}{2})$, for any $x$ such that $\hat{r}^b(x) - \hat{\tau}_y(x) < 0$ and for any sufficiently small $\epsilon>0$ we have $\hat{r}^b(x+\epsilon) - \hat{\tau}_y(x+\epsilon) < 0$. Since the expected revenue is strictly increasing in $x$ within \hyperref[case:both_r_star_equal_tau_y_hat]{Case \ref*{case:both_r_star_equal_tau_y_hat}}, a sufficiently small increase in $x$ remains in the same case and strictly raises revenue. Hence no solution in \hyperref[case:both_r_star_equal_tau_y_hat]{Case \ref*{case:both_r_star_equal_tau_y_hat}} can be optimal.

%%%%%%%%%%%%%%%%%%%%%%%%%%%%%%%%%%%%%%%%%%%%%%%%%%%%%%%%%%%%%%%%%%%%%%%%%%%%%%%%%%%%%%%%%%%%%%%%%%%%%%%%%%%%

% INTERIOR ATTAINMENT LEMMA Case 2

\paragraph{Case \ref{case:r_s_star_equal_tau_y_hat_r_b_star_not_equal_tau_y_hat}: $r^b_*(x) = \hat{r}^b(x)$ and $r^s_*(x) = \hat{\tau}_y(x)$.} In this case, the expected revenue is
\begin{equation}
  \widehat{ER}(x, r^b_*(x), r^s_*(x)) = \log \hat{r}^b(x) - \hat{\tau}_x(x)\delta + \hat{\tau}_x(x) \log\frac{\hat{\tau}_x(x)}{x(1-x)}  + \hat{\tau}_y(x) \log \hat{\tau}_y(x). \label{eq:expected_revenue_in_case_2_interior_attainment_lemma}
\end{equation}

Observe that the two revenue components at $x$ can be rewritten as
\begin{align*}
&R^b(x, r^b_*(x)) = \min\left\{ \log \frac{r^b_*(x)}{x}, \ \delta + \log \frac{1-r^b_*(x)}{1-x} \right\} = \log \frac{r^b_*(x)}{x}, \\
&R^s(x, r^s_*(x)) = \min\left\{ \log \frac{r^s_*(x)}{x}, \ -\delta + \log \frac{1-r^s_*(x)}{1-x} \right\} = -\delta + \log \frac{1-r^s_*(x)}{1-x}.
\end{align*}

Recall that $\widehat{ER}(x, r^b_*(x), r^s_*(x)) = ER(x, 1, r^b_*(x), r^s_*(x))$ and observe that for any $y<1$ that is sufficiently close to $1$, we obtain by continuity 
\begin{align*}
&R^b(y, r^b_*(x)) = \min\left\{ \log \frac{r^b_*(x)}{y}, \ \delta + \log \frac{1-r^b_*(x)}{1-y} \right\} = \log \frac{r^b_*(x)}{y}. \\
&R^s(y, r^s_*(x)) = \min\left\{ \log \frac{r^s_*(x)}{y}, \ -\delta + \log \frac{1-r^s_*(x)}{1-y} \right\} = \log \frac{r^s_*(x)}{y}.
\end{align*}
Define $f(x, y): (0, \frac{1}{2}) \times (\frac{1}{2}, 1] \to \R$ as $f(x, y) \equiv ER(x, y, r^b_*(x), r^s_*(x))$. Then for any $x$ in \hyperref[case:r_s_star_equal_tau_y_hat_r_b_star_not_equal_tau_y_hat]{Case \ref*{case:r_s_star_equal_tau_y_hat_r_b_star_not_equal_tau_y_hat}} and $y<1$ sufficiently close to $1$,
we have
\begin{align*}
f(x, y) &= \tau_x(x, y) \left[ \log \frac{r^b_*(x)}{x} - \delta + \log \frac{1-r^s_*(x)}{1-x} \right] + \tau_y(x, y) \left[ \log \frac{r^b_*(x)}{y} + \log\frac{r^s_*(x)}{y} \right] \\
& = \tau_x(x, y) \left[ \log \frac{\hat{r}^b(x)}{x} - \delta + \log \frac{1-\hat{\tau}_y(x)}{1-x} \right] + \tau_y(x, y) \left[ \log \frac{\hat{r}^b(x)}{y} + \log\frac{\hat{\tau}_y(x)}{y} \right] \\
& = \tau_x(x, y) g(x) + \tau_y(x, y) \left[ \log \hat{r}^b(x) + \log \hat{\tau}_y(x) - 2\log y \right],
\end{align*}
where  $g(x) \equiv \log \frac{\hat{r}^b(x)}{x} - \delta + \log \frac{1-\hat{\tau}_y(x)}{1-x}$. Differentiating $f$ with respect to $y$, we have
\begin{equation}
  \frac{\partial f}{\partial y}(x, y) = \frac{\frac{1}{2}-x}{(y-x)^2}g(x) + \tau_y(x, y) \left[ -\frac{2}{y} \right] - \frac{\frac{1}{2}-x}{(y-x)^2} \left[ \log \frac{\hat{r}^b(x)}{y} + \log\frac{\hat{\tau}_y(x)}{y} \right]. \label{eq:partial_derivative_of_f_with_respect_to_y_case_2_interior_attainment_lemma}
\end{equation}

The left-side partial derivative of $f$ with respect to $y$ at $y=1$ is
\begin{align*}
  \frac{\partial f}{\partial y}\bigg{|}_{y=1^-} &=  \frac{\frac{1}{2}-x}{(1-x)^2}g(x) -2\hat{\tau}_y(x) - \frac{\frac{1}{2}-x}{(1-x)^2} \left[ \log \hat{r}^b(x) + \log\hat{\tau}_y(x) \right] \\
  &=  \frac{1-2x}{2(1-x)^2} \left[g(x) - \log \hat{r}^b(x) - \log\hat{\tau}_y(x)  \right] -2\hat{\tau}_y(x) \\
  &=  \frac{\hat{\tau}_y(x)}{(1-x)} \left[g(x) - \log \hat{r}^b(x) - \log\hat{\tau}_y(x)  \right] -2\hat{\tau}_y(x) \\
  &=  \frac{\hat{\tau}_y(x)}{(1-x)} \log \frac{\hat{\tau}_x(x)}{\hat{\tau}_y(x)x(1-x)e^{\delta}} -2\hat{\tau}_y(x) \\
 &= \hat{\tau}_y(x) \left(\frac{1}{1-x} \log \frac{1}{x(1-2x)(1-x)e^{\delta}} -2 \right).
\end{align*}

Let $h(x) \equiv \frac{1}{1-x} \log \frac{1}{x(1-2x)(1-x)e^{\delta}} -2$. If $h(x) < 0$, then $\frac{\partial f}{\partial y}\big{|}_{y=1^-} < 0$. We can then find a sufficiently small $\epsilon>0$ such that $ER(x, 1-\epsilon, r^b_*(x), r^s_*(x)) > ER(x, 1, r^b_*(x), r^s_*(x))$, which implies that the solution $(x, 1, r^b_*(x), r^s_*(x))$ cannot be optimal.

From now on, assume that $h(x) \geq 0$. Then we have
\begin{equation}
 \log \frac{1}{x(1-2x)(1-x)e^{\delta}} \geq 2(1-x). \tag{A} \label{eq:inequality_for_h_x_nonnegative_case_2_interior_attainment_lemma}
\end{equation}

Observe that the expected revenue \eqref{eq:expected_revenue_in_case_2_interior_attainment_lemma} in \hyperref[case:r_s_star_equal_tau_y_hat_r_b_star_not_equal_tau_y_hat]{Case \ref*{case:r_s_star_equal_tau_y_hat_r_b_star_not_equal_tau_y_hat}} can be rewritten as
\begin{align*}
  \widehat{ER}(x, r^b_*(x), r^s_*(x)) = \hat{\tau}_y(x)\left[ \delta + \log x \right] &- \hat{\tau}_x(x)\log(1-x) - \log(1-x + xe^\delta) \\ 
  &+ \hat{\tau}_x(x) \log \hat{\tau}_x(x) + \hat{\tau}_y(x) \log \hat{\tau}_y(x).
\end{align*}

Totally differentiating $\widehat{ER}(x, r^b_*(x), r^s_*(x))$ with respect to $x$, we have
\begin{align*}
  \frac{d}{dx} \widehat{ER}(x, r^b_*(x), r^s_*(x)) &= \frac{1}{2(1-x)^2} \log \frac{\hat{\tau}_x(x)}{\hat{\tau}_y(x)x(1-x)e^{\delta}} + \frac{\hat{\tau}_y(x)}{x} + \frac{\hat{\tau}_x(x)}{1-x}  - \frac{e^\delta-1}{1-x + xe^\delta} \\
  &= \frac{h(x)+2}{2(1-x)} + \frac{\hat{\tau}_y(x)}{x} + \frac{\hat{\tau}_x(x)}{1-x} - \frac{e^\delta-1}{1-x + xe^\delta} \\
  &= \frac{h(x)+2}{2(1-x)} + \frac{\hat{\tau}_y(x)}{x} + \frac{\hat{\tau}_x(x)}{1-x} - \frac{\hat{r}^b(x) - x}{x(1-x)},
\end{align*}
where the last line uses the fact that $\hat{r}^b(x) -  x = \frac{x(1-x)( e^{\delta} -  1)}{1-x + x e^{\delta}}$. Using \eqref{eq:inequality_for_h_x_nonnegative_case_2_interior_attainment_lemma}, we have
\begin{align*}
  \frac{d}{dx} \widehat{ER}(x, r^b_*(x), r^s_*(x)) & \geq \frac{2}{2(1-x)} + \frac{\hat{\tau}_y(x)}{x} + \frac{\hat{\tau}_x(x)}{1-x} - \frac{\hat{r}^b(x) - x}{x(1-x)} \\
  &= \frac{x + (1-x)\hat{\tau}_y(x) + x\hat{\tau}_x(x) - \hat{r}^b(x) + x}{x(1-x)} \\
  &\propto 2x + (1-x)\hat{\tau}_y(x) + x\hat{\tau}_x(x) - \hat{r}^b(x) \\
  &= \frac{4x(1-x) + (1-x)(1-2x) + x}{2(1-x)} - \hat{r}^b(x) \\
  &= x + \frac{1}{2(1-x)} - \hat{r}^b(x)  \quad = \quad x + \hat{\tau}_x(x) - \hat{r}^b(x).
\end{align*}

To show that $\frac{d}{dx} \widehat{ER}(x, r^b_*(x), r^s_*(x)) > 0$, it suffices to show that $x + \hat{\tau}_x(x) > \hat{r}^b(x)$.
\begin{claim} \label{claim:final_inequality_for_derivative_of_expected_revenue_in_case_2_interior_attainment_lemma}
If $h(x) \geq 0$, then $x + \hat{\tau}_x(x) > \hat{r}^b(x)$.
\end{claim}
\begin{proof}[Proof of Claim \ref{claim:final_inequality_for_derivative_of_expected_revenue_in_case_2_interior_attainment_lemma}] 
  From the definition of $\hat{r}^b(x)$ and \eqref{eq:inequality_for_h_x_nonnegative_case_2_interior_attainment_lemma}, we have
  \begin{equation} \label{inequality_for_h_x_nonnegative_case_2_interior_attainment_lemma_rewritten}
   \frac{1-\hat{r}^b(x)}{\hat{r}^b(x)} = \underbrace{\frac{1-x}{xe^{\delta}} \geq  (1-2x)(1-x)^2\exp\left(2(1-x)\right)}_{\textnormal{from \eqref{eq:inequality_for_h_x_nonnegative_case_2_interior_attainment_lemma}}}.
  \end{equation}

  \begin{enumerate*}
    \item Suppose $\hat{\tau}_x(x) \geq 1-x$, i.e. $\frac{1}{2(1-x)} \geq 1-x$. This case is immediate:
    \begin{equation*}
      x + \hat{\tau}_x(x) = x + \frac{1}{2(1-x)} \geq x + (1-x) = 1 > \hat{r}^b(x).
    \end{equation*}

    \item Suppose $\hat{\tau}_x(x) < 1-x$, i.e. $\frac{1}{2(1-x)} < 1-x$ or $(1-x)^2 > \frac{1}{2}$. From \eqref{inequality_for_h_x_nonnegative_case_2_interior_attainment_lemma_rewritten}, we get
    \begin{equation} \label{inequality_for_h_x_nonnegative_case_2_interior_attainment_lemma_rewritten_2}
   \frac{1-\hat{r}^b(x)}{\hat{r}^b(x)} >  (1-2x) \frac{1}{2}\exp\left(2\frac{1}{\sqrt{2}}\right) = (1-2x) \frac{\exp\left(\sqrt{2}\right)}{2} > 1-2x. 
  \end{equation}

  Rearranging \eqref{inequality_for_h_x_nonnegative_case_2_interior_attainment_lemma_rewritten_2}, we get $\hat{r}^b(x) < \frac{1}{2(1-x)} = \hat{\tau}_x(x) < \hat{\tau}_x(x) + x$. \qedhere
  \end{enumerate*}
\end{proof}

 Recall that in
\hyperref[case:r_s_star_equal_tau_y_hat_r_b_star_not_equal_tau_y_hat]{Case \ref*{case:r_s_star_equal_tau_y_hat_r_b_star_not_equal_tau_y_hat}}, we have $\hat r^s(x)-\hat\tau_y(x)<0$ and $\hat r^b(x)-\hat\tau_y(x)\geq 0$. Since $x\mapsto\hat r^s(x)-\hat\tau_y(x)$ is continuous on $(0,\frac12)$, whereas $x\mapsto\hat r^b(x)-\hat\tau_y(x)$ is continuous and strictly increasing on $(0,\frac12)$, both inequalities continue to hold at $x+\epsilon$ for any sufficiently small $\epsilon>0$. Moreover, we have shown that the derivative of expected revenue with respect to $x$ is strictly positive whenever $h(x)\geq0$. Hence, whenever $h(x)\geq0$, a sufficiently small increase in $x$ remains in the same case and strictly raises expected revenue. Combining this observation with our argument for $h(x)<0$ above,
we conclude that no solution in \hyperref[case:r_s_star_equal_tau_y_hat_r_b_star_not_equal_tau_y_hat]{Case \ref*{case:r_s_star_equal_tau_y_hat_r_b_star_not_equal_tau_y_hat}}
can be optimal.

%%%%%%%%%%%%%%%%%%%%%%%%%%%%%%%%%%%%%%%%%%%%%%%%%%%%%%%%%%%%%%%%%%%%%%%%%%%%%%%%%%%%%%%%%%%%%%%%%%%%%%%%%%%%

% INTERIOR ATTAINMENT LEMMA Case 3

\paragraph{Case \ref{case:both_r_star_not_equal_tau_y_hat}: $r^b_*(x) = \hat{r}^b(x)$ and $r^s_*(x) = \hat{r}^s(x)$.} In this case, the expected revenue is
\begin{equation}
  \widehat{ER}(x, r^b_*(x), r^s_*(x)) = \log \hat{r}^b(x) + \log \hat{r}^s(x) - 2 \hat{\tau}_x(x) \log x \label{eq:expected_revenue_in_case_3_interior_attainment_lemma}
\end{equation}

To simplify notation, let $a \equiv e^{\delta} > 1$ and $b \equiv a-1 > 0$. Then rewrite \eqref{eq:expected_revenue_in_case_3_interior_attainment_lemma} as
\begin{align}
  \widehat{ER}(x, r^b_*(x), r^s_*(x)) &= \log \frac{ax}{1+bx} + \log \frac{x}{a-bx} - 2 \hat{\tau}_x(x) \log x \nonumber \\
  & = \log a - \log \left((1+bx)(a-bx)\right) +2(1-\hat{\tau}_x(x)) \log x \nonumber \\
  &= \log a - \log \left((1+bx)(a-bx)\right) + 2 \hat{\tau}_y(x) \log x \nonumber \\
  &= \delta - \log \left(a + bx(a-1) -b^2x^2 \right) + 2 \hat{\tau}_y(x) \log x \nonumber \\
  &= \delta - \log \left(a + b^2x(1-x) \right) + 2 \hat{\tau}_y(x) \log x. \label{eq:expected_revenue_in_case_3_interior_attainment_lemma_simplified}
\end{align}
  Differentiating \eqref{eq:expected_revenue_in_case_3_interior_attainment_lemma_simplified} with respect to $x$, we have
\begin{align*}
  \frac{d}{dx} \widehat{ER}(x, r^b_*(x), r^s_*(x)) &= - \frac{b^2(1-2x)}{a + b^2 x(1-x)}  + 2 \hat{\tau}_y(x) \frac{1}{x} + 2 \frac{d\hat{\tau}_y}{dx} \log x \\
  &= - \frac{b^2(1-2x)}{a + b^2 x(1-x)} + \frac{1-2x}{x(1-x)} +  2\frac{d\hat{\tau}_y}{dx} \log x\\
  &= \underbrace{- \frac{b^2(1-2x)}{a + b^2 x(1-x)} + \frac{b^2(1-2x)}{b^2x(1-x)}}_{>0} +  2\underbrace{\frac{d\hat{\tau}_y}{dx}}_{< 0} \underbrace{\log x}_{< 0} >0.
\end{align*}

 Since $x \mapsto \hat{r}^s(x) - \hat{\tau}_y(x)$ is continuous and strictly increasing  in $x$ on $(0, \frac{1}{2})$, for any $x$ such that $\hat{r}^s(x) - \hat{\tau}_y(x) \geq 0$ and for any sufficiently small $\epsilon>0$ we have $\hat{r}^s(x+\epsilon) - \hat{\tau}_y(x+\epsilon) \geq 0$. Since the expected revenue is strictly increasing in $x$ within \hyperref[case:both_r_star_not_equal_tau_y_hat]{Case \ref*{case:both_r_star_not_equal_tau_y_hat}}, a sufficiently small increase in $x$ remains in the same case and strictly raises revenue. Hence no solution in \hyperref[case:both_r_star_not_equal_tau_y_hat]{Case \ref*{case:both_r_star_not_equal_tau_y_hat}} can be optimal.
\end{proof}

%%%%%%%%%%%%%%%%%%%%%%%%%%%%%%%%%%%%%%%%%%%%%%%%%%%%%%%%%%%%%%%%%%%%%%%%%%%%%%%%%%%%%%%%%%%%%%%%%%%%%%%%%%%%
%%%%%%%%%%%%%%%%%%%%%%%%%%%%%%%%%%%%%%%%%%%%%%%%%%%%%%%%%%%%%%%%%%%%%%%%%%%%%%%%%%%%%%%%%%%%%%%%%%%%%%%%%%%%
%%%%%%%%%%%%%%%%%%%%%%%%%%%%%%%%%%%%%%%%%%%%%%%%%%%%%%%%%%%%%%%%%%%%%%%%%%%%%%%%%%%%%%%%%%%%%%%%%%%%%%%%%%%%

% CALCULATION OF EXPECTED REVENUES FOR THE NON-TRIVIAL LEARNING CASE

\section{Calculation of expected revenues for Section \ref{revenue_maximization_in_symmetric_binary_environments_section}}
\label{revenue_maximization_in_symmetric_binary_environments_calculation_of_expected_revenues_appendix}

Recall from
\hyperref[proposition:optimality_conditions_for_non_trivial_learning]
{Proposition \ref*{proposition:optimality_conditions_for_non_trivial_learning}}
that any optimal solution with non-trivial learning
and two interior posterior beliefs $(x,1-x)$ and $(1-y,y)$,
 satisfies \eqref{optimality_condition_for_buyer_in_non_trivial_learning_case}
and \eqref{optimality_condition_for_seller_in_non_trivial_learning_case}. It is therefore without loss of generality to restrict attention to solutions satisfying these conditions. Since non-trivial learning requires $x+y\neq 1$, there are two cases: $x+y>1$ and $x+y<1$.
In each case, we calculate $f(x,\gamma^b,\gamma^s)$ and $f(1-y,\gamma^b,\gamma^s)$, where $\gamma^b$ and $\gamma^s$ are determined by \eqref{optimality_condition_for_buyer_in_non_trivial_learning_case}
and \eqref{optimality_condition_for_seller_in_non_trivial_learning_case} for given $x$ and $y$.

\paragraph{Preliminaries.} Observe first that we have:
\begin{align}
  \log \frac{\gamma^s(\underline{\theta})}{x} < \log \frac{\gamma^s(\overline{\theta})}{1-x} - \delta &\Leftrightarrow \log\frac{1-x}{x} < \log \gamma^s(\overline{\theta}) - \log \gamma^s(\underline{\theta}) - \delta \nonumber \\
  &\Leftrightarrow \log\frac{1-x}{x} < \log \frac{ye^\delta}{1-y+ye^\delta} - \log \frac{1-y}{1-y+ye^\delta} - \delta \nonumber \\
  &\Leftrightarrow \log \frac{1-x}{x} < \log \frac{y}{1-y} \quad  \Leftrightarrow \quad x+y>1. \label{eq:case_1_condition_for_optimal_gamma_s}
\end{align}

By the same reasoning, we obtain:
\begin{align}
\log \frac{\gamma^b(\underline{\theta})}{1-y} > \log \frac{\gamma^b(\overline{\theta})}{y} + \delta  &\Leftrightarrow \log \frac{1-y}{y} < \log \gamma^b(\underline{\theta}) - \log \gamma^b(\overline{\theta}) - \delta \nonumber \\
  &\Leftrightarrow \log \frac{1-y}{y} < \log \frac{xe^\delta}{1-x + xe^\delta} - \log \frac{1-x}{1-x + xe^\delta} - \delta \nonumber \\
  &\Leftrightarrow \log \frac{1-y}{y} < \log \frac{x}{1-x} \quad  \Leftrightarrow \quad x+y>1. \label{eq:case_1_condition_for_optimal_gamma_b}
\end{align}

\paragraph{Expected revenue when $x+y>1$.} 

From \eqref{eq:case_1_condition_for_optimal_gamma_s}, we obtain:
\begin{align*}
f(x,\gamma^b,\gamma^s) &= \min  \underbrace{\left\{ \log \frac{\gamma^b(\underline{\theta})}{x}, \log \frac{\gamma^b(\overline{\theta})}{1-x} + \delta \right\}}_{\textnormal{Equal by construction}}  + \min\left\{  \log \frac{\gamma^s(\underline{\theta})}{x},  \log \frac{\gamma^s(\overline{\theta})}{1-x} - \delta \right\} \\
& = \log \frac{\gamma^b(\underline{\theta})}{x} + \log \frac{\gamma^s(\underline{\theta})}{x} \\
& = \log \frac{xe^\delta}{1-x + xe^\delta} - \log x + \log \frac{1-y}{1-y + ye^\delta} - \log x \\
& = \delta - \log\left(\left(1-x + xe^\delta\right)\left(1-y + ye^\delta\right)\right) + \log\frac{1-y}{x}.
\end{align*}

From \eqref{eq:case_1_condition_for_optimal_gamma_b}, we obtain:
\begin{align*}
f(1-y,\gamma^b,\gamma^s) &= \min  \left\{ \log \frac{\gamma^b(\underline{\theta})}{1-y}, \log \frac{\gamma^b(\overline{\theta})}{y} + \delta \right\} + \min\underbrace{\left\{  \log \frac{\gamma^s(\underline{\theta})}{1-y},  \log \frac{\gamma^s(\overline{\theta})}{y} - \delta \right\}}_{\textnormal{Equal by construction}}  \\
& = \log \frac{\gamma^b(\overline{\theta})}{y} + \delta + \log \frac{\gamma^s(\overline{\theta})}{y} - \delta \\
& = \log \frac{1-x}{1-x + xe^\delta} - \log y + \log \frac{ye^\delta}{1-y + ye^\delta} - \log y \\
& = \delta - \log\left(\left(1-x + xe^\delta\right)\left(1-y + ye^\delta\right)\right) + \log\frac{1-x}{y}.
\end{align*}

We then obtain the following expression for the expected revenue when $x+y>1$:
\begin{align*}
ER_>(x,y) &= \tau_x(x,y) f(x,\gamma^b,\gamma^s) + \tau_y(x,y) f(1-y,\gamma^b,\gamma^s) = \\
&=\delta - \log\left(\left(1-x + xe^\delta\right)\left(1-y + ye^\delta\right)\right) + \tau_x(x,y) \log\frac{1-y}{x} + \tau_y(x,y) \log\frac{1-x}{y}.
\end{align*}

\paragraph{Expected revenue when $x+y<1$.}

Since $x+y<1$ in this case, \eqref{eq:case_1_condition_for_optimal_gamma_s} implies that the reverse inequality holds, and we obtain:
\begin{align*}
f(x,\gamma^b,\gamma^s) &= \min  \underbrace{\left\{ \log \frac{\gamma^b(\underline{\theta})}{x}, \log \frac{\gamma^b(\overline{\theta})}{1-x} + \delta \right\}}_{\textnormal{Equal by construction}}  + \min\left\{  \log \frac{\gamma^s(\underline{\theta})}{x},  \log \frac{\gamma^s(\overline{\theta})}{1-x} - \delta \right\}. \\
& = \log \frac{\gamma^b(\overline{\theta})}{1-x} + \delta + \log \frac{\gamma^s(\overline{\theta})}{1-x} - \delta \\
& = \log \frac{1-x}{1-x + xe^\delta} - \log(1-x) + \log \frac{ye^\delta}{1-y + ye^\delta} - \log(1-x) \\
& = \delta - \log\left(\left(1-x + xe^\delta\right)\left(1-y + ye^\delta\right)\right) + \log\frac{y}{1-x}.
\end{align*}

Since $x+y<1$, \eqref{eq:case_1_condition_for_optimal_gamma_b} implies that the reverse inequality holds, and we obtain:
\begin{align*}
f(1-y,\gamma^b,\gamma^s) &= \min  \left\{ \log \frac{\gamma^b(\underline{\theta})}{1-y}, \log \frac{\gamma^b(\overline{\theta})}{y} + \delta \right\} + \min\underbrace{\left\{  \log \frac{\gamma^s(\underline{\theta})}{1-y},  \log \frac{\gamma^s(\overline{\theta})}{y} - \delta \right\}}_{\textnormal{Equal by construction}}  \\
& = \log \frac{\gamma^b(\underline{\theta})}{1-y} + \log \frac{\gamma^s(\underline{\theta})}{1-y} \\
& = \log \frac{xe^\delta}{1-x + xe^\delta} - \log(1-y) + \log \frac{1-y}{1-y + ye^\delta} - \log(1-y) \\
& = \delta - \log\left(\left(1-x + xe^\delta\right)\left(1-y + ye^\delta\right)\right) + \log\frac{x}{1-y}.
\end{align*}

We then obtain the following expression for the expected revenue when $x+y<1$:
\begin{align*}
ER_<(x,y) &= \tau_x(x,y) f(x,\gamma^b,\gamma^s) + \tau_y(x,y) f(1-y,\gamma^b,\gamma^s)  \\
&= \delta - \log\left(\left(1-x + xe^\delta\right)\left(1-y + ye^\delta\right)\right) + \tau_x(x,y) \log\frac{y}{1-x} + \tau_y(x,y) \log\frac{x}{1-y}.
\end{align*}

%%%%%%%%%%%%%%%%%%%%%%%%%%%%%%%%%%%%%%%%%%%%%%%%%%%%%%%%%%%%%%%%%%%%%%%%%%%%%%%%%%%%%%%%%%%%%%%%%%%%%%%%%%%%
%%%%%%%%%%%%%%%%%%%%%%%%%%%%%%%%%%%%%%%%%%%%%%%%%%%%%%%%%%%%%%%%%%%%%%%%%%%%%%%%%%%%%%%%%%%%%%%%%%%%%%%%%%%%
%%%%%%%%%%%%%%%%%%%%%%%%%%%%%%%%%%%%%%%%%%%%%%%%%%%%%%%%%%%%%%%%%%%%%%%%%%%%%%%%%%%%%%%%%%%%%%%%%%%%%%%%%%%%

% SUPERMODULARITY OF REVENUE LEMMA

\section{Proof of Lemma \ref{lemma:supermodularity_of_expected_revenue} (Supermodularity of revenue)}
\label{supermodularity lemma proof appendix}
\begin{proof}[Proof of Lemma \ref{lemma:supermodularity_of_expected_revenue}]

  Symmetry is immediate. To check strict supermodularity, define the function $f: (0, \frac{1}{2})^2 \to \R$ via the following expression:
\begin{align*}
f(x, y) &\equiv \tau_x(x,y) \log\frac{y}{1-x} + \tau_y(x,y) \log\frac{x}{1-y} \\
& = \frac{\frac{1}{2} - y}{1- x - y } \log\frac{y}{1-x} + \frac{\frac{1}{2} - x}{1- x - y} \log\frac{x}{1-y} \\
& = \log\left(xy \right) - \frac{\frac{1}{2} - y}{1- x - y } \log\left(x(1-x) \right) - \frac{\frac{1}{2} - x}{1- x - y} \log\left(y(1-y) \right).
\end{align*}

Observe that $\frac{\partial^2 f}{\partial x \partial y} = \frac{\partial^2 ER_<}{\partial x \partial y}$, hence it suffices to show that $f$ is strictly supermodular. To this end, we compute $\frac{\partial^2 f}{\partial x \partial y}$ and show that it is strictly positive for all $(x, y) \in (0, \frac{1}{2})^2$.

The partial derivative of $f$ with respect to $x$ is given by:
\begin{equation*}
\frac{ \partial f}{\partial x } = \frac{1}{x} + \frac{\frac{1}{2} - y}{(1-x-y)^2} \log \bigg{[}  \frac{y(1-y)}{x(1-x)} \bigg{]} - \frac{\frac{1}{2} - y}{1 - x- y}\frac{1-2x}{x(1-x)}.
\end{equation*}

The cross derivative $\frac{\partial^2 f}{\partial x \partial y}$ is given by:
\begin{align*}
\frac{\partial^2 f}{\partial x \partial y} = & \ \frac{-(1-x-y)^2 + 2(1-x-y)(\frac{1}{2}-y)}{(1-x-y)^4}\log \bigg{[}  \frac{y(1-y)}{x(1-x)} \bigg{]} \\
& + \frac{\frac{1}{2} - y}{(1-x-y)^2}\frac{1-2y}{y(1-y)} - \frac{-(1-x-y) + \frac{1}{2} - y}{(1-x-y)^2} \frac{1-2x}{x(1-x)},
\end{align*}
which simplifies to:
\begin{equation*}
\frac{\partial^2 f}{\partial x \partial y}  = \frac{x-y}{(1-x-y)^3}\log \bigg{[}  \frac{y(1-y)}{x(1-x)} \bigg{]}  + \frac{1}{2}\frac{(1-2y)^2}{y(1-y)(1-x-y)^2} + \frac{1}{2}\frac{(1-2x)^2}{x(1-x)(1-x-y)^2}. 
\end{equation*}
Direct calculation shows that for $x = y$ we get $ \frac{\partial^2 f}{\partial x \partial y} = \frac{1}{x(1-x)} > 0$. Let $x < y$ wlog:
\begin{small}
\begin{align*}
\frac{\partial^2 f}{\partial x \partial y} &\propto (x-y) \log\bigg{[}  \frac{y(1-y)}{x(1-x)} \bigg{]} + \frac{1-x-y}{2}\bigg{[}  \frac{(1-2y)^2}{y(1-y)} + \frac{(1-2x)^2}{x(1-x)} \bigg{]} \\
& \geq (x-y) \bigg{[}  \frac{y(1-y)}{x(1-x)} - 1 \bigg{]}  + \frac{1-x-y}{2}\bigg{[}  \frac{(1-2y)^2}{y(1-y)} + \frac{(1-2x)^2}{x(1-x)} \bigg{]}  \\
& = (x-y) \bigg{[}  \frac{y(1-y)}{x(1-x)} - 1 \bigg{]} + \frac{1-x-y}{2}  \frac{x(1-x)(1-2y)^2 + y(1-y)(1-2x)^2}{x(1-x)y(1-y)} \\
& \propto y(1-y)(x-y)\big{[} y(1-y) - x(1-x)   \big{]} + \frac{1-x-y}{2} \big{[}x(1-x)(1-2y)^2 + y(1-y)(1-2x)^2 \big{]} \\
&    = - y(1-y)(y-x)(y-x)(1-x-y) + \frac{1-x-y}{2} \big{[}x(1-x)(1-2y)^2 + y(1-y)(1-2x)^2 \big{]}  \\
& \propto - 2y(1-y)(y-x)^2 +  (1-2y)^2 x (1-x) + (1-2x)^2y(1-y)  \\
& \geq - 2y(1-y)(y-x)^2 + (1-2x)^2y(1-y)  \\
& = y(1-y)\big{[} (1-2x)^2 - 2(y-x)^2    \big{]} \\
& \propto (1-2x)^2 - 2(y-x)^2 > (1-2x)^2 - 2\left(\frac{1}{2}-x\right)^2 = 2\left(\frac{1}{2}-x\right)^2 > 0. \qedhere
\end{align*}
\end{small}
\end{proof}

%%%%%%%%%%%%%%%%%%%%%%%%%%%%%%%%%%%%%%%%%%%%%%%%%%%%%%%%%%%%%%%%%%%%%%%%%%%%%%%%%%%%%%%%%%%%%%%%%%%%%%%%%%%%
%%%%%%%%%%%%%%%%%%%%%%%%%%%%%%%%%%%%%%%%%%%%%%%%%%%%%%%%%%%%%%%%%%%%%%%%%%%%%%%%%%%%%%%%%%%%%%%%%%%%%%%%%%%%
%%%%%%%%%%%%%%%%%%%%%%%%%%%%%%%%%%%%%%%%%%%%%%%%%%%%%%%%%%%%%%%%%%%%%%%%%%%%%%%%%%%%%%%%%%%%%%%%%%%%%%%%%%%%

% CALCULATIONS FOR THE OPTIMAL SOLUTION IN THE SYMMETRIC BINARY ENVIRONMENT

\section{Solution to \eqref{max_revenue_program_symmetric_binary_optimal_solution} in Section \ref{revenue_maximization_in_symmetric_binary_environments_section}}
\label{revenue_maximization_in_symmetric_binary_environments_optimal_solution_appendix}

For any $x\in(0,\frac12)$, the derivative of $ER$ with respect to $x$ is given by
\begin{equation*}
\frac{dER}{dx} = -\frac{2(e^\delta-1)}{1-x+x e^\delta} + \frac{1}{x} + \frac{1}{1-x} = \frac{2(e^\delta-1) x^2 - (e^\delta-1)x + 1}{x(1-x)(1-x+x e^\delta)}. \tag{DER} \label{derivative_of_expected_revenue_function_nontrivial_learning}
\end{equation*}

The denominator of the right-hand side of \eqref{derivative_of_expected_revenue_function_nontrivial_learning} is strictly positive for all $x\in(0,\frac12)$ and all $\delta>0$, hence the sign of $\frac{dER}{dx}$ is determined by the numerator, which is quadratic in $x$. Let $N(x) \equiv 2(e^\delta-1) x^2 - (e^\delta-1)x + 1$ denote the numerator. The discriminant of $N(x)$ is given by $(e^\delta-1)^2 - 8(e^\delta-1) = (e^\delta-9)(e^\delta-1)$. Hence, the numerator has roots if and only if $e^\delta \geq 9$, i.e. $\delta \geq \log 9$, moreover $N(x) > 0$ for any $x\in(0,\frac12)$ if $\delta<\log 9$. Hence, for $\delta<\log 9$, the derivative of $ER$ is strictly positive for all $x\in(0,\frac12)$, and the global maximum of $ER$ is attained at $x=\frac12$. 

From now on, suppose that $\delta \geq \log 9$. In this case, the numerator of \eqref{derivative_of_expected_revenue_function_nontrivial_learning} has two distinct roots, which are given by
\begin{equation*}
x_1 = \frac{1}{4}\left(1-\sqrt{\frac{e^{\delta}-9}{e^\delta-1}}\right) \quad\textnormal{and} \quad x_2 = \frac{1}{4}\left(1+\sqrt{\frac{e^{\delta}-9}{e^\delta-1}}\right).
\end{equation*}

If $\delta = \log 9$, then $x_1 = x_2 = \frac14$, and the derivaive of $ER$ is strictly positive for $x\in(0,\frac14) \cup (\frac14, \frac12)$, hence $ER$ achieves its global maximum at $\frac12$. If $\delta > \log 9$, then $0 < x_1  < \frac14 < x_2 < \frac12$, and $N(x) > 0$ for $x \in (0, x_1) \cup (x_2,\frac12)$ and $N(x) < 0$ for $x\in(x_1, x_2)$. Hence, the derivative of $ER$ is strictly positive for $x\in(0,x_1) \cup (x_2,\frac12)$ and strictly negative for $x\in(x_1, x_2)$. It follows that whenever $\delta > \log 9$, the global maximum of $ER$ is attained either at $\frac12$ or at the interior point $x^*_L = x_1$.

To solve \eqref{max_revenue_program_symmetric_binary_optimal_solution} for $\delta > \log 9$, we thus need to compare the revenue from the interior solution $x^*_L$ to the revenue from the boundary solution $\frac{1}{2}$. Since $x^*_L$ is solves the first-order condition of \eqref{max_revenue_program_symmetric_binary_optimal_solution}, we have $e^\delta = \frac{1}{x_L^*(1-2x_L^*)} + 1$, which implies that 
\begin{align}
ER(x_L^*) &= \delta - 2\log\left(1-x_L^* + x_L^* \left(\frac{1}{x_L^*(1-2x_L^*)} + 1\right) \right) + \log x_L^* - \log(1-x_L^*) \nonumber \\
& = \delta + \log \frac{x_L^*(1-2x_L^*)^2 }{4(1-x_L^*)^3}. \label{eq:expected_revenue_interior_solution_symmetric_binary_environment_appendix}
\end{align}

Likewise, we obtain the following expression for the revenue from $\frac{1}{2}$:
\begin{equation}
ER\left(\frac{1}{2}\right) = \delta - 2\log\left(\frac{1}{2} + \frac{1}{2} e^\delta \right)  = \delta - \log\frac{\left(1+2x_L^* - 4(x_L^*)^2\right)^2}{4(x_L^*)^2(1-2x_L^*)^2}. \label{eq:expected_revenue_boundary_solution_symmetric_binary_environment_appendix}
\end{equation}

Subtracting \eqref{eq:expected_revenue_boundary_solution_symmetric_binary_environment_appendix} from \eqref{eq:expected_revenue_interior_solution_symmetric_binary_environment_appendix}, we obtain
\begin{equation*}
ER(x_L^*) - ER\left(\frac{1}{2}\right) = \log \frac{x_L^*(1-2x_L^*)^2 \left(1+2x_L^* - 4(x_L^*)^2\right)^2}{4(1-x_L^*)^3 4(x_L^*)^2(1-2x_L^*)^2} =\log \frac{\left(1+2x_L^* - 4(x_L^*)^2\right)^2}{16x_L^*(1-x_L^*)^3 }. 
\end{equation*}

We have $ER(x_L^*) > ER\left(\frac{1}{2}\right)$ if and only if $\left(1+2x_L^* - 4(x_L^*)^2\right)^2 > 16x_L^*(1-x_L^*)^3$, which is equivalent to $(2x_L^*-1)^2(8(x_L^*)^2 - 8x_L^* +1)>0$, which is itself equivalent to $(8(x_L^*)^2 - 8x_L^* +1)>0$. Observe that $x^*_L \in \left(0, \frac{1}{4}\right)$ for all $\delta > \log 9$.  The roots of the quadratic $8x^2-8x+1=0$ are given by $\underline{x}\equiv \frac{2-\sqrt{2}}{4}$ and  $\overline{x} \equiv \frac{2+\sqrt{2}}{4}$. Since $x_L^*\in(0,\frac14)$ for all $\delta>\log 9$, it follows that $8\left(x_L^*\right)^2-8x_L^*+1>0$ if and only if $x^*_L <\underline{x} = \frac{2-\sqrt{2}}{4}$. 
Hence the following comparison between expected revenues hold:

\begin{equation*}
ER\left(x^*_L\right) \quad
\begin{cases}
>ER\left(\frac12\right), & \textnormal{if } x_L^* <  \underline{x} = \frac{2-\sqrt{2}}{4},\\
=ER\left(\frac12\right), & \textnormal{if } x_L^* = \underline{x} = \frac{2-\sqrt{2}}{4},\\
<ER\left(\frac12\right), & \textnormal{if } x_L^* > \underline{x} =  \frac{2-\sqrt{2}}{4}.
\end{cases}
\end{equation*}

Moreover, $x_L^*(\delta)$ is strictly decreasing in $\delta$ for $\delta>\log 9$, hence there exists a unique threshold $\delta^*>\log 9$ for which $x_L^*(\delta^*)=\underline{x} = \frac{2-\sqrt{2}}{4}$. To determine $\delta^*$, solve
\begin{equation*}
e^{\delta^*} = \frac{1}{\underline{x}\left(1-2\underline{x}\right)} + 1 \quad \implies \quad \delta^* = \log(5+4\sqrt{2}).
\end{equation*}

%%%%%%%%%%%%%%%%%%%%%%%%%%%%%%%%%%%%%%%%%%%%%%%%%%%%%%%%%%%%%%%%%%%%%%%%%%%%%%%%%%%%%%%%%%%%%%%%%%%%%%%%%%%%
%%%%%%%%%%%%%%%%%%%%%%%%%%%%%%%%%%%%%%%%%%%%%%%%%%%%%%%%%%%%%%%%%%%%%%%%%%%%%%%%%%%%%%%%%%%%%%%%%%%%%%%%%%%%
%%%%%%%%%%%%%%%%%%%%%%%%%%%%%%%%%%%%%%%%%%%%%%%%%%%%%%%%%%%%%%%%%%%%%%%%%%%%%%%%%%%%%%%%%%%%%%%%%%%%%%%%%%%%

%  PROPERTIES OF THE OPTIMAL SOLUTION IN THE SYMMETRIC BINARY ENVIRONMENT

\section{Proof of Proposition \ref{proposition:properties_of_x_star} (Properties of $x^*$)}
\label{proof_of_proposition:properties_of_x_star}

\begin{proof}[Proof of Proposition \ref{proposition:properties_of_x_star}]

For $\delta>\delta^*$, we have
\begin{equation*}
x^*(\delta) = \frac14\left(1-\sqrt{\frac{e^\delta-9}{e^\delta-1}} \right).
\end{equation*}
Since $\delta^*>\log 9$, the expression under the square root is strictly positive for every $\delta>\delta^*$, and therefore $x^*$ is continuous on $(\delta^*,\infty)$. To establish monotonicity, define
$f(\delta) \equiv \frac{e^\delta-9}{e^\delta-1}$. Differentiating $f$ with respect to $\delta$ yields
\begin{equation*}
f'(\delta) = \frac{e^\delta(e^\delta-1)-e^\delta(e^\delta-9)}{(e^\delta-1)^2} = \frac{8e^\delta}{(e^\delta-1)^2}>0,
\end{equation*}
Since $x^*(\delta) = \frac14\left(1-\sqrt{f(\delta)}\right)$, it follows that $x^*$ is strictly decreasing in $\delta$ on $(\delta^*,\infty)$.

To see that $\lim_{\delta\to\infty}x^*(\delta)=0$, observe that $\lim_{\delta\to\infty} \frac{e^\delta-9}{e^\delta-1} = 1$ and thus $\lim_{\delta\to\infty}x^*(\delta) = \frac14(1-1) = 0$. Finally, since $e^{\delta^*} = 5+4\sqrt2$, we obtain
\begin{equation*}
\lim_{\delta \to \delta^*+}x^*(\delta) = \frac14\left(1-\sqrt{\frac{5+4\sqrt2-9}{5+4\sqrt2-1}} \right) = \frac{2-\sqrt2}{4} \neq \frac12. \qedhere
\end{equation*}
\end{proof}

%%%%%%%%%%%%%%%%%%%%%%%%%%%%%%%%%%%%%%%%%%%%%%%%%%%%%%%%%%%%%%%%%%%%%%%%%%%%%%%%%%%%%%%%%%%%%%%%%%%%%%%%%%%%
%%%%%%%%%%%%%%%%%%%%%%%%%%%%%%%%%%%%%%%%%%%%%%%%%%%%%%%%%%%%%%%%%%%%%%%%%%%%%%%%%%%%%%%%%%%%%%%%%%%%%%%%%%%%
%%%%%%%%%%%%%%%%%%%%%%%%%%%%%%%%%%%%%%%%%%%%%%%%%%%%%%%%%%%%%%%%%%%%%%%%%%%%%%%%%%%%%%%%%%%%%%%%%%%%%%%%%%%%

%  PROPERTIES OF THE OPTIMAL SOLUTION IN THE SYMMETRIC BINARY ENVIRONMENT

\section{Proof of Proposition \ref{proposition:properties_of_ER_star} (Properties of $ER^*$)}
\label{proof_of_proposition:properties_of_ER_star}
\begin{proof}[Proof of Proposition \ref{proposition:properties_of_ER_star}]

  Observe first that $ER^*$ can be more explicitly written as:
\begin{equation*}
ER^*(\delta) = \begin{cases}
\delta + 2\log2 - 2\log\left(1+e^\delta\right), & \textnormal{if } \delta \leq \delta^* = \log(5+4\sqrt{2}),\\
\delta - 2\log\left(1-x^*_L(\delta)+ x^*_L(\delta)e^\delta\right) + \log \frac{x^*_L(\delta)}{1-x^*_L(\delta)}, & \textnormal{if } \delta > \delta^* = \log(5+4\sqrt{2}),
\end{cases}
\end{equation*}
where $x^*_L(\delta) \equiv \frac{1}{4}\left(1-\sqrt{\frac{e^\delta-9}{e^\delta-1}}\right)$ for $\delta > \log 9$. It follows from \hyperref[proposition:properties_of_x_star]{Proposition \ref{proposition:properties_of_x_star}} that $x^*_L$ is continuous and strictly decreasing on $(\delta^*, \infty)$ and $x^*_L(\delta) \in (0, \frac{1}{4})$ for all $\delta > \delta^*$. Hence, $ER^*$ is continuous on $(\delta^*, \infty)$. It is also immediate that $ER^*$ is continuous on $(0, \delta^*)$. To see that $ER^*$ is also continuous at $\delta^*$, observe that continuity of $ER$ and $x^*_L$ implies
\begin{equation*}
\lim_{\delta \to \delta^*-} ER^*(\delta) = ER\left(\frac{1}{2}; \delta^*\right) = ER\left(x^*_L(\delta^*), \delta^*\right) = \lim_{\delta \to \delta^*+} ER^*(\delta).
\end{equation*}

To see that $ER^*$ is strictly decreasing on $(0, \infty)$, observe that for $\delta < \delta^*$, we have
\begin{equation*}
\frac{dER^*}{d\delta} = 1 - \frac{2e^\delta}{1+e^\delta} = \frac{1-e^\delta}{1+e^\delta} < 0.
\end{equation*}

Observe further that for $\delta > \delta^*$, we have
\begin{equation}
\frac{dER^*}{d\delta} =  \underbrace{\frac{\partial ER}{\partial x}}_{=0}\frac{dx^*_L}{d\delta}  + \frac{\partial ER}{\partial \delta} = 1-\frac{2x_L^*(\delta)e^\delta}{1-x^*_L(\delta) + x^*_L(\delta) e^\delta}. \label{eq:derivative_of_ER_star_with_respect_to_delta}
\end{equation}

From the first-order condition for $x^*_L(\delta)$, we have $e^\delta = \frac{1}{x_L^*(\delta)(1-2x_L^*(\delta))} + 1$. Pluggin it into the right-hand side of \eqref{eq:derivative_of_ER_star_with_respect_to_delta}, we obtain $\frac{dER^*}{d\delta} = -2x_L^*(\delta) < 0$.

To establish the limit of $ER^*$ as $\delta \to \infty$, recall that $\lim_{\delta \to \infty} x^*_L(\delta) = 0$ by \hyperref[proposition:properties_of_x_star]{Proposition \ref{proposition:properties_of_x_star}}. 
Recall from \eqref{eq:expected_revenue_interior_solution_symmetric_binary_environment_appendix} that we have for any $\delta > \delta^*$:
\begin{align*}
ER^*(\delta)= ER\left(x_L^*(\delta)\right) & = \delta + \log \frac{x_L^*(\delta)(1-2x_L^*(\delta))^2 }{4(1-x_L^*(\delta))^3} \\ 
&= \log \left(e^\delta x_L^*(\delta)\right) + \log \frac{(1-2x_L^*(\delta))^2 }{4(1-x_L^*(\delta))^3} \\
&= \log \left(\frac{1}{1-2x_L^*(\delta)} + x^*_L(\delta)\right) + \log \frac{(1-2x_L^*(\delta))^2 }{4(1-x_L^*(\delta))^3},
\end{align*}
where we have used $e^\delta = \frac{1}{x_L^*(\delta)(1-2x_L^*(\delta))} + 1$ again in the last equality. We then have:
\begin{equation*}
\lim_{\delta \to \infty} ER^*(\delta) = \lim_{x \to 0} \left[\log \left(\frac{1}{1-2x} + x\right) + \log \frac{(1-2x)^2 }{4(1-x)^3}\right] = \log \frac{1}{4} = -2\log 2.
\end{equation*}

To establish the limit of $ER^*$ as $\delta \to 0^+$, observe that
\begin{equation*}
\lim_{\delta \to 0^+} ER^*(\delta) = \lim_{\delta \to 0} \left[\delta + 2\log2 - 2\log\left(1+e^\delta\right)\right] = 2\log2 - 2\log(1+1) = 0. \qedhere
\end{equation*}
\end{proof}

%%%%%%%%%%%%%%%%%%%%%%%%%%%%%%%%%%%%%%%%%%%%%%%%%%%%%%%%%%%%%%%%%%%%%%%%%%%%%%%%%%%%%%%%%%%%%%%%%%%%%%%%%%%%
%%%%%%%%%%%%%%%%%%%%%%%%%%%%%%%%%%%%%%%%%%%%%%%%%%%%%%%%%%%%%%%%%%%%%%%%%%%%%%%%%%%%%%%%%%%%%%%%%%%%%%%%%%%%
%%%%%%%%%%%%%%%%%%%%%%%%%%%%%%%%%%%%%%%%%%%%%%%%%%%%%%%%%%%%%%%%%%%%%%%%%%%%%%%%%%%%%%%%%%%%%%%%%%%%%%%%%%%%

%  INDIRECT IMPLEMENTATION OF THE OPTIMAL MECHANISM IN SYMMETRIC BINARY ENVIRONMENTS

\section{Proof of Proposition \ref{proposition:indirect_implementation_of_optimal_mechanism_in_symmetric_binary_environments} (Indirect implementation)}
\label{proof_of_proposition:indirect_implementation_of_optimal_mechanism_in_symmetric_binary_environments}

\begin{proof}[Proof of Proposition \ref{proposition:indirect_implementation_of_optimal_mechanism_in_symmetric_binary_environments}]
  Suppose first that $\delta \leq \delta^*$. In this case, we have for the buyer:
  \begin{align*}
   P_0^b(\delta) & = u^b(\underline{\theta}) + \chi \min \underbrace{\left\{ \log \frac{\gamma^b_*(\underline{\theta})}{\mu_0(\underline{\theta})}, \log \frac{\gamma^b_*(\overline{\theta})}{\mu_0(\overline{\theta})} + \delta \right\}}_{\textnormal{Equal terms}} = u^b(\underline{\theta}) + \chi \log 2\gamma^b_*(\underline{\theta}) \\
    & = u^b(\underline{\theta}) + \chi \log \frac{2e^\delta}{1+e^\delta} = u^b(\underline{\theta}) +\chi\delta - \chi \log\frac{1+e^\delta}{2} =  u^b(\overline{\theta}) - \chi \log\frac{1+e^\delta}{2}.
  \end{align*}
  Likewise, we have for the seller:
  \begin{align*}
   -P_0^s(\delta) &= - u^s(\underline{\theta}) + \chi \min \underbrace{\left\{ \log \frac{\gamma^s_*(\underline{\theta})}{\mu_0(\underline{\theta})}, \log \frac{\gamma^s_*(\overline{\theta})}{\mu_0(\overline{\theta})} - \delta \right\}}_{\textnormal{Equal terms}} = -u^s(\underline{\theta}) + \chi \log 2\gamma^s_*(\underline{\theta}) \\
   & = - u^s(\underline{\theta}) + \chi \log \frac{2}{1+e^\delta} = - u^s(\underline{\theta})  - \chi \log\frac{1+e^\delta}{2}.
  \end{align*}

   Suppose now that $\delta > \delta^*$. Under the posterior $\mu_1^*$, we have for the buyer:
   \begin{align*}
   P_1^b(\delta) & = u^b(\underline{\theta}) + \chi \min \left\{ \log \frac{\gamma^b_*(\underline{\theta})}{\mu_1^*(\underline{\theta})}, \log \frac{\gamma^b_*(\overline{\theta})}{\mu_1^*(\overline{\theta})} + \delta \right\} \\
   &= u^b(\underline{\theta}) + \chi \min \underbrace{\left\{ \log \frac{\gamma^b_*(\underline{\theta})}{x^*(\delta)}, \log \frac{\gamma^b_*(\overline{\theta})}{1-x^*(\delta)} + \delta \right\}}_{\textnormal{Equal terms}} = u^b(\underline{\theta}) + \chi \log \frac{\gamma^b_*(\underline{\theta})}{x^*(\delta)} \\
    & = u^b(\underline{\theta}) + \chi \log \frac{x^*(\delta)e^\delta}{x^*(\delta)D^*(\delta)} = u^b(\underline{\theta}) + \chi \delta - \chi \log D^*(\delta) =  u^b(\overline{\theta}) - \chi \log D^*(\delta).
  \end{align*}
   Likewise, we have for the seller:
  \begin{align*}
   -P_1^s(\delta) &= - u^s(\underline{\theta}) + \chi \min \left\{ \log \frac{\gamma^s_*(\underline{\theta})}{\mu_1^*(\underline{\theta})}, \log \frac{\gamma^s_*(\overline{\theta})}{\mu_1^*(\overline{\theta})} - \delta \right\}  \\
   &=- u^s(\underline{\theta}) + \chi \min \bigg{\{} \log \frac{\gamma^s_*(\underline{\theta})}{x^*(\delta)}, \underbrace{\log \frac{\gamma^s_*(\overline{\theta})}{1-x^*(\delta)} - \delta}_{\textnormal{Smaller term}} \bigg{\}} = - u^s(\underline{\theta}) + \chi \log \frac{\gamma^s_*(\overline{\theta})}{1-x^*(\delta)} - \chi \delta \\
   & = - u^s(\underline{\theta}) + \chi \log \frac{x^*(\delta) e^\delta}{(1-x^*(\delta))D^*(\delta)} - \chi \delta = - u^s(\underline{\theta}) - \chi \log D^*(\delta) + \chi \log \frac{x^*(\delta)}{1-x^*(\delta)}.
  \end{align*}

  Under the posterior $\mu_2^*$, we have for the buyer:
  \begin{align*}
   P_2^b(\delta) & = u^b(\underline{\theta}) + \chi \min \left\{ \log \frac{\gamma^b_*(\underline{\theta})}{\mu_2^*(\underline{\theta})}, \log \frac{\gamma^b_*(\overline{\theta})}{\mu_2^*(\overline{\theta})} + \delta \right\} \\
   &= u^b(\underline{\theta}) + \chi \min \bigg{\{} \underbrace{\log \frac{\gamma^b_*(\underline{\theta})}{1-x^*(\delta)}}_{\textnormal{Smaller term}}, \log \frac{\gamma^b_*(\overline{\theta})}{x^*(\delta)} + \delta \bigg{\}} = u^b(\underline{\theta}) + \chi \log \frac{\gamma^b_*(\underline{\theta})}{1-x^*(\delta)} \\
    & = u^b(\underline{\theta}) + \chi \log \frac{x^*(\delta)e^\delta}{(1-x^*(\delta))D^*(\delta)} = u^b(\underline{\theta}) + \chi \delta - \chi \log D^*(\delta) + \chi \log \frac{x^*(\delta)}{1-x^*(\delta)} \\
    &=  u^b(\overline{\theta}) - \chi \log D^*(\delta) + \chi \log \frac{x^*(\delta)}{1-x^*(\delta)}.
  \end{align*}

  Likewise, we have for the seller:
  \begin{align*}
   -P_2^s(\delta) &= - u^s(\underline{\theta}) + \chi \min \left\{ \log \frac{\gamma^s_*(\underline{\theta})}{\mu_2^*(\underline{\theta})}, \log \frac{\gamma^s_*(\overline{\theta})}{\mu_2^*(\overline{\theta})} - \delta \right\}  \\
   &=- u^s(\underline{\theta}) + \chi \min \underbrace{\left\{ \log \frac{\gamma^s_*(\underline{\theta})}{1-x^*(\delta)}, \log \frac{\gamma^s_*(\overline{\theta})}{x^*(\delta)} - \delta \right\}}_{\textnormal{Equal terms}} = - u^s(\underline{\theta}) + \chi \log \frac{\gamma^s_*(\underline{\theta})}{1-x^*(\delta)} \\
   &= - u^s(\underline{\theta}) + \chi \log \frac{1-x^*(\delta)}{(1-x^*(\delta))D^*(\delta)}  = - u^s(\underline{\theta}) - \chi \log D^*(\delta).
  \end{align*}

  To compute the termination fees for the non-trivial learning case $\delta > \delta^*$, observe first that for any $\delta > \delta^*$, we have $x^*(\delta) < \frac{1}{2}$, and therefore $\log \frac{1-x^*(\delta)}{x^*(\delta)} > 0$. Moreover, we have $\delta > \log \frac{1-x^*(\delta)}{x^*(\delta)}$ for all $\delta > \delta^*$ as well. To see that, recall from the first-order condition that $e^\delta = \frac{1}{x^*(\delta)(1-2x^*(\delta))} + 1 > \frac{1-x^*(\delta)}{x^*(\delta)}$ for all $\delta > \delta^*$. 

  The buyer's fee is bounded by $F^b(\delta) \geq  \max_{\substack{k \neq \ell \\ \theta \in \Theta}} \left\{ P_\ell^b(\delta) - u^b(\theta) + \chi \log \frac{\mu_\ell^*(\theta)}{\mu_k^*(\theta)} \right\}$. Hence, there are four cases, corresponding to the four possible combinations of $(k, \ell)$ and $\theta$.
  
  \paragraph{Case 1:}$k=1, \ \ell=2, \ \theta  = \underline{\theta}$. In this case, we have
  \begin{align*}
    F^b &\geq P_2^b(\delta) - u^b(\underline{\theta}) + \chi \log \frac{\mu_2^*(\underline{\theta})}{\mu_1^*(\underline{\theta})} \\
    & = u^b(\overline{\theta}) - \chi \log D^*(\delta) + \chi \log \frac{x^*(\delta)}{1-x^*(\delta)} - u^b(\underline{\theta}) + \chi \log \frac{1-x^*(\delta)}{x^*(\delta)} \\
    & = u^b(\overline{\theta}) - u^b(\underline{\theta}) - \chi \log D^*(\delta) \quad = \quad \chi\delta - \chi \log D^*(\delta) \equiv \underline{F}^b_1(\delta).
  \end{align*}

  \paragraph{Case 2:}$k=1, \ \ell=2, \ \theta  = \overline{\theta}$. In this case, we have
  \begin{align*}
    F^b &\geq P_2^b(\delta) - u^b(\overline{\theta}) + \chi \log \frac{\mu_2^*(\overline{\theta})}{\mu_1^*(\overline{\theta})} \\
    & = u^b(\overline{\theta}) - \chi \log D^*(\delta) + \chi \log \frac{x^*(\delta)}{1-x^*(\delta)} - u^b(\overline{\theta}) + \chi \log \frac{x^*(\delta)}{1-x^*(\delta)} \\
    & = - \chi \log D^*(\delta) - 2\chi \log \frac{1-x^*(\delta)}{x^*(\delta)} \equiv \underline{F}^b_2(\delta).
  \end{align*}

  \paragraph{Case 3:}$k=2, \ \ell=1, \ \theta  = \underline{\theta}$. In this case, we have
  \begin{align*}
    F^b &\geq P_1^b(\delta) - u^b(\underline{\theta}) + \chi \log \frac{\mu_1^*(\underline{\theta})}{\mu_2^*(\underline{\theta})} \\
    & = u^b(\overline{\theta}) - \chi \log D^*(\delta) - u^b(\underline{\theta}) + \chi \log \frac{x^*(\delta)}{1-x^*(\delta)} \\
    & = \chi\delta - \chi \log D^*(\delta) - \chi \log \frac{1-x^*(\delta)}{x^*(\delta)} \equiv \underline{F}^b_3(\delta).
  \end{align*}
  
  \paragraph{Case 4:}$k=2, \ \ell=1, \ \theta  = \overline{\theta}$. In this case, we have
  \begin{align*}
    F^b &\geq P_1^b(\delta) - u^b(\overline{\theta}) + \chi \log \frac{\mu_1^*(\overline{\theta})}{\mu_2^*(\overline{\theta})} \\
    & = u^b(\overline{\theta}) - \chi \log D^*(\delta) - u^b(\overline{\theta}) + \chi \log \frac{1-x^*(\delta)}{x^*(\delta)} \\
    & = - \chi \log D^*(\delta) + \chi \log \frac{1-x^*(\delta)}{x^*(\delta)} \equiv \underline{F}^b_4(\delta).
  \end{align*}

  From the observations above, we have $\max\{\underline{F}^b_1(\delta), \underline{F}^b_2(\delta), \underline{F}^b_3(\delta), \underline{F}^b_4(\delta)\} = \underline{F}^b_1(\delta)$, which yields the buyer's termination fee bound $F^b(\delta) \geq \chi\delta - \chi \log D^*(\delta)>0$. To see the strict positivity of the bound, observe that $D^*(\delta) = 1-x^*(\delta) + x^*(\delta)e^\delta < e^\delta$ for all $\delta > \delta^*$, which implies that $\chi\delta - \chi \log D^*(\delta) > 0$.

   The seller's fee is bounded by $F^s(\delta) \leq  \min_{\substack{k \neq \ell \\ \theta \in \Theta}} \left\{ P_k^s(\delta) - u^s(\theta) + \chi \log \frac{\mu_\ell^*(\theta)}{\mu_k^*(\theta)} \right\}$.  There are also four cases, corresponding to the four possible combinations of $(k, \ell)$ and $\theta$.

  \paragraph{Case 1:}$k=1, \ \ell=2, \ \theta  = \underline{\theta}$. In this case, we have
  \begin{align*}
    F^s &\leq P_1^s(\delta) - u^s(\underline{\theta}) + \chi \log \frac{\mu_2^*(\underline{\theta})}{\mu_1^*(\underline{\theta})} \\
    & =  u^s(\underline{\theta}) + \chi \log D^*(\delta) - \chi \log \frac{x^*(\delta)}{1-x^*(\delta)} - u^s(\underline{\theta}) + \chi \log \frac{1-x^*(\delta)}{x^*(\delta)} \\
    & =\chi \log D^*(\delta) +2\chi \log \frac{1-x^*(\delta)}{x^*(\delta)} \equiv \overline{F}^s_1(\delta) = - \underline{F}^b_2(\delta).
  \end{align*}

  \paragraph{Case 2:}$k=1, \ \ell=2, \ \theta  = \overline{\theta}$. In this case, we have
  \begin{align*}
    F^s &\leq P_1^s(\delta) - u^s(\overline{\theta}) + \chi \log \frac{\mu_2^*(\overline{\theta})}{\mu_1^*(\overline{\theta})} \\
    & =  u^s(\underline{\theta}) + \chi \log D^*(\delta) - \chi \log \frac{x^*(\delta)}{1-x^*(\delta)} - u^s(\overline{\theta}) + \chi \log \frac{x^*(\delta)}{1-x^*(\delta)} \\
    & = -\chi \delta + \chi \log D^*(\delta) \equiv \overline{F}^s_2(\delta) = - \underline{F}^b_1(\delta).
  \end{align*}

  \paragraph{Case 3:}$k=2, \ \ell=1, \ \theta  = \underline{\theta}$. In this case, we have
  \begin{align*}
    F^s &\leq P_2^s(\delta) - u^s(\underline{\theta}) + \chi \log \frac{\mu_1^*(\underline{\theta})}{\mu_2^*(\underline{\theta})} \\
    & =  u^s(\underline{\theta}) + \chi \log D^*(\delta) - u^s(\underline{\theta}) + \chi \log \frac{x^*(\delta)}{1-x^*(\delta)} \\
    & = \chi \log D^*(\delta) - \chi \log \frac{1-x^*(\delta)}{x^*(\delta)} \equiv \overline{F}^s_3(\delta) = - \underline{F}^b_4(\delta).
  \end{align*}

  \paragraph{Case 4:}$k=2, \ \ell=1, \ \theta  = \overline{\theta}$. In this case, we have
  \begin{align*}
    F^s &\leq P_2^s(\delta) - u^s(\overline{\theta}) + \chi \log \frac{\mu_1^*(\overline{\theta})}{\mu_2^*(\overline{\theta})} \\
    & =  u^s(\underline{\theta}) + \chi \log D^*(\delta) - u^s(\overline{\theta}) + \chi \log \frac{1-x^*(\delta)}{x^*(\delta)} \\
    & = -\chi \delta + \chi \log D^*(\delta) + \chi \log \frac{1-x^*(\delta)}{x^*(\delta)} \equiv \overline{F}^s_4(\delta) = - \underline{F}^b_3(\delta).
  \end{align*}

  From the observations above, we have $\min\{\overline{F}^s_1(\delta), \overline{F}^s_2(\delta), \overline{F}^s_3(\delta), \overline{F}^s_4(\delta)\} = \overline{F}^s_2(\delta)$, which yields the seller's termination fee bound $F^s(\delta) \leq -\chi\delta + \chi \log D^*(\delta)<0$.
\end{proof}

\section{Extensions}
\label{extensions_section}

\subsection{Informational fine-tuning under general assumptions}

Our informational fine-tuning insight extends to much more general payoff environments. To see this, relax our baseline assumption that $u^b(\theta)>u^s(\theta)$ for all $\theta\in\Theta$ and assume instead only $u^b(\theta), u^s(\theta)>0$ for all $\theta\in\Theta$\footnote{This specification accommodates both our baseline model and, in particular, a finite counterpart of the private-values environment of \cite{MyersonSatterthwaite1983} by setting $\theta=(v^b,v^s)$, $u^b(\theta)=v^b$, $u^s(\theta)=v^s$, and $\mu_0(v^b, v^s) \equiv \mu_0^b(v^b) \mu_0^s(v^s)$ for some probability distributions $\mu_0^b$ and $\mu_0^s$.}. Partition the state space into the set of trading states $\Theta^T$ and the set of non-trading states $\Theta^N$, where
\begin{equation*}
    \Theta^T\equiv\{\theta\in\Theta\mid u^b(\theta)>u^s(\theta)\},
    \qquad
    \Theta^N\equiv\{\theta\in\Theta\mid u^b(\theta)\leq u^s(\theta)\}.
\end{equation*}
In an \textit{ex post} efficient equilibrium, trade occurs with probability one in every state in $\Theta^T$ and with probability zero in every state in $\Theta^N$.

While efficiency no longer requires common knowledge of beliefs at the interim stage, it requires common knowledge of beliefs conditional on whether or not trade takes place. The following theorem formalizes this insight.

\begin{theorem}[Informational fine-tuning]
\label{informational_fine_tuning_general_valuations_theorem}
Suppose \hyperref[cost_of_information_assumption]{Assumption~\ref*{cost_of_information_assumption}} holds. If $\alpha$ is an efficient information structure, then for any non-null $\Xi\in\{\Theta^T,\Theta^N\}$, the conditional information structure $\alpha(\cdot\mid\Xi)$ induces \hyperref[common_knowledge_of_beliefs_definition]{common knowledge of beliefs} over $\Xi$.
\end{theorem}

We do not provide a complete formal proof of \hyperref[informational_fine_tuning_general_valuations_theorem]{Theorem~\ref*{informational_fine_tuning_general_valuations_theorem}} but we note that its proof follows essentially the same argument as that of \hyperref[perfect correlation of signal realizations lemma]{Theorem~\ref*{perfect correlation of signal realizations lemma}}. The key observation is that the perturbation underlying the Agreement Lemma leaves the deviating player's gross payoff unchanged whenever the two states involved in the perturbation require the same efficient allocation. Applying the pairwise argument to all pairs of states within $\Theta^T$ and within $\Theta^N$, respectively, establishes the desired result.

Thus, even when efficiency does not require the players to be symmetrically informed at the interim stage, it severely restricts the nature of their informational asymmetries. Observing whether or not trade takes place must alone be sufficient to establish common knowledge of their posterior beliefs about the payoff-relevant state.

\subsection{(Im)possibility without voluntary participation} Observe that the impossibility result of \hyperref[impossibility_of_unintermediated_trade_theorem]{Theorem \ref*{impossibility_of_unintermediated_trade_theorem}} continues to hold even if we dispense with the \hyperref[voluntary_participation_definition]{voluntary participation} requirement. Indeed, its proof relies only on the stationarity conditions in \eqref{stationary_condition_buyer} and \eqref{stationary_condition_seller}, the dual feasibility conditions in \eqref{dual_feasibility}, and the complementary slackness conditions in \eqref{complementary_slackness}, all of which remain necessary for implementability in \hyperref[entropy_fcd_example]{Entropy-FCD} environments even in the absence of opt-out messages. Thus, the impossibility of sustaining non-trivial learning in an \textit{ex post} efficient equilibrium of an \hyperref[unintermediated_mechanism_definition]{unintermediated} mechanism stems not from the players' ability to abstain from participation, but from the inability of the mechanism to align their information acquisition incentives so as to sustain \hyperref[common_knowledge_of_beliefs_definition]{common knowledge of beliefs}.

\end{document}